\documentclass[twocolumn,prd,10pt,tightenlines,aps,letterpaper,amsmath,amssymb,preprintnumbers,showpacs,floatfix,longbibliography,nofootinbib,superscriptaddress]{revtex4-2}
\usepackage{subfiles}
\usepackage{siunitx}
\usepackage{graphicx}
\graphicspath{ {./figures/} }
\usepackage[export]{adjustbox}
\usepackage[caption=false]{subfig}
\usepackage{bm}  %
\usepackage{makecell} %
\usepackage{siunitx}
\allowdisplaybreaks %
\usepackage[hypertexnames=true]{hyperref}
\usepackage{tikz}
\usepackage{pgfplots}
\pgfplotsset{compat=1.18}
\usepackage{amsmath}

\definecolor{AoneColor}{RGB}{0,114,178}
\definecolor{EColor}{RGB}{213,94,0}
\definecolor{TtwoColor}{RGB}{0,158,115}

\usepackage[capitalize]{cleveref}
\crefname{equation}{Eq.}{Eqs.}
\crefname{figure}{Fig.}{Figs.}
\crefname{table}{Tab.}{Tabs.}
\crefname{section}{Sec.}{Secs.}
\crefname{appendix}{App.}{Apps.}

\Crefname{table}{Table}{Tables}
\Crefname{figure}{Figure}{Figures}

\hypersetup{
    colorlinks=true,       %
    linkcolor=blue,          %
    citecolor=blue,        %
    filecolor=blue,      %
    urlcolor=blue           %
}

\usepackage{slashed}
\usepackage{mathtools}
\usepackage{listings}
\usepackage{pgf}
\usepackage{fancyvrb}
\usepackage{longtable}
\usepackage{siunitx}
\usepackage{braket}
\usepackage{duckuments}
\usepackage{soul}
\usepackage{comment}

\usepackage{enumitem} %

\newcommand{\id}[0]{\bm{1}}

\usepackage[normalem]{ulem} %
\usepackage{dsfont} %

\usepackage{tikz}
\usetikzlibrary{shapes,arrows,chains}
\usetikzlibrary{calc}
\usetikzlibrary{patterns}
\usetikzlibrary{patterns}
\usetikzlibrary{positioning,decorations.pathmorphing,decorations.markings}

\tikzset{>=latex}
\tikzset{every picture/.style={line width=0.75pt}}

\usepackage{array}
\newcolumntype{P}[1]{>{\centering\arraybackslash}p{#1}}

\usepackage{soul}

\DeclareMathAlphabet{\mathbbb}{U}{bbold}{m}{n}

\definecolor{listinggreen}{rgb}{0,0.6,0}
\definecolor{listinggray}{rgb}{0.5,0.5,0.5}
\definecolor{listingmauve}{rgb}{0.58,0,0.82}
\definecolor{listingkeywordcolor}{rgb}{1.0,0.4,0.0}
\definecolor{listinglightgray}{rgb}{0.8863,0.8863,0.8863}

\newcommand{\Id}[0]{\mathds{1}}

\newcommand{\imag}{\mathrm{i}}

\usepackage{colortbl}

\newcommand{\lsp}{\Lambda_{\cal S}}

\newcommand{\SUF}{\texorpdfstring{SU(3)\ensuremath{_\text{F}}}{SU(3)F}}

\newcommand{\Egap}{\hat{E}_{\text{miss}}}

\extrafloats{128}

\usepackage{orcidlink}
\begin{document}

\preprint{FERMILAB-PUB-26-0704-T}
\preprint{INT-PUB-26-045}
\preprint{MIT-CTP/6139}

\title{H-dibaryon bound state from 
QCD with $m_\pi/M_N = 1/2$}

\author{William Detmold\,\orcidlink{0000-0002-0400-8363}}
\affiliation{Center for Theoretical Physics - A Leinweber Institute, Massachusetts Institute of Technology, Cambridge, MA 02139, USA}
\author{Yang Fu\,\orcidlink{0000-0002-8965-1402}}
\affiliation{Center for Theoretical Physics - A Leinweber Institute, Massachusetts Institute of Technology, Cambridge, MA 02139, USA}
\author{Anthony V. Grebe\,\orcidlink{0000-0003-1032-0158}}
\affiliation{Department of Physics and Maryland Center for Fundamental Physics, University of Maryland, College Park, MD 20742, USA}
\author{Daniel C. Hackett\,\orcidlink{0000-0001-6039-3801}}
\affiliation{Institute for Nuclear Theory, University of Washington, Seattle, WA 98195-1550, USA}
\affiliation{Fermi National Accelerator Laboratory, Batavia, IL 60510, USA}
\author{Jakob~Hoffmann\,\orcidlink{0009-0009-8584-2517}}
\affiliation{Institut f\"ur Theoretische Physik, Goethe-Universit\"at Frankfurt, D-60438 Frankfurt am Main, Germany}
\author{Marc~Illa\,\orcidlink{0000-0003-3570-2849}}
\affiliation{InQubator for Quantum Simulation (IQuS), Department of Physics, University of Washington, Seattle, WA 98195, USA}
\author{Robert J. Perry\,\orcidlink{0000-0002-2954-5050}}
\affiliation{Center for Theoretical Physics - A Leinweber Institute, Massachusetts Institute of Technology, Cambridge, MA 02139, USA}
\author{Phiala E. Shanahan\,\orcidlink{0000-0002-0916-7603}}
\affiliation{Center for Theoretical Physics - A Leinweber Institute, Massachusetts Institute of Technology, Cambridge, MA 02139, USA}
\author{Michael L. Wagman\,\orcidlink{0000-0001-7670-1880}}
\affiliation{Fermi National Accelerator Laboratory, Batavia, IL 60510, USA}

 \begin{figure}
   \vskip -1.0cm
   \leftline{\includegraphics[width=0.15\textwidth]{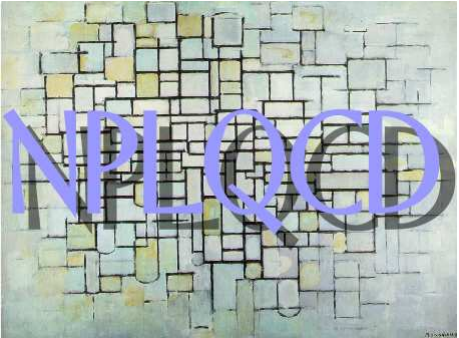}}
 \end{figure}

\begin{abstract}
  A determination of the H-dibaryon binding energy and associated scattering phase shifts in quantum chromodynamics (QCD) is presented in the limit of exact \SUF{} symmetry at a quark mass corresponding to $m_\pi/M_N=1/2$. Lattice QCD calculations on 11 ensembles of gauge-field configurations spanning a factor of two in lattice spacing and a factor of three in spatial extent are used to constrain near-threshold continuum-limit scattering amplitudes.
  Discretization effects are included in the analysis of finite-volume quantization conditions through corrections to scattering parameters as well as through additive corrections to finite-volume energies, which can also straightforwardly incorporate quark-mass mistuning and other nuisance effects.
  Spectral bounds computed from Lanczos spectroscopy methods provide rigorous constraints on the finite-volume energies under the assumption that no more than one bound state is present. 
  No assumptions about the size of excited-state effects or interpolating-operator overlaps are required.
  The L\"uscher method is used to extract S-wave and D-wave scattering phase shifts and the H-dibaryon is identified as a bound-state pole in the baryon-baryon scattering amplitude at this set of quark masses. 
\end{abstract}

\maketitle

\tableofcontents

\section{Introduction}

The H-dibaryon is a hypothesized bound state with the quantum numbers of spin $J=0$, isospin $I=0$, strangeness $S=-2$, and baryon number $B=2$. Its existence was initially postulated by Jaffe in the 1970s~\cite{Jaffe:1976yi} on the basis of calculations in the MIT bag model and more generally on the strongly attractive nature of quark-model interactions in this channel.
Stable neutral dibaryons with these quantum numbers
are also debated as potential dark matter candidates~\cite{Farrar:2003qy,Farrar:2017eqq,Kolb:2018bxv,McDermott:2018ofd,Gross:2018ivp,Azizi:2019xla,Moore:2024mot}. Experimental evidence for the existence or non-existence of this state comes from a number of sources including from experiments with stopped kaon beams \cite{Dover:1982zh,E885:2000ped,Yoon:2007aq}, studies of doubly-$\Lambda$ hypernuclear decays \cite{Takahashi:2001nm} and more recent direct searches and femtoscopy studies in heavy-ion collisions \cite{ALICE:2018ysd,Fabbietti:2020bfg}. The current consensus points towards an above-threshold enhancement but new searches are underway at the JPARC E42 experiment \cite{Kim:2022bwb} and through both anti-proton experiments \cite{Maury:2014gxa,Caravita:2025peq} and heavy ion collisions \cite{ALICE:2022wpn} planned at CERN. 

Numerous theoretical predictions for the H-dibaryon have been made 
based on hadronic models, effective field theory, and using lattice quantum chromodynamics (LQCD), with 
mixed results \cite{Gal:2016boi}. 
At unphysical quark masses, significant progress has been made in LQCD, with multiple groups finding evidence for a bound state at quark masses corresponding to pion masses in the range $m_\pi\in[0.4,1.0]$ GeV \cite{Mackenzie:1985vv,Iwasaki:1987db,Pochinsky:1998zi,Wetzorke:2002mx,Luo:2007zzb,Beane:2009py,Luo:2011ar,NPLQCD:2010ocs,Inoue:2010es,Inoue:2011ai,NPLQCD:2012mex,Sasaki:2016gpc,Wagman:2017tmp,Francis:2018qch,Green:2021qol,BaSc:2026fdy}. A single calculation at 
lighter quark masses, 
$m_\pi\sim0.23$ GeV~\cite{Beane:2011zpa}, is inconclusive regarding the existence of a bound state and efforts to use effective field theory (EFT) to control extrapolations to the physical quark masses indicate a very shallow bound state~\cite{Beane:2011zpa,Hu:2026pyr} or an unbound system~\cite{Shanahan:2011su,Haidenbauer:2011ah,Haidenbauer:2011za,Shanahan:2013yta,Yamaguchi:2016kxa}. Additional indications \cite{Green:2021qol}, albeit with statistical limitations, are that for some lattice actions there are significant discretization effects that may affect previous results and that effects of excited states may be underestimated~\cite{Iritani:2016jie,Amarasinghe:2021lqa,Detmold:2026shh,Detmold:2026vjx}. 
Given this situation, new first-principles calculations in LQCD that build on existing work and seek to fully quantify all uncertainties are warranted. 

This work focuses on the H-dibaryon at a single unphysically-heavy \SUF-symmetric set of quark masses where the ratio of the pion mass to the nucleon mass is $m_\pi/M_N=1/2$. While ultimately the status of the H-dibaryon in nature requires calculations with physical quark masses, the quark-mass dependence of this state is interesting in and of itself. The chosen  quark mass is an interesting %
point in the parameter space of QCD as there are previous LQCD calculations at similar quark masses that suggest the existence of a bound state, albeit with unquantified uncertainties from discretization artifacts and potentially underestimated excited-state effects. Calculations at this mass point are also computationally cheaper than those at the physical quark masses, enabling a detailed exploration of methodologies. Given the complexity of spectroscopy in two-baryon systems \cite{Detmold:2026shh,Detmold:2026vjx}, such an exploration is particularly important before embarking on physical-point calculations. 

Determination of the properties of exclusive hadronic scattering amplitudes from Euclidean-space LQCD calculations necessarily~\cite{Maiani:1990ca} involves two stages. First, the finite-volume (FV) energies of the scattering system must be determined from analysis of spectroscopic calculations. Secondly, the shifts in these energies must be processed into scattering phase-shift information using the L\"uscher method \cite{Luscher:1986pf} or matched to finite-volume EFTs (FVEFT) and extrapolated to infinite volume in the context of that theory \cite{Eliyahu:2019nkz,Detmold:2021oro,Sun:2022frr,Detmold:2023lwn}. This procedure is complicated by the need to incorporate systematic effects in the LQCD calculations from discretization, mass mistunings, and excited-state spectroscopic contamination. 

Excited-state effects and associated uncertainties  are particularly relevant in cases such as two-hadron scattering where a dense spectrum is expected and the Euclidean time extent reliably probed by correlation functions is insufficient to filter out excitations. Refs.~\cite{Detmold:2026shh,Detmold:2026vjx} showed that the common \textit{$N$-state-saturation} assumptions used in most two-baryon studies to date can fail dramatically when the overlap of the chosen set of interpolating operators onto the eigenstates of the theory is small. These works explored new analysis tools that are less reliant on such assumptions: \textit{residual bounds} introduced to LQCD spectroscopy in Refs.~\cite{Wagman:2024rid} that only rely on Hermiticity of the transfer matrix, and \textit{gap bounds} that only make assumptions about spectral gaps~\cite{Detmold:2026shh,Detmold:2026vjx}. 
Under the \emph{no-missing-states} assumption required for the validity of gap bounds, \emph{variational bounds} arising from Cauchy's interlacing theorem (see for example Refs.~\cite{Fleming:2023zml,Detmold:2024iwz}) provide additional upper bounds that can be combined with gap lower bounds. %
In this work, this combination of \emph{spectral bounds} is used to rigorously constrain 
the H-dibaryon binding energy and the \SUF-singlet scattering phase shift without assuming $N$-state saturation or any other implicit assumptions about interpolating-operator quality. 
The results are compared with analyses of energy estimators based on commonly applied $N$-state saturation assumptions.

Various approaches to mass mistunings and in particular to lattice discretization effects are possible in the context of hadronic scattering amplitudes and are explored in this work. 
While previous works \cite{Green:2021qol} have included such effects in parameterizations of the scattering amplitude or as a further rotational symmetry-breaking step \cite{Hansen:2024cai}, the nonlinear relations between energies and scattering information encountered in the L\"uscher method or FVEFT suggest that discretization effects in multi-hadron spectroscopy are more naturally addressed at the level of lattice-spacing-dependent effects in the FV energy levels (these are already physical quantities).
Various parameterizations for these effects 
are explored for both fits to energy estimators assuming $N$-state saturation as well as determinations of spectral-bound constraints.

In order to test these strategies and determine the nature of the H-dibaryon and the related scattering amplitude, LQCD calculations are performed using 11 ensembles of gauge-field configurations with spatial extents from 2.4 to 7.2 fm and lattice spacings ranging from 0.077 to 0.15 fm,
and a range of quark masses near the target $m_\pi/M_N=1/2$ point. Spectroscopy is performed in the \SUF-singlet channel containing the H-dibaryon for six irreducible representations (irreps) of the little groups for four different center-of-mass boosts with 5--33 interpolating operators included per boost. 
Through analysis of these calculations, the low-energy  scattering phase shifts in the \SUF-singlet channel are determined in the $S$ and $D$ partial waves and it is concluded that the H-dibaryon is bound at this mass point.

This work is organized as follows.
Section~\ref{sec:op} describes the construction of two-baryon interpolating operators in the \SUF-singlet channel, the contraction methods used to compute their correlation functions, and the Lanczos methods used to extract energy estimators and spectral bounds.
Section~\ref{sec:QC} reviews the quantization condition relating finite-volume energies to scattering amplitudes and introduces the parameterizations of discretization effects used in this work.
Section~\ref{sec:bounds_methods} develops statistical methods for stochastic two-sided spectral bounds and their constraints on scattering parameters.
The LQCD ensembles studied here and spectroscopy results are presented in Sec.~\ref{sec:results}.
Scattering-amplitude fits to energy estimators assuming $N$-state saturation are presented in Sec.~\ref{sec:FV_fits}.
Spectral-bound analysis of the H-dibaryon binding energy and phase shifts which does not rely on this assumption is presented in Sec.~\ref{sec:bounds}.
Conclusions are given in Sec.~\ref{sec:conclusions}.
Appendix~\ref{app:su3flavor_irrep} details the flavor structure of the two-baryon operators.
Appendix~\ref{app:tmax} shows additional correlation-function analysis plots.
Appendix~\ref{app:Wilks} proves coverage properties of spectral-bound confidence intervals.

\section{Two-baryon correlation functions}
\label{sec:op}

\subsection{Interpolating operators}\label{sec:interps}

For the single octet baryon, symmetric correlation functions are built from baryon interpolating operators
\begin{equation}
    B_\sigma(x) = \varepsilon_{ijk}T^{(B)}_{uvw} 
    \ q^{iT}_{u}(x)C\gamma_5 P_+q^j_{v}(x)\ \Pi_\sigma q^k_{w}(x),
\end{equation}
where  $i,\ j,\ k$ are color indices, and $u,\ v,\ w$ are flavor indices, and the flavor tensor $T^{(B)}$ specifies the particular octet baryon, where $B\in\{p, n, \Sigma^-, \Sigma^0, \Sigma^+, \Xi^-, \Xi^0, \Lambda\}$, see \cref{app:su3flavor_irrep} for details. This ensures that the single-baryon operators transform in the octet representation of \SUF{}.
The quark fields are four-component spinors and $C = \gamma_2\gamma_4$ is the Euclidean charge conjugation matrix, $P_\pm = (1\pm\gamma_4)/2$ is the parity projector, and
\begin{equation}
  \begin{split}
    \Pi_\sigma = \begin{cases} P_{+} \left(  \Id - (-1)^\sigma \imag \gamma_1 \gamma_2 \right)/2, & \sigma \in \{0,1\}\ 
    \\ 
    P_{-} \left( \Id - (-1)^\sigma \imag \gamma_1 \gamma_2 \right)/2, & \sigma \in \{2,3\}\ 
    \end{cases},
  \end{split}
\end{equation}
projects the quark spin to a specific row $\sigma \in \{0,\ldots,3\}$ of the spinor representation ($G_1^+ \oplus G_1^-$) of the lattice isometry group $O_h^D$.

Sets of interpolating operators for two-baryon systems are constructed from  products of  plane-wave-projected single-baryon operators as 
\begin{equation}
  \begin{split}
\label{eq:dibaryon}
    D^{B_1B_2}_{\sigma_1\sigma_2\bm{n}_1}(t,\bm{P}) &= \sum_{\bm{x}_1,\bm{x}_2 \in \Lambda_{\mathcal{S}}} 
  \psi_{\bm{n}_1}(\bm{P};\bm{x}_1,\bm{x}_2) \\
    &\hspace{20pt} \times B_{1\sigma_1}(t,\bm{x}_1)\,  B_{2\sigma_2}(t,\bm{x}_2),
  \end{split}
\end{equation} 
where $\bm{x}_i$ are spatial lattice coordinates, 
$\Lambda_{\mathcal{S}}$ is a sparse sublattice with $L/\mathcal{S}$ sites in each dimension that is introduced to make the volume sums computationally tractable as described in Refs.~\cite{Detmold:2019fbk,Amarasinghe:2021lqa}, and $\sigma_1, \sigma_2 \in \{0,1\}$ label the rows of the positive-parity ($G_1^+$) single-baryon operators, so that operators are constructed in the product basis of single-baryon spins.
The spatial wave function $\psi$ is taken to be a product of plane waves,
\begin{equation}
\psi_{\bm{n}_1}(\bm{P};\bm{x}_1,\bm{x}_2) = e^{\imag \frac{2\pi}{L} \left( \bm{n}_1 \cdot \bm{x}_1 + \bm{n}_2 \cdot \bm{x}_2 \right)},
\end{equation}
where $\bm{P}=\frac{2\pi}{L}\bm{d}$ labels the center-of-mass (CoM) boosts with
\begin{equation}
     \bm{d} \in \left\{ (0,0,0),\, (1,0,0),\, (0,1,1), \, (1,1,1) \right\},
\end{equation}
and $\tfrac{2\pi}{L}\bm{n}_1$ and $\tfrac{2\pi}{L}\bm{n}_2=\tfrac{2\pi}{L}(\bm{d}-\bm{n}_1)$ are the single-baryon momenta.
Operators are organized into \emph{shells} labeled by $s = \lceil (|\bm{n}_1|^2 + |\bm{n}_2|^2)/2 \rceil$.
In the rest frame, where $\bm{n}_2 = -\bm{n}_1$, shells simply correspond to $s = |\bm{n}_1|^2$.

Operators for fixed boost but different ${\bm n}_1$, $\sigma_1$, and $\sigma_2$ are combined into irreps of the little group corresponding to the boost momentum vector by a single combined projection of the spatial and spin wavefunctions, implemented using the \texttt{mhi} software library~\cite{Detmold:2024ifm}. Since the putative H-dibaryon is even parity, only irreps that correspond to $\ell=0$ and $\ell=2$ orbital angular momentum are considered. Because $\ell=0$ and $\ell=2$ states have FV-induced mixing in some boosted frames studied here, irreps of the appropriate little group of lattice isometries that dominantly overlap with both $\ell=0$ and $\ell=2$ are included.
The flavor-singlet combination defined below is symmetric under baryon exchange, so only space-spin combinations that are antisymmetric under exchange contribute.
In boosted frames, where parity is not a good quantum number, the $A_1$ irreps therefore receive contributions from both spin-singlet combinations with exchange-symmetric spatial wavefunctions and spin-triplet combinations with exchange-antisymmetric spatial wavefunctions. %

Two-baryon operators constructed as products of single-baryon operators do not transform as irreducible representations of \SUF{}. In particular, these operators may be decomposed into a direct sum of flavor irreps:
\begin{equation}
\mathbf{8}_{{\rm MA}}\otimes \mathbf{8}_{{\rm MA}} = \mathbf{1} \oplus \mathbf{8}_{{\rm S}} \oplus \mathbf{8}_{{\rm A}} \oplus \mathbf{10}\oplus \overline{\mathbf{10}}\oplus \mathbf{27}.
\end{equation}
The focus of this work is on the \SUF{} flavor-singlet channel which has previously been found to hold the lowest-energy two-baryon state~\cite{NPLQCD:2012mex}.\footnote{Preliminary studies of other flavor irreps indicate that this is also the case for the current calculations, but a detailed analysis is left to future work.}
Flavor-symmetric two-baryon operators in the baryon basis are defined to be\footnote{Operator indices and arguments are suppressed for clarity.}
\begin{align}
&\mathcal{O}_1 =\frac{1}{2}\left[D^{\Lambda \Sigma^0}+D^{\Sigma^0\Lambda}  \right], &
&\mathcal{O}_2  =D^{\Lambda\Lambda}, \nonumber \\
&\mathcal{O}_3  =D^{\Sigma^0\Sigma^0}, &
&\mathcal{O}_4  =\frac{1}{2}\left[D^{\Sigma^+\Sigma^-} + D^{\Sigma^-\Sigma^+} \right], \nonumber\\
&\mathcal{O}_5  =\frac{1}{2}\left[D^{\Xi^- p} + D^{p \Xi^-} \right], &
&\mathcal{O}_6  =\frac{1}{2}\left[D^{\Xi^0 n} + D^{n \Xi^0} \right]. \nonumber
\end{align}
The linear combination of these two-baryon-basis operators that projects onto the \SUF{} singlet, $\mathbf{1}$, is
\begin{equation}
D^\mathbf{1} = \tfrac{1}{4}\mathcal{O}_2+\tfrac{1}{4}\mathcal{O}_3 + \tfrac{1}{2}\mathcal{O}_4+\tfrac{1}{2}\mathcal{O}_5+\tfrac{1}{2}\mathcal{O}_6 .
\end{equation}
Relative to the \SUF{} Clebsch--Gordan coefficients $\sqrt{1/8}$ and $\sqrt{1/4}$, the coefficients of $\mathcal{O}_2$ and $\mathcal{O}_3$ include additional factors of $1/\sqrt{2}$ that compensate for the baryon-exchange contractions that are present only for identical baryons, which make the norms of $D^{\Lambda\Lambda}$ and $D^{\Sigma^0\Sigma^0}$ larger by a factor of $\sqrt{2}$ than those of the other baryon-pair operators; see \cref{app:su3flavor_irrep} for the derivation.
Using these dibaryon operators, correlation matrices
\begin{equation}
\widetilde C_{ab}(t;\Gamma,\bm{P}) = \braket{D_a^\mathbf{1}(t,\Gamma,\bm{P}) D_b^{\mathbf{1}\dagger}(0,\Gamma,\bm{P})},
\label{eq:tildeCij}
\end{equation}
where $a,b$ are labels which enumerate the operators in the hypercubic irrep $\Gamma$ and center-of-mass frame $\bm{P}$, can be computed. 

\subsection{Contractions}

The correlation functions in \cref{eq:tildeCij} require the contraction of six quark propagators between four different spatial locations that are summed over, naively requiring ${\cal O}(V_{\mathcal{S}}^4)$ operations, where $V_{\mathcal{S}} = L^3 / \mathcal{S}^3$.
Since flavor and irrep projections are linear, it is convenient to first compute correlation functions of the product-basis operators in \cref{eq:dibaryon} with definite spins and flavors,
\begin{equation}
    G^{B_1B_2;B_1'B_2'}_{\sigma_1\sigma_2\bm{n}_1;\sigma_1'\sigma_2'\bm{n}_1'}(t) = \left< D^{B_1B_2}_{\sigma_1\sigma_2\bm{n}_1}(t,\bm{P})\, D^{B_1'B_2'\dagger}_{\sigma_1'\sigma_2'\bm{n}_1'}(0,\bm{P}) \right>.
\label{eq:Gpw}
\end{equation}
The flavor-singlet plane-wave correlation function is
\begin{equation}
  \begin{split}
    G^{\mathbf{1}}_{\sigma_1\sigma_2\bm{n}_1;\sigma_1'\sigma_2'\bm{n}_1'}(t) &= \sum_{B_1B_2} \sum_{B_1'B_2'} T^{\mathbf{1}}_{B_1B_2} T^{\mathbf{1}}_{B_1'B_2'}\, \\
    &\hspace{30pt} \times G^{B_1B_2;B_1'B_2'}_{\sigma_1\sigma_2\bm{n}_1;\sigma_1'\sigma_2'\bm{n}_1'}(t),
\label{eq:Gsinglet}
  \end{split}
\end{equation}
where $T^{\mathbf{1}}_{B_1B_2}$ are the coefficients of the flavor-singlet operator in the baryon-pair basis, $D^{\mathbf{1}} = \sum_{B_1B_2} T^{\mathbf{1}}_{B_1B_2} D^{B_1B_2}$, and the correlation-function matrix of \cref{eq:tildeCij} is then obtained as
\begin{equation} \label{eq:Cproj}
  \begin{split}
    \widetilde C_{ab}(t;\Gamma,\bm{P}) &= \sum_{\bm{n}_1, \sigma_1\sigma_2} \sum_{\bm{n}_1', \sigma_1'\sigma_2'} U^{\bm{P},\Gamma}_{a,\sigma_1\sigma_2\bm{n}_1} \left[ U^{\bm{P},\Gamma}_{b,\sigma_1'\sigma_2'\bm{n}_1'} \right]^* \\
    &\hspace{30pt} \times G^{\mathbf{1}}_{\sigma_1\sigma_2\bm{n}_1;\sigma_1'\sigma_2'\bm{n}_1'}(t),
  \end{split}
\end{equation}
where $U^{\bm{P},\Gamma}_{a,\sigma_1\sigma_2\bm{n}_1}$ is the change-of-basis matrix from the product basis to the $a$-th operator in the little-group irrep $\Gamma$, which performs the combined space-spin projection and is computed using \texttt{mhi}~\cite{Detmold:2024ifm}.

The nominal $O(V_{\mathcal{S}}^4)$ cost of computing \cref{eq:Gpw} is reduced to $O(V_{\mathcal{S}}^3)$ by defining local and bilocal baryon blocks (generalizing from nucleon blocks in Ref.~\cite{Amarasinghe:2021lqa}).
The bilocal block in which source quark field $q \in \{1,2,3\}$ is connected to the sink operator at $\bm{x}_2$ while the other two quarks are connected to $\bm{x}_1$ is defined by
\begin{equation}
  \begin{split}
    \mathfrak{E}^{B(q)ijk}_{\sigma \bm{n}'}(t;\bm{x}_1,\bm{x}_2) &= \sum_{\alpha'} w_{\alpha'}^{[B]\sigma} \sum_{\bm{y}\in \lsp} e^{-\imag \frac{2\pi}{L} \bm{n}' \cdot \bm{y}}\, \\
    &\hspace{20pt} \times S^{ii'(\alpha')}\left(\bm{x}_{1+\delta_{q,1}},t;\bm{y},0\right) \\
    &\hspace{20pt} \times S^{jj'(\alpha')}\left(\bm{x}_{1+\delta_{q,2}},t;\bm{y},0\right) \\
    &\hspace{20pt} \times S^{kk'(\alpha')}\left(\bm{x}_{1+\delta_{q,3}},t;\bm{y},0\right),
  \end{split}
 \label{eq:exblock1}
\end{equation}
where $w^{[B]\sigma}_{\alpha'}$ are the weights of the single-baryon operator $B_\sigma$, whose $\alpha'$-th term contains quark fields with spin-color indices $i'(\alpha')$, $j'(\alpha')$, $k'(\alpha')$, and $\bm{x}_{1+\delta_{q,r}}$ denotes $\bm{x}_2$ if $q=r$ and $\bm{x}_1$ otherwise.
Here, the sink momenta are labeled by the integer triple $\bm{n}'$, which corresponds to $\bm{n}_1'$ or $\bm{n}_2' = \bm{d} - \bm{n}_1'$.
The bilocal block with two quark propagators connected to the sink at $\bm{x}_2$ and the $q$-th source quark field connected to the sink at $\bm{x}_1$ is simply given by argument interchange as  $\mathfrak{E}^{B(q)ijk}_{\sigma \bm{n}'}(t;\bm{x}_2,\bm{x}_1)$.
Local blocks in which all three source quark fields are connected to the same sink operator correspond to bilocal blocks with coincident arguments,
\begin{equation}
    \mathfrak{B}^{B\, ijk}_{\sigma \bm{n}'}(t;\bm{x}) = \mathfrak{E}^{B(q)ijk}_{\sigma \bm{n}'}(t;\bm{x},\bm{x}).
\label{eq:blockdef}
\end{equation}
In terms of these objects, the plane-wave correlation functions are given by
\begin{equation}
  \begin{split}
    & G^{B_1B_2;B_1'B_2'}_{\sigma_1\sigma_2\bm{n}_1;\sigma_1'\sigma_2'\bm{n}_1'}(t) \\
    &= \sum_{\bm{x}_1, \bm{x}_2 \in \lsp} \psi_{\bm{n}_1}(\bm{P};\bm{x}_1,\bm{x}_2) \sum_{\alpha_1,\alpha_2} w_{\alpha_1}^{[B_1]\sigma_1} w_{\alpha_2}^{[B_2]\sigma_2} \\
    &\hspace{20pt} \times \Big\lbrace \sum_{\mathcal{P} \in \mathbb{P}_0} \sigma_{\mathcal{P}}\, \mathfrak{B}_1^{\mathcal{P}}(t;\bm{x}_1)\, \mathfrak{B}_2^{\mathcal{P}}(t;\bm{x}_2) \\
    &\hspace{30pt} + \sum_{\mathcal{P} \in \mathbb{P}_1} \sigma_{\mathcal{P}}\, \mathfrak{E}_1^{\mathcal{P}}(t;\bm{x}_1,\bm{x}_2)\, \mathfrak{E}_2^{\mathcal{P}}(t;\bm{x}_2,\bm{x}_1) \\
    &\hspace{30pt} + \sum_{\mathcal{P} \in \mathbb{P}_2} \sigma_{\mathcal{P}}\, \mathfrak{E}_1^{\mathcal{P}}(t;\bm{x}_2,\bm{x}_1)\, \mathfrak{E}_2^{\mathcal{P}}(t;\bm{x}_1,\bm{x}_2) \\
    &\hspace{30pt} + \sum_{\mathcal{P} \in \mathbb{P}_3} \sigma_{\mathcal{P}}\, \mathfrak{B}_1^{\mathcal{P}}(t;\bm{x}_2)\, \mathfrak{B}_2^{\mathcal{P}}(t;\bm{x}_1) \Big\rbrace,
\end{split}\label{eq:NN-NNblocks}
\end{equation}
where the index $\alpha = (\alpha_1,\alpha_2)$ labels the terms of the product of sink weights, with spin-color indices $i,j,k \equiv i(\alpha_1),j(\alpha_1),k(\alpha_1)$ and $l,m,n \equiv l(\alpha_2),m(\alpha_2),n(\alpha_2)$, $\mathcal{P}[i]$ denotes the spin-color index of the sink quark field that $\mathcal{P}$ maps to position $i$, and $\sigma_{\mathcal{P}} \equiv \text{sign}(\mathcal{P})$.
The permutations $\mathcal{P}$ of the six sink quark fields that preserve quark flavor between $B_1B_2$ and $B_1'B_2'$ are divided into the sets $\mathbb{P}_r$ in which $r \in \{0,1,2,3\}$ quarks from the first source baryon are connected to the sink at $\bm{x}_2$, and $q^1_{\mathcal{P}}, q^2_{\mathcal{P}} \in \{1,2,3\}$ denote the positions of the unpaired quark fields in the first and second source baryons.
The permuted source blocks appearing in \cref{eq:NN-NNblocks} are abbreviated as
\begin{equation}
  \begin{split}
    \mathfrak{B}_1^{\mathcal{P}}(t;\bm{x}) &\equiv \mathfrak{B}^{B_1'\,\mathcal{P}[i]\mathcal{P}[j]\mathcal{P}[k]}_{\sigma_1'\bm{n}_1'}(t;\bm{x}), \\
    \mathfrak{B}_2^{\mathcal{P}}(t;\bm{x}) &\equiv \mathfrak{B}^{B_2'\,\mathcal{P}[l]\mathcal{P}[m]\mathcal{P}[n]}_{\sigma_2'\bm{n}_2'}(t;\bm{x}), \\
    \mathfrak{E}_1^{\mathcal{P}}(t;\bm{x}_1,\bm{x}_2) &\equiv \mathfrak{E}^{B_1'(q^1_{\mathcal{P}})\mathcal{P}[i]\mathcal{P}[j]\mathcal{P}[k]}_{\sigma_1'\bm{n}_1'}(t;\bm{x}_1,\bm{x}_2), \\
    \mathfrak{E}_2^{\mathcal{P}}(t;\bm{x}_1,\bm{x}_2) &\equiv \mathfrak{E}^{B_2'(q^2_{\mathcal{P}})\mathcal{P}[l]\mathcal{P}[m]\mathcal{P}[n]}_{\sigma_2'\bm{n}_2'}(t;\bm{x}_1,\bm{x}_2),
  \end{split}
\end{equation}
The $r=3$ terms, in which the two baryons are exchanged as a whole, only arise when $B_1$ and $B_2$ have the same quark content.

The $S=-2$, $Q=0$ sector contains six $BB$ pairs, $\{ \Lambda\Sigma^0, \Lambda\Lambda, \Sigma^0\Sigma^0, \Sigma^+\Sigma^-, \Xi^- p, \Xi^0 n \}$, corresponding to the operators $\mathcal{O}_1,\ldots,\mathcal{O}_6$ above. Considering all source/sink combinations, there are naively 36 baryon-pair correlation functions $G^{B_1B_2;B_1'B_2'}$ that need to be computed before forming \cref{eq:Gsinglet}.
However, in the \SUF-symmetric limit the baryon-pair correlation-function matrix is diagonal in the \SUF{} irreps of $\mathbf{8}\otimes\mathbf{8}$, and each exchange-symmetry sector contains only three of them: the flavor-symmetric $\mathbf{27}$, $\mathbf{8}_{\rm S}$, and $\mathbf{1}$, which combine with space-spin wavefunctions that are antisymmetric under baryon exchange, and the flavor-antisymmetric $\mathbf{10}$, $\overline{\mathbf{10}}$, and $\mathbf{8}_{\rm A}$, which combine with exchange-symmetric ones.
Three independent baryon-pair correlation functions, both the spin-singlet and spin-triplet components, therefore determine all six flavor-irrep correlation functions.

In particular, only the three baryon-pair correlation functions $\Lambda\Sigma^0 \to \Lambda\Sigma^0$, $\Xi^0 n \to \Lambda\Sigma^0$, and $\Xi^0 n \to \Xi^0 n$ are computed, and all three symmetric flavor-irrep correlation functions, including $G^{\mathbf{1}}$, are obtained from fixed linear combinations of them that follow from \SUF{} Clebsch--Gordan relations derived in \cref{app:su3flavor_irrep}; the full $6\times 6$ baryon-pair correlation-function matrix is never constructed.
Furthermore, in the \SUF-symmetric limit, the baryon blocks for the nucleon and the $\Lambda$ baryon are identical, and the baryon block for the $\Sigma^0$ can be reconstructed from a linear combination of the nucleon and a spin-transposed version of the nucleon, so only one baryon block needs to be computed.

In addition to the \SUF{} relations, several other performance optimizations substantially accelerated the construction of the nucleon blocks in order to make contractions computationally feasible as detailed in \cref{app:code}.

\subsection{Spectroscopy with Lanczos methods}\label{sec:spec_methods}

Lattice-regularized FV energies are determined by studying matrix elements of the transfer matrix $T$, a Hilbert-space operator that generates discrete time-translations by integer multiples of the lattice spacing.
The Hamiltonian of the corresponding continuum theory is the limit $ H=-\lim_{a\to0} \ln( T)/a$. 
For a given lattice system, the spectrum of  energy eigenvalues $E_n$ can be defined from the transfer-matrix eigenstates $\{\ket{n}\ |\ n = 0,1,2\dots \}$ and corresponding eigenvalues $\lambda_n$, which satisfy
\begin{equation}
T\ket{n} = \lambda_n \ket{n},
\end{equation}
where
$E_n = -\ln\lambda_n$.
Consequently, extracting information about the transfer-matrix eigenvalues over a range of lattice spacings allows information about the eigenvalues of the FV Hamiltonian to be determined.

The symmetrized, unit-normalized correlator matrix for a given boost and little-group irrep is
\begin{equation}
\label{eq:Cab}
C_{ab}(t;\Gamma,\bm{P}) = \frac{1}{2}\frac{\text{Re}[\widetilde C_{ab}(t;\Gamma,\bm{P})+\widetilde C_{ba}(t;\Gamma,\bm{P})]}{\sqrt{\widetilde {C}_{aa}(2m_0;\Gamma,\bm{P})\widetilde {C}_{bb}(2m_0;\Gamma,\bm{P})}},
\end{equation}
where $m_0=1$ and  $a,b$ run over the set of operators.\footnote{The dependence of correlation functions and quantities derived from them on $L_t$, the spatial volume, and action parameters is suppressed.}
Each matrix element may be expressed as a spectral decomposition
\begin{equation}
\begin{split}
  {{C}}_{ab}(t;\Gamma,\bm{P}) &=
\sum_{n=0}^{\infty} Z_{na}^* Z_{nb} e^{-E_n t},
    \label{eq:spectral_decomposition_thermal}
    \end{split}
\end{equation}
where $Z_{n,a} = \langle \Omega | D_a^{\mathbf{1}}(0,\Gamma,\bm{P}) | n \rangle$ and thermal states are suppressed.\footnote{Thermal states are incorporated straightforwardly \cite{Wagman:2024rid,Hackett:2024nbe,Detmold:2026vjx}.}

By applying $m$ iterations of the Lanczos algorithm~\cite{Lanczos:1950zz} to a rank-$r$ correlator matrix built from the elements in \cref{eq:Cab},  Ritz values 
$\lambda_k^{(m)}$ for $k \in \{0,\ldots,m r-1\}$ are produced \cite{Wagman:2024rid}. These are algebraic estimators of transfer-matrix eigenvalues and consequently provide energy estimators as $E^{(m)}_k \equiv - \log \lambda^{(m)}_k$. 
Right and left Ritz vectors $\ket{y_k^{R/L(m)}}$  that generate the $m$th-iteration Krylov-space approximation of $T$,
\begin{equation}
    T^{(m)} = \sum_k \ket{y^{R(m)}_k} \lambda^{(m)}_k \bra{y^{L(m)}_k},
\end{equation}
are also produced by the Lanczos algorithm.
The Ritz vectors are constructed as superpositions of the right and left Krylov vectors 
$\{\ket{k_{ta}^R}\} = \{T^t \ket{ \psi_a } ~|~ \forall\ a,t\}$ and $\{\bra{k_{tb}^L}\} = \{\bra{\psi_b} T^t ~ |~ \forall\ b,t\},$
 where at zero temperature $\ket{\psi_a}= D_a^{\mathbf{1}\dagger}(0,\Gamma,\bm{P})|\Omega\rangle$.

It has been shown~\cite{Fischer:2020bgv,Wagman:2024rid,Ostmeyer:2024qgu,Chakraborty:2024scw,Hackett:2024nbe,Abbott:2025yhm} that the (block) Lanczos method \cite{Golub:1973,Cullum:1974,Golub:1977,Kim:1988,Kim:1990,Bai:1999,Abdel-Rehim:2014} and related Prony~\cite{Prony,Fleming:2004hs,Lin:2007iq,Beane:2009kya,Beane:2009gs,Fleming:2009wb,Fleming:2023zml} and generalized pencil-of-functions~\cite{Hua:1989,Sarkar:1995,Aubin:2010jc,Aubin:2011zz} methods, which compute an exact decomposition of any $r \times r$ correlator matrix of temporal extent $2m$ of the form 
\begin{equation}\label{eq:prony_ritz}
   \bm{C}(t) = \sum_{k=0}^{mr-1} \bm{A}_k e^{-t E_k},
\end{equation}
form a Prony--Ritz equivalence class~\cite{Abbott:2025yhm}. 
In the above equation, $\bm{A}_k$   
is a rank-one matrix, which can be interpreted as the product of overlap factors between Ritz vectors and  initial and final operators, that is $[\bm{A}_k]_{ab} \equiv [Z^R_{ka}]^* Z^L_{kb} $, where $Z^{R/L(m)}_{ka} = \braket{y^{R/L(m)}_k | \psi_a}$.
Ritz values and (un-normalized) right Ritz coefficients $\vec{P}^{R(m)}$  can be obtained from the solution of a generalized eigenvalue problem (GEVP): 
\begin{equation}
\label{eq:hankel_gevp}
\bm{H}^{(1)} \vec{P}^{R(m)}_k = \bm{H}^{(0)} \vec{P}^{R(m)}_k \lambda_k^{(m)},
\end{equation}
where $\bm{H}^{(p)}$ is an $mr \times mr$ block Hankel matrix~\cite{Abbott:2025yhm} with components
\begin{equation}
[\bm{H}^{(p)}_{ij}]_{ab} = C_{ab}(i + j + p),
\end{equation}
where boost- and little-group-irrep-dependence is suppressed for brevity 
and $\vec{P}^{R(m)}$ is an $mr$-component vector with $[\vec{P}^{R(m)}_k]_{ta} = P^{R(m)}_{tak}$.
The corresponding left Ritz coefficients can be obtained as $\bm{P}^L = [\bm{H}^{(0)} \bm{P}^R]^{-1}$ with an additional normalization step required to obtain unit-normalized Ritz vectors~\cite{Hackett:2024xnx,Hackett:2024nbe,Abbott:2025yhm}.

Even with the symmetrized correlation matrix in \cref{eq:Cab}, the Lanczos algorithm produces spurious eigenvalues at finite statistics and a procedure for filtering to the physical states in the spectrum is required. In this work, the Hermitian subspace test~\cite{Hackett:2024xnx} is used to remove complex Ritz values and non-normalizable Ritz vectors.
The ZCW test \cite{Hackett:2024nbe}, in which Ritz values satisfying
\begin{equation}\label{eq:ZCW}
    \Delta_k^{\rm ZCW} \equiv \left| \sum_{ab} Z^{R(m)*}_{ka} [\bm{C}(0)^{-1}]_{ab} Z^{L(m)}_{k b} \right| < \varepsilon_{\rm ZCW} ~ ,
\end{equation}
are defined to be spurious and filtered out, is also used to remove small-amplitude spurious states arising from noise.
Here, the cutoff $\varepsilon_{\rm ZCW}$ is a hyperparameter whose choice is detailed in \cref{sec:spec_analysis} below.
Non-spurious eigenvalues are sorted using the symmetric Lanczos Ritz-vector labeling (SLRVL) strategy introduced in Ref.~\cite{Detmold:2026vjx}.
Nested-bootstrap statistical uncertainties are computed as in Ref.~\cite{Wagman:2024rid} and summarized in \cref{sec:spec_analysis} below.

The Lanczos approach allows access to two-sided bounds on eigenvalues of the transfer matrix. These bounds are constructed from a residual norm that can be defined concretely as 
\begin{equation}
\begin{split}
    B^{L(m)}_k     =& 
        \frac{1}{ \left[ \bm{P}^{L} \bm{H}^{(0)} \bm{P}^{L\dagger} \right]_{kk} }
     \bigg(\left[ \bm{P}^{L} \bm{H}^{(2)} \bm{P}^{L\dagger} \right]_{kk} \\
      & \qquad
        - 2 \mathrm{Re}[\lambda^{(m)}_k] \left[ \bm{P}^{L} \bm{H}^{(1)} \bm{P}^{L\dagger} \right]_{kk} \\
        & \qquad
        + |\lambda^{(m)}_k|^2 \left[ \bm{P}^{L} \bm{H}^{(0)} \bm{P}^{L\dagger} \right]_{kk}\bigg).
\end{split} \label{eq:Bexplicit}
\end{equation}
Residual bounds provide windows whose sizes are controlled by $\sqrt{|B^{L(m)}_k|}$~\cite{Wagman:2024rid,Detmold:2026vjx}, while the more constraining Haas--Nakatsukasa gap bounds \cite{Haas:2025,Detmold:2026vjx} that will be used below provide windows of the form 
\begin{equation}
   E_n \in \left[ -\ln\left(\lambda_k^{(m)} + \frac{|B_k^{L(m)}|}{\hat{G}_k^{(m)}} \right), \  -\ln\left(\lambda_k^{(m)} - \frac{|B_k^{L(m)}|}{\hat{G}_k^{(m)}} \right) \right],
   \label{eq:E_window_Gap}
\end{equation}
where
\begin{equation}\label{eq:GkEgap}
  \hat{G}_k^{(m)} \equiv \left| e^{-\Egap} - \lambda_k^{(m)} \right|.
\end{equation}
Here, $\hat E_{\rm miss}$ is an input energy threshold below which it is assumed that there are no states with non-negligible overlap onto the set of operators used to build the correlator matrix, which is the no-missing-states assumption of Refs.~\cite{Detmold:2026vjx,Detmold:2026shh}.
The value of $\hat E_{\rm miss}$ should depend on the interpolating-operator set and is discussed further in \cref{sec:bounds} below.

\section{Two-baryon scattering amplitudes}
\label{sec:QC}

Scattering amplitudes can be constrained using LQCD spectroscopy results through quantization conditions that relate FV energies to scattering phase shifts.
In practice, this requires parameterization of scattering amplitudes, computation of the corresponding FV energies, parameterization of discretization and other nuisance effects, and constructions of a $\chi^2$ function using these fit models and LQCD results. 

\subsection{Scattering phase-shift parameterization}

Scattering amplitudes may be computed by considering matrix elements of the $S$-matrix. In order to isolate the interacting piece of the $S$-matrix, it is natural to introduce the $T$-matrix, which is related to the $S$-matrix by %
\begin{equation}
    \bm{S} = \id + \imag 2 \sqrt{\bm{\rho}}\,\bm{T}\sqrt{\bm{\rho}}.
\end{equation}
The $T$-matrix thus encodes the non-trivial scattering between asymptotic states. The phase-space factor $\bm{\rho}_{IJ}$ is 
\begin{equation}
    \bm{\rho}_{IJ} = \delta_{IJ}\frac{ 2 k^\star}{ \sqrt{s} },
\end{equation}
where
\begin{equation}\label{eq:s_Mandelstam}
    s = E^2 - \bm{P}^2
\end{equation}
is the usual Mandelstam variable and 
\begin{equation}\label{eq:kstar}
    k^\star = \frac{1}{2} \sqrt{s - 4M_B^2}
\end{equation}
is the relative momentum in the center-of-mass frame.
From the unitarity of the $S$-matrix, an uncoupled angular momentum channel can be parameterized in terms of a phase shift $\delta_\ell(E)$ defined by $S_{\ell\ell}(E) = e^{2 \imag \delta_{\ell}(E)}$. 
It is then convenient to express the $T$-matrix in terms of $k^\star$ as
\begin{equation}
\begin{split}
    T_{\ell \ell}(k^\star) &= \frac{-\imag}{2\rho_{\ell \ell}(k^\star)}(e^{2\imag\delta(k^\star)} - 1) \\ %
    &= \frac{\sqrt{s}}{2} \frac{1}{k^\star \cot\delta_\ell(k^\star) - \imag k^\star}.
    \end{split}
\end{equation}
For relative momenta whose magnitude is smaller than the $t$-channel left-hand cut, $|k^\star| < m_\pi / 2$, it can be shown that $k^{\star 2\ell+1} \cot\delta_{\ell}(k^\star)$ is an analytic function with a convergent power series known as the effective range expansion (ERE)
\begin{equation}
    k^{\star 2\ell +1} \cot \delta_{\ell}(k^\star) = -\frac{1}{a_{\ell}} + \frac{1}{2}r_{\ell} {k^\star}^2 + \rho_\ell {k^\star}^4 + \ldots,
\end{equation}
where $a_\ell$, $r_{\ell}$, and $\rho_{\ell}$ denote the scattering length, effective range, and shape parameter for a given channel.
A dimensionless parameterization is obtained by dividing by $m_{\pi}^{2\ell +1}$, 
\begin{equation}\label{eq:ERE}
\begin{split}
    \frac{k^{\star2\ell +1}}{m_{\pi}^{2\ell +1}}  \cot \delta_{\ell}(k^\star) &= -\frac{1}{a_{\ell} m_{\pi}^{2\ell+1}} + \frac{r_{\ell}m_{\pi}^{-2\ell+1}}{2} \left( \frac{{k^\star}^2}{m_{\pi}^2} \right) \\
    &\hspace{10pt} + \rho_\ell m_{\pi}^{-2\ell+3} \left( \frac{{k^\star}^4}{m_{\pi}^4} \right)  + \ldots,
    \end{split}
\end{equation}
and $\chi^2$-minimization fits below will employ $a_{\ell} m_\pi^{2\ell+1}$, $r_\ell m_\pi^{-2\ell+1}$, and $\rho_\ell m_\pi^{-2\ell+3}$ as free parameters.

These dimensionless ERE coefficients can be expected to be $O(1)$ in potentials in which $V(r) \sim e^{-m_{\pi}r}$ at large distances.
However, it is known that $a_S m_{\pi} \gg 1$ for two-nucleon systems at the physical point and heavier quark masses \cite{Detmold:2026shh,Detmold:2026vjx}.
Similar results are found in the \SUF-singlet channel below, and it is therefore numerically convenient to use $1/(a_S m_\pi)$ as a free fit parameter so that fits can smoothly pass through the bound-state-formation threshold at $1/(a_S m_\pi) = 0$.
Conversely, D-wave interactions are not found to be finely tuned below, and fits are performed directly using $a_D m_\pi^5$.

$S$-matrix poles describing infinite-volume bound states are given by solutions to
\begin{equation}
    k^\star \cot \delta_{\ell}(k^\star) - \imag k^\star = 0.
\end{equation}
For sub-threshold energies, $k^\star$ is imaginary and it is convenient to introduce the binding momentum, $\kappa \equiv -\imag k^\star$, in terms of which the bound-state condition is
\begin{equation}\label{eq:ERE_kappa}
    -\frac{1}{a_\ell} - \frac{1}{2}r_\ell \kappa^2 + \rho_\ell \kappa^4 + \ldots = \kappa (-1)^{\ell+1}.
\end{equation}
The binding energy is then obtained by the difference between the two-baryon threshold and the associated center-of-mass energy $2\sqrt{M_B^2 - \kappa^2}$, which gives
\begin{equation}
    B_H / M_B = 2 - 2\sqrt{1 - \kappa^2/M_B^2}.
\end{equation}
Bound states with real-valued energies are therefore present whenever \cref{eq:ERE_kappa} admits solutions with real-valued $\kappa$.
As discussed further below, an artifact of ERE parameterizations is that they admit both physical bound states where the $S$-matrix has a positive residue at the bound-state pole, as well as negative-residue ``ghosts'' that must be excluded from models of FV energy spectra.

\subsection{Quantization condition}\label{sec:QCs}

Constraints on the infinite-volume scattering amplitude can be determined by studying the FV shifts of the two-baryon energies from the non-interacting two-particle energies~\cite{Luscher:1986pf}. 
This relation is formalized by the quantization conditions (QCs), which may be written~\cite{Luscher:1986pf,Luscher:1990ux,Rummukainen:1995vs,Beane:2003da,Bedaque:2004kc,Feng:2004ua,Kim:2005gf,Christ:2005gi,He:2005ey,Bernard:2008ax,Luu:2011ep,Davoudi:2011md,Leskovec:2012gb,Hansen:2012tf,Briceno:2012yi,Gockeler:2012yj,Briceno:2013lba,Briceno:2013bda,Briceno:2014oea,Morningstar:2017spu,Briceno:2017max}
\begin{equation}\label{eq:QC}
    \det[\id + \imag \bm{\rho}(E)\bm{T}(E)(\id + \imag \bm{\mathcal{M}}^{(\Gamma)}(E,L))] = 0,
\end{equation}
where the determinant is over open angular momentum channels, the volume dependence of the spectrum is encoded by the FV matrix $\bm{\mathcal{M}}^{(\Gamma)}$ with components $\mathcal{M}_{IJ}^{(\Gamma)}$ where $I, J$ are channel indices.
The form of $\bm{\mathcal{M}}^{(\Gamma)}$ also depends on the center-of-mass momentum $\bm{P}$  and associated little-group irrep  $\Gamma$ of the system.
For the two-baryon systems studied here, the required QC is derived in Ref.~\cite{Briceno:2013lba}.\footnote{Note that in the nonrelativistic limit, the QC for $\bm{d} = (1,1,1)$ is identical to the $\bm{d} = (0,0,0)$ QC explicitly presented in Ref.~\cite{Briceno:2013lba}.} 
Results there are presented for the case of the 
\SUF{} irrep relevant to the H-dibaryon in terms of an FV matrix $\bm{\mathcal{F}}^{(\Gamma)}_{I=1,S=0}$, which is related to $\bm{\mathcal{M}}^{(\Gamma)}$ by
\begin{equation}
  \bm{\mathcal{M}}^{(\Gamma)} =  \frac{4\pi}{M_B k^\star} \bm{\mathcal{F}}^{(\Gamma)}_{I=1,S=0}.
\end{equation}

Although conceptually straightforward, the root-finding process used to constrain scattering parameters from \cref{eq:QC} is numerically cumbersome due to the presence of poles in $\bm{\mathcal{M}}$ and $\bm{T}$, where irrep labels on $\bm{\mathcal{M}}^{(\Gamma)}$ are suppressed for brevity here and below. 
In particular, $\bm{\mathcal{M}}$ has poles at each non-interacting FV energy. 
Refs.~\cite{Woss:2019dnv,Woss:2020cmp} demonstrated that these poles can be removed by introducing the Cayley transform of $\bm{\mathcal{M}}$ defined by $\bm{V} = ( \id + \imag \bm{\mathcal{M}}) ( \id - \imag \bm{\mathcal{M}})^{-1}$ and rearranging the QC into the equivalent form
\begin{equation}\label{eq:QC_SV}
    \det[\id + \bm{S}(E)\bm{V}(E,L)] = 0.
\end{equation}
A downside of this approach is that roots appear at the elastic threshold that are not present in the original QC, \cref{eq:QC}, but since the threshold location is known in advance these roots can be detected and removed as discussed in Ref.~\cite{Woss:2020cmp} and in \cref{app:rootfinding}.

Root-finding for \cref{eq:QC_SV} during ERE parameter fitting is simplified by noting that $\bm{S}(E)$ is independent of $L$ and further that $\bm{V}(E,L)$, which includes all the $L$-dependent $\zeta$-functions that are the largest computational cost in QC evaluations, is independent of the ERE parameters.
Therefore, $\bm{V}(E,L)$ can be precomputed over a fine grid of energies for the $L$ relevant for each ensemble. This allows grid searches for sign crossings of the eigenvalues of $\bm{Q}(E,L) \equiv \id + \bm{S}(E)\bm{V}(E,L)$ to be performed rapidly with only $\bm{S}(E)$ needing to be recomputed at each step of ERE parameter optimization.
After identifying adjacent grid points with sign changes, QC roots are precisely determined using Brent's method~\cite{Brent:1973} %
and verified to be genuine roots where $|\det(\bm{Q})| \approx 0$ rather than poles.

Several further safeguards against missed and spurious roots, which are needed in particular near bound-state poles and the elastic threshold, are described in \cref{app:rootfinding}.

\subsection{Discretization effects}\label{sec:discretization}

Since LQCD calculations must be performed at finite lattice spacing, the FV energies directly determined from LQCD are contaminated by discretization effects, and therefore, strictly speaking, cannot be used to directly constrain scattering parameters through the QCs, which are derived in the continuum.  In this work, the ways in which calculations at a range of lattice spacings can be rigorously analyzed by accounting for the presence of discretization effects are examined.

Previous works have explored different approaches to incorporating lattice artifacts in calculations of multi-hadron interactions. 
In Ref.~\cite{Green:2021qol} (see also Ref.~\cite{Liu:2026gxr}), the approach taken was to implement the L\"uscher quantization condition at non-zero lattice spacing and then extrapolate the resulting parameterized phase shift to the continuum limit. For simple parameterizations such as the effective range expansion, this amounts to extrapolating the inverse scattering length, the effective range and in principle higher-order shape parameters.
Ref.~\cite{Hansen:2024cai} takes an intermediate approach of defining a form of the L\"uscher quantization condition that includes the effects of $O(4)$ symmetry breaking in the ultraviolet (UV) from lattice artifacts as well as in the infrared (IR) from volume effects. This allows some of the discretization effects of the single-hadron dispersion relation to be included directly, while still resulting in a  discretized scattering amplitude that requires further extrapolation to resolve the continuum limit. 

Another approach is to model discretization effects directly in FV energy levels, which enables discretization effects to be subtracted from LQCD results.
The resulting FV energies are then used to infer the scattering amplitude using continuum QCs.
The advantages of this approach are that the FV energies are well-defined in lattice field theory, and that
it separates the modeling of discretization effects from the 
numerically challenging problem of finding zeros of the %
QCs.
However, implementing this approach directly requires energies to be determined at multiple lattice spacings for the same physical volume, which introduces conceptual and practical difficulties from scale and volume matching. To alleviate these difficulties, the volume and lattice-spacing dependence of the spectrum can be parameterized and a global fit performed to the extracted energies or to the scattering amplitude constructed from the push-forward of those parameterized energies through the QCs.  

In order to avoid scale-setting ambiguities at non-physical quark masses, dimensionless ratios of energies are considered. In particular, we use the ratio
\begin{equation}
\mathcal{E}_n(L,a) \equiv \frac{\Delta E_n(L,a)}{M_B(L,a)},
\end{equation}
where $M_B(L,a)$ and $\Delta E_n(L,a) = E_n(L,a) - 2 M_B(L,a)$ are the baryon mass and energy relative to the two-baryon threshold, respectively. 

Continuum extrapolations of hadron masses typically involve fits to power-series expansions in $a$,
\begin{equation}
    [M_B w_0] (L,a) = [M_B w_0](L,0) + f_B \frac{a^2}{w_0^2} + \ldots,
\end{equation}
where $f_B$ is a dimensionless coefficient and chiral-symmetry-violating $O(a/w_0)$ terms are added when appropriate for a given action.
Here, $w_0$ is used as a proxy for a typical hadronic scale of order $\Lambda_{\rm QCD}$.

Depending on the degree of cancellation between two-body and one-body $O(a^2 \Lambda_{\rm QCD}^2)$ terms, discretization effects on FV energy shifts may include analogous $O(a^2 \Lambda_{\rm QCD}^2)$ effects.
However, two-hadron FV energies differ from single-hadron masses in describing a pair of constituents moving with relative momentum $k^\star$. 
Since single-hadron states with nonzero momentum include additional discretization effects proportional to the momenta squared, two-hadron FV energies can be expected to have discretization effects that depend on $O(a^2 {k^\star}^2)$,
\begin{equation}\label{eq:eft_latt_model}
\begin{split}
    \mathcal{E}_n(L,a) &= \mathcal{E}_n(L,0) +  f_n^{(a^2/w_0^2)}\frac{a^2}{w_0^2} \\
    &\hspace{20pt} + f_n^{(a^{2} k^{2})} a^2 [k_n^{\star}]^2 + \ldots,
    \end{split}
\end{equation}
where $f_n^{(a^2/w_0^2)}$ and $f_n^{(a^{2} k^{2})}$ are dimensionless coefficients.

Odd powers of $a / w_0$ could also arise from chiral-symmetry-violating $O(a \Lambda_{\rm QCD})$ effects in Symanzik EFT~\cite{Symanzik:1983dc,Sharpe:1998xm} for Wilson-like fermions, and one might similarly expect odd powers of $a|k_n^\star| \equiv a \sqrt{ |[k_n^\star]^2| }$ to arise on dimensional grounds. %
In boosted frames, discretization effects that depend on the total center-of-mass momentum $|\bm{P}|$ could also arise.
This leads to the ansatz
\begin{equation}\label{eq:latt_model}
\begin{split}
    \mathcal{E}_n(L,a;\bm{f}) &= \mathcal{E}_n(L,0) +  \sum_{p=1}^\infty f_n^{(a^p/w_0^p)}\frac{a^p}{w_0^p} \\
    &\hspace{20pt} + \sum_{p=1}^\infty f_n^{(a^{2p} k^{2p})} \left(a^2 [k_n^{\star}]^2\right)^p  \\
    &\hspace{20pt} + \sum_{p=1}^\infty f_n^{(a^{2p-1} k^{2p-1})} a^{2p-1} |k_n^{\star}|^{2p-1} \\
    &\hspace{20pt} + \sum_{p=1}^\infty f_n^{(a^{p} P^{p})} a^{p} |\bm{P}|^{p},
    \end{split}
\end{equation}
where $\bm{f}$ collectively denotes the $f_n^{(\ldots)}$ coefficients.

Since $[k_n^\star]^2 \approx \Delta E M_B$ has different volume dependence from $w_0$, the joint expansion in powers of $k_n^\star$ and $w_0$ provides some flexibility in the parameterization of the volume dependence of lattice artifacts, although it does not capture arbitrary volume dependence of discretization effects.
Grouping powers of lattice spacing, \cref{eq:latt_model} can be reorganized as
\begin{equation}
    \mathcal{E}_n(L,a;\bm{f}) = \mathcal{E}_n(L,0) + f_n^{(a)}(L) a + O(a^2),
\end{equation}
where
\begin{equation}
    f_n^{(a)}(L) = f_n^{(a k)} | k_n^\star| + f_n^{(a/w_0)} /w_0 + f_n^{(a P)} |\bm{P}| ,
\end{equation}
implicitly provides an ansatz for the $L$ as well as $|\bm{P}|$ dependence of $O(a)$ discretization effects.
The ansatz for $O(a^2)$ effects associated with \cref{eq:latt_model} is
\begin{equation}
    f_n^{(a^2)}(L) = f_n^{(a^2 k^2)} [ k_n^\star]^2 + f_n^{(a^2/w_0^2)} /w_0^2 + f_n^{(a^2 P^2)} \bm{P}^2 .
\end{equation}
Other strategies are possible, for instance Taylor expanding $f_n^{(a)}(L)$ and $f_n^{(a^2)}(L)$ in powers of $1/L$.
Whether the particular forms of $f_n^{(a)}(L)$ and $f_n^{(a^2)}(L)$ implied by \cref{eq:latt_model} are sufficiently expressive to describe LQCD data, and which terms included above can be resolved at present statistics, is studied in \cref{sec:FV_fits,sec:bounds}.

\subsection{Energy-estimator $\chi^2$ and nuisance amplitudes}\label{sec:estimator_chi2}

The parameterization of discretization effects above must be combined with a model of the continuum FV energies and other nuisance effects such as quark-mass mistuning in order to provide a parameterized model that can be fit directly to LQCD FV energy results.
For low energies where $|k^\star| < m_\pi / 2$, the ERE in \cref{eq:ERE} provides a convergent expansion and its truncations provide convenient parameterizations of scattering amplitudes.
Solving for the QC roots of these parameterized amplitudes then provides a model for continuum FV energy shifts.

The dimensionless ERE parameters in \cref{eq:ERE}, collectively denoted $\bm{\theta}$ below, are naturally expressed in terms of the scale $m_\pi$ setting its radius of convergence. This means that QC predictions for the dimensionless quantities $\mathcal{E}_n = \Delta E_n/M_B$ with fixed $\bm{\theta}$ depend on $m_\pi / M_B$ as well as $L M_B$. This defines a continuum FV energy model $\mathcal{E}_n^{\rm cntm}\left(L M_B,\frac{m_\pi}{M_B};\bm{\theta} \right)$, which is implicitly defined by the QC solution
\begin{equation}
   \det\left[\bm{Q}\left( \mathcal{E}_n^{\rm cntm}+2 ,LM_B \right) \right] = 0,
\end{equation}
or in the near-threshold region through the analogous solution of \cref{eq:QC}.

In practice, LQCD results also include differences between ratios $m_\pi / M_N$ on different ensembles due to quark-mass mistuning.
Some quark-mass dependence arises implicitly through the $m_\pi / M_B$ dependence of $\mathcal{E}_n^{\rm cntm}\left(L M_B,\frac{m_\pi}{M_B};\bm{\theta} \right)$; however, this implicit dependence may not accurately capture the quark-mass dependence of LQCD results. 
For ensembles generated in the vicinity of a common target $[m_\pi / M_N]_0$, residual quark-mass mistuning effects can be explicitly included through a Taylor expansion of $\mathcal{E}_n$ in $m_\pi / M_N$ about the target point.
Augmenting \cref{eq:latt_model} with a continuum FV energy-shift model as well as nuisance parameters describing these quark-mass mistuning effects leads to a fit model, 
\begin{equation}\label{eq:latt_model_full}
\begin{split}
    &\mathcal{E}_n\left(L,a,m_\pi,M_B;\bm{\theta},\bm{f}\right) = \mathcal{E}_n^{\rm cntm}\left(L M_B,\frac{m_\pi}{M_B};\bm{\theta} \right) \\
    &\hspace{50pt} + \sum_{p=1}^\infty f_n^{(a^p/w_0^p)}\frac{a^p}{w_0^p} \\
    &\hspace{50pt} + \sum_{p=1}^\infty f_n^{(a^{2p} k^{2p})} \left(a^2 [k_n^{\star}]^2\right)^p  \\
    &\hspace{50pt} + \sum_{p=1}^\infty f_n^{(a^{2p-1} k^{2p-1})} a^{2p-1} |k_n^{\star}|^{2p-1}  \\
    &\hspace{50pt} + \sum_{p=1}^\infty f_n^{(a^{p} P^{p})} a^{p} |\bm{P}|^{p} \\
    &\hspace{50pt} + \sum_{p=1}^\infty f_n^{(m_\pi^p/M_N^p)} \left( \frac{m_\pi}{M_N} - \left[\frac{m_\pi}{M_N}\right]_0\right)^p,
    \end{split}
\end{equation}
where $\bm{f}$ includes the $f_n^{(m_\pi^p/M_N^p)}$ terms. Away from the \SUF{} limit where $M_N = M_B$, separate strange-quark-mass mistuning terms involving $m_K / M_N$ should also be included.
Note that in practical applications of \cref{eq:latt_model_full}, the values of $m_\pi$, $M_B$, $w_0$, and $k_n^\star$ will be taken from LQCD results and they should therefore be viewed implicitly as functions of $a$ and $L$.

Fits to this model can be performed directly in energy space, following the approach of Refs.~\cite{Dudek:2012xn,Dudek:2014qha,Wilson:2015dqa}.
In this approach, QCs are solved as functions of scattering parameters in order to predict FV energies that are then compared with LQCD results for the same energies.
For a set of energy-level estimates $\mathcal{E}^{(i)}$, where $i,j,\ldots$ collectively index data across boosts/irreps/states/ensembles, 
\begin{equation}\label{eq:chi2_direct}
  \begin{split}
    \chi^2(\bm{\theta},\bm{f}) &= \sum_{i,j} \left[ \mathcal{E}^{(i)} - \mathcal{E}_{n^{(i)}}(L^{(i)},a^{(i)};\bm{\theta},\bm{f}) \right] \\
    &\hspace{10pt} \times \overline{\mathcal{C}}^{-1}_{ij} \left[ \mathcal{E}^{(j)} - \mathcal{E}_{n^{(j)}}(L^{(j)},a^{(j)};\bm{\theta},\bm{f}) \right],
\end{split}
\end{equation}
where $\overline{\mathcal{C}}_{ij}$ is an estimator for the covariance of $\mathcal{E}^{(i)}$ and $\mathcal{E}^{(j)}$ defined below.

The correlated $\chi^2$ of \cref{eq:chi2_direct} requires the covariance matrix of all energy levels entering the fit.
Different ensembles are statistically independent by construction; correlations must be explicitly computed between all energy levels from the same ensemble regardless of their frame and irrep.
Lanczos state identification failures can lead to outliers in bootstrap samples, and because the sample covariance matrix defined by
\begin{equation}
  \begin{split}
    \mathcal{C}_{nm} =& \frac{1}{N_{\rm boot}} \sum_{b =1}^{N_{\rm boot}} \Delta E_n^{(b)} \Delta E_m^{(b)} \\
    & - \left( \frac{1}{N_{\rm boot}} \sum_{b =1}^{N_{\rm boot}} \Delta E_n^{(b)} \right) \left( \frac{1}{N_{\rm boot}} \sum_{b =1}^{N_{\rm boot}} \Delta E_m^{(b)} \right)
  \end{split}
\end{equation}
is a second moment, even a small population of such outliers can dominate it.

To safeguard against outlier effects, a robust covariance matrix estimator $\overline{\mathcal{C}}_{nm}$ is employed below in which averages are restricted to the set of bootstrap samples for which $\Delta E_n$ and $\Delta E_m$ are both within 5$\sigma$ as defined from the 68\% empirical bootstrap confidence interval, denoted $\delta \Delta E_n$, and bootstrap median, denoted $\overline{\Delta E}_n$.
Concretely, the set of non-outlier bootstrap indices for each state is defined as $\mathcal{S}_n = \{ b\ |\ |\Delta E_n^{(b)} - \overline{\Delta E}_n| < 5 \delta \Delta E_n \}$, and the robust covariance matrix estimator is defined as
\begin{equation}\label{eq:robust_cov}
  \begin{split}
    \overline{\mathcal{C}}_{nm} =& \frac{1}{|\mathcal{S}_n \cap \mathcal{S}_{m}|} \sum_{b \in \mathcal{S}_n \cap \mathcal{S}_{m} } \Delta E_n^{(b)} \Delta E_m^{(b)} \\
    & - \left( \frac{1}{ |\mathcal{S}_n \cap \mathcal{S}_{m}| } \sum_{b \in \mathcal{S}_n \cap \mathcal{S}_{m}} \Delta E^{(b)}_n \right)
    \\
    & \times \left( \frac{1}{ |\mathcal{S}_n \cap \mathcal{S}_{m}| } \sum_{b \in \mathcal{S}_n \cap \mathcal{S}_{m}} \Delta E^{(b)}_m \right).
  \end{split}
\end{equation}
Column-wise rescalings of $\overline{\mathcal{C}}_{nm}$ could be included to account for finite-statistics biases resulting from outlier drops,  but they are expected to be subdominant compared to other finite-statistics effects  and are not pursued further here.

Because the coefficients $f_n^{(\ldots)}$ associated with discretization effects enter $\chi^2$ linearly, it is straightforward to directly solve for the values of these coefficients that minimize $\chi^2$ for any value of $\bm{\theta}$ using the variable projection (VarPro) method~\cite{Golub:1973vp,Golub:2003vp}.
For example, in a fit model including only $f_n^{(a^p k^p)}$ nuisance parameters, the best-fit parameters $\overline{f}_n^{(a^p k^p)}(\bm{\theta})$ can be computed for fixed scattering-amplitude parameters as 
\begin{equation}\label{eq:CVP}
  \begin{split}
    \overline{f}^{(a^p k^p)}_n(\bm{\theta}) &= \sum_{i,j} \sum_{n',q} \left[ \mathcal{E}^{(i)} - \overline{\mathcal{E}}^{(i)}(\bm{\theta}) \right]  \overline{\mathcal{C}}_{ij}^{-1} \\
    &\hspace{20pt} \times \delta_{n' n^{(j)}} \left(a^{(j)} k^{(j)} \right)^q [V^{-1}]^{(n'q)(np)},
  \end{split}
\end{equation}
where $[k^{(i)}]^2 = [k_{n^{(i)}}^\star]^2$ is obtained from
\begin{equation}
\frac{[k^{(i)}]^2}{M_B^2} = \frac{1}{4}\left( [\mathcal{E}^{(i)} + 2]^2 - [P^{(i)}]^2 \right) - 1
\end{equation}
with $P^{(i)} = |\bm{P}^{(i)}|/M_B$
\begin{equation}
    \overline{\mathcal{E}}^{(i)}(\bm{\theta}) = \mathcal{E}_{n^{(i)}}\left(L^{(i)},a^{(i)},m_\pi^{(i)},M_B^{(i)};\bm{\theta},\bm{f}=\bm{0}\right)
\end{equation}
denotes model predictions with  nuisance amplitudes set to zero.
Powers of $a^{(i)} k^{(i)}$ are defined as in \cref{eq:latt_model_full} by $(a^{(i)} k^{(i)})^{2p} \equiv (a^{(i)2} [k^{(i)}]^2)^p$, which is negative below threshold for odd $p$, and $(a^{(i)} k^{(i)})^{2p-1} \equiv (a^{(i)} |k^{(i)}|)^{2p-1}$, and
\begin{equation}\label{eq:Vdef}
  V^{(np)(n'q)} = \sum_{i,j} \delta_{n n^{(i)}} \left[a^{(i)} k^{(i)} \right]^p \overline{\mathcal{C}}_{ij}^{-1} \delta_{n' n^{(j)}} \left[a^{(j)} k^{(j)}\right]^q.
\end{equation}
In models that also include a second type of nuisance parameter such as $N_w$ terms of the form $f_n^{(a^p/w_0^p)}$ and $N_k$ momentum-dependent terms of the form above, analogous results apply with $V^{(np)(n'q)}$ defined with $\{ a^{(i)}/w_0^{(i)}, \ldots, (a^{(i)}/w_0^{(i)})^{N_w},\ a^{(i)} k^{(i)}, \ldots, (a^{(i)} k^{(i)} )^{N_k} \}$ replacing the set of $(a^{(i)} k^{(i)})^p$ terms in \cref{eq:Vdef}.
With this approach, mass-mistuning parameters also enter $\chi^2$ linearly and can be solved using VarPro by extending the nuisance-parameter set above to include some number of $f_n^{(m_\pi^p/M_N^p)} (m_\pi/M_N - [m_\pi/M_N]_0)^p$ terms.

Various truncations of this ansatz are explored in fits to LQCD results below.
Other variations are also considered, for example with $k_n^\star$ defined in terms of $\mathcal{E}_n(L,0)$ rather than $\mathcal{E}_n(L,a)$,  and with $O(a^2 / w_0^2)$ corrections added to ERE parameters (i.e., $a_\ell$,  $r_\ell$ and $\rho_\ell$) as in Refs.~\cite{Green:2021qol,Liu:2026gxr}.

\section{Methods to analyze stochastic two-sided bounds}\label{sec:bounds_methods}

Usual correlated-$\chi^2$ fitting procedures can be understood as maximizing the likelihood of stochastic data being described by a parameterized fit plus Gaussian fluctuations.
The assumption of Gaussian fluctuations inherent in $\chi^2$ analyses is typically innocuous in LQCD because the central limit theorem guarantees that averages of many identically distributed random variables, as arise in Monte Carlo estimates of correlators and other observables, approach Gaussian distributions in the large-statistics limit.
However, spectral bounds involve two-sided constraints on energies that are fundamentally distinct from point estimates.
At infinite statistics, these bounds approach finite-width windows.
At finite statistics, the edges of these windows are determined by stochastic variables for which the central limit theorem is applicable, and the bounds therefore involve two-sided constraint regions of fluctuating width.

Because there are finite-width windows where a given pair of upper/lower bounds are both satisfied, spectral-bound analyses do not provide unique best-fit models: even in the infinite-statistics limit it is possible for multiple points in parameter space to provide models passing through each two-sided constraint window.
While standard $\chi^2$-minimization can be viewed as answering ``which model parameters best describe this collection of data points?''\ spectral-bound analyses require parameter estimation to be rephrased in terms of questions such as ``which model parameters are consistent with this collection of bounds at a given likelihood?''

Constructing the analog of correlated-$\chi^2$ fitting for two-sided constraint regions of fluctuating width requires the construction of a modified test statistic associated with the likelihood appropriate for this distinct setting.
The construction of test statistics for constrained random variables has a long history of applications and has been extensively studied in pure mathematics in the context of $\overline{\chi}^2$-mixture distributions~\cite{Kudo:1963,Perlman:1969,Shapiro:1985,Self:1987,Shapiro:1988}; see Refs.~\cite{Brunk:1973,Silvapulle:2005} for textbook reviews.
Test statistics for constrained variables can be defined geometrically as a minimum distance between parameter-space points and the \emph{feasible region} where all constraints are satisfied.
They differ from the standard $\chi^2$ in that computing the test statistic for a given point in parameter space requires solving an optimization problem to minimize this distance.
This turns parameter optimization into a two-level nested optimization problem.

A solution for this is provided by the Karush--Kuhn--Tucker (KKT) conditions~\cite{Karush:1939,Kuhn:1951} from convex optimization theory.
Once an \emph{active set} of constraints $\mathcal{A}$ is identified for which the KKT conditions are satisfied, the $\overline{\chi}^2$-mixture-distributed test statistics required for spectral-bound analysis are simply given by standard correlated $\chi^2$ statistics for the active set,
\begin{equation}\label{eq:chi2_bound_def}
  \chi^2_{\rm bound} = \sum_{i,j \in \mathcal{A}} z^i [\mathcal{R}_{\mathcal{AA}}]^{-1}_{ij} z^j,
\end{equation}
where $\mathcal{R}_{\mathcal{AA}}$ is the restriction of the correlation matrix to the active set and the $z^i$ are $z$-scores encoding ``how many standard deviations away from feasible'' each constraint is.
The remainder of this section summarizes the results from constrained statistics and the KKT conditions required to compute \cref{eq:chi2_bound_def} for bootstrap ensembles of two-sided spectral bounds in LQCD. 

\subsection{$z$-scores for spectral bounds}

The first ingredient required for evaluation of \cref{eq:chi2_bound_def} is an explicit definition of the $z$-scores associated with each upper and lower bound.
For this purpose, an alternative construction of the standard $\chi^2$ using the empirical cumulative distribution function (CDF) is first reviewed.
Using this construction, it is straightforward to define analogous $z$-scores for two-sided spectral bounds using empirical bootstrap CDFs computable in LQCD.

\begin{figure*}[tp]
    \centering
    \includegraphics[width=0.49\linewidth]{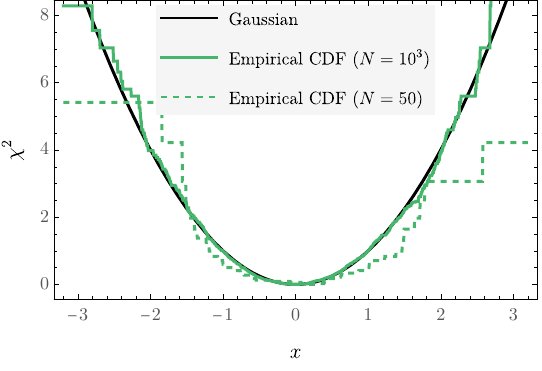}
    \includegraphics[width=0.49\linewidth]{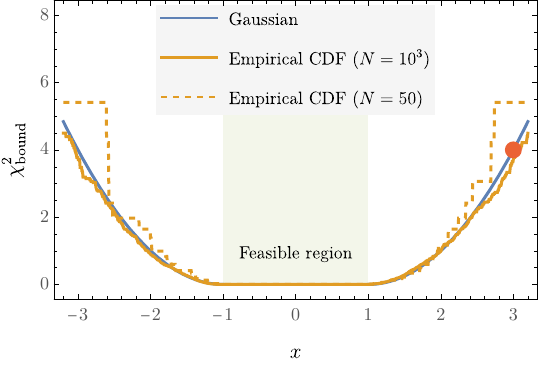}
    \caption{Gaussian $\chi^2$ values and their empirical CDF approximations with two different levels of statistics for a single unit-normal random variable (left) and the analogous $\chi^2_{\rm bound}$ test statistic for a random variable satisfying two-sided bounds $-1 < x < 1$ for which the upper/lower bound edges are unit-normal random variables (right). The feasible region in which both upper and lower bounds are satisfied---at the median level for the finite statistics cases---is indicated. The point where the upper bound is infeasible  at $2\sigma$, corresponding to $\chi^2_{\rm bound} = 4$, is shown for reference. }
    \label{fig:gaussian_chi2}
\end{figure*}

For an ensemble of Gaussian random variables with location parameter $x^*$ and variance $\sigma^2$ whose location is predicted by a fit model to be $x$, the standard $z$-score is defined by
\begin{equation}
    z(x) = \frac{x - x^*}{\sigma}.
\end{equation}
For a sample of Gaussian random variables, the sample mean or median is often used for $x^*$.
In this case, $x^*$ is Gaussian distributed and therefore $z$ is Gaussian as well. 
If $x$ provides an unbiased estimator of $x^*$ then $z \sim \mathcal{N}(0,1)$ is unit normal.
Its square $\chi^2 \equiv z^2$ then follows a one-dimensional $\chi^2$ distribution.

The probability that an ensemble of random Gaussian variables with location parameter $x^*$ has an underlying mean $\mu$ that satisfies $\mu \leq x$ is
\begin{equation}
    \mathcal{P}(\mu \leq x)= \int_{-\infty}^{z(x)} \frac{dz}{\sqrt{2\pi}} \ e^{-z^2/2} \equiv \Phi(z(x)),
\end{equation}
where $\Phi(z) = \frac{1}{2}(1+\text{erf}(z/\sqrt{2}))$ is the Gaussian CDF.
This means that if the sampling procedure leading to $x^*$ is repeated, or bootstrap resampling is performed, the fraction of sample/bootstrap ensembles with $\mu \leq x$ is
\begin{equation}
    F(x) = \Phi(z(x)).
\end{equation}
Alternatively, this result can be inverted to provide a way to compute $z$-scores as
\begin{equation}\label{eq:probit}
    z(x) = \Phi^{-1}(F(x)),
\end{equation}
given an estimator for $F(x)$.
This is the van der Waerden normal-scores transform~\cite{vanderWaerden:1952}, with $\Phi^{-1}$ often called the probit function.

Starting with a finite-statistics ensemble of random variables $x^{(a)}$ with $a \in \{1,\ldots,N\}$,\footnote{Here and in the remainder of this section, $a$ is used to index generic statistical distributions whose size is denoted $N$.} the fraction of samples with $x^{(a)} \leq x$ is the empirical CDF
\begin{equation}\label{eq:CDF}
    F^{N}(x) = \frac{1}{N} \sum_{a=1}^{N} \Theta(x - x^{(a)}),
\end{equation}
where $\Theta(x)$ is the Heaviside step function.
This provides a finite-statistics $z$-score estimator via \cref{eq:probit},
\begin{equation}
    z^{N}(x) = \Phi^{-1}(F^{N}(x)).
\end{equation}
This finite-statistics estimator converges to $z$ and therefore $[z^N]^2 \rightarrow \chi^2$ as $N \rightarrow \infty$ for an ensemble of $N$ Gaussian random variables as illustrated in \cref{fig:gaussian_chi2}.

Empirical CDFs describing spectral-bound violation probabilities can be used to construct analogous $z$-scores for spectral bounds.
Consider a pair of ensembles of Gaussian variables $x_\pm^{(a)}$ describing stochastic upper/lower bounds of the form $x_-^{(a)} \leq x \leq x_+^{(a)}$.  
The fraction of upper-bound estimators that are violated at a given $x$ is the empirical CDF 
\begin{equation}\label{eq:CDF_p}
    F^N_+(x) = \frac{1}{N} \sum_{a=1}^{N} \Theta(x - x_+^{(a)}),
\end{equation}
which can be interpreted as the probability that $x$ violates the upper bound.
The empirical CDF for $x_-^{(a)}$ is given analogously by
\begin{equation}\label{eq:CDF_m}
    F^N_-(x) = \frac{1}{N} \sum_{a=1}^{N} \Theta(x - x_-^{(a)}),
\end{equation}
which describes the fraction of lower bounds that are satisfied (rather than violated) at a given $x$ and therefore the probability that $x$ satisfies the lower bound.
Applying the probit function turns these empirical CDFs into $z$-score estimates
\begin{equation}
    z^N_\pm(x) = \Phi^{-1}(F^N_\pm(x)),
\end{equation}
which can be computed directly from the $x_\pm^{(a)}$.

For a single pair of upper/lower bounds that are constructed to satisfy $x_-^{(a)} < x_+^{(a)}$ for all samples $a$, the active-set construction required to compute $\chi^2_{\rm bound}$ from these $z$-scores using \cref{eq:chi2_bound_def} is straightforward to understand intuitively without recourse to the KKT conditions.
The region of $x$ where $z^N_+(x) > 0$ corresponds to the region where the upper bounds $x \leq x^{(a)}$ are violated on a majority of samples---this is defined to be the region where the upper bound is active.
Similarly, the region of $x$ where $z^N_-(x) < 0$ violates the lower bounds $x \geq x^{(a)}$ on a majority of samples and is defined to be the region where the lower bound is active.
By construction, the two constraints are never active for the same $x$.
There may also be a feasible region where $z^N_-(x) \geq 0$ and $z^N_+(x) \leq 0$ in which both constraints are satisfied for a majority of samples.
In the feasible region, the active set is empty and $\chi^2_{\rm bound}$ vanishes.
In the regions where one constraint is active, the correlation matrix $\mathcal{R}_{\mathcal{A}\mathcal{A}}$ is a $1\times 1$ identity matrix and $\chi^2_{\rm bound}$ is equal to whichever of $[z_\pm^N]^2$ corresponds to the active constraint. Combining results from these different regions, \cref{eq:chi2_bound_def} reduces to
\begin{equation}
  \chi_{\rm bound}^{2}(x) = [z^N_+(x)]^2 \Theta(z^N_+) + [z^N_-(x)]^2 \Theta(-z^N_-). 
\end{equation}
An example of this active-set geometry is illustrated in \cref{fig:gaussian_chi2} for a noisy version of the two-sided bound $-1 < x < 1$ in which $x_\pm \sim \mathcal{N}(\pm 1, 1)$ are Gaussian random variables centered at the edges of the feasible region.
This construction of $\chi^2_{\rm bound}$ has the appealing feature that quantitative statements about constraint satisfaction can be drawn from the usual thresholds in $\chi^2$ analyses: in particular, the region where $\chi_{\rm bound}^2 \leq 1$ is by construction the region where $\approx 68\%$ of bootstrap upper and lower bounds are both satisfied. 
The regions where $z_\pm^2 > 1$ are where $\approx 84\%$ of bootstrap upper/lower bounds are violated.
Coverage statements for the generic multivariate case are more complicated and discussed below.

The Gaussian limit of the active-set probit test statistic
\begin{equation}
\begin{split}
    \chi_{\rm bound}^2(x) \rightarrow& \left[ \frac{(x - x^*_+)^2}{\sigma_+^2} \right] \Theta(z_+) \\
    &\hspace{10pt} + \left[ \frac{(x - x^*_-)^2}{\sigma_-^2} \right] \Theta(-z_-),
    \end{split}
\end{equation}
is shown for comparison in \cref{fig:gaussian_chi2}.
This limit has a simple interpretation: there is 0 penalty in $\chi_{\rm bound}^2$ for solutions that land in the feasible region, while solutions that land in the active set of either constraint are penalized by a term quadratic in the distance to the active-set boundary.
The curvature of this quadratic is set by the variance of the active bound estimator.

In LQCD calculations, stochastic results for two-sided bounds are not computable sample-by-sample but must be derived from Monte Carlo ensemble-averaged correlators.
Bootstrap resampling resolves this issue by providing ensembles $x_\pm^{(b)}$ with $b \in \{1,\ldots,N_{\rm boot}\}$ of upper/lower bound edges.
The empirical bootstrap CDF  
\begin{equation}\label{eq:bound_F_boot}
    \overline{F}_\pm(x) = \frac{1}{N_{\rm boot}} \sum_{b=1}^{N_{\rm boot}} \Theta(x - x_\pm^{(b)}),
\end{equation}
provides a non-parametric estimator that converges to $F_\pm$ in the joint $N,N_{\rm boot} \rightarrow \infty$ limit~\cite{Lehmann:1975,Kochar:2001}.
This enables spectral-bound $z$-score estimators 
\begin{equation}\label{eq:bound_z}
    \overline{z}_\pm(x) = \Phi^{-1}(\overline{F}_\pm(x)),
\end{equation}
to be computed directly from bootstrap-level LQCD results for energies and residual-norm-squares.
This enables \cref{eq:chi2_bound_def} to be practically evaluated for a given active set by replacing the components of $z$ with the bootstrap-level estimators $\overline{z}^i_{\pm}$ for each active constraint.

\subsection{Multivariate statistics with constraints}

The remaining ingredient needed for evaluation of \cref{eq:chi2_bound_def} is the specification of the active set for the case of multiple correlated two-sided bounds.
Before turning to the KKT conditions that define the active set in this case, the general definition of $\chi^2_{\rm bound}$ for the multivariate case is needed.
This requires formalizing the notion of $\chi^2(x)$ as a distance between $x$ and $x^*$ in order to make precise the sense in which $\chi^2_{\rm bound}(x)$ is the minimum distance between $x$ and the feasible region.

The geometric definition of $\chi^2$ is based on  Mahalanobis distance~\cite{Mahalanobis:1936}: the distance defined using $\mathcal{C}^{-1}_{ij}$ as the metric.
The Mahalanobis distance between two vectors of fit predictions and/or data points, $\bm{x}$ and $\bm{y}$, is defined as
\begin{equation}
  M(\bm{x}, \bm{y}) = \sum_{i,j} (x^i - y^i) \mathcal{C}^{-1}_{ij} (x^j - y^j).
\end{equation}
Introducing the correlation matrix $\mathcal{R}_{ij} = \mathcal{C}_{ij}/\sqrt{\mathcal{C}_{ii} \mathcal{C}_{jj}}$, a data location parameter $\bm{x}^*$, and the $z$-score vector $z^i(\bm{x}) = (x^i - x^{*i})/\sqrt{\mathcal{C}_{ii}}$ allows the Mahalanobis distance between $\bm{x}$ and $\bm{x}^*$ to be expressed as
\begin{equation}\label{eq:Mz}
  M(\bm{x}, \bm{x}^*) = \sum_{i,j} z^i \mathcal{R}^{-1}_{ij} z^j.
\end{equation}
This is the standard $\chi^2$ test statistic,
\begin{equation}
  \chi^2(\bm{x}) = M(\bm{x}, \bm{x}^*),
\end{equation}
where dependence on the data location parameter $\bm{x}^*$ is implicit.
For Gaussian distributed $z$-scores, fluctuations of this Mahalanobis distance are distributed according to the $\chi^2$-distribution
\begin{equation}\label{eq:chi2_dist}
  \begin{split}
    \mathcal{P}_{\chi^2_d}(M) &= \frac{1}{\sqrt{2 \pi }} \sum_{z = \pm \sqrt{M}} \left[ \frac{dM}{dz} \right]^{-1} e^{-z^2/2}  \\
    &= \frac{1}{2^{d/2}\Gamma(d/2)} M^{d/2-1} e^{-M/2},
\end{split}
\end{equation}
with $d$ degrees of freedom for $\bm{x},\bm{y} \in \mathbb{R}^d$.

To connect with LQCD spectroscopy applications, consider a set of $K$ two-sided bounds $x^i \leq x^{*i}_{+}$ and $x^i \geq x^{*i}_{-}$ where the location parameter $\bm{x}^* = (x^{*1}_{+},\ldots,x^{*K}_{+},x^{*1}_{-},\ldots,x^{*K}_{-}) \in \mathbb{R}^{2K}$ can be identified with a vector of the bootstrap-median bound estimators above and $\bm{x} = (x^1,\ldots,x^K,x^1,\ldots,x^K)$ is the set of fit predictions for the $x^i = \mathcal{E}^{(i)}$ associated with each corresponding energy level.
Concretely, the $z$-scores $z_{\pm}^i(\bm{x}) = \Phi^{-1}(F_{\pm}(x^i))$ can be identified with the bootstrap $z$-score estimators $\overline{z}^i_\pm$ introduced above.\footnote{
  While the $\overline{z}_{\pm}^i(\bm{x})$ are nonparametric estimators that do not assume Gaussianity of the underlying bootstrap distributions (except in the conventional mapping between the $z$-score value and the coverage probabilities), it is not straightforward to construct a fully nonparametric multivariate $z$-score.
Generic multivariate distributions can be expressed as a collection of marginal distributions joined together with a copula~\cite{Sklar:1959}; the test statistic defined here corresponds to a Gaussian copula model in which correlations between all variables are included while multivariate analogs of higher cumulants are omitted.
}
The true correlation matrix appearing above can be approximated (up to neglected $O(1/N)$ effects) by its bootstrap estimator.

The feasible region for this collection of two-sided bounds is
\begin{equation}
  \mathcal{F} = \{ \bm{x} \ : \ x^i_{+} \leq x_{+}^{*i} ,\ x^i_{-} \geq x_{-}^{*i} \}.
\end{equation}
This region includes all values of $\bm{x}$ where all two-sided bounds are satisfied, corresponding to each energy level being inside the flat interior region of \cref{fig:gaussian_chi2} between its upper and lower bounds.
In terms of $z$-scores $\zeta^i_{\pm}$, the feasible region corresponds to 
\begin{equation}
  \mathcal{F}_z = \{ \bm{z} \ : \ z^i_{+} \leq 0 ,\ z^{i}_{-} \geq 0 \}.
\end{equation}
The test statistic for a generic $z$-score vector $\bm{z}(\bm{x})$ is defined as the Mahalanobis distance from it to the nearest point in the feasible region,
\begin{equation}\label{eq:Tz}
  \chi^2_{\rm bound}(\bm{x}) = \min_{\zeta \in \mathcal{F}_z} \sum_{i,j=1}^{2K} (z^i(\bm{x}) - \zeta^i) \mathcal{R}^{-1}_{ij} (z^j(\bm{x}) - \zeta^j),
\end{equation}
where $z^i = (z_{+}^i, z_{-}^i)$.
For Gaussian $z$, this shows that $\chi^2_{\rm bound}(\bm{x})$ follows a $\chi^2$ distribution, but the number of degrees of freedom will be lower than $2K$ if $\bm{z}(\bm{x})$ is in a region where one or more constraints are inactive.
In particular, if $\bm{z}(\bm{x})$ is in the feasible region then $\bm{\zeta} = \bm{z}$ is allowed and therefore $\chi^2_{\rm bound} = 0$.
Inside the feasible region, $d=0$ and fluctuations have a uniform likelihood.

\begin{figure}[tbp]
    \centering
    \includegraphics[width=\linewidth]{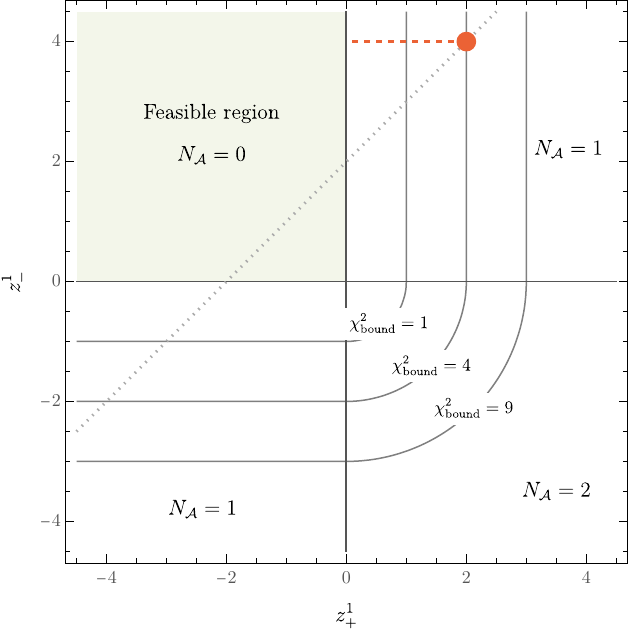}
    \caption{Active-set geometry for the same two-sided constraint shown in \cref{fig:gaussian_chi2} as a function of the upper/lower bound $z$-scores $z^1_+$ / $z^1_-$, here treated as independent variables.
    The gray dotted line shows the one-dimensional slice appearing in \cref{fig:gaussian_chi2} with the colored point again corresponding to $2\sigma$ upper-bound infeasibility, $z^1_+ = 2$. 
    The dashed colored line illustrates that $\chi^2_{\rm bound}$ for this point is the square of its minimum distance to the feasible region in $(z^1_-, z^1_+)$ space (Mahalanobis distance).
    Contours of fixed $\chi^2_{\rm bound} \in \{1,4,9\}$ correspond to fixed Mahalanobis distance from the feasible region. The size of the active set $|\mathcal{A}|$ in each quadrant labels the number of upper/lower bounds whose $z$-score indicate the constraint is violated on a majority of samples and plays the role of degrees of freedom for interpreting the statistics of $\chi^2_{\rm bound}$. }
    \label{fig:kkt_geom_1}
\end{figure}

\begin{figure}[tbp]
    \centering
    \includegraphics[width=\linewidth]{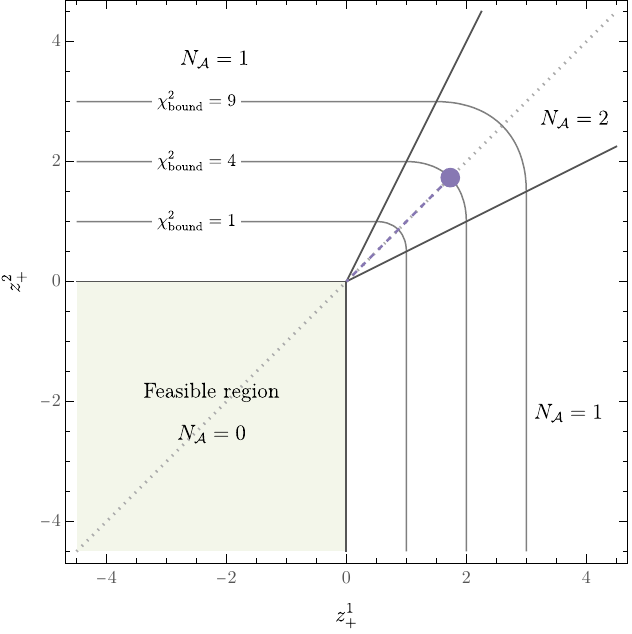}
    \caption{Active-set geometry for a pair of 50\% correlated constraints $z^1_+$ / $z^2_+$, which could represent a pair of upper bounds for energy levels from the same ensemble. The corresponding one-dimensional profile along the dashed $z^1_+ = z^2_+$ line and point where $\chi^2_{\rm bound} = 4$ are also shown in \cref{fig:kkt_corr_prof}. Since $|\mathcal{A}| = 2$ along this line the coverage interpretation differs from the analogous point in \cref{fig:kkt_geom_1}; other details are the same as that figure. }
    \label{fig:kkt_geom_2}
\end{figure}

The $\chi^2_{\rm bound}$ and active-set geometry of the same upper/lower bound example appearing in \cref{fig:gaussian_chi2} is illustrated for the two-dimensional $(z^1_+, z^1_-)$ plane in \cref{fig:kkt_geom_1}.
The feasible region for this example corresponds to the quadrant where $z^1_+ < 0$ and $z^1_- > 0$.
The opposite quadrant corresponds to both constraints being active and is never realized in samples for which $x_+^{(b)} > x_-^{(b)}$ holds bootstrap-sample-by-sample as in the spectral-bound definitions used in this work.
In the remaining quadrants, one constraint is active and level sets of constant distance from the feasible region simply correspond to lines of constant $z^1_{\pm}$.
For example, the point where $z^1_+ = 2$ illustrated in both \cref{fig:gaussian_chi2,fig:kkt_geom_1} has a Mahalanobis distance of two from the feasible region and therefore corresponds to $\chi^2_{\rm bound} = 4$.

Another example of $\chi^2_{\rm bound}$ and active-set geometry, this time corresponding to a pair of 50\% correlated upper bounds $(z^1_+, z^2_+)$, is shown in \cref{fig:kkt_geom_2}.
The feasible region here corresponds to the $z^1_+, z^2_+ < 0$ quadrant.
In this case, the opposite region where both constraints are active could be reached in LQCD applications.
In this region, the minimum Mahalanobis distance to the feasible region is obtained from the line connecting any point to the $z^1_+ = z^2_+ = 0$ corner of the feasible region.
Level sets of constant $\chi^2_{\rm bound}$ therefore correspond to curves of fixed $\sum_{i,j=1}^{2} z^i_+ \mathcal{R}_{ij}^{-1} z^j_+$.

Parameter inference for fits involving constrained variables can be performed using \cref{eq:Tz} for a parameterized model $\bm{x}(\theta_1,\ldots,\theta_{N_p})$.
A novel feature arising in the constrained case is that for each parameter choice $\theta_1,\ldots,\theta_{N_p}$ considered in an ``outer'' optimization loop there is an ``inner'' optimization problem required to find the minimum-Mahalanobis-distance point in the feasible region in order to evaluate $\chi^2_{\rm bound}(\bm{x}(\theta_1,\ldots,\theta_{N_p}))$.
This inner optimization problem can be recast in a standard form by shifting the minimization variable to $\eta^i = z^i(\bm{x}) - \zeta^i$ to express $\chi^2_{\rm bound}(\bm{x})$ in quadratic form
\begin{equation}\label{eq:Tmin}
  \chi^2_{\rm bound}(\bm{x}) = \min_{\eta \in \mathcal{S}_z} \sum_{i,j=1}^{2K} \eta^i \mathcal{R}^{-1}_{ij} \eta^j,
\end{equation}
where
\begin{equation}\label{eq:set_z}
  \mathcal{S}_z = \{ \bm{\eta} \ : \ \eta_{+}^i \geq  z_{+}^i,\ \eta_{-}^i \leq z_{-}^i \}
\end{equation}
represents the space of $z$-scores reachable by shifting $\bm{z}(\bm{x})$ by $-\bm{\zeta}$ where $\bm{\zeta}$ is a point in the feasible region.

With this approach, spectral-bound analyses do not require a covariance matrix, but they do require a correlation matrix.
It is natural to approximate $\mathcal{R}$ above using the correlation matrix derived from the outlier-robust covariance estimator of \cref{eq:robust_cov},
\begin{equation}\label{eq:corr_deff}
  \overline{\mathcal{R}}_{nm} = \frac{ \overline{\mathcal{C}}_{nm} }{ \sqrt{\overline{\mathcal{C}}_{nn}} \sqrt{\overline{\mathcal{C}}_{mm}} },
\end{equation}
which shares the outlier robustness of $\overline{\mathcal{C}}_{nm}$.
This correlation matrix estimator and the bootstrap $z$-score estimators discussed above permit $\chi^2_{\rm bound}$ to be computed directly from LQCD results by solving the minimization problem defined by substituting these estimators into \cref{eq:Tmin}.

With the spectral-bound test statistic $\chi^2_{\rm bound}$ now precisely defined, the remaining step needed for practical LQCD applications is an efficient method for solving the inner optimization problem in \cref{eq:Tmin} for every point in parameter space explored in an analysis.
This is provided by the active-set methods reviewed next.

\subsection{Active-set methods and KKT conditions}\label{sec:KKT}

The (inner) minimization problem entering computation of $\chi^2_{\rm bound}(\bm{x})$ can be recognized as convex optimization of a quadratic program (QP), and efficient algorithms for its solution have been developed.
Necessary conditions for the minimum of a constrained nonlinear program to exist are given by the KKT conditions~\cite{Karush:1939,Kuhn:1951} presented below.
For convex functions, which includes $\eta^i \mathcal{R}_{ij}^{-1} \eta^j$ with real-symmetric $\mathcal{R}$, the KKT conditions are also sufficient to ensure that a minimum exists.
The KKT conditions further ensure that the minimum is unique in the convex case, which establishes that $\chi^2_{\rm bound}(\bm{x})$ is a well-defined single-valued function of $\bm{x}$.

The KKT conditions can be phrased for an abstract optimization problem of minimizing $f(\bm{\eta})$ with constraints $g^i(\bm{\eta})\leq 0$ by introducing Lagrange multipliers and minimizing the function
\begin{equation}\label{eq:KKT_dual}
  \mathcal{L}(\bm{\eta}, \bm{\lambda}) = f(\bm{\eta}) + \sum_{i = 1}^{2K} \lambda_i g^i(\bm{\eta})
\end{equation}
in both $\eta$ and $\lambda$. 
For computation of $\chi^2_{\rm bound}(\bm{x})$, the objective function $f(\bm{\eta})$ corresponds to
\begin{equation}
  f(\bm{\eta}) = \sum_{i,j=1}^{2K} \eta^i \mathcal{R}^{-1}_{ij} \eta^j.
\end{equation}
The constraints on $\bm{\eta} \in \mathcal{S}_z$ can be expressed in the standard form of $g_{\pm}^i(\bm{\eta}) \leq 0$ using
\begin{equation}\label{eq:g_eta}
  g_{\pm}^i(\bm{\eta}) = \mp[\eta_{\pm}^i - z_{\pm}^i(\bm{x})].
\end{equation}
For a minimum of $\mathcal{L}(\bm{\eta})$ to exist, KKT showed that there must be an active set $\mathcal{A} \subset \{1,\ldots 2K\}$ of constraints for which the following conditions are satisfied at the minimum $\bm{\eta} = \bm{\eta}^*$:
\begin{itemize}
  \item \emph{Stationarity:} $\bm{\nabla}  f(\bm{\eta}^*) + \sum_{j\in\mathcal{A}} \lambda_j \bm{\nabla} g^j(\bm{\eta}^*) = 0$.
  \item \emph{Primal feasibility:} $g^i(\bm{\eta}^*) = 0$ for $i \in \mathcal{A}$ and $g^j(\bm{\eta}^*) \leq 0$ for $j \notin \mathcal{A}$.
  \item \emph{Dual feasibility:} $\lambda_i \geq 0$ for $i \in \mathcal{A}$.
  \item \emph{Complementary slackness:} $\lambda_i = 0$ for $i \notin \mathcal{A}$.
\end{itemize}
The first condition is the standard Lagrange multiplier result showing that the constraint force $\sum_j \lambda_j \bm{\nabla} g^j(\bm{\eta}^*)$ balances the gradient force  $\bm{\nabla} f(\bm{\eta}^*)$ in regions where constraints are active.
The fact that the constraints are inequalities rather than equalities leads to the remaining because constraint forces are only needed to balance against gradient forces at points where $\bm{\nabla} f(\bm{\eta}^*)$ pushes away the feasible region.

The KKT conditions can be used to analytically solve the constrained minimization needed to compute $\chi^2(\bm{x})$ from \cref{eq:Tmin} once $\mathcal{A}$ is known.
Substituting $\partial_{\eta^j_{\pm}} g^i_{\pm}(\bm{\eta}) = \mp \delta_{ij}$ and $\partial_{\eta^j_{\mp}} g^i_{\pm}(\bm{\eta}) = 0$ from \cref{eq:g_eta} into the KKT stationarity condition gives
\begin{equation}\label{eq:KKT_grad}
  \partial_{\eta^i} f(\bm{\eta}^*) = 2\sum_{j=1}^{2K} \mathcal{R}^{-1}_{ij} \eta^{* j} = -(g' \lambda)_i,
\end{equation}
where $(g' \lambda)_{\pm i} = \mp \lambda_i$,
which can be inverted to obtain
\begin{equation}\label{eq:eta_lambda_min}
  \eta^{*i} = -\frac{1}{2} \sum_{j=1}^{2K} \mathcal{R}^{ij} (g' \lambda)_{j},
\end{equation}
for $i \in \mathcal{A}$. 
The objective $f(\bm{\eta}) = \sum_{i,j} \eta^i \mathcal{R}^{-1} \eta^j$ appearing in \cref{eq:Tmin} evaluated at the minimum is
\begin{equation}\label{eq:f_lambda_min}
  \begin{split}
    f(\bm{\eta}^*)  &= \sum_{i,j=1}^{2K} \eta^{*i} \mathcal{R}^{-1}_{ij} \eta^{*j} \\
    &= \frac{1}{4} \sum_{i,j=1}^{2K} (g' \lambda)_{i} \mathcal{R}^{ij} (g' \lambda)_{j} \\
    &= \frac{1}{4} \sum_{i,j \in \mathcal{A}} (g' \lambda)_{i}  [\mathcal{R}_{\mathcal{AA}}]^{ij} (g' \lambda)_{j},
  \end{split}
\end{equation}
where $\mathcal{R}_{\mathcal{AA}}$ denotes the restriction of $\mathcal{R}$ to active-set coordinates and the KKT complementary slackness condition has been used to remove vanishing contributions from $\lambda_i = 0$ for $i \notin \mathcal{A}$.

The optimal Lagrange multipliers appearing in \cref{eq:f_lambda_min} can be obtained by combining \cref{eq:eta_lambda_min} with the primal feasibility KKT condition, $g^i(\bm{\eta})=0$ and therefore $\eta^{*i} = z^i(\bm{x})$ for $i \in\mathcal{A}$,
\begin{equation}\label{eq:lambda_A}
  \lambda_{i\pm} = \pm 2 [\mathcal{R}_{\mathcal{AA}}]^{-1}_{ij} z_{\pm}^j(\bm{x}),
\end{equation}
for all $i \in \mathcal{A}$.
Dual feasibility requires $\lambda_i > 0$ for all $i \in \mathcal{A}$; for a single active constraint, or for uncorrelated bounds, this implies $z_{+}^i > 0$ or $z_{-}^i < 0$, while with correlated bounds an active constraint can have either sign of its $z$-score.
Substituting this into \cref{eq:f_lambda_min} then gives
\begin{equation}\label{eq:T_KKT}
  \chi^2_{\rm bound}(\bm{x}) = f(\bm{\eta}^*) = \sum_{i,j \in \mathcal{A}} z^i(\bm{x}) [\mathcal{R}_{\mathcal{AA}}]^{-1}_{ij} z^j(\bm{x}).
\end{equation}
This result means that once an active set $\mathcal{A}$ satisfying the KKT conditions can be identified, the $\overline{\chi}^2$-distributed test statistic $\chi^2_{\rm bound}(\bm{x})$ can be evaluated directly from the active-set bootstrap probit $z$-scores and the inverse of the correlation matrix restricted to the active set.
The restriction of $\mathcal{R}$ to the active set must be done before inverting for correctness---the appearance of $\mathcal{R}_{\mathcal{AA}}^{-1}$ rather than $\mathcal{R}^{-1}$ can be traced to a Schur complement arising from marginalizing over variables outside the active set.

The core idea of active-set methods is to identify $\mathcal{A}$ by starting with a working set $\mathcal{S}$ treated as a candidate active set, testing whether the KKT conditions are satisfied for the working set, and then iteratively removing constraint violations until a working set fulfilling all conditions is obtained. 
For a convex QP, identification of such an active set guarantees that the global optimum has been identified.
Various algorithms exist for efficiently determining $\mathcal{A}$~\cite{Brunk:1973,Gill:81,Fletcher:2000}.
Here, we apply a simple ``guess-and-check'' method (also known as an iterative primal-dual active-set method):  %
\begin{enumerate}
  \item Initialize the working set $\mathcal{S}$ as the set of constraint indices for which $z^i_+ > 0$ or $z^i_- < 0$ with Lagrange multipliers $\lambda_i^{\mathcal{S}}$. %
  \item \emph{Complementary slackness:} Set $\lambda^{\mathcal{S}}_i = 0$ for $i \notin \mathcal{S}$.
  \item \emph{All KKT conditions:} Compute non-zero Lagrange multipliers from the working-set analog of \cref{eq:lambda_A}, that is $\lambda^{\mathcal{S}}_i = \pm 2 \sum_{j \in \mathcal{S}} [\mathcal{R}_{\mathcal{SS}}]^{-1}_{ij} z_{\pm}^j(\bm{x})$.
  \item \emph{Dual feasibility:} Drop constraints from $\mathcal{S}$ for which $\lambda^{\mathcal{S}}_i < 0$, which would violate KKT dual feasibility.
  \item \emph{Stationarity:} Compute the working-set candidate $\eta_{\mathcal{S}}^{*i}$ by substituting $\lambda_{i\pm}^{\mathcal{S}}$ into  \cref{eq:eta_lambda_min}: $\eta_{\mathcal{S}}^{*i} = -\frac{1}{2} \sum_{j\in\mathcal{S}} \mathcal{R}^{ij} (g' \lambda^{\mathcal{S}})_{j}$.
  \item \emph{Primal feasibility:} add constraints to $\mathcal{S}$ for which $\eta_{\mathcal{S}+}^{*i} < z_{+}^i(\bm{x})$ or $\eta_{\mathcal{S}-}^{*i} > z_{-}^i(\bm{x})$ that are not in $\mathcal{S}$, which would violate KKT primal feasibility.
  \item Terminate once no constraints are dropped or added. Otherwise repeat steps 2--6.
\end{enumerate}
Here, the KKT condition (or conditions) relevant for each step are listed explicitly.
This algorithm is almost equivalent to the Lawson--Hanson algorithm~\cite{Lawson:1995}, with the exception that multiple constraints are allowed to be added or dropped within a round.
This variation leads to faster convergence when many constraints are active.
It has the downside that termination is not formally guaranteed, but for a convex QP, this is not expected to be a practical concern. 
Note that termination implies the KKT conditions are satisfied and therefore the global minimum $\eta_{\pm}^{*i} = \eta_{\pm}'^i$ has been found. 
At this point, $\chi^2_{\rm bound}(\bm{x})$ can be directly computed from \cref{eq:T_KKT}.
This provides the concrete realization of the active set implicit in \cref{eq:chi2_bound_def}.

\begin{figure}[tbp]
    \centering
    \includegraphics[width=\linewidth]{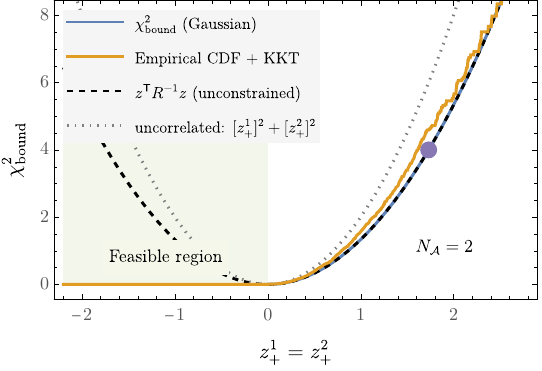}
    \caption{The bound violation test statistic $\chi^2_{\rm bound}$ for two 50\% correlated upper bounds along the line $z^1_+ = z^2_+$ indicated in \cref{fig:kkt_geom_2}. The exact Gaussian result in the $|\mathcal{A}| = 2$ region coincides with the standard correlated $\chi^2$ formed from $z^1_+$ and $z^2_+$. Across both regions it can be interpreted as the correlated $\chi^2$ formed from all constraints in the active set, which is approximated by the KKT solution obtained from empirical $z$-scores for $N = 10^3$ correlated Gaussian draws of $(z^1_+, z^2_+)$. The uncorrelated $z$-score sum is shown for comparison.  }
    \label{fig:kkt_corr_prof}
\end{figure}

An example application of this algorithm is shown in \cref{fig:kkt_corr_prof} for the correlated $(z^1_+, z^2_+)$ pair of bounds whose constraint geometry is illustrated in \cref{fig:kkt_geom_2}.
A correlated random Gaussian ensemble for $(x^1_+, x^2_+)$ is generated, its empirical CDF is computed, and its finite-statistics $z$-score estimates are computed.
Along the line $z^1_+ = z^2_+$, the KKT conditions are satisfied with an empty active set, $|\mathcal{A}| = 0$, when $z^1_+ = z^2_+ < 0$ (the feasible region) and are satisfied with $|\mathcal{A}| = 2$ when $z^1_+ = z^2_+ > 0$ and non-zero Lagrange multipliers are required for both constraints.
In the $|\mathcal{A}| = 2$ region, the active-set construction therefore reproduces the minimum Mahalanobis distance $\sum_{i,j=1}^{2} z^i_+ \mathcal{R}_{ij}^{-1} z^j_+$ as expected.
Along this particular line in $z$-score space, the KKT conditions are never satisfied for a working set with one constraint supposed to be active.

\subsection{Parameter estimation}\label{sec:Wilks}

The fact that the dimensionality of the active set varies with $\bm{x}$ leads to $\chi^2_{\rm bound}(\bm{x})$ being distributed as a $\chi^2_d$ random variable with different $d$ for different $\bm{x}$.
This means that $\chi^2_{\rm bound}(\bm{x})$ is distributed according to a mixture of different $\chi^2$ distributions, which is the defining feature of $\overline{\chi}^2$ statistics.
In particular, 
$\chi^2_{\rm bound}(\bm{x})=0$ corresponds to the feasible region where all constraints are inactive, which might be reached by a range of $\bm{x}$.
This means that a parameterized model $\bm{x}(\theta_1,\ldots,\theta_{N_p})$ may not have a unique point in parameter space that minimizes $\chi^2_{\rm bound}$. %
For this reason, meaningful parameter inference cannot be performed simply by minimizing $\chi^2_{\rm bound}(\bm{x}(\theta_1,\ldots,\theta_{N_p}))$ with respect to the fit parameters.

Statistically meaningful constraints on fit parameters can be achieved by explicitly computing $\chi^2_{\rm bound}(\bm{x}(\theta_1,\ldots,\theta_{N_p}))$ for all parameters  of interest, identifying the minimum value of $\chi^2_{\rm bound}$ achieved (for one or more $\theta$), and locating the regions within a given range of $\Delta \chi^2_{\rm bound}$ from the minimum.
However, locating regions within a desired confidence region becomes increasingly challenging with the dimensionality of the parameter space.
One practical approach is to focus on one parameter at a time and minimize the spectral-bound test statistic over the remaining fit parameters.
In this case $\chi^2_{\rm bound}(\bm{x}(\theta))$ is a one-dimensional function that can be scanned over $\theta$ intervals of interest with minimization over any other scattering / nuisance parameters $\theta_2,\ldots,\theta_{N_p}$,
\begin{equation}\label{eq:chi2_prof}
    \chi^2_{\rm bound}(\theta) = \min_{\theta_2,\ldots,\theta_{N_p}} \chi^2_{\rm bound}(\bm{x}(\theta,\theta_2,\ldots,\theta_{N_p})).
\end{equation}
It is proven in \cref{app:Wilks} that standard one-dimensional $\Delta \chi^2 \leq X^2$ coverage intervals can be used to interpret
\begin{equation}\label{eq:Deltachi2bound}
    \Delta \chi^2_{\rm bound}(\theta) = \chi^2_{\rm bound}(\theta) - \min_{\theta} \chi^2_{\rm bound}(\theta).
\end{equation}
This is analogous to Wilks' theorem~\cite{Wilks:1938} for unconstrained variables.

Note that in this setup, the number of active constraints plays the role of the number of data points, rather than the number of model parameters.
It is this distinction that leads to simple one-dimensional $\chi^2$ coverage intervals rather than the more complicated coverage intervals relevant for $\overline{\chi}^2$ distributions when the number of unconstrained model parameters varies across parameter space.

A simple example of this confidence interval construction is provided by interpreting $\chi^2_{\rm bound}$ in  \cref{fig:gaussian_chi2} as the test statistic for $K=1$ two-sided constraint on the $N_p=1$ model $x = \theta = \mathcal{E}_0$.
In this example, there is a feasible region where $\chi^2_{\rm bound} = 0$, the active set is empty, and there is zero curvature.
This means that $\Delta \chi^2_{\rm bound}$ and $\chi^2_{\rm bound}$ coincide for this example.
Moving rightward from the feasible region, there is an active-set boundary where $x$ crosses into the $z_+ \geq 0$ region, the upper bound becomes active and the curvature of $\Delta \chi^2_{\rm bound}$ becomes non-zero.
In this region, a majority of upper-bound estimates are violated and $z_+$ is defined to have the coverage interpretation of a Gaussian $z$-score.
By construction, it reaches $\Delta \chi^2_{\rm bound} = 1$ at the point where a fraction $F_+ = \Phi(1) \approx 0.84$ of upper-bound estimates are violated. %
The same logic applies moving leftward where the active-set boundary is crossed for $z_- \leq 0$, and the region between 84\% violation fractions of upper/lower bounds defines the 68\% coverage interval.
The fact that the curvature of $\Delta \chi^2_{\rm bound}$ is different between the two $|\mathcal{A}|=1$ regions just results in confidence intervals that are not symmetric around the feasible region.
The existence of the $|\mathcal{A}|=0$ feasible region itself extends the width of the resulting confidence intervals, but it does not invalidate the coverage interpretation of $\Delta \chi^2_{\rm bound} \leq X^2$ regions.

\section{Lattice QCD results}\label{sec:results}

\subsection{Ensembles and propagators}\label{sec:ensembles} 

\begin{table*}
\centering
\begin{ruledtabular}
\begin{tabular}{c c c c c c @{} c @{} | c c c c @{} c @{} | r c c c}
Ensemble & $\beta$ & $L$ & $L_t$ & $am_q$ & $c_{\text{sw}}$ & & $t_0/a^2$ & $w_0/a$ & $m_\pi L$ & $a/w_0$ & & $N_{\text{conf}}$ & $\mathcal{S}$ & $N_{\rm tsrc}$ & smearing width \\
\hline
A & 6.5 & 32 & 64 & $-0.1788$ & 1.1701 & & 3.4968(71) & 2.0473(34) & 9.7 & 0.488 & & 541 & 8 & 8 & 6.0 \\
B & 6.5 & 48 & 96 & $-0.1788$ & 1.1701 & & 3.4821(43) & 2.0382(18) & 14.6 & 0.491 & & 763 & 8 & 8 & 6.0 \\
\hline
C & 6.3 & 36 & 64 & $-0.2170$ & 1.2054 & & 2.2250(51) & 1.6486(29) & 11.3 & 0.607 & & 384 & 6 & 1 & 4.0 \\
D & 6.3 & 36 & 64 & $-0.2050$ & 1.2054 & & 1.9278(17) & 1.5068(10) & 14.5 & 0.664 & & 636 & 6 & 2 & 4.0 \\
E & 6.3 & 48 & 64 & $-0.2050$ & 1.2054 & & 1.9292(9) & 1.5072(5) & 19.3 & 0.663 & & 256 & 6 & 4 & 4.0 \\
\hline
F & 6.2 & 30 & 60 & $-0.2250$ & 1.2259 & & 1.3904(8) & 1.2725(5) & 14.0 & 0.786 & & 613 & 5 & 2 & 4.0 \\
G & 6.2 & 30 & 60 & $-0.2200$ & 1.2259 & & 1.3105(5) & 1.2270(3) & 15.1 & 0.815 & & 635 & 5 & 2 & 4.0 \\
\hline
H & 6.1 & 16 & 48 & $-0.2450$ & 1.2493 & & 0.9328(12) & 1.0125(10) & 9.5 & 0.988 & & 14150 & 4 & 6 & 2.1 \\
I & 6.1 & 24 & 48 & $-0.2450$ & 1.2493 & & 0.9346(7) & 1.0137(6) & 14.3 & 0.986 & & 16367 & 4 & 6 & 2.1 \\
J & 6.1 & 32 & 48 & $-0.2450$ & 1.2493 & & 0.9344(8) & 1.0138(7) & 19.0 & 0.986 & & 4465 & 4 & 1 & 2.1 \\
K & 6.1 & 48 & 64 & $-0.2450$ & 1.2493 & & 0.9350(3) & 1.0140(2) & 28.5 & 0.986 & & 126 & 4 & 1 & 2.1 \\
\end{tabular}
\end{ruledtabular}
  \caption{Parameters for the ensembles at $m_\pi\sim M_N/2$ where we have computed $BB$ two-point functions for spectroscopy. Left: $\beta=6/g^2$ is the inverse bare coupling, $L$ and $L_t$ are the dimensionless spatial and temporal extents of the lattice, $m_q$ is the bare quark mass, and $c_{\text{sw}}$ is the clover coefficient. Middle: Wilson flow scales $t_0/a^2$ and $w_0/a$ with statistical uncertainties, $m_\pi L$ computed from the pion masses in \cref{tab:results_single_hadron}, and the lattice spacing $a$ in units of $w_0$.  Right: correlators have been computed for $N_{\rm conf}$ configurations separated by 10 trajectories (100 for Ensemble K) after discarding at least 500 trajectories for thermalization, using quark propagators computed on timeslice grids with sparsening factor $\mathcal{S}$; $N_\text{tsrc}$ refers to the number of source timeslices per configuration, each of which contains a grid of $(L/\mathcal{S})^3$ sources.
}
\label{tab:ensem_details}
\end{table*}

\begin{figure}
    \centering
    \includegraphics[width=\linewidth]{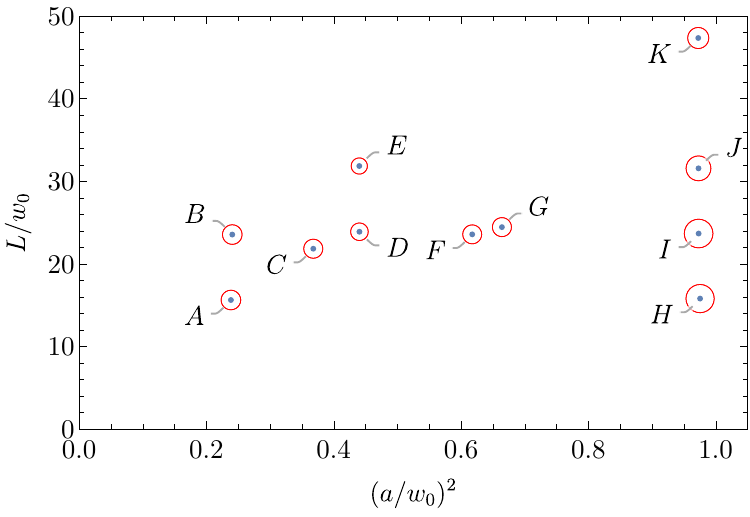}
    \caption{Lattice spacings and volumes of the ensembles used in this work. The size of the circle at each point is set by the logarithm of the number of configurations in the ensemble. %
    }
    \label{fig:ensembles}
\end{figure}

\begin{table}
\centering
\begin{ruledtabular}
\begin{tabular}{c c c c c c c c}
$\bm{d}$ & \multicolumn{3}{c}{$(0,0,0)$} & $(1,0,0)$ & $(0,1,1)$ & $(1,1,1)$ & \\
Little group & \multicolumn{3}{c}{$O_h$} & $C_{4v}$ & $C_{2v}$ & $C_{3v}$ & \\
Ensemble & $A_1^+$ & $E^+$ & $T_2^+$ & $A_1$ & $A_1$ & $A_1$ & $N_{\rm bins}$ \\
\hline
 A & 7 & 6 & 3 & 13 & 31 & 19 & 54 \\
 B & 7 & 6 & 5 & 16 & 33 & 19 & 76 \\ \hline
 C & 7 & 6 & 5 & 16 & 33 & 19 & 76 \\
 D & 7 & 6 & 5 & 16 & 33 & 19 & 63 \\
 E & 7 & 6 & 5 & 16 & 33 & 19 & 64 \\ \hline
 F & 7 & 6 & 5 & 16 & 33 & 19 & 61 \\
 G & 7 & 6 & 5 & 16 & 33 & 19 & 63 \\ \hline
 H & 5 & 3 & 2 & - & - & - & 1415 \\
 I & 5 & 3 & 2 & - & - & - & 1629 \\
 J & 7 & 6 & 5 & 16 & 33 & 19 & 446 \\
 K & 7 & 6 & 5 & 16 & 33 & 19 & 126

\end{tabular}
\end{ruledtabular}
  \caption{Correlator-matrix ranks used for each boost vector $\bm{d}$, with $\bm{P} = \tfrac{2\pi}{L}\bm{d}$, and irrep of the corresponding little group, and the number of bootstrap bins $N_{\rm bins}$ entering the analysis, for each ensemble. Ranks of 7, 6, 5, 16, 33, and 19 correspond to the full bases of flavor-singlet plane-wave dibaryon operators with all shells $s \leq 6$. Measurements are averaged into bins of 10 configurations, except for Ensembles C and E where bins of 5 and 4 configurations are used, respectively, to keep $N_{\rm bins} \geq 60$, and Ensemble K, which uses widely spaced trajectories and is not binned. Dashes in the boosted-frame columns indicate frames not computed on a given ensemble.
}
\label{tab:corr_ranks}
\end{table}

\begin{figure}[t]
    \centering
    \includegraphics[width=\linewidth]{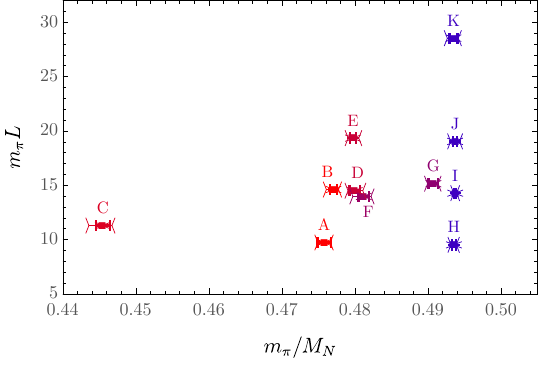} 
    \caption{Baryon-to-pseudoscalar mass ratios and volumes for all ensembles. %
    Points with error bands show 68\% bootstrap confidence intervals for Lanczos energy estimators. 
    Thin bands with chevron endpoints show spectral-bound windows from variational and gap bounds at $68\%$ confidence. 
    Gap parameters for the ground-state pion and nucleon are estimated with $\hat{E}_{\rm miss}$ taken to be the minimum of $E_1^{(m)}$ and the lowest non-interacting $3\pi$ and $B\pi$ P-wave  energy, respectively. Letters label the ensembles of \cref{tab:ensem_details}.
    In these and other plots below, points are color-coded by $a^2/w_0^2$ with energies from finer ensembles (smaller $a^2/w_0^2$) in red and energies from coarser ensembles (larger $a^2/w_0^2$) in blue. %
 }
    \label{fig:single_hadron}
\end{figure}

\begin{table*}[t]
\centering
\begin{ruledtabular}
\begin{tabular}{c S[table-format=1.4(1)] S S[table-format=1.4(2)] S S[table-format=1.4(1)] S}
{Ensemble} & {$a m_{\pi}$} & {Gap bound (68\%)} & {$a M_B$} &  {Gap bound (68\%)} & {$m_{\pi} / M_N$} &  {Gap bound (68\%)} \\
\hline
 A & 0.3039(3) & {$[0.3035, 0.3044]$} & 0.6388(10) & {$[0.6376, 0.6401]$} & 0.4758(5) & {$[0.4749, 0.4766]$} \\
 B & 0.3042(1) & {$[0.3038, 0.3044]$} & 0.6376(6) & {$[0.6367, 0.6383]$} & 0.4771(4) & {$[0.4761, 0.4778]$} \\ \hline
 C & 0.3135(5) & {$[0.3128, 0.3141]$} & 0.7036(10) & {$[0.7019, 0.7061]$} & 0.4455(8) & {$[0.4436, 0.4467]$} \\
 D & 0.4024(4) & {$[0.4019, 0.4029]$} & 0.8385(10) & {$[0.8366, 0.8399]$} & 0.4800(4) & {$[0.4791, 0.4811]$} \\
 E & 0.4026(2) & {$[0.4024, 0.4029]$} & 0.8393(6) & {$[0.8381, 0.8403]$} & 0.4797(4) & {$[0.4791, 0.4805]$} \\ \hline
 F & 0.4655(4) & {$[0.4649, 0.4660]$} & 0.9673(11) & {$[0.9651, 0.9698]$} & 0.4812(5) & {$[0.4797, 0.4822]$} \\
 G & 0.5044(4) & {$[0.5038, 0.5048]$} & 1.0279(11) & {$[1.0265, 1.0295]$} & 0.4908(3) & {$[0.4899, 0.4914]$} \\ \hline
 H & 0.5944(2) & {$[0.5940, 0.5946]$} & 1.2043(5) & {$[1.2034, 1.2052]$} & 0.4935(1) & {$[0.4932, 0.4939]$} \\
 I & 0.5942(1) & {$[0.5940, 0.5944]$} & 1.2035(2) & {$[1.2032, 1.2039]$} & 0.4937(1) & {$[0.4935, 0.4939]$} \\
 J & 0.5946(2) & {$[0.5941, 0.5951]$} & 1.2043(6) & {$[1.2035, 1.2052]$} & 0.4937(2) & {$[0.4931, 0.4943]$} \\
 K & 0.5941(3) & {$[0.5938, 0.5947]$} & 1.2040(12) & {$[1.2025, 1.2062]$} & 0.4935(4) & {$[0.4927, 0.4942]$}

\end{tabular}
\end{ruledtabular}
  \caption{Pseudoscalar meson and octet baryon masses in lattice units. Second, fourth, and sixth columns show large-$m$ median Lanczos energy estimators with statistical uncertainties. Third, fifth, and seventh columns show the intervals constrained to include a genuine energy level by gap lower bounds and variational upper bounds at $68\%$ confidence. See the main text for details of assumptions entering gap/variational bounds.  
  }
\label{tab:results_single_hadron}
\end{table*}

The goal of this work is to determine the interactions in the H-dibaryon channel in the continuum, infinite-volume limit at a fixed set of quark masses defined by exact \SUF{} symmetry and by a fixed value of $M_B/m_{PS} = M_N/m_\pi$.
To do this, calculations are undertaken using  $N_f=3$ flavors of mass-degenerate quarks with the bare parameters specified in \cref{tab:ensem_details} and shown in \cref{fig:ensembles}. 

The gauge action is the tadpole-improved tree-level L\"uscher--Weisz action, and the fermion action is the clover-improved Wilson action with a tree-level tadpole-improved clover coefficient $c_{\text{sw}}$, in which the gauge links entering the Dirac operator are stout smeared~\cite{Morningstar:2003gk} with one step of smearing with parameter $\rho=0.125$.
The quark fields satisfy periodic boundary conditions in the spatial directions and antiperiodic boundary conditions in the temporal direction.
All ensembles were generated using the rational hybrid Monte Carlo (RHMC) algorithm~\cite{Clark:2006fx}, with the determinant of the three mass-degenerate flavors, $\det(D^\dagger D)^{3/2}$, included using rational approximations valid over the spectral intervals relevant for each ensemble. %
The molecular dynamics equations were integrated using a second-order minimum-norm (Omelyan) integrator~\cite{Omelyan:2002qkh,Takaishi:2005tz} in a nested multiple-time-scale scheme~\cite{Sexton:1992nu}, with trajectories of length $\tau = 1.414$ for all ensembles.
The outer (fermion-force) time scale used 16 integration steps per trajectory for $\beta \geq 6.2$ and 12 steps for $\beta = 6.1$, with 5 gauge-force steps nested within each outer step.
Configurations were saved every 10 trajectories, and at least 500 trajectories were discarded for thermalization from each Markov chain.
The number of independent Markov chains (streams) used for each ensemble is 6, 1, 1, 1, 1, 1, 1, 7, 17, 3, and 2 for Ensembles A--K, respectively.

The lattice spacings shown in \cref{tab:ensem_details} are determined by Wilson flow and the relevant flow scales are also listed in \cref{tab:ensem_details}. %
Setting the scale with $\sqrt{t_0} = 0.14474(57)$ fm~\cite{FlavourLatticeAveragingGroupFLAG:2024oxs} gives $a \in [0.077, 0.150]$ fm and spatial extents $aL \in [2.4, 7.2]$ fm, while setting it with $w_0 = 0.17187(68)$ fm~\cite{FermilabLattice:2025dui} gives $a \in [0.084, 0.170]$ fm and $aL \in [2.7, 8.1]$ fm. This difference reflects the scheme dependence of defining physical units at unphysical quark masses; all results below are restricted to dimensionless ratios to sidestep this issue. %

On each of the ensembles, quark propagators are computed from sparse spatial grids of smeared sources on $N_{{\rm src}}$ timeslices equally spaced in the temporal direction, with each timeslice containing a grid of $(L/\mathcal{S})^3$ sources separated by $\mathcal{S}$ sites in each spatial direction. Sources are smeared using gauge-invariant Gaussian smearing~\cite{Gusken:1989ad,Gusken:1989qx,Alexandrou:1990dq}, $\psi \to \left(1 + \frac{\sigma^2}{4 n_\sigma} \nabla^2 \right)^{n_\sigma} \psi$, where $\nabla^2$ is the gauge-covariant three-dimensional lattice Laplacian, $\sigma$ is the Gaussian smearing radius, and $n_\sigma$ is the number of smearing steps. The widths $\sigma = 6.0$, $4.0$, and $2.1$ are used with $n_\sigma = 150$, $100$, and $20$ steps on the $\beta = 6.5$, $\beta \in \{6.3, 6.2\}$, and $\beta = 6.1$ ensembles, respectively. On all ensembles, the spatial links entering $\nabla^2$ are first subject to eight steps of three-dimensional stout smearing~\cite{Morningstar:2003gk} with $\rho = 0.16$, as in Ref.~\cite{Detmold:2026vjx}. The sparsening factors $\mathcal{S}$, numbers of equispaced source timeslices $N_{\rm src}$, smearing widths, and numbers of configurations $N_{\rm conf}$ used for subsequent measurements are shown in \cref{tab:ensem_details} for each ensemble. Propagators are sink smeared using the same parameters as for the source and sparsened. 

The resulting timeslice-to-all propagators are then used to build the two-point correlation functions defined by the operators given in \cref{sec:interps}, above.  
All operators with momentum shell $s \leq 6$ are included on every ensemble and frame, with two exceptions: on Ensembles H and I only rest-frame operators with $s \leq 4$ are computed, and on Ensemble A the sparsened sink grid has only $(L/\mathcal{S})^3 = 4^3$ sites, so plane-wave momenta differing by multiples of $L/\mathcal{S} = 4$ in any component are indistinguishable.
Linear combinations of operators that vanish under this aliasing are removed. 
The resulting correlator-matrix ranks are listed in \cref{tab:corr_ranks}.
Correlation-function results are averaged over the available source timeslices.
They are further averaged over bins of nearby trajectories in order to reduce autocorrelations to a negligible level as discussed below. 

\subsection{Spectroscopy}\label{sec:spec_analysis}

For each ensemble, frame, and cubic irrep, block-Lanczos bootstrap-median energy estimators are computed as detailed in \cref{sec:spec_methods} using $200 \times 200$ nested bootstrap samples. 
All results use all Euclidean times free from contact terms up to the midpoint: $t \in [2a, L_t/2]$.
The correlator-matrix rank used for each ensemble, frame, and irrep is listed in \cref{tab:corr_ranks}.
Spurious-state filtering is performed using the ZCW test with $F_{\rm ZCW} = 10$.\footnote{We explicitly verified that $F_{\rm ZCW} \in [2, 100]$ gives consistent results with a median difference of $0.0\sigma$ and maximum difference of $1.1\sigma$ over all energy estimators reported below.}
State identification is performed using SLRVL~\cite{Detmold:2026vjx} for all ensembles.

Autocorrelations are estimated to be $O(10)$ trajectories through calculations of integrated autocorrelation times and binning studies.
Based on these studies, bin sizes of 10 are used for all ensembles except for Ensembles C and E, where bin sizes of five and four, respectively, are used to keep the total number of bins sufficiently large; see \cref{tab:corr_ranks}.
For Ensemble K, configurations separated by 100 trajectories rather than 10 are used in order to avoid autocorrelations while keeping the cost of this large-volume ensemble affordable; correlation functions on Ensemble K are therefore not binned and $N_{\rm bins} = N_{\rm conf} = 126$.
To estimate the size of residual autocorrelation effects, the full analysis is repeated using double the bin sizes: median changes to energy-estimator errors from this doubling range from 0.89--1.14 across ensembles.
This suggests that uncertainty underestimates from residual autocorrelations are at most 10--20\%, which is the expected size of ``uncertainties on uncertainties'' arising from bootstrap resampling with $N_{\rm boot} = 200$.

\begin{figure}[t]
    \centering
    \includegraphics[width=\linewidth]{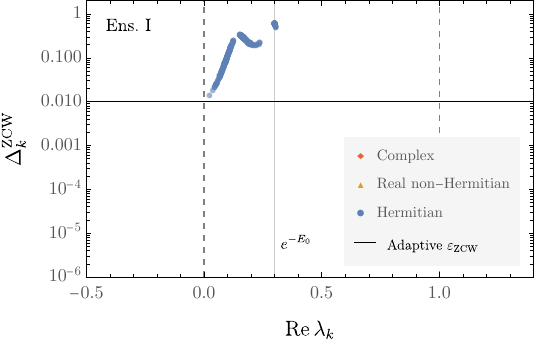} \\
    \includegraphics[width=\linewidth]{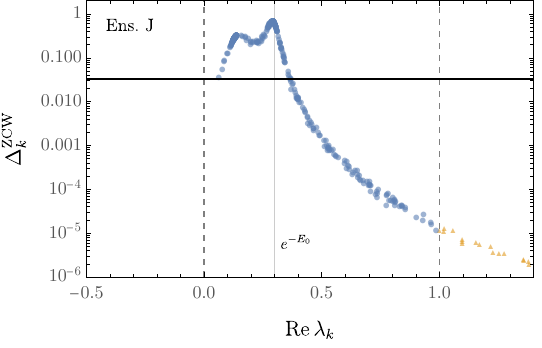} \\
    \includegraphics[width=\linewidth]{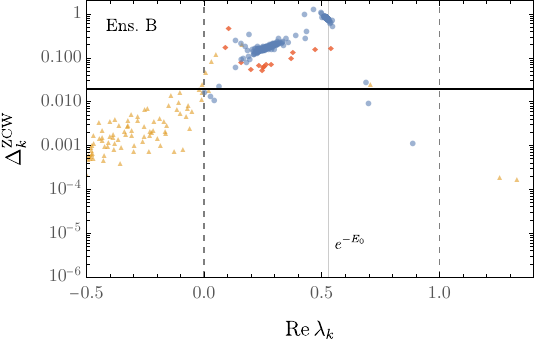}
    \caption{Real parts of nucleon Ritz values and ZCW-test scores $\Delta_k^{\rm ZCW}$ (summed squared overlaps) for 200 bootstrap samples of $m=3$ Lanczos iterations on the higher-precision Ensemble I (top),  intermediate Ensemble J (middle), and lower-precision Ensemble B (bottom). The adaptive $\varepsilon_{\rm ZCW}$ cut arising from $F_{\rm ZCW} = 10$ with the robust quantile-based definition described in the main text is shown as a black line. %
 }
    \label{fig:spurious_nuc}
\end{figure}

For the pion and single-baryon channels, excited-state effects are expected to be mild at these unphysically heavy quark masses and only one interpolator is used.
Lanczos energy estimators give excitation gaps $(E_1^{(m)} - E_0^{(m)}) / m_\pi \sim 1$--2. %
Other non-interacting energy levels that might have low overlap with the operators considered here arise at $3 m_\pi$ and $\sqrt{M_B^2 + (2\pi/L)^2} + \sqrt{m_\pi^2 + (2\pi/L)^2}$ for the pion and nucleon channels, respectively.
Gap bounds for pion and nucleon energies therefore take $\hat{E}_{\rm miss}$ to be the minimum of $E_1^{(m)}$ and these non-interacting thresholds to obtain $\hat{G}_0$ as in \cref{eq:GkEgap} when forming gap-bound windows.
For the nucleon, $E_1^{(m)} / m_\pi \sim $1--2 and $\hat{E}_{\rm miss}$ is set by the $N\pi$ P-wave threshold on 8/11 ensembles. %
Spectral bounds under the no-missing-states assumptions are obtained from the unions of these gap lower bounds with the variational upper bounds provided by the energy estimators themselves.
Appropriate ratios of upper/lower bounds on $M_B$ and $m_\pi$ provide spectral bounds on $m_\pi / M_N$ shown in \cref{tab:results_single_hadron} and \cref{fig:single_hadron}, which show that the eleven ensembles studied here span $m_\pi / M_N \in [0.44, 0.49]$ with all but Ensemble C in $m_\pi / M_N \in [0.475, 0.494]$.

\begin{figure*}[tp]
    \centering
    \includegraphics[width=\linewidth]{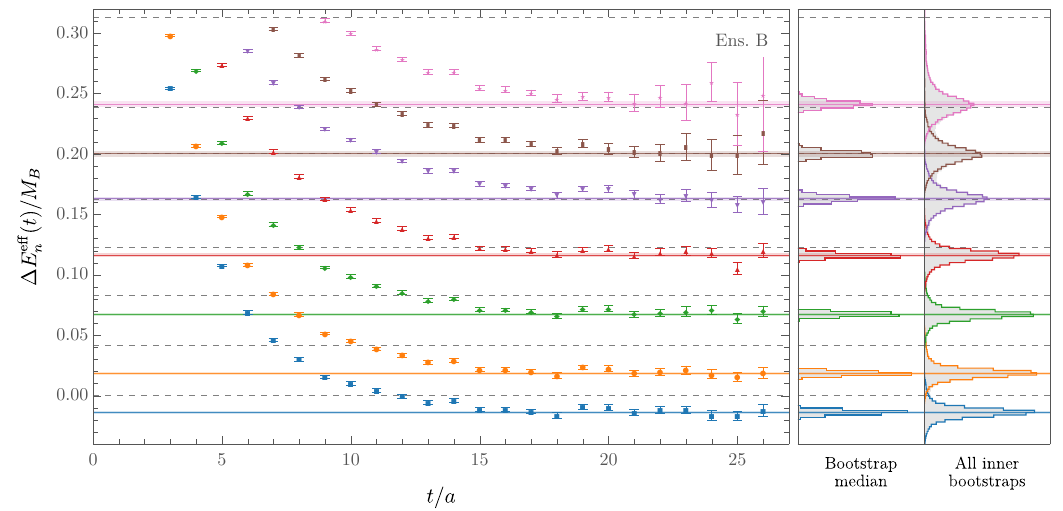}
    \caption{State identification and convergence for the lowest-energy $r=7$ rest-frame $A_1^+$ states on Ensemble B.
    Left: GEVP principal-correlator effective energies $\Delta E_n^{\rm eff}(t)/M_B$ for all $r=7$ levels, shown where their statistical uncertainties are below $0.05$, with colors matching the histograms at right and marker shapes distinguishing the levels $n$; lines and bands show the corresponding block-Lanczos energy estimators and their statistical uncertainties, averaged over the last $m_{\rm window} = 3$ iterations for which spectral bounds are available as in \cref{fig:convergence}.
    Right: histograms of bootstrap-median estimators (``Bootstrap median'') and of all nested bootstrap samples (``All inner bootstraps''; all non-spurious Ritz values in gray, identified states in color) for the final $m_{\rm window} = 3$ block-Lanczos iterations, using filter-and-sort and SLRVL state identification, shown on the same energy axis using the central value of $M_B$ with the block-Lanczos bands of the left panel overlaid.
    Gray dashed lines show the non-interacting two-baryon energies $2\sqrt{M_B^2 + (2\pi \bm{n}/L)^2} - 2M_B$.}
    \label{fig:state_ID}
\end{figure*}

\Cref{fig:spurious_nuc} shows scatter plots of bootstrap $(\lambda_k,\Delta_k^{\rm ZCW})$ results that illustrate the role of spurious-state filtering and the populations of spurious and non-spurious Ritz values present in noisy data analyses.
Genuine states have stable $(\lambda_k,\Delta_k^{\rm ZCW})$ estimates across bootstraps and  appear as compact clusters of points with $\Delta^{\rm ZCW}_k \gtrsim 10^{-2}$ at $\lambda_k \approx e^{-E_k}$.
Spurious Ritz values come in two kinds.
Complex Ritz values are removed by the Hermitian subspace test.
Real spurious Ritz values cannot be identified by their eigenvalues alone: they form a continuous population lying along a band in $(\lambda_k,\Delta_k^{\rm ZCW})$ that is smoothly connected to the genuine ground-state cluster.
It includes very small overlap states with unphysical $\lambda_k > 1$ violating energy positivity.
Removing this real spurious Ritz-value population is the role of the ZCW cut.

Use of SLRVL state identification reduces dependence on $\varepsilon_{\rm ZCW}$, but it is essential that the ``last symmetric'' iteration used to define reference Ritz vectors for state identification is free of both real and complex spurious Ritz values. 
The single-baryon correlator on Ensemble J illustrates why removing only complex Ritz values is not sufficient to isolate a physically meaningful population of Ritz values: at $m=3$ its Ritz values are Hermitian on almost all bootstrap samples, and the spurious band descends continuously from the ground state to overlaps many orders of magnitude smaller with its extreme tail violating the energy-positivity bound.
Defining $\varepsilon_{\rm ZCW}$ and SLRVL reference vectors based on treating this population of Ritz values as non-spurious leads to catastrophic state-identification failures on larger-$m$ iterations.
By contrast, all $m=3$ Ritz values appear genuine on the higher-precision Ensemble I and using this iteration as $m_{\rm label}$ is acceptable.
At the other extreme, $m=3$ has many non-Hermitian Ritz values on the lower-precision Ensemble B and should obviously not be used as $m_{\rm label}$.
For the large-$m$ iterations used in the final analysis, populations of both complex and Hermitian low-overlap spurious states are present in general.

Defining the ``last Hermitian iteration'' $m_{\rm last}$ strictly, as the largest iteration at which\footnote{The choice of 99\% as the acceptability quantile is a hyperparameter; we have verified that 95\% and 100\% give identical results for all energy estimators except on Ensemble H, where 95\% changes $M_B$ by less than one part in $10^5$.} 99\% of bootstrap samples have only Hermitian Ritz values satisfying $0 < \lambda_k^{(m)} < 1$, provides a robust definition that we adopt throughout this work.
This robust definition is useful more broadly; for the highest-precision ensembles it makes no difference while for the lowest-precision ensembles it successfully alleviates growth in ground-state energy uncertainties with increasing correlator-matrix rank.

\begin{figure*}[t]
    \centering
    \includegraphics[width=\textwidth]{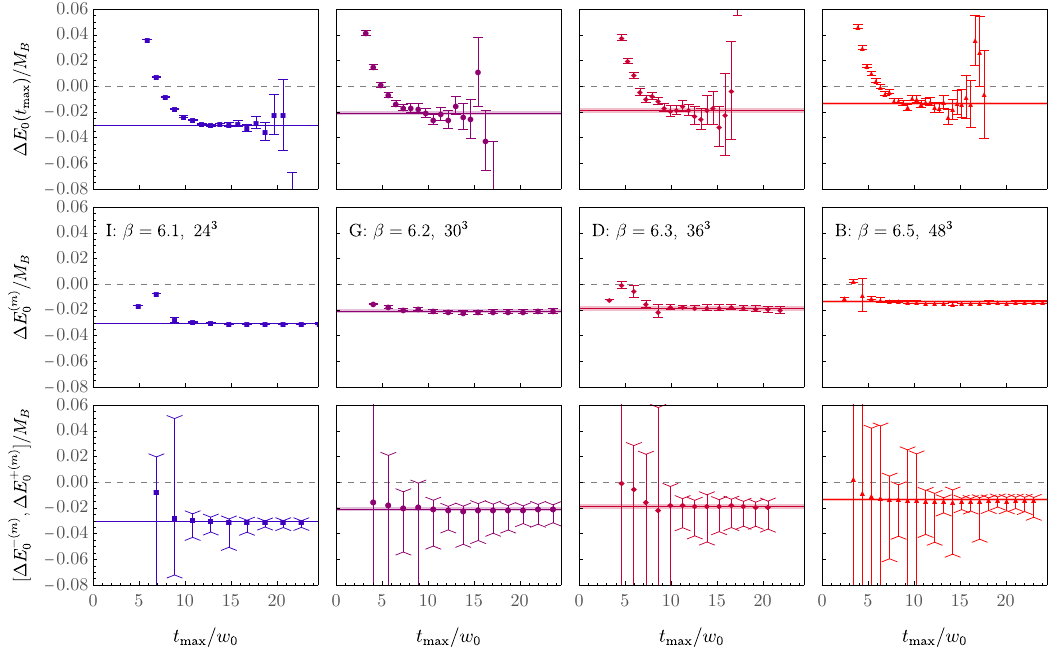}
    \caption{Dependence of GEVP energy estimators (top row), block-Lanczos energy estimators (middle row), and spectral-bound windows (bottom row) on $t_{\rm max}$ in units of $w_0$ for four approximately volume-matched ensembles with $m_\pi L \in [14, 15]$, ordered from coarsest (left) to finest (right) lattice spacing. 
    In each column, the solid line and shaded band show the block-Lanczos ground-state energy estimator for that ensemble and its statistical uncertainty, averaged over the last $m_{\rm window} = 3$ iterations for which spectral bounds are available. Dashed lines indicate $\Delta E_0 = 0$.
    }
    \label{fig:convergence}
\end{figure*}

In the two-baryon sector, an identical strategy of spurious-state filtering and SLRVL state identification is used.
For all ensembles, the seven lowest-energy states in the rest frame identified by SLRVL using Ritz-vector inner products also correspond to clear peaks in Ritz-value histograms; see \cref{fig:state_ID} for an illustrative example.
The energies determined from these Ritz values are consistent with the large-$t$ behavior of GEVP principal correlator effective masses, as shown in the same figure.
In boosted frames, a clear gap is visible between the ground state and excited-state Ritz values, but the excited-state spectrum is too dense to separate isolated peaks besides the ground state. 

A quartet of approximately equal physical-volume ensembles with $L M_B \in [29, 31]$ is provided by Ensembles B, D, G, and I.
Convergence and consistency of block-Lanczos and GEVP ground-state energy estimators as a function of lattice spacing are illustrated by comparing results from these four ensembles in \cref{fig:convergence}.
There is broad consistency in the excited-state curvature and rough location of the ground-state plateaus of GEVP and Lanczos energy estimators in units of $M_B$, suggesting that interpolating operators and LQCD spectra are similar across these ensembles.
However, differences between $\Delta E_0^{(m)} / M_B$ plateaus for different ensembles are clearly visible.
Both energy estimators and spectral bounds show statistically significant differences between volume-matched ensembles at different lattice spacings.
This provides a first indication that discretization effects must be explicitly included in the energy-estimator and spectral-bound QC analyses below.

Block-Lanczos energy estimators converge with increasing $t_{\rm max}$ notably faster than GEVP energy estimators, as seen in \cref{fig:convergence}; analogous results for the other seven ensembles are shown in \cref{app:tmax}.
This clear convergence advantage holds even for correlated differences of one- and two-baryon energies, which differs from the $NN$ results of Ref.~\cite{Detmold:2026vjx}.
It is also noteworthy that spectral-bound interval widths shrink noticeably with increasing $t_{\rm max}$, even over ranges of $t_{\rm max}$ for which the energy estimators have stable central values and uncertainties. 
Using all available results with $t_{\rm max} = L_t / 2$ provides significant advantages in spectral-bound width, while leading to either no differences or mild increases in energy-estimator uncertainties in comparison with smaller $t_{\rm max}$ results.%

\begin{figure}[tbp]
    \centering
    \includegraphics[width=\linewidth]{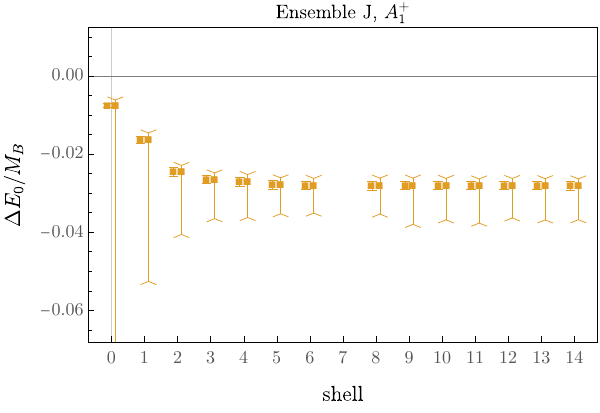} \\
    \includegraphics[width=\linewidth]{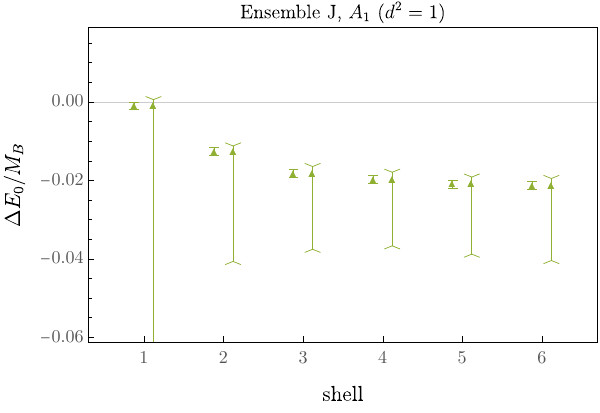} 
    \caption{Block-Lanczos ground-state energy estimators and gap bounds for the rest frame and the $\bm{d} = (1,0,0)$ frame as a function of correlator-matrix rank. The horizontal axis shows the number of plane-wave interpolator shells used (see \cref{sec:interps} for the precise definition in boosted frames); the corresponding correlator-matrix rank values are shown in \cref{tab:corr_ranks}.}
    \label{fig:rank}
\end{figure}

There is significant correlator-matrix rank dependence of $\Delta E_0$ for the H-dibaryon channel. In particular, the dependence is larger than for the corresponding $NN$ results of Ref.~\cite{Detmold:2026vjx}. Illustrative examples of this rank dependence are shown for the rest-frame and $(1,0,0)$ boosted frame of Ensemble J in \cref{fig:rank}.
The $r=1$ dibaryon scalar correlator gives $-0.0076(6)$, a factor of roughly four smaller than the $r=7$ six-shell result $-0.0281(11)$ used here and the $r=15$ fourteen-shell result $-0.0282(10)$.
This more than 10$\sigma$ difference arises from steep monotonic growth of $|\Delta E_0|$ from $r=1$ to $r=4$, after which further $r$-dependence shifts the energy estimators by less than $1\sigma$.

Spectral bounds have the appealing feature of becoming more precise as the interpolator set is improved, rather than more accurate.
This tendency is clearly visible in \cref{fig:rank}, in which gap lower-bound widths shrink by an order of magnitude over the same $r \in \{1,\ldots,4\}$ range in which $\Delta E_0 / M_B$ shifts downward by 10$\sigma$.
Significant shifts in gap-bound widths with increasing $r$ are also visible in boosted-frame results.
This effect is driven by increasing $\hat{E}_{\rm miss}$ with $r$ while $B_0^{(m)}$ stays approximately $r$-independent at small $r$.
At larger $r$, $B_0^{(m)}$ grows at finite statistics (although it must shrink monotonically with $r$ at infinite statistics).
For the ensembles studied here, truncating at the sixth shell avoids the noisy large-$r$ region satisfactorily.

\begin{table*}
\centering
\begin{ruledtabular}
\begin{tabular}{c S[table-format=2.4(2)] S[table-format=1.4(2)] S[table-format=1.4(1)] S[table-format=1.4(2)] S[table-format=1.4(2)] S[table-format=1.4(1)]}
{Ensemble} & {$\Delta E_0^{(A_1^+)} / M_B$} & {$\Delta E_1^{(A_1^+)} / M_B$} & {$\Delta E_2^{(A_1^+)} / M_B$} & {$\Delta E_0^{(E^+)} / M_B$} & {$\Delta E_1^{(E^+)} / M_B$} & {$\Delta E_0^{(T_2^+)} / M_B$} \\
\hline
 A & -0.0254(13) & 0.0620(18) &  &  &  &  \\
 B & -0.0136(12) & 0.0186(12) &  & 0.0409(10) &  &  \\ \hline
 C & -0.0172(35) & 0.0350(35) &  & 0.0592(28) &  &  \\
 D & -0.0197(20) & 0.0161(13) &  & 0.0399(18) &  &  \\
 E & -0.0119(12) & 0.0072(6) & 0.0360(8) & 0.0241(6) & 0.0474(7) & 0.0459(6) \\ \hline
 F & -0.0239(20) & 0.0165(18) &  & 0.0420(20) &  &  \\
 G & -0.0206(16) & 0.0143(11) &  & 0.0394(9) &  &  \\ \hline
 H & -0.0458(9) & 0.0523(10) &  &  &  &  \\
 I & -0.0310(5) & 0.0135(2) &  & 0.0413(2) &  &  \\
 J & -0.0281(11) & 0.0048(3) & 0.0357(5) & 0.0243(3) & 0.0489(5) & 0.0484(4) \\
 K & -0.0256(26) & 0.0015(10) & 0.0155(11) & 0.0110(11) & 0.0224(12) & 0.0221(12)

\end{tabular}
\end{ruledtabular}
  \caption{H-dibaryon FV energy differences within $1\sigma$ statistical uncertainties of the $t$-channel cut in the $A_1^+$, $E^+$, and $T_2^+$ irreps of the rest frame.
  All results correspond to correlated differences of (block) Lanczos energy estimators for one- and two-baryon systems with statistical uncertainties. 
}
\label{tab:results_DE_rest}
\end{table*}

\begin{table*}
\centering
\begin{ruledtabular}
\begin{tabular}{c c c c c c c}
{Ensemble} & {$\Delta E_0^{(A_1^+)} / M_B$} & {$\Delta E_1^{(A_1^+)} / M_B$} & {$\Delta E_2^{(A_1^+)} / M_B$} & {$\Delta E_0^{(E^+)} / M_B$} & {$\Delta E_1^{(E^+)} / M_B$} & {$\Delta E_0^{(T_2^+)} / M_B$} \\
\hline
 A & $[-0.031, -0.023]$ & $[0.049, 0.065]$ & - & - & - & - \\
 B & $[-0.022, -0.012]$ & $[0.009, 0.021]$ & - & $[0.035, 0.042]$ & - & - \\ \hline
 C & $[-0.038, -0.011]$ & $[0.011, 0.042]$ & - & $[0.041, 0.066]$ & - & - \\
 D & $[-0.033, -0.016]$ & $[0.002, 0.019]$ & - & $[0.029, 0.043]$ & - & - \\
 E & $[-0.026, -0.009]$ & $[-0.010, 0.010]$ & $[0.009, 0.038]$ & $[0.006, 0.026]$ & $[0.024, 0.050]$ & $[0.026, 0.048]$ \\ \hline
 F & $[-0.042, -0.020]$ & $[-0.002, 0.019]$ & - & $[0.031, 0.046]$ & - & - \\
 G & $[-0.031, -0.018]$ & $[0.004, 0.017]$ & - & $[0.030, 0.041]$ & - & - \\ \hline
 H & $[-0.049, -0.044]$ & $[0.045, 0.054]$ & - & - & - & - \\
 I & $[-0.034, -0.030]$ & $[0.010, 0.014]$ & - & $[0.039, 0.042]$ & - & - \\
 J & $[-0.035, -0.026]$ & $[-0.003, 0.006]$ & $[0.022, 0.037]$ & $[0.011, 0.025]$ & $[0.027, 0.050]$ & $[0.037, 0.049]$ \\
 K & $[-0.056, -0.020]$ & $[-0.022, 0.003]$ & $[-0.015, 0.018]$ & $[-0.025, 0.013]$ & $[-0.029, 0.024]$ & $[-0.033, 0.024]$

\end{tabular}
\end{ruledtabular}
  \caption{Combined variational and gap bounds on the same H-dibaryon FV energy differences shown in \cref{tab:results_DE_rest}.
}
\label{tab:gap_results_DE_rest}
\end{table*}

\begin{figure*}
    \centering
\includegraphics[width=\textwidth]{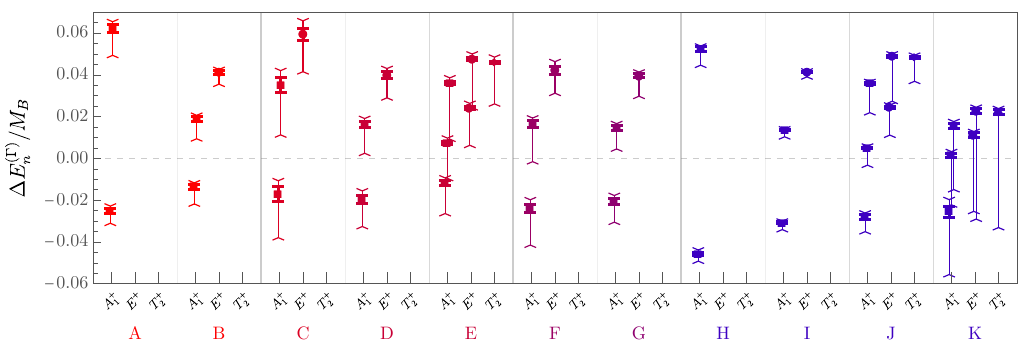}
\caption{Rest-frame H-dibaryon energy shifts $\Delta E_n^{(\Gamma)}/M_B$ for each ensemble and irrep $\Gamma \in \{A_1^+, E^+, T_2^+\}$.
Points with error bars show Lanczos energy estimators with 68\% statistical uncertainties, and thin bands with chevron endpoints show spectral-bound windows from variational and gap bounds at $68\%$ confidence.
Column positions and marker shapes indicate $\Gamma$, and within each column levels with larger $n$ are offset slightly to the right.
Colors vary from red to blue with increasing $a^2/w_0^2$, as in \cref{fig:single_hadron}, and darker vertical lines separate ensembles with different $\beta$.}
\label{fig:e_shifts}
\end{figure*}

\begin{figure*}
\includegraphics[width=\textwidth]{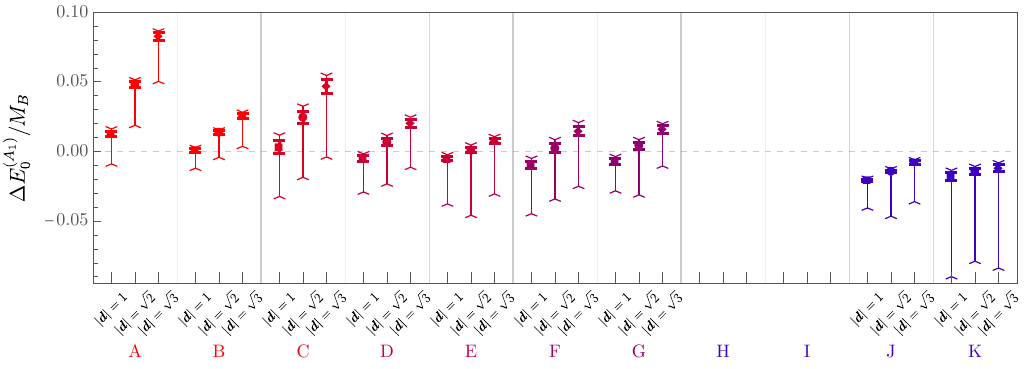}
\caption{Energy shifts $\Delta E_0^{(A_1)}/M_B$ of the lowest-energy states in the $A_1$ irreps of boosted frames with $|\bm{d}| = 1, \sqrt{2}, \sqrt{3}$, shown as in \cref{fig:e_shifts}. Boosted-frame results are not available for Ensembles H and I.}
\label{fig:more_e_shifts}
\end{figure*}

As the primary focus of this work is on the scattering amplitude below the ERE radius of convergence set by the $t$-channel cut arising from \SUF-octet-meson-exchange, and potential bound states, the subset of energies for which ${k^\star}^2 < m_\pi^2/4$ is shown in \crefrange{tab:results_DE_rest}{tab:results_DE_boosted} and displayed in \crefrange{fig:e_shifts}{fig:more_e_shifts}. In boosted frames, because of the additional difficulty of parity mixing, only the $A_1$ ground states for each moving frame are included in QC analysis.
The energy spectra in these irreps feature one state near or below the elastic threshold whose energy is consistent with the rest-frame ground-state energy plus the center-of-mass boost momentum $\bm{P}^2 / (4 M_B)$; there is no evidence for a negative-parity bound state or near-threshold resonance that would complicate the analysis.
Conversely, the first excited state is nearly degenerate with the second.
Although inspection of overlap factors suggests that they have significantly different overlaps with spin-singlet and spin-triplet interpolating operators, we defer study of this part of the spectrum to a more complete analysis of both positive- and negative-parity partial waves to avoid implicit assumptions about overlap factors.
Only the single near-threshold state is included in the parity-even analysis here.
With S--D mixing arising from FV effects in boosted frames included explicitly, the only assumptions entering FV analysis of rest- and boosted-frame energies are an $\ell < 4$ partial-wave truncation of the QCs and no-missing-states / $N$-state-saturation for spectral bounds / energy estimators.

\begin{table*}
\centering
\begin{ruledtabular}
\begin{tabular}{c S[table-format=2.3(1)] S S[table-format=2.3(1)] S S[table-format=2.3(1)] S}
{Ensemble} & {$\Delta E_0^{(\bm{d}^2=1,A_1)} / M_B$} & {Gap bound (68\%)} & {$\Delta E_0^{(\bm{d}^2=2,A_1)} / M_B$} & {Gap bound (68\%)} & {$\Delta E_0^{(\bm{d}^2=3,A_1)} / M_B$} &  {Gap bound (68\%)} \\
\hline
 A & 0.012(2) & {$[-0.009, 0.016]$} & 0.048(2) & {$[0.019, 0.051]$} & 0.082(3) & {$[0.050, 0.086]$} \\
 B & 0.001(1) & {$[-0.012, 0.003]$} & 0.013(1) & {$[-0.004, 0.015]$} & 0.025(2) & {$[0.004, 0.028]$} \\ \hline
 C & 0.003(4) & {$[-0.032, 0.012]$} & 0.024(4) & {$[-0.019, 0.032]$} & 0.047(5) & {$[-0.004, 0.054]$} \\
 D & -0.005(2) & {$[-0.029, -0.002]$} & 0.007(2) & {$[-0.023, 0.011]$} & 0.020(3) & {$[-0.011, 0.024]$} \\
 E & -0.005(1) & {$[-0.038, -0.003]$} & 0.001(2) & {$[-0.046, 0.004]$} & 0.007(2) & {$[-0.031, 0.010]$} \\ \hline
 F & -0.010(2) & {$[-0.045, -0.005]$} & 0.002(3) & {$[-0.034, 0.008]$} & 0.015(3) & {$[-0.025, 0.021]$} \\
 G & -0.007(2) & {$[-0.028, -0.004]$} & 0.004(3) & {$[-0.031, 0.008]$} & 0.016(3) & {$[-0.011, 0.020]$} \\ \hline
 J & -0.021(1) & {$[-0.041, -0.020]$} & -0.015(1) & {$[-0.047, -0.013]$} & -0.008(1) & {$[-0.036, -0.006]$} \\
 K & -0.018(3) & {$[-0.090, -0.014]$} & -0.014(2) & {$[-0.079, -0.011]$} & -0.012(2) & {$[-0.084, -0.008]$}

\end{tabular}
\end{ruledtabular}
\caption{H-dibaryon ground-state FV energy differences in $A_1$ irreps of boosted frames with $\bm{d} \in \{ (1,0,0),\, (0,1,1), \, (1,1,1)\}$. Second, fourth, and sixth columns show large-$m$ median Lanczos energy estimators with statistical uncertainties. Third, fifth, and seventh columns show the intervals constrained to include a genuine energy level by gap lower bounds and variational upper bounds at $68\%$ confidence. See the main text for details of assumptions entering gap/variational bounds.
}
\label{tab:results_DE_boosted}
\end{table*}

The remainder of this work adopts the no-missing-states assumption (or stronger $N$-state saturation assumptions) for the rest-frame $A_1^+$, $E^+$, and $T_2^+$ energy levels within the ERE radius of convergence and the $\bm{d}^2 = \{1,2,3\}$ boosted ground states.
Lanczos energy estimators median-averaged over the largest $m_{\rm window} = 3$ iterations for each of these energy levels are denoted $\Delta E_n / M_B$ with $n = 0,1,\ldots$.
The size of the outlier population defined around \cref{eq:robust_cov} ranges from exactly 0 on Ensembles A, B, C, F, H, and J to $\approx 0.5\%$ on Ensemble E, and no individual energy level has more than three outlying samples out of $N_{\rm boot} = 200$.
Haas--Nakatsukasa gap bounds are employed with $\hat{E}_{\rm miss}$ set by the non-interacting baryon-baryon spectrum of each irrep, assuming that there is no more than one S-wave bound state and no higher-partial-wave bound states,  as detailed in \cref{sec:bounds} below.

\section{Energy-estimator analysis}\label{sec:FV_fits}

Block-Lanczos energy-estimator results are used to constrain baryon-baryon scattering amplitudes under $N$-state saturation assumptions in the H-dibaryon channel through the QC analysis strategy discussed in \cref{sec:QC}.
Specifically, correlated-$\chi^2$ differences are taken between each energy estimator $\Delta E_n / M_B$ and the corresponding prediction of a scattering plus nuisance-parameter model for all available energy levels within the ERE radius of convergence. 
S--D mixing from FV effects in boosted frames is included directly, which corresponds to an $\ell < 4$ truncation of the QCs as discussed above.
A wide variety of different nuisance-parameter models are studied below along with different ERE truncations.

\begin{figure}[tbp]
    \centering
    \includegraphics[width=\linewidth]{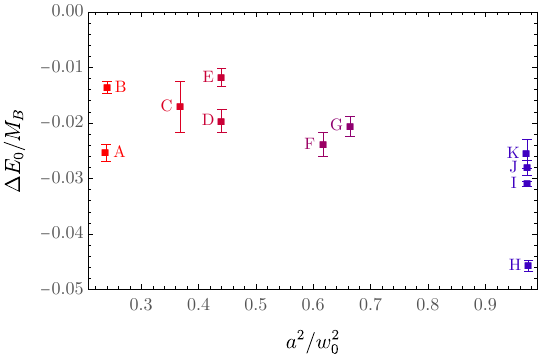} \\
    \includegraphics[width=\linewidth]{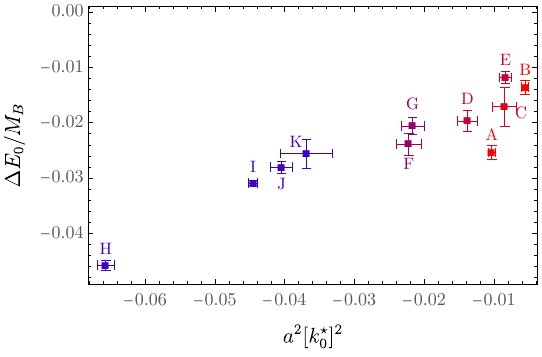} \\ 
    \includegraphics[width=\linewidth]{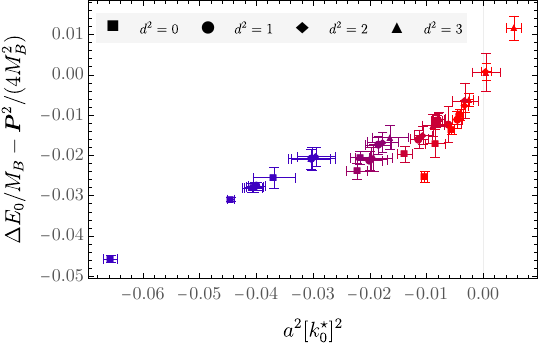}
    \caption{Ground-state energy shifts in units of $M_B$ plotted as functions of $a^2$ times different scales: the gradient flow scale $1/w_0^2$ sometimes used to determine $a$ in physical units via $w_0 \approx 0.17$ fm at the physical point (top), and the two-baryon center-of-mass momentum, $[k_0^{\star}]^2$, computed from the energy shift in lattice units  (middle and bottom).
    Here and below, colors vary from red to blue with increasing $a^2/w_0^2$, as in \cref{fig:single_hadron}, and letters in the top and middle panels label the ensembles of \cref{tab:ensem_details}. }
    \label{fig:data_latt}
\end{figure}

To gain intuition for the size and shape of discretization effects, $\Delta E_0 / M_B$ results are shown as a function of $a^2 / w_0^2$ and $a^2 [k_0^\star]^2$ in \cref{fig:data_latt}.
Note that the results show $\mathcal{E}_0(a,L)$ as functions of $a^2$ without correcting for FV differences; nevertheless they give some indication of trends in the results if residual FV effects are assumed to be small.

\subsection{Rest frame: S-wave phase shifts}

Since S- and D-wave contributions are decoupled in the rest frame, it is convenient to study a wide range of parameterizations for discretization effects and other nuisance parameters in the rest frame before turning to the full multi-frame analysis. In particular, fits are performed using the following nuisance models:
\begin{itemize}
    \item Momentum-independent discretization effects of the form $a^2/w_0^2$, which act as a proxy for $a^2 \Lambda_{\rm QCD}^2$, added to the energies.
    \item Momentum-dependent discretization effects involving powers of the relative momentum $ak^\star_n$ computed from $a \Delta E_n$ via \cref{eq:s_Mandelstam,eq:kstar} with $E_n$ corresponding to $\Delta E_n + 2 M_B$.
    \item Momentum-dependent discretization effects involving powers of the relative momentum appearing in the continuum QC (which differs from $a k^\star_n$ computed from $a \Delta E_n$ by discretization effects).
    \item Quark-mass mistuning corrections proportional to $m_\pi/M_N - 1/2$.
    \item Exponentially suppressed FV effects not included in quantization conditions proportional to $e^{-m_\pi L}$.
    \item Combinations of discretization and mass mistuning effects, and of discretization and exponentially suppressed FV effects.
    \item Discretization effects added to ERE parameters as in Refs.~\cite{Green:2021qol,Liu:2026gxr}.
\end{itemize}
In all but the last case, nuisance parameters enter the $\chi^2$ function above linearly and their optimal values for fixed ERE coefficients can be computed directly using VarPro as discussed in \cref{sec:estimator_chi2}. With discretization effects added to ERE parameters, all parameters enter $\chi^2$ nonlinearly and must be treated as optimization parameters analogous to the continuum ERE parameters.

To isolate the constraints provided by the $A_1^+$ ground state and excited states, fits are first performed to ground-state data only.
Statistical uncertainties on the binding energy are computed by repeating each fit for $N_{\rm boot}=200$ bootstrap samples and computing empirical bootstrap confidence intervals.
Discretization effects are clearly resolved to be present: fits with only mass-mistuning or exponentially suppressed FV effects are unable to achieve $\chi^2/N_{\rm dof} < 10$.
Conversely, the detailed structure of the discretization effects is not resolved from ground-state-only fits: 5 fits achieve $\chi^2/N_{\rm dof} < 1$.
For all nuisance models, ERE parameters with $1/(a_S m_{\pi}) > 0$ supporting a bound state are preferred, but the best-fit binding energy varies widely between nuisance models.

\begin{figure}[tbp]
    \centering
    \includegraphics[width=\linewidth]{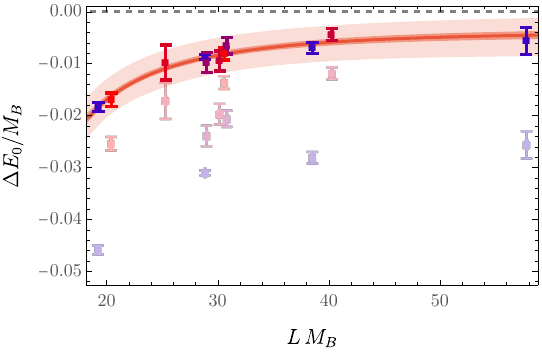}
    \caption{Volume dependence of rest-frame $n=0$ energy-estimator fits to 11 ensembles. The solid curve, dark shaded band, and light shaded band are the central value, statistical uncertainty, and systematic uncertainty of BMA for the 34 nuisance-parameter models of discretization, mass-mistuning, and residual FV effects described in the main text. Solid points show LQCD energies with fitted nuisance effects subtracted; semi-transparent open points show uncorrected LQCD energy shifts.
    Uncertainties on all points show 68\% empirical bootstrap confidence intervals; corrected points include correlated subtraction of fitted nuisance effects at the bootstrap level as well as the outlier drops described in the main text.
    Points are color-coded by $a^2/w_0^2$ with energies from coarser ensembles in red and finer ensembles in blue as in \cref{fig:data_latt}.%
}
    \label{fig:ground_fit}
\end{figure}

Bayesian model averaging~\cite{Jay:2020jkz} (BMA) with flat priors of these ground-state-only fits gives a model-averaged binding-energy estimate $B_H/M_B = 0.0038(14)(38)$, where the first uncertainty is statistical and the second is the BMA systematic.
The dominant uncertainty is systematic, reflecting the fact that different nuisance-parameter models lead to binding-energy predictions that achieve comparably good fits but vary by $O(1)$ fractions of the BMA binding energy when only constrained by ground-state data.
These ground-state-only BMA fit results can be used to predict the volume dependence of the continuum spectrum, which is compared to LQCD results with fitted discretization effects subtracted 
in \cref{fig:ground_fit}.
Both FV effects and discretization effects are clearly significant, with $\Delta E_0 / M_B$ from the smallest, coarsest ensemble showing factor-of-twelve deviations from $B_H/M_B$.
The functional form of the discretization effects varies widely between nuisance models and no clear preference is resolved in fits to $A_1^+$ ground-state energies only.
More precise statements about the breakdown between FV and discretization effects require including more LQCD constraints.

An analogous set of 34 models are used to fit the full set of 25 rest-frame energy levels below the $t$-channel cut across the 11 ensembles studied here.\footnote{Energy levels within $1\sigma$ of the $t$-channel cut are included. In particular, this ensures that $n=1$ energy levels on the A and H ensembles, which have approximately identical physical volumes but different lattice spacings, are both included. With a cut based on only the central values of LQCD energies, the $n=1$ state would be included for Ensemble A but not Ensemble H, which is theoretically unappealing and makes it more challenging to disentangle FV and discretization effects on the $n=1$ state. }
Unlike the ground-state-only case, where good fits can be achieved with either one or two parameter ERE models, the effective range is constrained more significantly by including $n\in \{1,2\}$ states and must be included to achieve a good fit.
Full rest-frame fits therefore compare two- and three-parameter ERE models.

\begin{figure}[tbp]
    \centering
    \includegraphics[width=\linewidth]{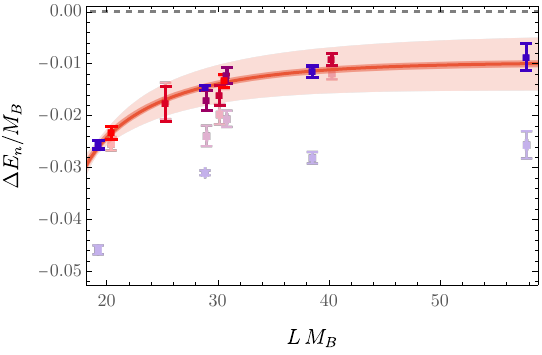}
    \includegraphics[width=\linewidth]{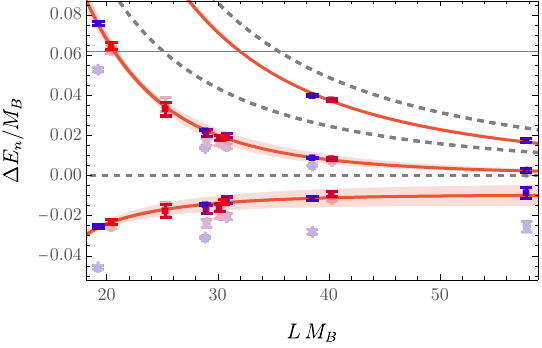}
    \caption{Volume dependence of rest-frame $n \in \{0,1,2\}$ energy-estimator fits to 25 energy levels across 11 ensembles within the ERE radius of convergence.
      Central values, BMA statistical uncertainties, and BMA systematic uncertainties are shown as curves, dark bands, and light bands for the $n=0$ state (top) and all three states with fitted energy levels (bottom).
      Solid points show LQCD energies with discretization effects, mass-mistuning, and other nuisance effects appearing in a given model subtracted; semi-transparent points show uncorrected LQCD energies.
      Color-coding by ensemble coarseness and other details are as in \cref{fig:data_latt}.}
    \label{fig:rest_fit}
\end{figure}

Fits to the rest-frame $n\in \{0,1,2\}$ levels constrain both the presence of discretization effects and their functional form.
Without any discretization effects in the nuisance models, $\chi^2 / N_{\rm dof} < 10$ cannot be achieved.
Fits including $O(a^2/w_0^2)$ discretization effects are marginally better but still cannot achieve $\chi^2 / N_{\rm dof} < 5$.
Fits with $ak^\star$, $a k_{\rm cntm}^\star$, and $(a k_{\rm cntm}^\star)^2$
nuisance parameters are somewhat better yet, but still cannot achieve $\chi^2 / N_{\rm dof} < 3$.
Within the single-nuisance-parameter models that act additively on $\Delta E_n$, $O(a^2 k^2)$ achieves the best $\chi^2 / N_{\rm dof} \approx 2.4$.
Within two-nuisance-parameter additive models, $O(a^2 k^2) + O(m_\pi /M_N)$ achieves the best $\chi^2 / N_{\rm dof} \approx 1.2$ and is the AIC preferred model within the additive class.
Models in which ERE parameters are shifted by $O(a^2 / w_0^2)$ can also achieve comparably good fits with $\chi^2 / N_{\rm dof} \approx 1.4$; see \cref{fig:rest_fit} and \cref{tab:fit_variations_rest_be}. Best-fit ERE parameters are tabulated in  \cref{app:qc_fits}.

\begin{table*}[t]
    \centering
    \begin{ruledtabular}
    \begin{tabular}{lllcc}
      ERE params & Nuisance & $B_H/M_B$ & $\chi^2 / N_{\rm dof}$ & Weight \\
    $a_{\mathbf{1}}^{\rm S}$, $r_{\mathbf{1}}^{\rm S}$ & - & 0.0232(4) & 22.13 & 0.000 \\
$a_{\mathbf{1}}^{\rm S}$, $r_{\mathbf{1}}^{\rm S}$, $\rho_{\mathbf{1}}^{\rm S}$ & - & 0.0228(4) & 22.92 & 0.000 \\
$a_{\mathbf{1}}^{\rm S}$, $r_{\mathbf{1}}^{\rm S}$ & $m_{\pi}/M_N$ & 0.0298(5) & 11.65 & 0.000 \\
$a_{\mathbf{1}}^{\rm S}$, $r_{\mathbf{1}}^{\rm S}$ & $e^{-m_{\pi}L}$ & 0.0235(7) & 24.30 & 0.000 \\
 \\
$\bm{a_{\mathbf{1}}^{\rm S},\  r_{\mathbf{1}}^{\rm S}}$ & \textbf{\boldmath $\text{ERE} + a^2 / w_0^2$} & \textbf{0.0047(8)} & \textbf{1.52} & \textbf{0.432} \\
$a_{\mathbf{1}}^{\rm S}$, $r_{\mathbf{1}}^{\rm S}$, $\rho_{\mathbf{1}}^{\rm S}$ & $\text{ERE} + a^2 / w_0^2$ & 0.0052(12) & 1.65 & 0.073 \\
$\bm{a_{\mathbf{1}}^{\rm S},\  r_{\mathbf{1}}^{\rm S}}$ & \textbf{\boldmath $\text{ERE} + a^2 / w_0^2,\ m_{\pi}/M_N$} & \textbf{0.0053(11)} & \textbf{1.53} & \textbf{0.187} \\
$a_{\mathbf{1}}^{\rm S}$, $r_{\mathbf{1}}^{\rm S}$, $\rho_{\mathbf{1}}^{\rm S}$ & $\text{ERE} + a^2 / w_0^2,\ m_{\pi}/M_N$ & 0.0083(15) & 1.66 & 0.040 \\
 \\
$a_{\mathbf{1}}^{\rm S}$, $r_{\mathbf{1}}^{\rm S}$ & $a^2k^2$ & 0.0151(7) & 8.00 & 0.000 \\
$a_{\mathbf{1}}^{\rm S}$, $r_{\mathbf{1}}^{\rm S}$, $\rho_{\mathbf{1}}^{\rm S}$ & $a^2k^2$ & 0.0131(8) & 2.71 & 0.000 \\
$a_{\mathbf{1}}^{\rm S}$, $r_{\mathbf{1}}^{\rm S}$ & $a^2k^2_{\text{cntm}}$ & 0.0123(7) & 8.23 & 0.000 \\
$a_{\mathbf{1}}^{\rm S}$, $r_{\mathbf{1}}^{\rm S}$, $\rho_{\mathbf{1}}^{\rm S}$ & $a^2k^2_{\text{cntm}}$ & 0.0104(7) & 3.11 & 0.000 \\
$a_{\mathbf{1}}^{\rm S}$, $r_{\mathbf{1}}^{\rm S}$ & $ak$ & 0.0018(17) & 5.24 & 0.000 \\
$a_{\mathbf{1}}^{\rm S}$, $r_{\mathbf{1}}^{\rm S}$, $\rho_{\mathbf{1}}^{\rm S}$ & $ak$ & 0.0008(5) & 3.29 & 0.000 \\
$a_{\mathbf{1}}^{\rm S}$, $r_{\mathbf{1}}^{\rm S}$ & $ak_{\text{cntm}}$ & 0.0030(8) & 8.05 & 0.000 \\
$a_{\mathbf{1}}^{\rm S}$, $r_{\mathbf{1}}^{\rm S}$, $\rho_{\mathbf{1}}^{\rm S}$ & $ak_{\text{cntm}}$ & 0.0014(8) & 5.68 & 0.000 \\
$a_{\mathbf{1}}^{\rm S}$, $r_{\mathbf{1}}^{\rm S}$ & $a^2/w_0^2$ & 0.0103(10) & 7.52 & 0.000 \\
$a_{\mathbf{1}}^{\rm S}$, $r_{\mathbf{1}}^{\rm S}$, $\rho_{\mathbf{1}}^{\rm S}$ & $a^2/w_0^2$ & 0.0092(11) & 7.73 & 0.000 \\
 \\
$a_{\mathbf{1}}^{\rm S}$, $r_{\mathbf{1}}^{\rm S}$ & $a^2k^2,\ m_{\pi}/M_N$ & 0.0189(10) & 7.59 & 0.000 \\
$\bm{a_{\mathbf{1}}^{\rm S},\  r_{\mathbf{1}}^{\rm S},\  \rho_{\mathbf{1}}^{\rm S}}$ & \textbf{\boldmath $a^2k^2,\ m_{\pi}/M_N$} & \textbf{0.0141(15)} & \textbf{1.43} & \textbf{0.263} \\
$a_{\mathbf{1}}^{\rm S}$, $r_{\mathbf{1}}^{\rm S}$ & $a^2k^2,\ e^{-m_{\pi}L}$ & 0.0111(8) & 2.14 & 0.001 \\
$a_{\mathbf{1}}^{\rm S}$, $r_{\mathbf{1}}^{\rm S}$, $\rho_{\mathbf{1}}^{\rm S}$ & $a^2k^2,\ e^{-m_{\pi}L}$ & 0.0110(8) & 2.11 & 0.001 \\
$a_{\mathbf{1}}^{\rm S}$, $r_{\mathbf{1}}^{\rm S}$ & $a^2k_{\text{cntm}}^2,\ m_{\pi}/M_N$ & 0.0168(10) & 7.76 & 0.000 \\
$a_{\mathbf{1}}^{\rm S}$, $r_{\mathbf{1}}^{\rm S}$ & $a^2k_{\text{cntm}}^2,\ e^{-m_{\pi}L}$ & 0.0096(7) & 3.50 & 0.000 \\
 \\
$a_{\mathbf{1}}^{\rm S}$, $r_{\mathbf{1}}^{\rm S}$ & $ak,\ a^2k^2$ & 0.0000(0) & 4.25 & 0.000 \\
$a_{\mathbf{1}}^{\rm S}$, $r_{\mathbf{1}}^{\rm S}$, $\rho_{\mathbf{1}}^{\rm S}$ & $ak,\ a^2k^2$ & 0.0097(33) & 2.59 & 0.000 \\
$a_{\mathbf{1}}^{\rm S}$, $r_{\mathbf{1}}^{\rm S}$ & $ak_{\text{cntm}},\ a^2k_{\text{cntm}}^2$ & 0.0060(20) & 8.81 & 0.000 \\
$a_{\mathbf{1}}^{\rm S}$, $r_{\mathbf{1}}^{\rm S}$, $\rho_{\mathbf{1}}^{\rm S}$ & $ak_{\text{cntm}},\ a^2k_{\text{cntm}}^2$ & 0.0224(61) & 2.46 & 0.000 \\
$a_{\mathbf{1}}^{\rm S}$, $r_{\mathbf{1}}^{\rm S}$ & $a^2k^2,\ a^2/w_0^2$ & 0.0071(17) & 5.38 & 0.000 \\
$a_{\mathbf{1}}^{\rm S}$, $r_{\mathbf{1}}^{\rm S}$, $\rho_{\mathbf{1}}^{\rm S}$ & $a^2k^2,\ a^2/w_0^2$ & 0.0109(17) & 2.71 & 0.000 \\
$a_{\mathbf{1}}^{\rm S}$, $r_{\mathbf{1}}^{\rm S}$ & $a^2k^2,\ a^3k^3$ & 0.0050(16) & 4.94 & 0.000 \\
$a_{\mathbf{1}}^{\rm S}$, $r_{\mathbf{1}}^{\rm S}$, $\rho_{\mathbf{1}}^{\rm S}$ & $a^2k^2,\ a^3k^3$ & 0.0058(35) & 2.09 & 0.001 \\
$a_{\mathbf{1}}^{\rm S}$, $r_{\mathbf{1}}^{\rm S}$ & $a^2k^2,\ a^4k^4$ & 0.0066(15) & 5.23 & 0.000 \\
$a_{\mathbf{1}}^{\rm S}$, $r_{\mathbf{1}}^{\rm S}$, $\rho_{\mathbf{1}}^{\rm S}$ & $a^2k^2,\ a^4k^4$ & 0.0074(23) & 2.08 & 0.001 \\
 \\
\textbf{model average} &  & \textbf{0.0075(11)(40)} & \textbf{1.51} &  \\

     \end{tabular}
    \end{ruledtabular}
      \caption{Rest-frame $A_1^+$ irrep $BB$ energy-estimator fit variations. In all cases, fits are performed to  $\Delta E_n/M_B$ with $n \in \{0,1,2\}$ for the 25 energy levels below the $t$-channel cut across the 11 gauge-field ensembles studied. Nuisance parameters all give additive corrections to $\Delta E_n / M_B$ except for rows 5 and 6, where nuisance parameters shift the $S$-wave ERE parameters $1/(m_{\pi} a_{S})$, $m_{\pi} r_{S}$, and (in row 6) $m_{\pi}^3 \rho_{S}$ by $O(a^2)$ nuisance parameters. Partial waves with $\ell \geq 4$ are neglected from all QCs.
    \label{tab:fit_variations_rest_be}
    }
\end{table*}    

Both ERE $O(a^2 / w_0^2)$ and energy-level $O(a^2 k^2)$ discretization effects provide reasonable fits to LQCD energy estimators, but they predict significantly different continuum binding energies.
For the models where nuisance effects are added to FV energies, BMA gives a $B_H / M_B$ result of $0.0144(13)(10)$, while for the class with discretization effects added to ERE parameters, BMA gives $0.0054(11)(11)$.
For this analysis, taking a BMA of both classes together gives $0.0097(12)(46)$; however, we emphasize that the different parameter-number counting of the two classes\footnote{Since fewer ERE parameters typically appear than energy levels, adding e.g. $O(a^2)$ nuisance terms requires many more ``free parameters'' in energy-level additive nuisance models than ERE nuisance models. This effect is relatively mild in rest-frame-only fits involving three energy levels  but becomes pronounced in multi-frame analyses involving nine energy levels below. } makes BMA across both classes very sensitive to small perturbations to the analysis. %

\subsection{Multi-frame: S-wave / D-wave phase shifts}

Parity is not a good quantum number in boosted frames, and therefore P-wave and other odd partial waves affect energies in the same $A_1$ irreps that  include S-wave ground states for boosted H-dibaryon systems.
However, QCs do not mix effects of even and odd partial waves for a given energy level.
The boosted spectrum is an uncoupled mixture of the even-parity and odd-parity QC roots.
Further, the lowest-energy levels in all boosted $A_1$ irreps studied here have energies that are relatively close (compared to the scale of discretization effects seen in rest-frame QC analyses)  to the rest-frame $A_1^+$ ground-state energy plus $\bm{P}^2/(4 M_B)$,
and there is no evidence for a second energy level below threshold that could be associated with an exotic P-wave bound state. %
Therefore boosted $A_1$ ground states are included using even-partial-wave QCs.
Inclusion of excited-state energies in boosted frames would require explicit inclusion of P-wave / F-wave QCs since there is not expected to be a significant energy gap between even/odd-parity excited-state energies.

Boosted-frame ground states include FV-induced mixing between S-wave and D-wave amplitudes for boosts with $\bm{d} = (1,0,0)$ and $\bm{d} = (1,1,0)$ even in the nonrelativistic limit.\footnote{Additional relativistic mixing occurs with $\bm{d}=(1,1,1)$. This mixing is explicitly suppressed by $\gamma = \sqrt{1 - \bm{P}^2 / M_B^2}$. It is included in this work but verified to have negligible impact by comparing with fits using nonrelativistic QCs.}
The leading effects of this mixing on an S-wave-dominated energy level are suppressed by $\tan\delta_D = O( k^5 )$. %
Although this shows D-wave effects are parametrically suppressed,
the levels entering this analysis reach ${k^\star}^2/m_\pi^2 \sim 0.1$ while FV energy shifts are resolved at the sub-percent level.
This means that D-wave interactions may be non-negligible, and indeed fits below resolve non-zero D-wave interactions of natural size.
The full $2\times 2$ and $3\times 3$ QC matrices needed to analyze the coupled S-wave / D-wave FV systems at these boosts are therefore solved directly.
Effects from neglected $\ell \geq 4$ partial waves (including the leading $\ell =4$ contamination of the rest-frame $A_1^+$ irrep) are further suppressed by $\tan \delta_G = O( k^9)$ and are expected to be negligible in the energy regime studied here. %
This extends previous analyses~\cite{Francis:2018qch,Green:2021qol}, which included boosted-frame ground- and excited-state energies while neglecting FV-induced S--D mixing.

Fits to all 67 energy levels within the ERE radius of convergence that are sensitive to S-wave and D-wave scattering amplitudes, including the $A_1^+$, $E^+$, and $T_2^+$ irreps in the rest frame along with boosted $A_1$ ground states, are performed using the same techniques described for rest-frame fits above.
Fits are performed using two or three S-wave ERE parameters and up to two D-wave ERE parameters. 
Eight families of discretization and other nuisance parameters able to adequately describe rest-frame data are used, corresponding to $O(a^2 k^2)$ corrections to FV energies (with or without a second nuisance parameter) and $O(a^2/w_0^2)$ corrections to ERE parameters (with or without a second nuisance parameter).
Fits with no nuisance parameters are included for completeness; as expected from the rest-frame results above they cannot achieve acceptable fits, giving $\chi^2 / N_{\rm dof} > 9$, even when three S-wave and two D-wave ERE parameters are included.

\begin{figure}[tbp]
    \centering
    \includegraphics[width=\linewidth]{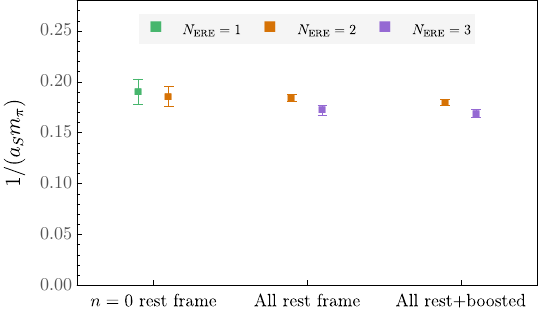}
    \includegraphics[width=\linewidth]{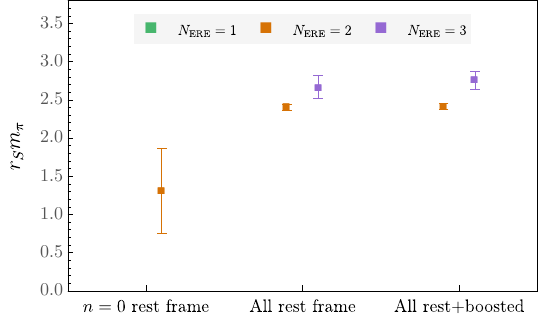}
    \includegraphics[width=\linewidth]{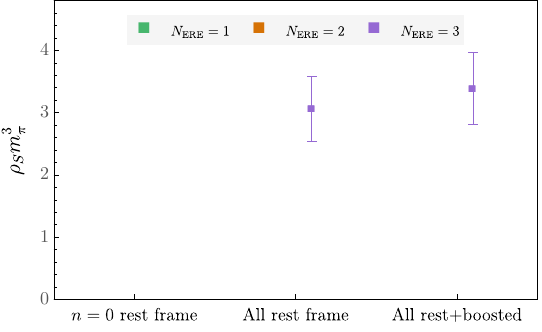}
    \caption{Best-fit parameters from various ERE truncations plus $O(a^2 k^2)$ and $O(m_{\pi}/M_N)$ nuisance parameters fit to various subsets of LQCD energies within the ERE radius of convergence. }
    \label{fig:boosted_fit_ere}
\end{figure}

Fits within the additive and ERE-shift classes of nuisance parameters are both able to achieve acceptable goodness-of-fit and indicate sensitivity to discretization modeling that is only partially captured by BMA systematics.
Within the additive class, $O(a^2 k^2)$ nuisance parameters alone achieve $\chi^2 / N_{\rm dof} = 1.5$, and the AIC-preferred model in this class adds $O(m_{\pi}/M_N)$ mass-mistuning terms to achieve $\chi^2 / N_{\rm dof} = 1.2$.
Within the class of models with ERE parameters shifted by $O(a^2/w_0^2)$, the best fits without and with $O(m_{\pi}/M_N)$ terms achieve $\chi^2 / N_{\rm dof} = 2.1$ and $1.8$, respectively.
The multi-frame dataset therefore separates the two classes by $\Delta \chi^2 \approx 36$. %
About 10 units of this $\chi^2$ difference are compensated in the AIC by the larger parameter count of the additive class, in which each nuisance family contributes one parameter per energy-level class rather than one per fitted ERE parameter, leaving the additive class preferred by $\Delta {\rm AIC} \approx 26$. %

As in the rest-frame analysis, the two classes predict significantly different binding energies: BMA within the additive class gives a $B_H/M_B$ result of $0.0127(11)(1)$, while the ERE-shift class gives $0.0083(10)(6)$.
In this case the combined BMA across both classes is dominated by the additive result and gives $0.0127(11)(1)$, which features a systematic uncertainty that is much smaller than the spread between BMA results for the two model classes.

Mild evidence for non-zero D-wave interactions is found.
Including a D-wave scattering length in the AIC-preferred additive model lowers $\chi^2$ by approximately 10 units for the 67-level dataset, with $a_D$ constrained directly by the rest-frame $E^+$ and $T_2^+$ levels and through FV-induced S--D mixing in the $\bm{d}^2 \in \{1,2\}$ boosted frames.
BMA over the combined model set gives $a_D m_\pi^5 = -4(2)(2)$, where the systematic uncertainty is dominated by the difference between models with and without a D-wave effective range. %
The D-wave scattering length therefore differs from zero by only $1.5\sigma$ and is not clearly resolved; however, the analysis is consistent with a D-wave interaction of natural size that has marginal effects on energy levels at current precision. %

Further nuisance terms including $O(a^2 \bm{P}^2)$ terms associated with center-of-mass momentum discretization effects were studied and found to provide only small $\chi^2$ improvements that worsen the AIC.
Models with multiplicative rather than additive nuisance parameters were also studied and found to lead to worse $\chi^2$ than additive models for $O(a^2 k^2)$, $O(a^4 k^4)$, and/or $O(a^2/w_0^2)$ nuisance-parameter families.
Models with a second shape parameter associated with a $k^6$ term in the ERE were also explored and found to be disfavored by AIC.

\begin{figure}[tbp]
    \centering
    \includegraphics[width=\linewidth]{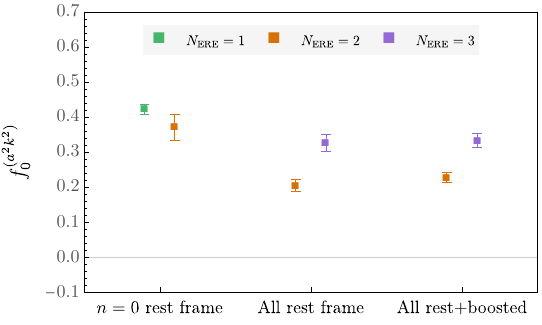}
    \includegraphics[width=\linewidth]{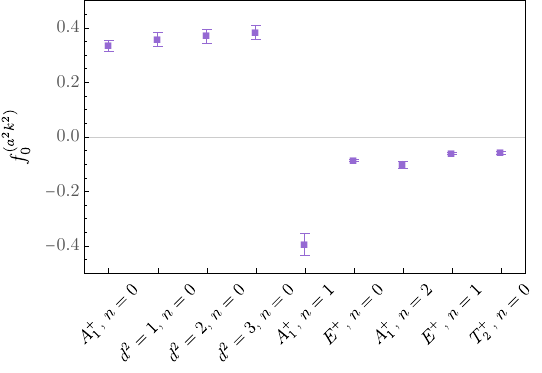}
    \caption{Amplitudes of $O(a^2 k^2)$ discretization effects in three-parameter ERE fits also including $O(m_{\pi}/M_N)$ nuisance parameters to the full 67 energy-level dataset.}
    \label{fig:boosted_fit_latt_nuisance}
\end{figure}

\begin{figure}[tbp]
    \centering
    \includegraphics[width=\linewidth]{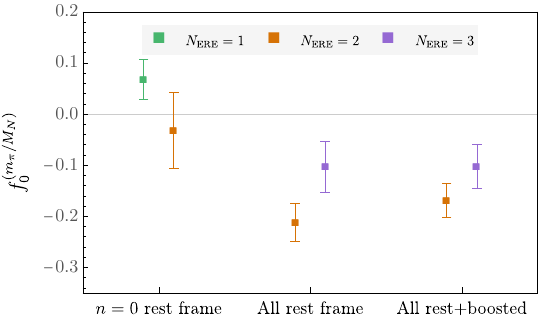}
    \includegraphics[width=\linewidth]{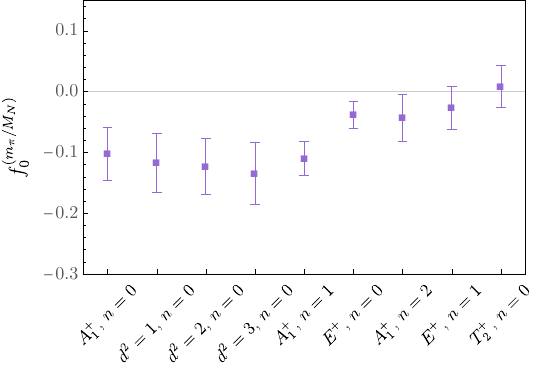}
    \caption{Amplitudes of $O(m_{\pi}/M_N)$ mass-mistuning effects in three-parameter ERE fits also including $O(a^2 k^2)$ nuisance parameters to the full 67 energy-level dataset.}
    \label{fig:boosted_fit_mass_nuisance}
\end{figure}

Within the AIC preferred $O(a^2 k^2)$, $O(m_{\pi}/M_N)$ nuisance model class, fitted ERE parameters are relatively stable across ERE truncation and data subset choices as shown in \cref{fig:boosted_fit_ere}.
Scattering length determinations are consistent within $2\sigma$ across fit variations and point towards an unnaturally large, positive scattering length; three-parameter ERE fits give $a_S m_{\pi} = 5.9(1)$.
The effective range shows statistically significant tensions between two- and three-parameter ERE truncations that suggest the two-parameter versions are insufficiently expressive; three-parameter ERE fits to the full dataset give $r_S m_{\pi} = 2.8(1)$. 
The shape parameter is clearly resolved from zero in fits to multiple energy levels; fits to the full dataset give $\rho_S m_{\pi}^3 = 3.4(6)$.
The ratio of scattering length to effective range is $a_S / r_S = 2.1(1)$, indicating that the H-dibaryon channel at these quark masses is close to the unitary fixed point but not as fine-tuned as nucleon-nucleon interactions in nature.

The amplitudes $f_n^{(a^2 k^2)}$ of $O(a^2 k^2)$ discretization effects are resolved at $5\sigma$ for all nine states; see \cref{fig:boosted_fit_latt_nuisance}.
Ground-state amplitudes are positive, with the rest-frame amplitude $f_0^{(a^2 k^2)} = +0.33(2)$ stable between $+0.2$ and $+0.4$ across data subsets and ERE truncations and consistent with the three boosted-frame ground-state amplitudes.
All above-threshold states have negative amplitudes, with $f_1^{(a^2 k^2)} = -0.39(4)$ for the first rest-frame excitation.
  Since the ground states have ${k^\star}^2 < 0$, this sign structure means that discretization effects shift every energy level downward. %
The magnitudes group into $|f| \approx 0.3$--$0.4$ for the $A_1^+$ $n \in \{0,1\}$ and boosted ground states versus $|f| \approx 0.06$--$0.10$ for the $A_1^+$ $n=2$, $E^+$, and $T_2^+$ states.
Comparisons across baryon-baryon channels in future studies could clarify the physical origin of this hierarchy.

Mass-dependence of the FV energies is resolved less clearly than discretization effects, but signals for five of the nine levels have $f_n^{(m_{\pi}/M_N)}$ resolved from zero at $2\sigma$; see \cref{fig:boosted_fit_mass_nuisance}.
The rest-frame ground-state amplitude $f_0^{(m_{\pi}/M_N)} = -0.10(4)$ is consistent with boosted-frame ground-state amplitudes.
The rest-frame $n=1$ state has a similarly resolved, slightly smaller amplitude $f_1^{(m_{\pi}/M_N)} = -0.11(3)$, while other states have somewhat smaller amplitudes consistent with zero at 1-2$\sigma$.

\begin{table*}[tp]
    \centering
    \begin{ruledtabular}\footnotesize
    \begin{tabular}{lllcc}
      ERE params & Nuisance & $B_H/M_B$ & $\chi^2 / N_{\rm dof}$ & Weight \\
    $a_S$, $r_S$ & - & 0.0190(3) & 21.28 & 0.000 \\
$a_S$, $r_S$, $a_D$ & - & 0.0227(3) & 9.40 & 0.000 \\
$a_S$, $r_S$, $\rho_S$ & - & 0.0193(4) & 21.49 & 0.000 \\
$a_S$, $r_S$, $\rho_S$, $a_D$ & - & 0.0223(3) & 9.33 & 0.000 \\
$a_S$, $r_S$, $\rho_S$, $a_D$, $r_D$ & - & 0.0222(4) & 9.31 & 0.000 \\
 \\
$a_S$, $r_S$ & $\text{ERE} + a^2 / w_0^2$ & 0.0061(6) & 15.85 & 0.000 \\
$a_S$, $r_S$, $a_D$ & $\text{ERE} + a^2 / w_0^2$ & 0.0066(6) & 2.29 & 0.000 \\
$a_S$, $r_S$, $\rho_S$ & $\text{ERE} + a^2 / w_0^2$ & 0.0065(5) & 15.19 & 0.000 \\
$a_S$, $r_S$, $\rho_S$, $a_D$ & $\text{ERE} + a^2 / w_0^2$ & 0.0070(6) & 2.13 & 0.000 \\
$a_S$, $r_S$, $\rho_S$, $a_D$, $r_D$ & $\text{ERE} + a^2 / w_0^2$ & 0.0074(7) & 2.18 & 0.000 \\
 \\
$a_S$, $r_S$ & $\text{ERE} + a^2 / w_0^2,\ m_{\pi}/M_N$ & 0.0102(9) & 11.35 & 0.000 \\
$a_S$, $r_S$, $a_D$ & $\text{ERE} + a^2 / w_0^2,\ m_{\pi}/M_N$ & 0.0066(9) & 1.87 & 0.000 \\
$a_S$, $r_S$, $\rho_S$ & $\text{ERE} + a^2 / w_0^2,\ m_{\pi}/M_N$ & 0.0112(11) & 11.14 & 0.000 \\
$a_S$, $r_S$, $\rho_S$, $a_D$ & $\text{ERE} + a^2 / w_0^2,\ m_{\pi}/M_N$ & 0.0084(10) & 1.78 & 0.000 \\
$a_S$, $r_S$, $\rho_S$, $a_D$, $r_D$ & $\text{ERE} + a^2 / w_0^2,\ m_{\pi}/M_N$ & 0.0085(11) & 1.86 & 0.000 \\
 \\
$a_S$, $r_S$ & $a^2k^2$ & 0.0152(5) & 4.66 & 0.000 \\
$a_S$, $r_S$, $a_D$ & $a^2k^2$ & 0.0156(5) & 3.92 & 0.000 \\
$a_S$, $r_S$, $\rho_S$ & $a^2k^2$ & 0.0123(6) & 1.68 & 0.000 \\
$a_S$, $r_S$, $\rho_S$, $a_D$ & $a^2k^2$ & 0.0126(6) & 1.49 & 0.007 \\
$a_S$, $r_S$, $\rho_S$, $a_D$, $r_D$ & $a^2k^2$ & 0.0127(6) & 1.50 & 0.004 \\
 \\
$a_S$, $r_S$ & $ak,\ a^2k^2$ & 0.0129(16) & 4.91 & 0.000 \\
$a_S$, $r_S$, $a_D$ & $ak,\ a^2k^2$ & 0.0141(16) & 4.13 & 0.000 \\
$a_S$, $r_S$, $\rho_S$ & $ak,\ a^2k^2$ & 0.0097(14) & 1.78 & 0.000 \\
$a_S$, $r_S$, $\rho_S$, $a_D$ & $ak,\ a^2k^2$ & 0.0103(15) & 1.59 & 0.000 \\
$a_S$, $r_S$, $\rho_S$, $a_D$, $r_D$ & $ak,\ a^2k^2$ & 0.0103(14) & 1.59 & 0.000 \\
 \\
$a_S$, $r_S$ & $a^2k^2,\ m_{\pi}/M_N$ & 0.0179(8) & 4.41 & 0.000 \\
$a_S$, $r_S$, $a_D$ & $a^2k^2,\ m_{\pi}/M_N$ & 0.0174(9) & 3.95 & 0.000 \\
$a_S$, $r_S$, $\rho_S$ & $a^2k^2,\ m_{\pi}/M_N$ & 0.0139(10) & 1.39 & 0.009 \\
$\bm{a_S,\  r_S,\  \rho_S,\ a_D }$ & \bm{$a^2k^2,\ m_{\pi}/M_N$} & \textbf{0.0127(11)} & \textbf{1.19} & \textbf{0.574} \\
$\bm{a_S,\  r_S,\  \rho_S,\ a_D,\ r_D }$ & \bm{$a^2k^2,\ m_{\pi}/M_N$} & \textbf{0.0127(12)} & \textbf{1.19} & \textbf{0.405} \\
 \\
$a_S$, $r_S$ & $a^2k^2,\ a^2/w_0^2$ & 0.0098(10) & 3.68 & 0.000 \\
$a_S$, $r_S$, $a_D$ & $a^2k^2,\ a^2/w_0^2$ & 0.0108(10) & 3.39 & 0.000 \\
$a_S$, $r_S$, $\rho_S$ & $a^2k^2,\ a^2/w_0^2$ & 0.0110(11) & 1.74 & 0.000 \\
$a_S$, $r_S$, $\rho_S$, $a_D$ & $a^2k^2,\ a^2/w_0^2$ & 0.0114(11) & 1.66 & 0.000 \\
$a_S$, $r_S$, $\rho_S$, $a_D$, $r_D$ & $a^2k^2,\ a^2/w_0^2$ & 0.0115(11) & 1.68 & 0.000 \\
 \\
$a_S$, $r_S$ & $a^2k^2,\ a^3k^3$ & 0.0139(6) & 5.04 & 0.000 \\
$a_S$, $r_S$, $a_D$ & $a^2k^2,\ a^3k^3$ & 0.0147(6) & 4.15 & 0.000 \\
$a_S$, $r_S$, $\rho_S$ & $a^2k^2,\ a^3k^3$ & 0.0112(8) & 1.75 & 0.000 \\
$a_S$, $r_S$, $\rho_S$, $a_D$ & $a^2k^2,\ a^3k^3$ & 0.0117(7) & 1.57 & 0.000 \\
$a_S$, $r_S$, $\rho_S$, $a_D$, $r_D$ & $a^2k^2,\ a^3k^3$ & 0.0117(8) & 1.59 & 0.000 \\
 \\
$a_S$, $r_S$ & $a^2k^2,\ a^4k^4$ & 0.0136(6) & 4.95 & 0.000 \\
$a_S$, $r_S$, $a_D$ & $a^2k^2,\ a^4k^4$ & 0.0143(6) & 4.09 & 0.000 \\
$a_S$, $r_S$, $\rho_S$ & $a^2k^2,\ a^4k^4$ & 0.0111(7) & 1.67 & 0.000 \\
$a_S$, $r_S$, $\rho_S$, $a_D$ & $a^2k^2,\ a^4k^4$ & 0.0116(7) & 1.51 & 0.000 \\
$a_S$, $r_S$, $\rho_S$, $a_D$, $r_D$ & $a^2k^2,\ a^4k^4$ & 0.0116(7) & 1.53 & 0.000 \\
 \\
\textbf{model average} &  & \textbf{0.0127(11)(1)} & \textbf{1.20} &  \\

     \end{tabular}
    \end{ruledtabular}
      \caption{Energy-estimator fit variations for the full dataset of 67 energy levels below the $t$-channel cut across the 11 gauge-field ensembles studied: the $n\in\{0,1,2\}$ states in the rest-frame $A_1^+$ irrep, $n \in \{0,1\}$ states in the rest-frame $E^+$ irrep, $n\in \{0\}$ state in the rest-frame $T_2^+$ irrep, and the ground states of the $A_1$ irrep in boosted frames with $\bm{d}^2 \in \{1,2,3\}$. Nuisance parameters give additive corrections to $\Delta E_k / M_B$. Note that S-wave and D-wave QCs are decoupled for $\bm{d}^2 \in \{0,3\}$, while FV-induced coupling between $S$ and $D$ waves is included in $\bm{d}^2 \in \{1,2\}$ QCs. Partial waves with $\ell \geq 4$ are neglected from all QCs.
    \label{tab:fit_variations_be}
    }
\end{table*}

\begin{figure*}[tp]
    \centering
    \includegraphics[width=0.49\linewidth]{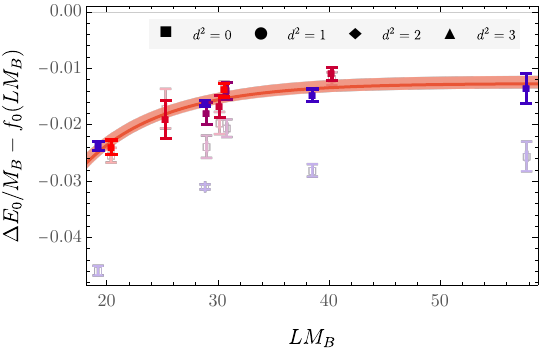}
    \includegraphics[width=0.49\linewidth]{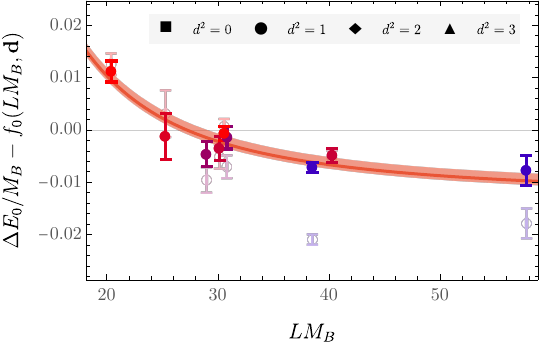}
    \includegraphics[width=0.49\linewidth]{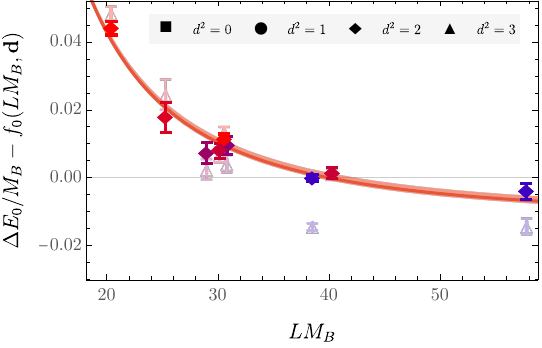}
    \includegraphics[width=0.49\linewidth]{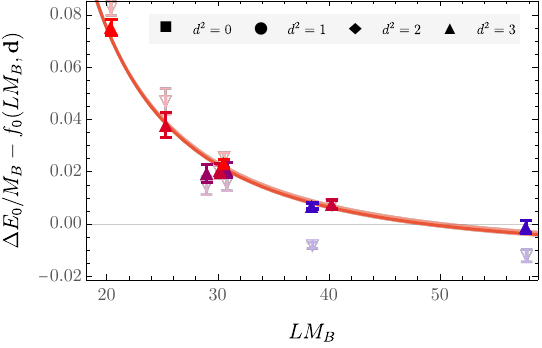}
    \includegraphics[width=0.49\linewidth]{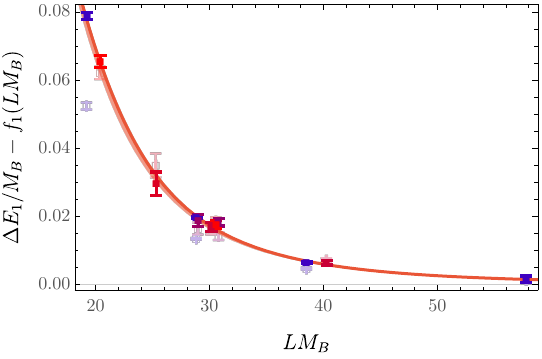}
    \includegraphics[width=0.49\linewidth]{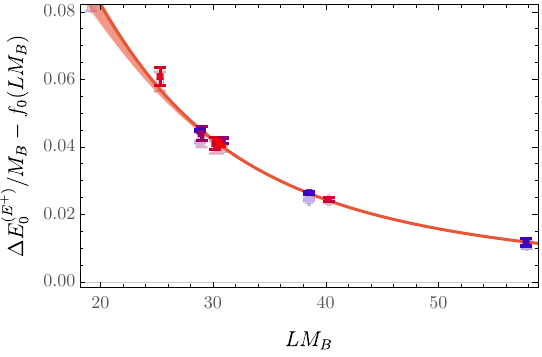}
    \caption{Volume dependence of fits to energy estimators for all 67 levels across frames and ensembles as described in the main text.
      All results correspond to BMA of the 45 models of discretization and other nuisance effects shown in \cref{tab:fit_variations}.
      Central values, BMA statistical uncertainties, and BMA systematic uncertainties are shown as curves, dark bands, and light bands, respectively.
      Solid points show LQCD energies with discretization effects, mass-mistuning, and other nuisance effects appearing in a given model subtracted; semi-transparent points show uncorrected LQCD energies.
      Color-coding by ensemble coarseness and other details are as in \cref{fig:data_latt}.}
    \label{fig:boosted_fit_vol}
\end{figure*}

\begin{figure*}[tp]
    \centering
    \includegraphics[width=0.49\linewidth]{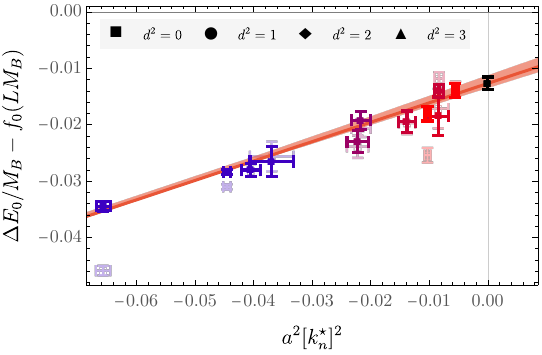}
    \includegraphics[width=0.49\linewidth]{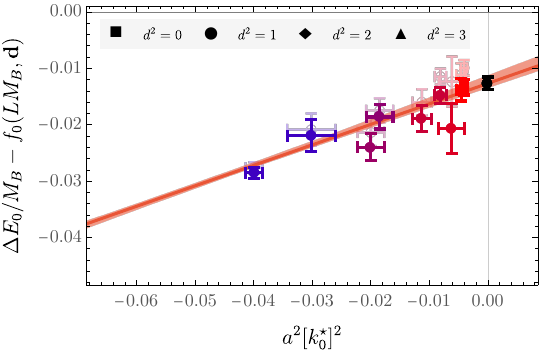}
    \includegraphics[width=0.49\linewidth]{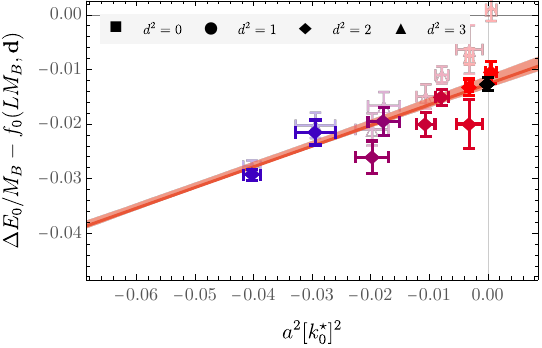}
    \includegraphics[width=0.49\linewidth]{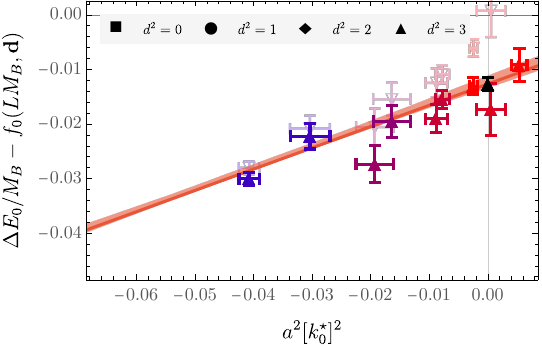}
    \includegraphics[width=0.49\linewidth]{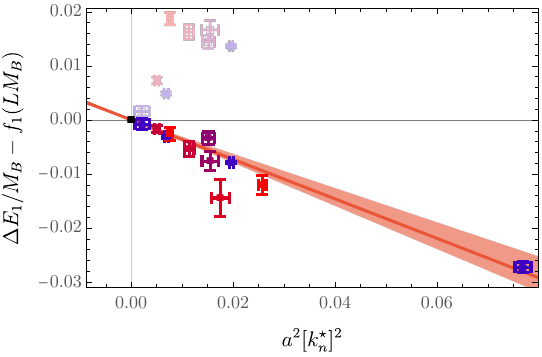}
    \includegraphics[width=0.49\linewidth]{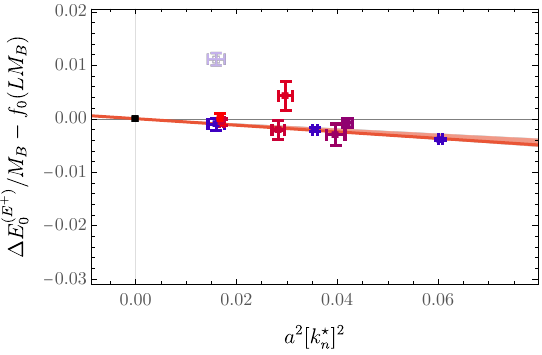}
    \caption{Dependence on the baryon-baryon momentum in lattice units for the same fits shown in \cref{fig:boosted_fit_vol}. Solid points in this case show LQCD energies with finite-volume and mass-mistuning effects subtracted. Semi-transparent points show unsubtracted LQCD results in the rest frame and LQCD results with $\bm{P}^2 / (4 M_B^2)$ subtracted for boosted frames. Black points show fit results for continuum, infinite-volume energies at the target mass point $m_\pi/M_N = 1/2$.}
    \label{fig:boosted_fit_latt}
\end{figure*}

\begin{figure*}[tp]
    \centering
    \includegraphics[width=0.49\linewidth]{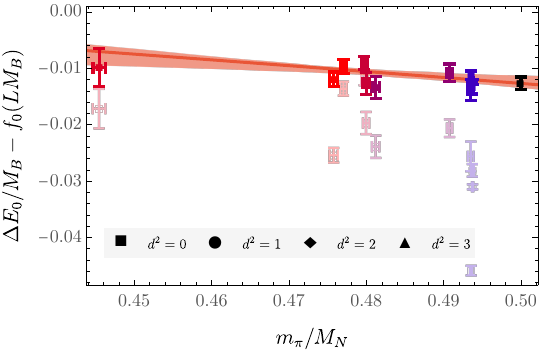}
    \includegraphics[width=0.49\linewidth]{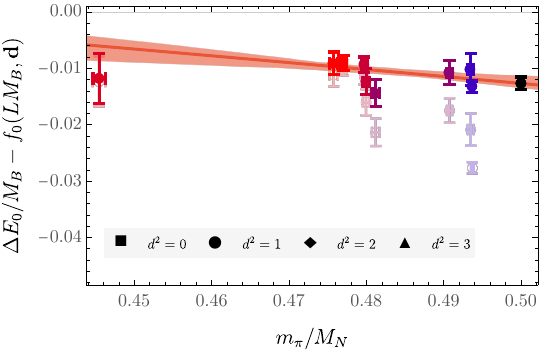}
    \includegraphics[width=0.49\linewidth]{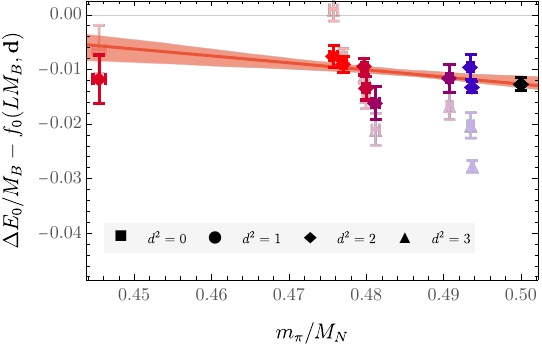}
    \includegraphics[width=0.49\linewidth]{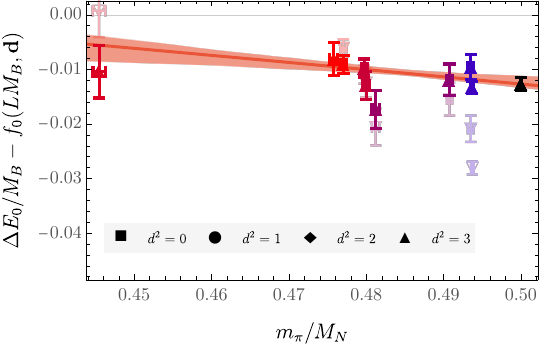}
    \caption{Dependence on the pion-to-baryon mass ratio for the same fits shown in \cref{fig:boosted_fit_vol}. Solid points in this case show LQCD energies with finite-volume and discretization effects subtracted.  Semi-transparent points show unsubtracted LQCD results in the rest frame and LQCD results with $\bm{P}^2 / (4 M_B^2)$ subtracted for boosted frames. Black points show fit results for continuum, infinite-volume energies at the target mass point $m_\pi/M_N = 1/2$.} %
    \label{fig:boosted_fit_mass}
\end{figure*}

The volume dependence of the BMA over 45 nuisance models for fits to all 67 energy levels is shown in \cref{fig:boosted_fit_vol}.
Six distinct states\,---\,$n=0$ in the $A_1^+$ / $A_1$ frames at four boosts, $n = 1$ in the rest-frame $A_1^+$ irrep, and $n=0$ in the rest-frame $E^+$ irrep\,---\,are represented (and within the ERE radius of convergence) on at least eight LQCD ensembles.\footnote{The three remaining states only appear within the ERE radius of convergence on three LQCD ensembles, and with two state-dependent nuisance parameters their fits are highly constrained.}
It is clear that good agreement is achieved between predictions of the continuum, $m_\pi/M_N = 1/2$ QC and the LQCD results after removal of fitted nuisances; however, it is also clear that the discretization and mass-mistuning effects are large fractions of the lattice FV energy shifts.  
Volume effects are also large fractions of the rest-frame ground-state FV energy shifts in the smallest physical volumes, for both the coarsest and finest lattice spacings, which underscores the importance of having a wide range of lattice spacings and physical volumes for controlled determinations of scattering parameters from LQCD spectroscopy calculations.

Lattice-spacing dependence of the fitted results is directly illustrated in \cref{fig:boosted_fit_latt} for the same six states represented on at least eight ensembles. 
Clear linear dependence in $a^2 [k_n^\star]^2$ is visible for all states once FV effects and mass-mistuning effects are subtracted.
The $O(1/L^2)$ volume shifts due to the center of mass can be removed from boosted results without fits by subtracting $\bm{P}^2/(4M_B^2)$ from $\Delta E_0/M_B$, after which an approximate linear trend in $a^2 [k_n^\star]^2$ is visible even before further subtractions (\cref{fig:data_latt}). %
Conversely, for above-threshold states %
FV effects are $O(1)$ fractions of the energy shifts (all such levels approach threshold in the infinite-volume, continuum limit) and the unsubtracted data span a wide range in energies.
Nonetheless, after subtracting fitted FV effects, the results show linear trends analogous to the $n=0$ results.  
Similar slopes can be seen for the $A_1^+$ states with $n \in \{0,1\}$ and the boosted ground states, while the $E^+$ ground state has a much shallower dependence.

Dependence of the energies on $m_\pi/M_N$ after subtracting fitted FV and discretization effects is shown in \cref{fig:boosted_fit_mass}.
Clear dependence can be seen for the rest-frame and boosted-frame ground states, with similar slopes in all cases.
The fitted H-dibaryon binding energy increases with $m_{\pi}/M_N$ in the vicinity of $m_{\pi}/M_N = 1/2$ and $B_H/M_B$ varies from $0.0065(21)$ at $m_\pi/M_N = 0.44$ to $0.0127(11)$ at $m_\pi/M_N = 0.50$, the range over which LQCD results constrain the mass dependence. This gives a BMA result
\begin{equation}\label{eq:mass_slope}
    \frac{d(B_H/M_B)}{d(m_\pi/M_N)} = 0.106(47)(8),
\end{equation}
at $m_\pi/M_N = 1/2$, combining the implicit $m_\pi$-scaling of the ERE parameterization with the explicit fitted $O(m_\pi/M_N)$ energy shifts.

Through the Feynman--Hellmann theorem, this slope constrains the H-dibaryon sigma term.
Since the quark masses are varied along the \SUF-symmetric line, the relevant quantity is the flavor-singlet sigma term 
\begin{equation}
    \sigma_X = m_q \langle X | \bar{u}u + \bar{d}d + \bar{s}s | X \rangle = m_q\, \frac{\partial M_X}{\partial m_q},
\end{equation}
where $m_q$ is the common quark mass and the derivative is taken at fixed $\Lambda_{\rm QCD}$, rather than the light-quark sigma term at fixed strange-quark mass studied for light nuclei in Ref.~\cite{Beane:2013kca}.
Since $M_H = 2M_B - B_H$, the binding-energy derivative measures the deviation of $\sigma_H$ from the sigma term $2\sigma_B$ of two isolated octet baryons. Using $M_N = M_B$, the relative deviation used in Ref.~\cite{Beane:2013kca} can be written as
\begin{equation}\label{eq:dsigmaH}
  \delta\sigma_H \equiv \frac{\sigma_H}{2\sigma_B} - 1 = -\frac{B_H}{2M_B} - \frac{1 - t}{2t}\, \frac{m_\pi}{M_N}\, \frac{d(B_H/M_B)}{d(m_\pi/M_N)},
\end{equation}
where $t \equiv \partial \ln M_B / \partial \ln m_\pi$.
Since \cref{eq:dsigmaH} measures a relative deviation, factors of $dm_\pi/dm_q$ cancel between numerator and denominator, $\delta \sigma_H$ does not depend on the relation between $m_\pi$ and $m_q$.
Derivatives at fixed $\Lambda_{\rm QCD}$ correspond to derivatives at fixed bare coupling in a mass-independent renormalization scheme, so $t$ can be determined from masses in lattice units, without scale setting, using ensembles with the same $\beta$ and different quark masses.
Finite differences between Ensembles F and G at $\beta = 6.2$ and between Ensembles C and D at $\beta = 6.3$ (see \cref{tab:ensem_details}) give $t = 0.76(2)$ and $t = 0.70(1)$ at average $m_\pi/M_N \approx 0.49$ and $0.46$, respectively.
The average of these results for $t$ gives $\delta\sigma_H \approx -0.016(5)$ within this scheme for defining $t$.

\begin{figure}[tbp]
    \centering
    \includegraphics[width=\linewidth]{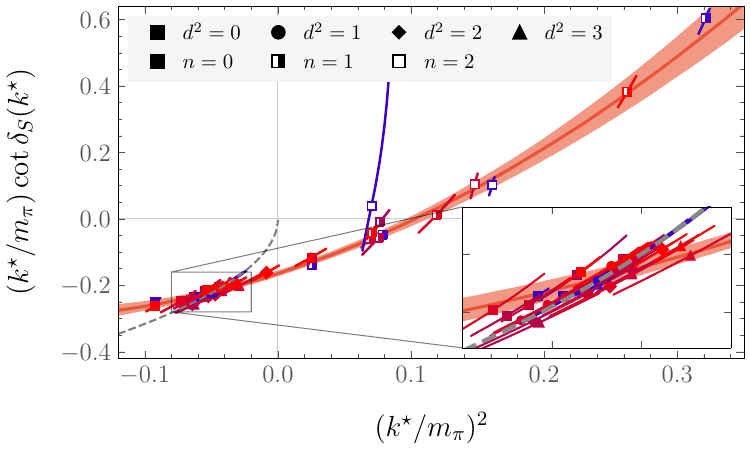}
    \caption{S-wave phase shift and ${k^\star}^2$ values extracted from the highest-weighted model shown in \cref{tab:fit_variations_be}, with the discretization effects removed. Only statistical uncertainties are displayed. The band shows the BMA central and statistical uncertainties of the S-wave ERE parameters. The color-coding by ensemble coarseness is as in \cref{fig:data_latt}. The dashed gray line plots the function $-\sqrt{-{k^\star}^2}/m_\pi$, whose intersection with $k^\star\cot\delta_S/m_\pi$ below threshold (zoomed inset) locates the bound-state pole.}
    \label{fig:boosted_phase_shifts}
\end{figure}

The S-wave phase shifts predicted from a BMA over these 45 nuisance models are shown in \cref{fig:boosted_phase_shifts}.
After subtracting fitted discretization and mass-mistuning effects from LQCD energies, the continuum-extrapolated LQCD results for all 67 energy levels can be mapped through the QC to phase-shift constraints at a particular $k^\star$.
Clear agreement is visible between these continuum-extrapolated LQCD energies and the phase-shift fits.
The phase-shift curve clearly passes through ${k^\star}^2 = 0$ at negative values of $k^\star \cot \delta$, consistent with the positive sign of the fitted scattering length, and crosses the curve $k^\star \cot\delta - \imag k^\star = 0$ indicating the presence of a bound-state pole.

The binding energy can be computed by solving this pole condition for each model as shown in \cref{tab:fit_variations_be}.
BMA over all 45 models gives $B_H/M_B = 0.0127(11)(1)$.
We emphasize that this BMA systematic is only designed to capture fit variations within the space of nuisance-parameter models explored here. 
It does not reflect the systematic spread between additive and ERE-shift classes of models because of the large AIC gap between the two classes, 
and it does not quantify uncertainties associated with limitations of the model space studied here.

Further unquantified systematics arise from excited-state effects, which are not parametrically suppressed because $t (E_1 - E_0) \gg 1$ cannot currently be achieved for multi-baryon systems even with large statistics and unphysical quark masses.
Robust constraints from spectral bounds that do not rely on excited-state effects being small, and how to incorporate discretization and other nuisance effects in their analysis, are discussed next. %

\section{Spectral-bound analysis}\label{sec:bounds}

Any multi-ensemble FV analysis must assume that states can be labeled consistently between ensembles.
This is essentially equivalent\footnote{In full generality, one could assume that there is a known, non-zero number of ``missing states'' on certain ensembles to concretely specify energy-level labels. The variational- and gap-bound analysis in this section could be straightforwardly extended to this case if needed.} to the ``no missing states'' assumption introduced in Refs.~\cite{Detmold:2026shh,Detmold:2026vjx}, e.g. the $A_1^+$ energies analyzed here must be assumed to specifically correspond to the $n \in \{0,1,2\}$ states in order to compare concrete QC predictions of the spectrum to LQCD results.
Beyond this, parameterizations of both the scattering amplitude and discretization effects that include a finite number of parameters must be assumed to obtain meaningful results from a finite number of LQCD constraints.

The binding energy estimates above rely on an additional assumption, ``$N$-state saturation,'' in order to conclude that all energy estimators have converged to their asymptotic large-$t$ values within statistical uncertainties.
For systems where $\delta E t \gg 1$ can be achieved, where $\delta E \equiv E_1 - E_0$ is the true excitation energy, excited-state effects are exponentially suppressed by $O(e^{-\delta E t})$ and this assumption 
might be reliable.
However, for two-baryon systems the combination of small gaps and exponential signal-to-noise degradation implies that $\delta E t \gg 1$ cannot be achieved in practice and $N$-state saturation assumptions can fail, either subtly or violently~\cite{Detmold:2026shh,Detmold:2026vjx}. 
This motivates the construction of a FV scattering analysis that does not require more than the minimal assumptions of no missing states and parameterizations of the scattering amplitudes and discretization effects.

Residual bounds do not imply any statement about the position of a given residual bound window in the discretized, FV spectrum, and in principle allow no-missing-states assumptions to be relaxed.
However, linking residual bounds across ensembles requires further assumptions to be made. In addition, the residual bound windows for the calculations in this work are considerably larger than those for gap bounds. Consequently, residual bounds are not used in the subsequent phase-shift determinations.

\begin{figure*}[tp]
    \centering
    \includegraphics[width=0.49\linewidth]{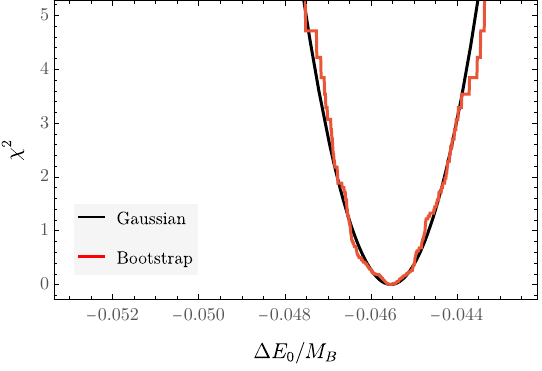}
    \includegraphics[width=0.49\linewidth]{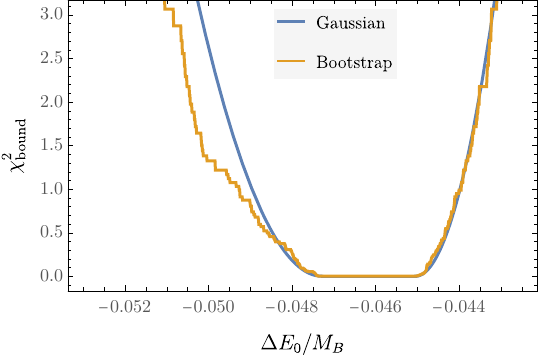}
    \caption{Bootstrap probit scores $z^2$ defined from \cref{eq:bound_F_boot,eq:bound_z} for the bootstrap distribution of ground-state energy estimates in Ensemble H are shown in red, left, compared to the usual Gaussian $\chi^2 = (\Delta E_0/M_B-\mu)^2/\sigma^2$
    with $\mu$ and $\sigma^2$ the median and variance (built from the square of the outlier-robust bootstrap percentile estimator used in the main text), in black. Synthetic Gaussian data comparisons are shown in \cref{fig:gaussian_chi2}.}
    \label{fig:probit_chi2}
\end{figure*}

Gap bounds, computable in (block) Lanczos correlator analysis frameworks, provide two-sided constraints on LQCD energy spectra from symmetric correlator (matrices) as detailed in Refs.~\cite{Detmold:2026shh,Detmold:2026vjx}.
Their validity rests on the same no-missing-states assumption that is required for a multi-ensemble FV scattering analysis.
Variational upper bounds on ground- and excited-state energies can be combined with gap bounds to obtain tighter two-sided bounds under the same assumption plus a zero-temperature assumption that is also typically taken in FV scattering analysis.\footnote{See Ref.~\cite{Hoffmann:2026tur} for recent work on finite-temperature QCs.}
Spectral bounds from combined variational and gap bounds therefore rely on minimal assumptions that are generically required for FV scattering analyses, and it is natural to study how well they can constrain parameterized scattering amplitudes without introducing $N$-state-saturation assumptions.

The energy below which there are assumed to be ``no missing states,'' $\hat{E}_{\rm miss}$, is used to define the gap-parameter estimate in \cref{eq:GkEgap} needed for gap bounds.
Here, it is determined from the non-interacting energy spectrum under the assumption that no more than $N_{\rm bs} = 1$ bound state is present.
At the \SUF{} symmetric point studied here, non-interacting two-baryon energy levels all take the form
\begin{equation}
\begin{split}
    \hat{E}(n_1, n_2) &= \sqrt{ M_B^2 + n_1^2 \left( \frac{2\pi }{L} \right)^2 } \\
    &\hspace{20pt} + \sqrt{ M_B^2 + n_2^2 \left( \frac{2\pi }{L} \right)^2 },
    \end{split}
\end{equation}
where $n_1 = |\bm{n}_1|$ and $n_2 = |\bm{d} - \bm{n}_1|$ are the two-baryon momenta divided by $(2\pi/L)$. 
For each $\bm{d}$ and irrep with correlator-matrix rank $r$, the lowest $r+1$ non-interacting levels $\hat{E}_{0},\ldots,\hat{E}_r$ including multiplicity in that irrep are computed by enumerating all available integer triples $\bm{n}_1$.
The no-missing-states threshold is then defined as
\begin{equation}
  \hat{E}_{\rm miss} = \hat{E}_{r - N_{\rm bs}},
\end{equation}
where $N_{\rm bs}$ is the expected number of bound states or additional resonances present, which appear in the spectrum in addition to scattering states whose energies approach the $\hat{E}(n_1, n_2)$ levels in asymptotically large volumes.
Here, $N_{\rm bs} = 1$ is chosen based on the fact that energy-estimator analysis suggests at most one bound state is present in the spectrum.
For the boosts and ensembles with full $s \leq 6$ operator bases studied here, this leads to $\hat{E}_{\rm miss} = \hat{E}( \sqrt{6}, \sqrt{6} )$ for $\bm{d}^2 \in \{0, 2\}$ and $\hat{E}_{\rm miss} = \hat{E}( \sqrt{5}, \sqrt{6} )$ for $\bm{d}^2 \in \{1,3\}$. The smaller rank entries of \cref{tab:corr_ranks} instead give $\hat{E}_{\rm miss} = \hat{E}(\sqrt{4},\sqrt{4})$ for $A_1^+$ and $E^+$, and $\hat{E}(\sqrt{3},\sqrt{3})$ for $T_2^+$, on Ensembles H and I, and $\hat{E}(\sqrt{5},\sqrt{5})$ for $T_2^+$ on Ensemble A. On Ensemble A, where aliased operators are removed (\cref{sec:ensembles}), any level left without an operator is counted as missing, so $\hat{E}_{\rm miss}$ is instead the lowest such level whenever it lies below $\hat{E}_{r - N_{\rm bs}}$ of the remaining operators; this gives $\hat{E}_{\rm miss} = \hat{E}(\sqrt{4},\sqrt{5})$ for $\bm{d}^2 = 1$ and $\hat{E}(\sqrt{4},\sqrt{6})$ for $\bm{d}^2 = 2$.

Formalism for using a collection of stochastic two-sided bounds to constrain parameterized models is presented in \cref{sec:bounds_methods}: the set of spectral constraints that are active for a given point in parameter space is determined using the KKT conditions, and then the correlated-$\chi^2$ test statistic for the active constraints is computed as in \cref{eq:chi2_bound_def}.
The basic ingredients computed from LQCD results that enter this construction are the correlations between each upper/lower bound, approximated by the outlier-robust bootstrap correlation matrix $\overline{\mathcal{R}}$, and the marginal $z$-scores encoding the probability of violating each constraint at a given point in parameter space.
Empirical bootstrap $z$-scores, defined via \cref{eq:bound_z}, provide a convenient estimator for the latter.
In particular, using such a nonparametric $z$-score estimator avoids the need to assume that the bound locations are Gaussian distributed.
This is appealing, because although bound estimators should become Gaussian at asymptotically large statistics, significant non-Gaussianity for residual-norm-square distributions has been reported in previous works~\cite{Hackett:2024nbe,Detmold:2026vjx} and is also observed here; see \cref{fig:probit_chi2}.

\subsection{H-dibaryon binding energy}

LQCD two-sided bound results can be used to define a $\overline{\chi}^2$-distributed test statistic 
\begin{equation}\label{eq:chi2bound_lqcd}
  \chi^2_{\rm bound}(a_S^{-1},r_S,\ldots) = \sum_{i,j\in\mathcal{A}} z^i [\overline{\mathcal{R}}_{\mathcal{AA}}]^{-1}_{ij} z^j,
\end{equation}
where $z^i(a_S^{-1},r_S,\ldots)$ is the $z$-score associated with the $i$-th LQCD bound estimator, where $i\in\{1,\ldots,2K\}$ for a collection of $K$ two-sided bounds, which is computed from the fraction of bootstrap-level bound locations that are violated by the corresponding fit prediction for the FV energy $\Delta E_n(a_S^{-1},r_S,\ldots)/M_B$ as in \cref{eq:bound_z}.
Here and below, dependence on the LQCD stochastic bound estimates is implicit. %
The summation and correlation matrix are restricted to the active set $\mathcal{A}$ satisfying the KKT conditions for each choice of scattering and nuisance parameters.

To constrain the $H$-dibaryon binding energy using LQCD spectral bounds, it is convenient to treat one of the ERE parameters as a function of the binding momentum such as
\begin{equation}
    a_S^{-1}(\kappa) = \kappa - \frac{1}{2} r_S \kappa^2 + \rho_S \kappa^4 + \ldots
\end{equation}
and then minimize over the remaining ERE parameters\footnote{Only parameter points at which the pole at $k = i\kappa$ has a positive residue, $1 - r_S \kappa + 4 \rho_S \kappa^3 > 0$, are retained in this minimization; otherwise the truncated ERE can place its second, negative-residue pole at $\kappa$ while its physical bound-state pole remains elsewhere.} and all nuisance parameters to obtain the one-dimensional function
\begin{equation}
    \chi^2_{\rm bound}( \kappa) = \min_{r_S,\ldots} \chi^2_{\rm bound} (a_S^{-1}(\kappa),r_S,\ldots).
\end{equation}
Since $B_H/M_B$ depends monotonically on $\kappa/M_B$, it is straightforward to scan over intervals of $\kappa/M_B$ and then map the results to
\begin{equation}
    \chi^2_{\rm bound}(B_H) = \min_{r_S,\ldots} \chi^2_{\rm bound} (a_S^{-1}(\kappa(B_H)),r_S,\ldots).
\end{equation}

The optimization required to compute $\chi^2_{\rm bound}(\kappa)$ for each $\kappa$ is more complicated than that used for energy-estimator $\chi^2$ fits above.
First, the $\chi^2_{\rm bound}$ objective is nonlinear in the nuisance amplitudes because different amplitude values lead to different active sets.
However, there is no need to resolve the continuum FV spectrum predicted by the ERE parameters for different amplitude values, and we therefore adopt a ``nonlinear VarPro'' strategy of nested nonlinear optimization.
Concretely, for each value of ERE parameters considered in the outer optimization loop, we perform a full nonlinear optimization of $\chi^2_{\rm bound}$ for the nuisance amplitudes with cached FV energies. 
Within the inner optimization loop, we perform the candidate active-set proposal loop, identify an active set $\mathcal{A}$ satisfying the KKT conditions,\footnote{In analyses of the full set of $K = 67$ two-sided bounds below, up to $|\mathcal{A}|=41$ constraints are found to be active in some fits.
The correlations between bound estimators are block-diagonal in the ensembles, and the primal-dual constraint drop/add loop is run per ensemble; it converges with a median of 2 and a maximum of 6 rounds.
Since the initial $\mathcal{S}$ is correct by construction for a set of uncorrelated constraints, the fact that more than one round is typically required shows the importance of correlations between bound estimators in determining which constraints are active.}
and then compute $\chi^2_{\rm bound}$ from \cref{eq:chi2bound_lqcd}.
Because the bootstrap probit $z$-scores are based on rank-based estimators and therefore discretized by finite $N_{\rm boot}$, gradients of $\chi^2_{\rm bound}$ are not well-defined and we use Nelder--Mead as both the inner and outer optimizer.

\begin{figure}[tbp]
    \centering
    \includegraphics[width=\linewidth]{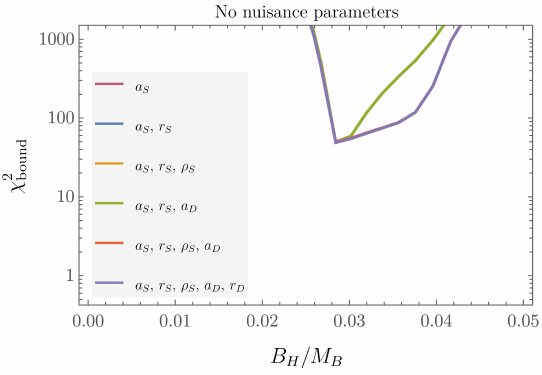} \\
    \includegraphics[width=\linewidth]{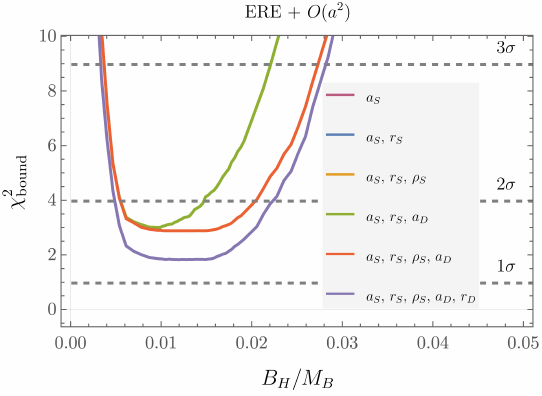}
    \caption{Profiles of the LQCD spectral-bound violation test statistic $\chi^2_{\rm bound}(B_H/M_B)$ versus H-dibaryon binding energy for models with the ERE parameters indicated.
    The top panel shows results for models with no nuisance parameters (note the logarithmic scale), while the bottom panel shows results for models with $O(a^2)$ corrections added to each ERE parameter.
    Dashed lines in the bottom panel mark $\chi^2_{\rm bound} = X^2$ for $X = 1,2,3$; CIs covering the interval where constraints are satisfied within $X$-$\sigma$ correspond to $\chi^2_{\rm bound} < X^2$ as shown in the main text.
    Models without a D-wave scattering length have $\chi^2_{\rm bound} > 10^4$ for all $B_H/M_B$ and lie off scale in both panels.
    Note that each profile point involves a separate optimization over all model parameters that can be varied at fixed $B_H/M_B$.}
    \label{fig:gap_bounds_1}
\end{figure}

\begin{figure}[tp]
    \centering
    \includegraphics[width=\linewidth]{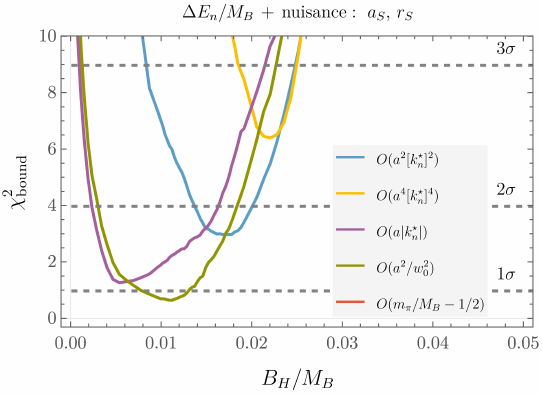} \\
    \includegraphics[width=\linewidth]{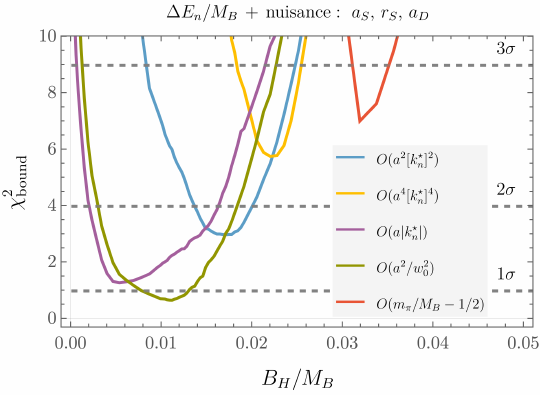} \\
    \includegraphics[width=\linewidth]{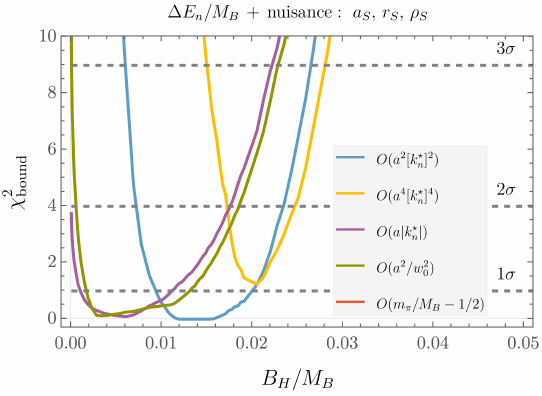}
    \caption{Spectral-bound violation profiles as in \cref{fig:gap_bounds_1} for models where discretization effects act as additive corrections to $\Delta E_n$, comparing the five nuisance-parameter forms shown at fixed ERE content: $a_S, r_S$ (top), $a_S, r_S, a_D$ (middle), and $a_S, r_S, \rho_S$ (bottom). Each model includes nine nuisance amplitudes, so that $N_p = 11$ (top) or $N_p = 12$ (middle, bottom).
    Only the $O(a^2 [k_n^\star]^2)$ model with $a_S, r_S, \rho_S$ achieves an exactly feasible region, $B_H/M_B \in [0.012, 0.015]$, in which all LQCD spectral-bound constraints are inactive (satisfied at the bootstrap-median level) and the spectral-bound violation test statistic vanishes.
    The $O(m_\pi/M_N - 1/2)$ models without $a_D$ have $\chi^2_{\rm bound} \gtrsim 200$ and lie off scale.}
    \label{fig:gap_bounds_2}
\end{figure}

Results for $\chi^2_{\rm bound}$ as a function of $B_H/M_B$ are shown for a variety of nuisance-parameter models in \cref{fig:gap_bounds_1,fig:gap_bounds_2}.
Models that only contain S-wave and D-wave ERE parameters without any discretization effects have $\chi^2_{\rm bound} \gtrsim 50$ for all $B_H/M_B$.
This means that they cannot satisfy the LQCD spectral-bound constraints with overwhelming probability.
Without a D-wave scattering length, the exclusion of nuisance-free models is even more extreme, with $\chi^2_{\rm bound} \gtrsim 10^4$.
Inclusion of a large D-wave scattering length, $a_D m_\pi^5 \approx -18$, provides a significant reduction in $\chi^2_{\rm bound}$, to a minimum of $\approx 50$ around $B_H/M_B \approx 0.03$.
At this minimum, $\chi^2_{\rm bound}$ contributions come primarily from the lower bound on the Ensemble~A rest-frame $A_1^+$ ground state (pull $\approx -5.5$, contributing $\approx 30$), followed by the $A_1^+$ ground-state upper bounds on Ensemble H and Ensemble I (pulls $\approx 2.6$ and $1.8$, contributing $\approx 7$ and $3$).
Further inclusion of $\rho_S$ or the D-wave effective range leads to negligible improvement. 

Including $O(a^2)$ corrections to S- and D-wave  ERE parameters leads to significant improvements in feasibility, although it remains challenging to construct an exactly feasible model within this class.
Without a D-wave scattering length $\chi^2_{\rm bound} \gtrsim 10^4$ as for nuisance-free models.
With $a_D$ explicitly included, the minimum $\chi^2_{\rm bound}$ drops from $\approx 50$ to  $\approx 3$.
Including $\rho_S$ does not significantly lower this minimum, while including $r_D$ provides a modest decrease of the minimum to $\approx 2$.
The values of $a_D$ at the minimum are much less extreme than in the no-nuisance-parameter case, with $a_D m_\pi^5 \approx -3$, while the fitted $O(a^2)$ coefficients of $a_D^{-1}$ are about three times larger than those of $a_S^{-1}$.
With $a_D$ but not $r_D$ included, the majority of $\chi^2_{\rm bound}$ at the minimum arises from the rest-frame $E^+$ $n=1$ upper bound on Ensemble J.
With $r_D$ included the minimum $\chi^2_{\rm bound}$ is spread over the rest-frame $E^+$ $n=0$ and $A_1^+$ $n=2$ upper bounds on Ensemble J and the $T_2^+$ upper bound on Ensemble K. %

\begin{figure}[tbp]
    \centering
    \includegraphics[width=.98\linewidth]{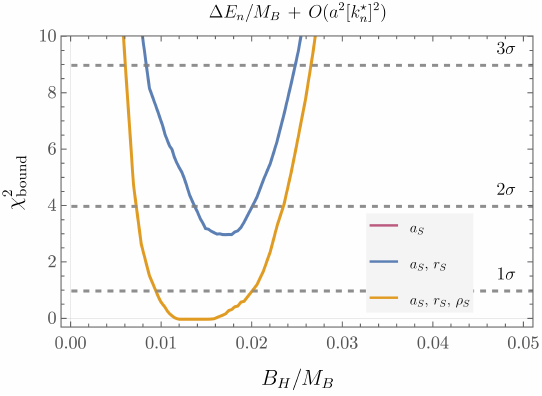} \\
    \includegraphics[width=.98\linewidth]{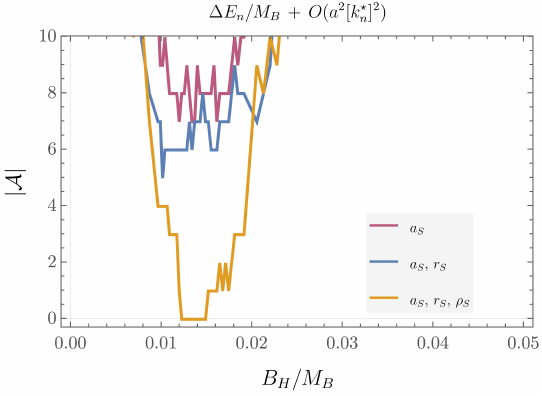}
    \caption{ Spectral-bound violation profiles (top) and the number of active LQCD spectral-bound constraints $|\mathcal{A}|$ (bottom) for models with additive $O(a^2 [k_n^\star]^2)$ corrections and the ERE parameters indicated. Here, $|\mathcal{A}| = 0$ corresponds to an exactly feasible region with vanishing $\chi^2_{\rm bound}(B_H/M_B)$, which is only achieved with $a_S, r_S, \rho_S$. The model with $a_S$ alone has $\chi^2_{\rm bound} \gtrsim 200$ and its profile lies off scale in the top panel. }
    \label{fig:gap_bounds_NA}
\end{figure}

Spectral-bound constraint profiles for models with discretization or mass-mistuning effects added to $\Delta E_n / M_B$  are shown in \cref{fig:gap_bounds_2}.
With only an S-wave scattering length, these models are excluded at high probability, $\chi^2_{\rm bound} \gtrsim 200$.
With $a_S$ and $r_S$, the $O(a^2/w_0^2)$, $O(a|k_n^\star|)$, $O(a^2 [k_n^\star]^2)$, and $O(a^4 [k_n^\star]^4)$ models reach minimum $\chi^2_{\rm bound}$ values of approximately 0.7, 1, 3, and 6, respectively.
Adding $a_D$ does not lead to significant further improvements for these models.
Conversely, adding $\rho_S$ gives the $O(a^2 [k_n^\star]^2)$ model an exactly feasible region with $\chi^2_{\rm bound} = 0$ for $B_H/M_B \in [0.012, 0.015]$ and enables $O(a|k_n^\star|)$ and $O(a^4 [k_n^\star]^4)$ models to reach $\chi^2_{\rm bound}$ of approximately 0.1 and 1.
The $1\sigma$ regions of the three near-feasible models with $a_S, r_S, \rho_S$ %
overlap near $B_H/M_B \approx 0.01$.
Models with $O(m_\pi / M_N)$ mass-mistuning effects but no explicit discretization effects are clearly unfeasible with only S-wave nuisance parameters and achieve $\chi^2_{\rm bound}$ of $\approx 7$ when a large D-wave scattering length, $a_D m_\pi^5 \approx -11$, is included.

The feasibility improvement brought by adding ERE parameters within a fixed nuisance class is shown for $O(a^2 [k_n^\star]^2)$ models in \cref{fig:gap_bounds_NA}.
The corresponding active-set sizes $|\mathcal{A}|$ are also shown in the same figure.
The feasible region where  $|\mathcal{A}| = 0$ is visible for models including $\rho_S$, while models with one or two ERE parameters have $|\mathcal{A}| \geq 6$ and $|\mathcal{A}| \geq 4$ respectively.
This figure also illustrates that $\chi^2_{\rm bound}$ minima are not necessarily minima of $|\mathcal{A}|$ and that $|\mathcal{A}|$ can contain sharp features even though $\chi^2_{\rm bound}$ is guaranteed to be continuous and differentiable by the KKT conditions.

For a given nuisance-parameter model, the likelihood interpretation of $\chi^2_{\rm bound}(B_H/M_B)$ is unambiguous, as discussed in \cref{sec:bounds}.
However, averaging over different nuisance-parameter models is less straightforward than for energy-estimator analyses.
In particular, BMA weights models by their likelihoods times a penalty $\propto e^{-N_p}$ for models with $N_p$ parameters that regularizes overfitting and smoothly cuts off the infinite space of possible models (within a given model class with enumerable parameters).
The likelihood term generalizes straightforwardly to the spectral constraint problem at hand due to the analysis in \cref{app:Wilks}, which indicates that the asymptotic likelihood $\mathcal{L}_m$ of model $m$ as $N\rightarrow \infty$ is 
\begin{equation}\label{eq:likeli_m}
\begin{split}
   &\mathcal{L}_m = \exp\left[ - \frac{1}{2} \min_{B_H} \chi^2_{\text{bound},m}(B_H/M_B) \right],
    \end{split}
\end{equation}
where $\bm{\theta}_m$ denotes the (ERE and nuisance) parameters and  $\chi^2_{\text{bound},m}(B_H)$ denotes the profiled test statistic
\begin{equation}
   \chi^2_{\text{bound},m}(B_H) = \min_{\bm{\theta}_m} \chi^2_{\rm bound}(B_H,\bm{\theta}_m),
\end{equation}
for model $m$.
The $e^{-N_p}$ factor arises from a correction to the minus-log-likelihood in the Takeuchi Information Criterion (TIC) commonly denoted $ \text{Tr}[ J^{-1} I ]$ arising from integrating over model space, which asymptotically approaches the $N_p$ of the AIC~\cite{Jay:2020jkz}. 
In the notation above $J$ corresponds to 1/2 the Fisher information $F$ in \cref{app:Wilks}. 
This matrix is singular whenever $|\mathcal{A}| < N_p$, preventing a straightforward evaluation of the $J^{-1}$ needed to construct the TIC correction term.
Further investigation of BMA for models constrained by stochastic two-sided bounds is required to resolve this issue and is deferred to future work.

Lacking a rigorous understanding of the BMA parameter penalty for spectral-bound constraints, we proceed by introducing the minimal structure needed to regularize the space of model parameters and define model weights
\begin{equation}\label{eq:weight_def}
  w_m = \frac{1}{\mathcal{N}} \Theta( N_p^\star - N_p^m ) \mathcal{L}_m,
\end{equation}
where $\sum_m w_m = 1$ follows from 
\begin{equation}
  \mathcal{N} = \sum_m \Theta( N_p^\star - N_p^m ) \mathcal{L}_m.
\end{equation}
Here $N_p^\star$ is defined as the minimum number of parameters needed to construct an exactly feasible region.
This form is motivated by the consideration that once a model has achieved exact feasibility, the constraining power of the data (stochastic two-sided bounds) has been exhausted and adding additional parameters necessarily introduces directions in which the model is entirely unconstrained by data.
On the other hand, weighting models proportionally to $e^{-N_p}$ would dramatically penalize models whose nuisance parameters are not needed to statistically satisfy constraints near the model's $\chi^2_{\rm bound}$ minimum. 

For the results at hand, $N_p^\star = 12$ because the only model realizing an exactly feasible region, additive $O(a^2 [k_n^\star]^2)$ corrections with $a_S, r_S, \rho_S$, has three ERE and nine nuisance parameters describing discretization effects. 
However, feasibility could still be achieved while decreasing $N_p$ by holding certain linear combinations of nuisance parameters fixed to identical values.
Including $e^{-N_p}$ weighting would make model-averaged results highly sensitive to whether independent nuisance parameters are included for every state (as expected on general field theory grounds) or whether a small number of independent nuisance parameters are included (as required by the spectral bounds from these LQCD calculations).
The weight definition in \cref{eq:weight_def} sidesteps this issue by providing identical weights for all models with no more nuisance parameters than expected on these general grounds. 

\begin{figure}[tbp]
    \centering
    \includegraphics[width=\linewidth]{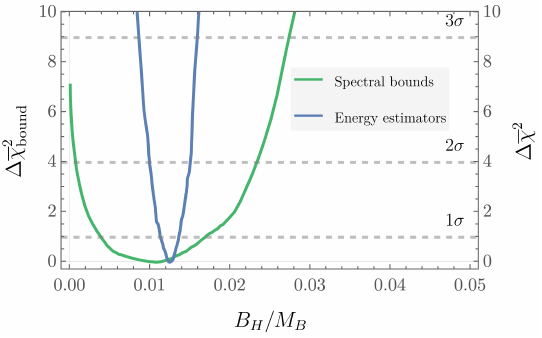}
    \caption{ Model-averaged spectral-bound-violation test statistic constructed from the 33 models with $N_p \leq N_p^\star = 12$, including those in \cref{fig:gap_bounds_1,fig:gap_bounds_2,fig:gap_bounds_NA}; the five such models not shown have $\chi^2_{\rm bound} \gtrsim 200$ and negligible weight. The weight $w_m$ of each model $m$ is proportional to its likelihood maximum $w_m \propto \max_{B_H} \mathcal{L}_m$, see \cref{eq:likeli_m,eq:weight_def}, and the model-averaged test statistic is defined as minus twice the logarithm of the weighted average of model likelihoods, \cref{eq:bound_notBMA}. The curve is shown relative to its minimum, and dashed lines mark $\Delta\overline{\chi}^2_{\rm bound} = X^2$ for $X = 1,2,3$. The blue curve (right axis) shows the analogous test statistic $\Delta \overline{\chi}^2$ for the energy-estimator fits, defined by $\overline{\chi}^2(B_H) = -2\ln \sum_m w_m e^{-z_m^2(B_H)/2}$ minus its minimum, where $z_m = \Phi^{-1}(F_m)$ is the probit transform of the bootstrap distribution function $F_m$ of $B_H$ in model $m$ and $w_m$ are the BMA weights of the 45 nuisance-parameter models in \cref{fig:gap_stat_comp}.} 
    \label{fig:gap_bounds_ave}
\end{figure}

Model-averaged spectral-bound test statistics using this weight definition are shown in \cref{fig:gap_bounds_ave}.
Within a fixed model, parameter likelihoods are given by $e^{-\tfrac{1}{2} \Delta \chi^2_{\text{bound},m}(B_H/M_B)}$ where
\begin{equation}
\begin{split}
    \Delta \chi^2_{\text{bound},m}(B_H)  &= \chi^2_{\text{bound},m}(B_H) \\
    &\hspace{10pt} - \min_{B_H} \chi^2_{\text{bound},m}(B_H).
    \end{split}
\end{equation}
Model-averaged likelihoods are then given by weighted sums of model likelihoods with weights $w_m$.
The model-averaged spectral-bound test statistic shown in \cref{fig:gap_bounds_ave} is then defined as minus twice this log-likelihood,
\begin{equation}\label{eq:bound_notBMA}
    \overline{\chi}^2_{\rm bound}(B_H) = -2\ln \left[ \sum_m w_m \, e^{-\frac{1}{2}\Delta \chi^2_{\text{bound},m}(B_H)} \right].
\end{equation}
From the form of the $w_m$ above, this is equivalent to
\begin{equation}
    \overline{\chi}^2_{\rm bound}(B_H) = -2\ln \left[ \frac{1}{\mathcal{N}} \sum_{m \in \mathcal{M}^\star} e^{-\frac{1}{2} \chi^2_{\text{bound},m}(B_H)} \right],
\end{equation}
where $\mathcal{M}^\star$ is the space of models with $N_p^m \leq N_p^\star$.
This shows that averaging $\Delta \chi^2_{\text{bound},m}(B_H)$ according to model likelihoods is equivalent to point-wise (in $B_H$) averaging of the absolute likelihood of feasibility $e^{-\chi^2_{\text{bound},m}(B_H)/2}$ for a given $B_H$ within each model.

Model-averaged spectral-bound constraints have a minimum $\overline{\chi}^2_{\rm bound} \approx 0.6$ at $B_H /M_B \approx 0.01$.
This minimum is larger than the $\chi^2_{\rm bound}$ minima of several individual models simply because they reach their minima at different $B_H$, and model-averaged CIs are therefore defined relative to the model-averaged minimum, 
\begin{equation}
    \Delta \overline{\chi}^2_{\rm bound} = \overline{\chi}^2_{\rm bound} - \min_{B_H} \overline{\chi}^2_{\rm bound}.
\end{equation}
The resulting 68\% CI defined by $\Delta \overline{\chi}^2_{\rm bound} < 1$ covers $B_H/M_B \in [0.004, 0.017]$.
This comfortably encloses the block-Lanczos estimate $B_H/M_B = 0.0127(11)(1)$, as well as fits to subsets of energy estimators that show tensions among themselves.
The lower bound on $B_H$ is primarily driven by LQCD variational upper bounds on $\Delta E_n$, which have similar variance to LQCD energy estimators for $\Delta E_n$, and therefore has a relatively steep rise.\footnote{Variational upper bounds on $\Delta E_n$ involve differences of $E_n$ variational upper bounds with twice $M_N$ lower gap bounds and therefore have slightly larger variance than estimates of $\Delta E_n$ that subtract energy estimators for $M_N$. }
On the other hand, upper bounds on $B_H$ are primarily driven by gap lower bounds on $\Delta E_n$ whose widths are set by the more uncertain two-baryon residual-norm-squares.
This leads to asymmetric broadening of larger coverage intervals, for example the 95\% CI for spectral-bound feasibility is $B_H / M_B \in [0.001, 0.023]$.
Within the class of nuisance models explored here, the point $B_H = 0$ for continuum-extrapolated QCD with $m_{\pi}/M_N = 1/2$ is infeasible with 99\% confidence, $\Delta\overline{\chi}^2_{\rm bound}(0) = 7.1$.

The LQCD spectral-bound constraints on $B_H/M_B$ obtained in this work have 68\% CI width $\approx 6$ times larger than the corresponding energy-estimator constraints.
This reflects the different levels of assumption entering these constraints: spectral bounds only assume that there is no more than one additional bound/resonant state within the ERE radius of convergence than for non-interacting baryons, while energy estimators further assume that excited-state effects from states outside the Krylov space generated by the correlators at hand are negligible even though $e^{-\delta E t} \ll 1$ is not achieved.

\begin{figure}[tbp]
    \centering
    \includegraphics[width=\linewidth]{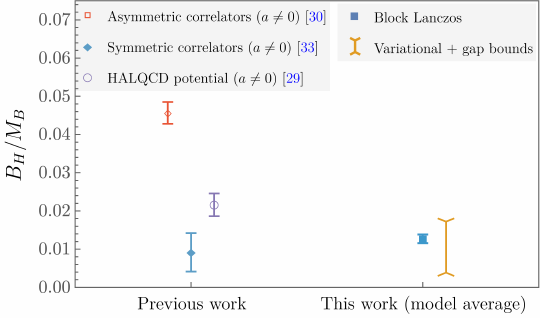}
    \caption{Comparison of 68\% CIs on H-dibaryon binding energy from spectral bounds under no-missing-states assumptions (orange chevrons) with corresponding 68\% CIs extracted under $N$-state-saturation assumptions (blue), together with previous results from Refs.~\cite{Inoue:2011ai,NPLQCD:2012mex,Francis:2018qch}, each divided by the octet-baryon mass determined in the same work.
    For spectral bounds, model-averaged results correspond to the likelihood-weighted average of the 33 models with $N_p \leq 12$ shown in \cref{fig:gap_bounds_ave}.
    For energy estimators, model-averaged results correspond to BMA over the 45 nuisance-parameter models shown in \cref{tab:fit_variations_be} and the inner and outer error bars correspond to BMA statistical and BMA total uncertainties, respectively.  
    }
    \label{fig:gap_stat_comp}
\end{figure}

Both energy estimators and spectral bounds from this work are compared with previous estimates of the H-dibaryon binding energy at similar quark masses in the literature in \cref{fig:gap_stat_comp}, with each previous result divided by the octet-baryon mass determined in the same work.
Large discrepancies between energy estimators are seen: the HAL QCD potential binding-energy estimate $B_H/M_B = 0.022(3)$ from Ref.~\cite{Inoue:2011ai} at $m_\pi/M_N \approx 0.48$ differs from the block-Lanczos estimate  $0.012(1)$ of this work by $3\sigma$, while the asymmetric correlator binding-energy estimate $0.046(3)$ from Ref.~\cite{NPLQCD:2012mex} at $m_\pi/M_N \approx 0.49$ differs from the block-Lanczos estimate of this work by $10\sigma$.
The symmetric-correlator estimate $0.009(5)$ from Ref.~\cite{Francis:2018qch}, obtained with $N_f = 2$ and $m_\pi/M_N \approx 0.47$, is consistent with the block-Lanczos estimate from this work within its relatively large uncertainties. %
These comparisons are complicated by the fact that these previous works involve results at one non-zero lattice spacing.
A continuum-extrapolated binding-energy estimate $B_H/M_B = 0.0039(11)$ has been previously computed in Ref.~\cite{Green:2021qol} at a significantly lighter $m_\pi / M_N \approx 0.36$; however, given the significant $m_\pi / M_N$ dependence suggested by \cref{eq:mass_slope}, quantitative comparison with this result is premature.

The importance of excited-state effects on $B_H/M_B$ results can be clearly seen by comparing the results of this work with the energy-estimator analysis in Ref.~\cite{NPLQCD:2012mex}, which also studies Ensembles I, J, and K but with a restricted set of interpolating operators that was accessible to previous generations of algorithms and computing.
Specifically, Ref.~\cite{NPLQCD:2012mex} used asymmetric correlation functions involving plane-wave baryon product sinks and spatially localized six-quark sources.
Rest-frame $n=0$ $A_1^+$ energies from the asymmetric-correlator analysis of Ref.~\cite{NPLQCD:2012mex} differ from block-Lanczos results for Ensembles I, J, and K by $7\sigma$, $7\sigma$, and $4\sigma$, respectively.
Even larger discrepancies are present in boosted systems.
This concretely demonstrates that $N$-state saturation assumptions lead to significant inconsistencies in $B_H/M_B$ when results using different interpolating operators are compared, as previously observed for $NN$ systems in Refs.~\cite{Iritani:2016jie,Francis:2018qch,Amarasinghe:2021lqa,Detmold:2024iwz,Detmold:2026vjx,Detmold:2026shh}.
Reliable predictions of baryon-baryon binding energies require simultaneously controlling systematic uncertainties from excited-state, discretization, and FV effects, each of which can have $O(1)$ impacts on final results for $B_H/M_B$.

\subsection{Phase shifts}

\begin{figure}[tbp]
    \centering
    \includegraphics[width=\linewidth]{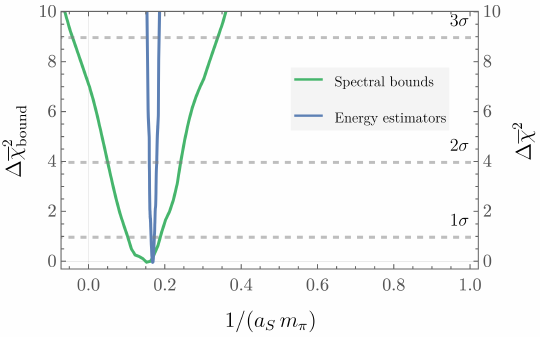}
    \caption{ Model-averaged spectral-bound-violation test statistic analogous to \cref{fig:gap_bounds_ave} for the inverse scattering length, averaged over the 16 models with $N_p \leq 12$ that carry essentially all of the weight in \cref{fig:gap_bounds_ave}. As in \cref{fig:gap_bounds_ave}, the curve is shown relative to its minimum ($\min \overline{\chi}^2_{\rm bound} = 0.65$) and dashed lines mark $\Delta\overline{\chi}^2_{\rm bound} = X^2$ for $X = 1,2,3$. The blue curve (right axis) shows the corresponding energy-estimator test statistic constructed from bootstrap distributions of $a_S^{-1}$ as in \cref{fig:gap_bounds_ave}. }
    \label{fig:gap_bounds_aInv}
\end{figure}

The same one-dimensional $\chi^2_{\rm bound}$ profiling strategy applied to $B_H/M_B$ above can be used to obtain spectral-bound constraints on scattering-amplitude parameters such as $a_S$, $r_S$ or the locations of resonance poles in more complicated scattering-amplitude parameterizations.
For the inverse scattering length, this amounts to profiling
\begin{equation}
    \chi^2_{\rm bound}(a_S^{-1}) = \min_{r_S,\ldots} \chi^2_{\rm bound} (a_S^{-1},r_S,\ldots),
\end{equation}
for various ERE and nuisance-parameter models.
For these H-dibaryon LQCD results, the additive $O(a^2 [k_n^\star]^2)$ model with $a_S, r_S, \rho_S$ that has an exactly feasible region in $B_H$ also has one in $a_S^{-1}$, $\chi^2_{\rm bound}(a_S^{-1}) = 0$, while the $O(a^2/w_0^2)$ and $O(a|k_n^\star|)$ models with the same ERE parameters come close, with minima of $\approx 0.1$.
Averaging over the models with $N_p \leq 12$ using the likelihood-based weights in \cref{eq:weight_def} leads to the $\overline{\chi}^2_{\rm bound}(a_S^{-1})$ results shown in \cref{fig:gap_bounds_aInv}.
With CIs defined relative to the minimum as above, $1/(a_S m_{\pi}) \in [0.10, 0.19]$ at $1\sigma$.
Spectral-bound constraints require a scattering length that is large compared with $1/m_\pi$, $a_S m_\pi \in [4.3, 22]$ at $2\sigma$.
The scattering-length sign $a_S > 0$ is determined by spectral bounds at 99\% confidence. %

This profile strategy can further be used to obtain constraints directly on phase shifts, or equivalently on values of the QCD $S$-matrix, at specific momentum values $k^\star$ by defining profiled $\chi^2_{\rm bound}$ functions such as
\begin{equation}
    \chi^2_{\rm bound}(\delta_S(k^\star)) = \min_{r_S,\ldots} \chi^2_{\rm bound} (a_S^{-1}(\delta_S(k^\star)),r_S,\ldots),
\end{equation}
where
\begin{equation}
   a_{S}^{-1}(\delta_S(k^\star)) = - k^\star\cot \delta_{S}(k^\star) + \frac{1}{2}r_{S} {k^\star}^2 + \rho_S {k^\star}^4 + \ldots.
\end{equation}
For each $k^\star$ value of interest, $\chi^2_{\rm bound}(\delta_S(k^\star))$ profile curves can be constructed and model averaged just as for $B_H/M_B$ above.
The locations of $X$-$\sigma$ CIs obtained by $\chi^2_{\rm bound}(\delta_S(k^\star)) < X^2$ then provide point-wise constraints on the phase shifts at particular $k^\star$.
Repeating this procedure for a range of $k^\star$ then leads to spectral-bound constraints on the function $\delta_S(k^\star)$ over intervals of interest.

\begin{figure}[tbp]
    \centering
    \includegraphics[width=\linewidth]{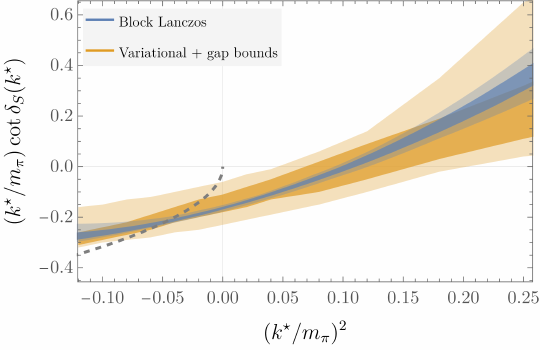}
    \caption{S-wave $k^\star \cot\delta_S$ constraints as functions of $(k^\star/m_\pi)^2$ from model-averaged spectral bounds at 68\% (darker orange) and 95\% (lighter orange) confidence, defined relative to the minimum of $\overline{\chi}^2_{\rm bound}$ at each ${k^\star}^2$, compared with the BMA of energy-estimator fits at $1\sigma$ (darker blue) and $2\sigma$ (lighter blue). The dashed line shows $-\sqrt{-{k^\star}^2}/m_\pi$, whose intersection with $k^\star\cot\delta_S/m_\pi$ below threshold locates the bound-state pole.}
    \label{fig:gap_phase_shifts}
\end{figure}

Results for spectral-bound constraints on $k^\star \cot \delta_S(k^\star)$ for the H-dibaryon channel are shown in \cref{fig:gap_phase_shifts}, together with the corresponding BMA results from energy estimators.
The spectral-bound CIs at each ${k^\star}^2$ are defined relative to the minimum of $\overline{\chi}^2_{\rm bound}$ at that ${k^\star}^2$, as for $B_H/M_B$ above.
The energy-estimator band overlaps the spectral-bound 68\% band and lies within its 95\% band at every ${k^\star}^2$ sampled.
The 68\% spectral-bound band is 2--4 times wider than the energy-estimator band below threshold and 5--6 times wider above threshold.
Both bands cross the bound-state condition $k^\star \cot\delta_S = -\sqrt{-{k^\star}^2}$ near $(k^\star/m_\pi)^2 \approx -0.04$, corresponding to $\kappa/M_B \approx 0.1$ and $B_H/M_B \approx 0.01$.

\section{Conclusions}\label{sec:conclusions}

This work presents a lattice QCD study of the H-dibaryon at the \SUF-symmetric point with $m_\pi/M_N~=~1/2$, using 11 gauge-field ensembles that span lattice spacings $a \approx 0.077$--$0.15$~fm and spatial extents of $\approx 2.4$--7.2~fm. %
Correlator matrices were computed from sparsened timeslice-to-all quark propagators using plane-wave dibaryon interpolating operators with up to six relative-momentum shells, in the rest frame and in three boosted frames.
Block-Lanczos methods provide both energy estimators and two-sided spectral bounds, combining variational upper bounds with gap lower bounds, for 67 finite-volume energy levels within the ERE radius of convergence in the rest-frame $A_1^+$, $E^+$, and $T_2^+$ irreps and the boosted-frame $A_1$ irreps.
Multi-ensemble quantization-condition analyses including S-wave and D-wave scattering amplitudes, finite-volume S--D mixing in boosted frames, and nuisance parameters describing discretization and quark-mass-mistuning effects give a Bayesian model-averaged energy-estimator result $B_H/M_B = 0.0127(11)(1)$.

Spectral bounds that do not rely on $N$-state saturation assumptions are required to obtain robust QCD constraints on the H-dibaryon binding energy that do not depend on interpolating-operator choices.
Our spectral-bound results provide rigorous constraints on the H-dibaryon binding energy in QCD with $m_{\pi} / M_N = 0.5$ under the no-missing-states assumption that at most one additional (e.g.~bound or resonant) state beyond the non-interacting state count exists within the ERE radius of convergence.
Spectral bounds averaged over a range of models for ERE truncations and discretization effects  constrain $B_H/M_B \in [0.004, 0.017]$ at 68\% confidence and exclude the no-bound-state scenario at 99\% confidence at these quark masses.
These bounds not only provide meaningful two-sided constraints \emph{a priori}, but the 68\% confidence interval consistent with our LQCD spectral-bound results is actually smaller than the spread between previous predictions without systematic control of excited-state and discretization effects~\cite{Inoue:2011ai,NPLQCD:2012mex,Francis:2018qch}.

The importance of systematically controlling discretization effects in multi-hadron spectroscopy calculations is highlighted in this work.
Estimators for rest-frame ground-state FV energy shifts extrapolated to infinite volume, but left at finite lattice spacing, vary by more than a factor of two over the range of lattice spacings explored here.
Models that do not include explicit discretization effects cannot achieve acceptable $\chi^2/N_{\rm dof}$ in fits to energy estimators.
Further, spectral-bound constraints are already sufficient to exclude models without explicit discretization effects with overwhelming confidence, for which $\chi^2_{\rm bound} \gtrsim 50$.
A weaker preference is found for models in which $O(a^2)$ effects act additively to $\Delta E_n$ rather than on the ERE parameters entering continuum quantization conditions; the latter are infeasible according to spectral bounds at 80\% confidence with the marginally feasible parameter space involving D-wave scattering lengths and/or discretization effects that are even larger than their (unnaturally large) S-wave counterparts.

Fits to energy estimators including discretization effects further show a preference for a $O(a^2 [k_n^\star]^2)$ functional form, where $k_n^\star \approx \sqrt{ M_B \Delta E_n}$ is the relative momentum derived from each FV energy shift.
This preference suggests a high degree of cancellation between one-body and two-body lattice artifacts on $\Delta E_n$, such that momentum-dependent effects provide the dominant contributions to discretization effects on FV energy shifts.
We conjecture that this cancellation could apply to other multi-hadron systems, at which point the parametric scaling $O(a^2 [k_n^\star]^2)$ provides a convenient way to roughly estimate discretization effects in single-ensemble calculations of multi-hadron systems.
Note however that the results of Refs.~\cite{Green:2021qol,Green:2025rel} indicate that the overall size of lattice artifacts, and likely the degree of $O(a^2 \Lambda_{\rm QCD}^2)$ cancellation between one- and two-hadron energies, can depend significantly on the form of the bare lattice action.
Further, spectral-bound feasibility does not significantly favor $O(a^2 [k_n^\star]^2)$ over other parametric forms for discretization effects acting additively on $\Delta E_n$.  
Predictions for multi-hadron interactions with fully quantified systematic uncertainties require explicit determination of discretization effects, averaging over nuisance-parameter models, and continuum extrapolation. 

The same techniques used here to make robust QCD predictions for the H-dibaryon binding energy with $m_\pi / M_N = 0.5$, namely continuum extrapolations of parameterized scattering amplitudes and discretization effects constrained by variational and Lanczos gap bounds, can be applied identically to other LQCD correlator matrices in order to constrain other hadronic scattering amplitudes at other quark masses.
Spectral-bound constraints are not limited to binding energies: the same $\chi^2_{\rm bound}$ profile scans used here to constrain $B_H / M_B$ can be applied to other parameters such as $a_S m_\pi$ or even $k \cot \delta(k)$ over specified $k$ ranges.
The widths of spectral-bound constraints, though a few times larger than the statistical uncertainties of energy estimators, will continue to shrink with increased statistics as long as residual-norm-squares $B$ are consistent with zero.\footnote{Extensive finite- and infinite-statistics studies of solvable lattice field theories and very high-statistics LQCD results in Ref.~\cite{Detmold:2026vjx} confirm that $B \sim e^{-2t \sqrt{a(E_1-E_0)}}$ at infinite statistics while $B \sim N^{-1/2} \gg e^{-2t \sqrt{a(E_1-E_0)}}$ at asymptotically large but finite statistics, which indicates that practical LQCD calculations will have noise-dominated spectral bounds for the foreseeable future. }
Spectral bounds therefore provide a systematically improvable path towards constraining hadronic scattering amplitudes from QCD at physical quark masses that does not rely on assuming that excited-state effects are small and is only limited by the computational cost of achieving a target precision.

\begin{acknowledgments}

We are grateful to Zohreh Davoudi and Assumpta Parre\~no for extensive discussions. We further thank Aida El-Khadra and Luka Jevsenak for helpful comments and discussions.
The software packages \texttt{Chroma}~\cite{Edwards:2004sx}, \texttt{qc}~\cite{qc}, \texttt{QDP-JIT}~\cite{Winter:2014dka}, \texttt{QPhiX} \cite{qphix}, and \texttt{QUDA}~\cite{Clark:2009wm,Babich:2010mu} were used to generate gauge-field configurations and compute quark propagators, and \texttt{mhi}~\cite{Detmold:2024ifm} was used to construct the little-group irrep projections of two-baryon interpolating operators.

WD, YF, PES and RJP are supported in part by the U.S. Department of Energy, Office of Science under grant Contract Number DE-SC0011090 and by the SciDAC5 award DE-SC0023116.
PES is additionally supported by the U.S. DOE Early Career Award DE-SC0021006 and by Simons Foundation grant 994314 (Simons Collaboration on Confinement and QCD Strings).
MI is partially supported by the Quantum Science Center (QSC), a National Quantum Information Science Research Center of the U.S. Department of Energy. JH acknowledges support by the Deutsche 
Forschungsgemeinschaft (DFG, German Research Foundation) through the 
CRC-TR 211 ``Strong-interaction matter under extreme conditions'' -- 
project number 315477589-TRR 211.
AVG is supported by the National Science Foundation under Grant No.~PHY-2402275.
We thank the Institute for Nuclear Theory at the University of Washington for its kind hospitality and stimulating research environment. This research was supported in part by the INT's U.S. Department of Energy grant No.\ DE-FG02-00ER41132.
This document was prepared using the resources of the Fermi National Accelerator Laboratory (Fermilab), a U.S. Department of Energy, Office of Science, Office of High Energy Physics HEP User Facility. Fermilab is managed by Fermi Forward Discovery Group, LLC, acting under Contract No.~89243024CSC000002.
This material is based upon work supported by the U.S. Department of Energy, Office of Science, Office of Advanced Scientific Computing Research, as part of the Genesis Mission, under the American Science Cloud Award Numbers DE-SCL0000151, DE-SCL0000152.

This research used resources of the 
National Energy Research Scientific Computing Center (NERSC), a Department of Energy Office of Science User Facility using NERSC award NP-ERCAPm747. 
We acknowledge EuroHPC JU for awarding the project ID EHPC-REG-2023R03-082 access to LUMI at CSC, Finland. 
The research reported in this work made use of computing facilities of the USQCD Collaboration, which are funded by the Office of Science of the U.S. Department of Energy.

{\bf AI Usage:} %
Substantive contributions to contraction code optimization, quantization-condition root-finding code optimization,  and development of statistical methods for analyzing collections of stochastic two-sided bounds were made by Anthropic Claude Fable 5.1, Opus 4.7, 4.8, 5, and 5.5, and Sonnet 4.7, as well as OpenAI ChatGPT Sol 5.6.
\end{acknowledgments}

{\bf Data:} %
Binned correlator matrices for all one- and two-hadron systems analyzed, as well as bootstrap-level results for energy estimators and variational/gap bounds, are available at https://doi.org/10.5281/zenodo.24791340.

\appendix

\section{H-dibaryon flavor tensor}
\label{app:su3flavor_irrep}

Previous studies of the H-dibaryon~\cite{Francis:2018qch,Green:2021qol} have used a set of single-baryon operators with the sign convention from  de Swart~\cite{RevModPhys.35.916} (defined in Ref.~\cite{Inoue:2010hs}). Here, the Savage--Wise sign convention~\cite{Savage:1995kv, NPLQCD:2012mex, Wagman:2017tmp} is used with the following octet-baryon matrix,
\begin{equation}
    \mathbf{8}_{\text{MA}}=\begin{pmatrix} 
    \frac{\Sigma^0}{\sqrt{2}}+\frac{\Lambda}{\sqrt{6}}  & \Sigma^+ & p \\
    \Sigma^- & -\frac{\Sigma^0}{\sqrt{2}}+\frac{\Lambda}{\sqrt{6}} & n \\
    \Xi^- & \Xi^0 & -\sqrt{\frac{2}{3}}\Lambda
    \end{pmatrix}\ .
\end{equation}
The $\mathbf{8}_{\text{MA}}$ octet baryon representation can be found from the $\mathbf{3}\otimes\mathbf{3}\otimes\mathbf{3} =(\mathbf{6}\oplus\overline{\mathbf{3}})\otimes \mathbf{3}=(\mathbf{10}\oplus \mathbf{8}_{{\rm MS}})\oplus(\mathbf{8}_{{\rm MA}} \oplus\mathbf{1})$ decomposition. With $\mathbf{3}_i=( u \ d \ s )^T_i$ and $\overline{\mathbf{3}}^i=\frac{1}{\sqrt{2}}\epsilon^{ijk}\mathbf{3}_j\mathbf{3}_k=( [ds] \ [su] \ [ud] )_i$, using $[ab]=(ab-ba)/\sqrt{2}$,
\begin{align}
    \mathbf{1}\oplus\mathbf{8}_{\text{MA}} & = \overline{\mathbf{3}}\otimes\mathbf{3} = \begin{pmatrix} [ds] & [su] & [ud] \end{pmatrix}\otimes \begin{pmatrix}
        u \\ d \\ s
    \end{pmatrix}\nonumber \\
    &  = \begin{pmatrix} 
    [ds]u  & [su]u & [ud]u \\
    [ds]d  & [su]d & [ud]d \\
    [ds]s  & [su]s & [ud]s
    \end{pmatrix} .
\end{align}
Comparing both matrices, each baryon wavefunction is identified as
\begin{align}
    & p =[ud]u, \qquad n = [ud]d , \nonumber \\ 
    &\Lambda = \frac{1}{\sqrt{6}}([ds]u+[su]d-2[ud]s) , \nonumber \\
    &\Sigma^+=[su]u , \quad  \Sigma^0 = \frac{1}{\sqrt{2}}([ds]u-[su]d), \quad \Sigma^- = [ds]d , \nonumber\\
    &\Xi^0 =[su]s , \qquad    \Xi^- = [ds]s  .
\label{eq:baryonflavour}
\end{align}

Two-baryon operators built from these octet baryons arise in the decomposition
\begin{equation}
    \mathbf{8}_{{\rm MA}}\otimes \mathbf{8}_{{\rm MA}} = \mathbf{1} \oplus \mathbf{8}_{{\rm S}} \oplus \mathbf{8}_{{\rm A}} \oplus \mathbf{10}\oplus \overline{\mathbf{10}}\oplus \mathbf{27}.
\end{equation}
Since the $\mathbf{1}$, $\mathbf{8}_{{\rm S}}$, $\mathbf{27}$ irreps are flavor symmetric, they combine with space-spin wavefunctions that are antisymmetric under baryon exchange (spin $J=0$ for exchange-symmetric spatial wavefunctions such as S waves), while the $\mathbf{8}_{{\rm A}}$, $\mathbf{10}$, and $\overline{\mathbf{10}}$ irreps combine with exchange-symmetric space-spin wavefunctions (spin $J=1$ for exchange-symmetric spatial wavefunctions).

For the strangeness $S=-2$, flavor-symmetric channels relevant for the H-dibaryon, the flavor-symmetric two-baryon operators in the baryon basis are 
\begin{align}
    & \mathcal{O}_1=\frac{1}{2}\left[\Lambda \Sigma^0+\Sigma^0\Lambda  \right], &
    & \mathcal{O}_2=\sqrt{2}\Lambda\Lambda, \nonumber \\
    &\mathcal{O}_3=\sqrt{2}\Sigma^0\Sigma^0, &
    &\mathcal{O}_4=\frac{1}{2}\left[\Sigma^+\Sigma^- + \Sigma^-\Sigma^+ \right], \nonumber\\
    &\mathcal{O}_5=\frac{1}{2}\left[\Xi^- p + p \Xi^- \right], &
    &\mathcal{O}_6=\frac{1}{2}\left[\Xi^0 n + n \Xi^0 \right], 
\end{align}
where $B_1 B_2$ with $B_1 \neq B_2$ denotes the two-baryon operator $D^{B_1B_2}$ of the main text, and $\Lambda\Lambda = D^{\Lambda\Lambda}/\sqrt{2}$ and $\Sigma^0\Sigma^0 = D^{\Sigma^0\Sigma^0}/\sqrt{2}$ denote Clebsch--Gordan normalized identical-baryon operators.
The additional baryon-exchange contraction present only for identical baryons makes the norms of $D^{\Lambda\Lambda}$ and $D^{\Sigma^0\Sigma^0}$ larger by a factor of $\sqrt{2}$ than those of the distinct-baryon operators, so that $\Lambda\Lambda$ and $\Sigma^0\Sigma^0$ have the same norm as $\mathcal{O}_1$, $\mathcal{O}_4$, $\mathcal{O}_5$, and $\mathcal{O}_6$.
The contraction code constructs every baryon-pair operator as the same unnormalized product $D^{B_1B_2}$, including for identical baryons, so that $\mathcal{O}_1,\ldots,\mathcal{O}_6$ are exactly the operators computed in the code and used in the main text, and the factors of $\sqrt{2}$ appear in the coefficients of the irrep operators below.

Linear combinations of these basis operators which project onto flavor-symmetric \SUF{} and isospin irreps are
\begin{align}
\mathcal{O}_{I=2}^\mathbf{27}&=-\sqrt{\tfrac{1}{2} \tfrac{2}{3}}\mathcal{O}_3+\sqrt{\tfrac{1}{3}}\mathcal{O}_4 \nonumber
\\
\mathcal{O}_{I=1}^\mathbf{27}&=-\sqrt{\tfrac{3}{5}}\mathcal{O}_1+\sqrt{\tfrac{1}{5}}\mathcal{O}_5-\sqrt{\tfrac{1}{5}}\mathcal{O}_6 \nonumber
\\
\mathcal{O}_{I=0}^\mathbf{27}&=-\sqrt{\tfrac{1}{2}\tfrac{27}{40}}\mathcal{O}_2-\sqrt{\tfrac{1}{2}\tfrac{1}{120}}\mathcal{O}_3 \nonumber
\\
&\quad -\sqrt{\tfrac{1}{60}}\mathcal{O}_4+\sqrt{\tfrac{3}{20}}\mathcal{O}_5+\sqrt{\tfrac{3}{20}}\mathcal{O}_6 \nonumber
\\
\mathcal{O}_{I=1}^\mathbf{8_S}&=\sqrt{\tfrac{2}{5}}\mathcal{O}_1+\sqrt{\tfrac{3}{10}}\mathcal{O}_5-\sqrt{\tfrac{3}{10}}\mathcal{O}_6 \nonumber
\\
\mathcal{O}_{I=0}^\mathbf{8_S}&=\sqrt{\tfrac{1}{2}\tfrac{1}{5}}\mathcal{O}_2-\sqrt{\tfrac{1}{2}\tfrac{1}{5}}\mathcal{O}_3-\sqrt{\tfrac{2}{5}}\mathcal{O}_4+\sqrt{\tfrac{1}{10}}\mathcal{O}_5+\sqrt{\tfrac{1}{10}}\mathcal{O}_6 \nonumber
\\
\mathcal{O}_{I=0}^\mathbf{1}&=\sqrt{\tfrac{1}{2}\tfrac{1}{8}}\mathcal{O}_2+\sqrt{\tfrac{1}{2}\tfrac{1}{8}}\mathcal{O}_3+\sqrt{\tfrac{1}{4}}\mathcal{O}_4+\sqrt{\tfrac{1}{4}}\mathcal{O}_5+\sqrt{\tfrac{1}{4}}\mathcal{O}_6
\end{align}

These two bases can be collected as
\begin{equation}
\vec O_{\mathrm{baryon}}
=
\bigl(
\mathcal{O}_1,\ldots,\mathcal{O}_6
\bigr)^T
\end{equation}
and
\begin{equation}
\vec O_{\mathrm{irrep}}
=
\bigl(
\mathcal{O}_{I=2}^\mathbf{27},
\mathcal{O}_{I=1}^\mathbf{27},
\mathcal{O}_{I=0}^\mathbf{27},
\mathcal{O}_{I=1}^\mathbf{8_S},
\mathcal{O}_{I=0}^\mathbf{8_S},
\mathcal{O}_{I=0}^\mathbf{1}
\bigr)^T,
\end{equation}
and the equations above define a linear transformation
\begin{equation}
\vec O_{\mathrm{irrep}} = T\,\vec O_{\mathrm{baryon}}.
\end{equation}
The singlet row of \(T\) gives the coefficients \(T^{\mathbf{1}}_{B_1B_2}\) used in the main text. With the present normalization conventions, \(T\) is invertible but not
orthonormal: since the baryon-pair operators have distinct flavor content, their matrix of inner products is diagonal, $N=\mathrm{diag}(1,2,2,1,1,1)$ up to an overall factor, and the irrep operators are orthonormal in the sense that $T N T^T = 1$.

Correlation function matrices can be built from these operators in the baryon basis
as
\begin{equation}
    G=\left\langle 
    \vec{\cal O}_{{\rm baryon}}
    \, \vec{\cal O}_{{\rm baryon}}^\dagger 
    \right\rangle,
\end{equation}
and in the irrep basis as
\begin{equation}
    C=\left\langle 
    \vec{\cal O}_{{\rm irrep}}\,
    \vec{\cal O}_{{\rm irrep}}^\dagger 
    \right\rangle.
\end{equation}

In the limit of exact \SUF{} symmetry, the irrep-basis correlator matrices must be diagonal and exhibit degeneracies between the different isospin multiplets,
\[
C= 
\mathrm{diag}\bigl(
C_{27},\;
C_{27},\;
C_{27},\;
C_{8_{{\rm S}}},\;
C_{8_{{\rm S}}},\;
C_{1}
\bigr).
\]
Consequently, the full $6\times 6$ baryon-basis correlator matrix only contains three independent entries.
These conventions were verified by computing the full $6\times 6$ matrix $G$ with the contraction code using both free-field and dynamical gauge-field configurations: in both cases all \SUF{} relations, including the vanishing of the off-diagonal elements of $C$ and the degeneracies between isospin multiplets, are satisfied to better than $10^{-8}$ once the factors of $\sqrt{2}$ in $\mathcal{O}_2$ and $\mathcal{O}_3$ are included, and are violated without them.
Algebraically, many different triples of baryon-basis matrix elements determine
\(\{C_{27},C_{8_{{\rm S}}},C_1\}\). The choice used in this work is
\begin{align}
C_{27} &= G_{11} + \frac{2}{\sqrt3} G_{16},\\
C_{8_{{\rm S}}} &= G_{11} - \sqrt3\, G_{16},\\
C_{1} &= 4 G_{66} - 3 G_{11} + \frac{2}{\sqrt3} G_{16},
\end{align}
which requires only the $\Lambda\Sigma^0$ and $\Xi^0 n$ two-baryon operators; in the \SUF-symmetric limit the $\Lambda$ and $\Sigma^0$ baryon blocks are obtained from the nucleon block as described in the main text, so these entries are no more expensive than the others.
Although $\mathcal{O}_1$ is pure $I=1$, $\mathcal{O}_6$ contains both $I=0$ and $I=1$ components, in particular $G_{66} = \tfrac{1}{4}C_1 + \tfrac{7}{20}C_{27} + \tfrac{2}{5}C_{8_{\rm S}}$; the $\mathbf{27}$ and $\mathbf{8}_{\rm S}$ contributions to $G_{66}$ are removed using $G_{11}$ and $G_{16}$, which relies on the degeneracy of the $I=0$ and $I=1$ members of each multiplet in the \SUF-symmetric limit. An equivalent choice that requires only the $\Sigma^0\Sigma^0$, $\Sigma^+\Sigma^-$, and $\Xi^- p$ operators is
\begin{align}
C_{27} &= G_{44} -G_{43},\\
C_{8_{{\rm S}}} &= G_{44} + \frac{2}{3} G_{43} - \frac{5}{3} G_{45},\\
C_{1} &= G_{44} + \frac{1}{3} G_{43} + \frac{8}{3} G_{45}.
\end{align}

The corresponding flavor-antisymmetric irrep operators are
\begin{align}
\hat{\cal{O}}_{I=1}^\mathbf{10}&=\sqrt{\frac{1}{6}}\hat{\cal{O}}_4 +\sqrt{\frac{1}{2}}\hat{\cal{O}}_1+\sqrt{\frac{1}{6}}\hat{\cal{O}}_5-\sqrt{\frac{1}{6}}\hat{\cal{O}}_6 \nonumber
\\
\hat{\cal{O}}_{I=1}^{\overline{\mathbf{10}}}&=\sqrt{\frac{1}{6}}\hat{\cal{O}}_4 -\sqrt{\frac{1}{2}}\hat{\cal{O}}_1+\sqrt{\frac{1}{6}}\hat{\cal{O}}_5-\sqrt{\frac{1}{6}}\hat{\cal{O}}_6 \nonumber
\\
\hat{\cal{O}}_{I=1}^\mathbf{8_A}&=-\sqrt{\frac{2}{3}}\hat{\cal{O}}_4 +\sqrt{\frac{1}{6}}\hat{\cal{O}}_5-\sqrt{\frac{1}{6}}\hat{\cal{O}}_6 \nonumber
\\
\hat{\cal{O}}_{I=0}^\mathbf{8_A}&=\sqrt{\frac{1}{2}}\hat{\cal{O}}_5+\sqrt{\frac{1}{2}}\hat{\cal{O}}_6
\end{align}
where the flavor-antisymmetric baryon-basis operators are
\begin{align}
&\hat{\cal{O}}_1=\frac{1}{2}\left[\Lambda \Sigma^0 - \Sigma^0\Lambda  \right], &
&\hat{\cal{O}}_4=\frac{1}{2}\left[\Sigma^+\Sigma^- - \Sigma^-\Sigma^+ \right],
\\
&\hat{\cal{O}}_5=\frac{1}{2}\left[\Xi^- p - p \Xi^- \right], &
&\hat{\cal{O}}_6=\frac{1}{2}\left[\Xi^0 n - n \Xi^0 \right]. \nonumber
\end{align}
Defining flavor- and irrep-basis correlator matrices, $\hat{G}$ and $\hat{C}$,  analogously to the flavor-symmetric sector, one choice for extracting the three independent quantities in the flavor-antisymmetric sector is
\begin{align}
\hat C_{8_{{\rm A}}} &= \hat G_{44}-\hat G_{45},\\
\hat C_{10} &= \hat G_{44}+2\,\hat G_{45}+\sqrt{3}\,\hat G_{14},\\
\hat C_{\overline{10}} &= \hat G_{44}+2\,\hat G_{45}-\sqrt{3}\,\hat G_{14}.
\end{align}

In what follows, the focus will be on the flavor $\mathbf{1}$ channel containing the H-dibaryon with the other channels left for future work.

\section{Contraction code CPU and GPU optimization}\label{app:code}

The following performance optimizations substantially accelerated baryon-block construction:
\begin{itemize}
    \item The product of two quark propagators from every source point $\bm{y}$ to every sink point $\bm{x}$ on timeslice $t$ can be precomputed and color-contracted at both ends
    \begin{equation}
        \epsilon^{ijk} \epsilon^{lmn} S_{il}^{\alpha\beta}(\bm{x},t;\bm{y},0)\, S_{jm}^{\gamma\delta}(\bm{x},t;\bm{y},0)
    \end{equation}
    at $O(V_{\mathcal{S}}^2)$ cost, leaving an object with two free color indices and four free spin indices.  This is essentially free compared to the $O(V_{\mathcal{S}}^3)$ block construction cost and reduces the latter cost by a factor of $N_c$ (and the cost of the first multiplication).
    Bilocal blocks are constructed after these products are formed and are therefore rank-two rather than rank-three color tensors, reducing the number of explicit color sums in bilocal block products.
  \item Bilocal blocks are only computed for one source quark field $q \in \{1,2,3\}$. Blocks with other $q$ are obtained by  permuting its spin indices and including signs from fermion anticommutativity.  Local blocks are obtained by setting $\bm{x}_1 = \bm{x}_2$ and contracting the sink color indices within the block so that terms involving two local blocks do not require color summations.
    \item The entire set of momenta needed for each block is computed via fast Fourier transform using the FFTW library \cite{fftw}. %
    \item On CPUs, the most computationally demanding step of the block construction was hand-vectorized with AVX intrinsics to improve performance on the x86 CPUs where the contraction code was run. %
\end{itemize}

In addition to the aforementioned CPU optimizations the contraction code was also ported to GPUs using CUDA \cite{cuda}. To this end, several GPU-specific optimizations were introduced:

\begin{itemize}
    \item  The projection of the nonlocal blocks onto source momenta is performed using either a batched matrix multiplication with cuBLAS or  a fast Fourier transform using cuFFT. The former runs on FP64 tensor cores if available. The faster of the two methods is chosen dynamically at runtime. The momentum projection of the local blocks as well as the projection of the two-baryon correlation functions to definite sink momenta are performed with cuFFT. The momentum-projected local blocks are re-used to construct single-baryon correlation functions on the GPU. 
    \item To obtain the two-baryon correlation functions, the color-contracted block products are computed once per thread block and stored in shared memory. The spin and flavor components of the two-baryon correlation functions are then distributed over warps. Each lane contracts a subset of the nonzero sink spin weights with the sink spin components of the block products. The full sum is obtained by combining the partial sums of these lanes using warp-shuffle reductions. Spin indices of local block products are contracted with local sink weights in the same way.
\end{itemize}
Because the NVIDIA A100 GPUs the code was run on have only 40 GB of device memory, chunking over spatial sink positions was used in practice for $12^3$ sparse grids. %
GPU runs for ensembles with smaller sparse grids used a single chunk.

\section{Lanczos and GEVP ground-state energy plots}\label{app:tmax}

\begin{figure*}[tp]
    \centering
    \includegraphics[width=\textwidth]{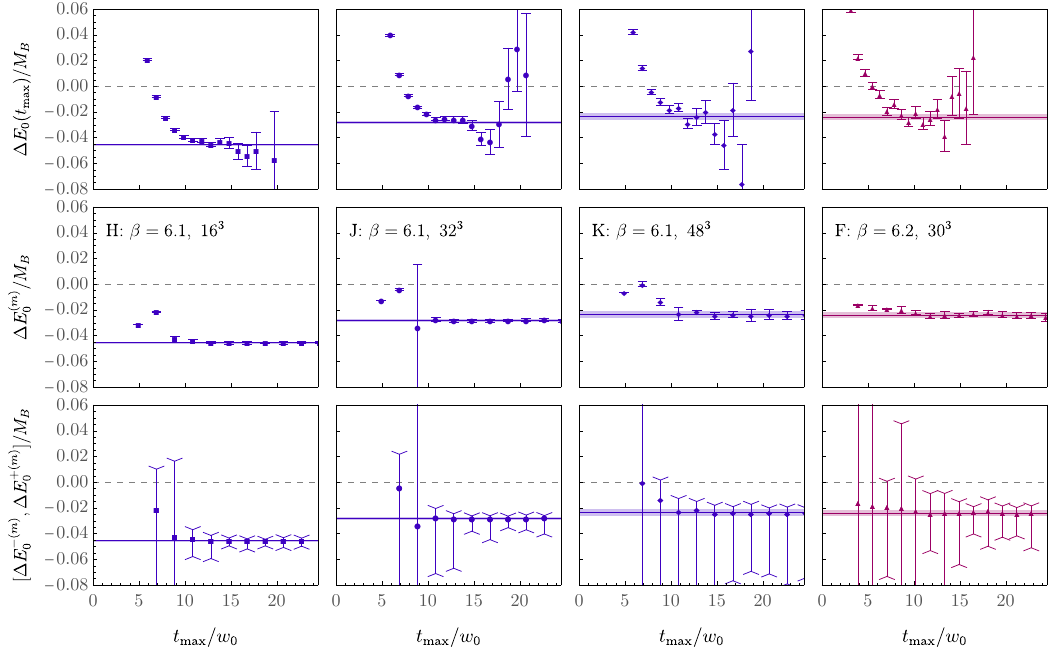}
    \caption{As in \cref{fig:convergence} for Ensembles H, J, K, and F.}
    \label{fig:convergence_HJKF}
\end{figure*}

\begin{figure*}[tp]
    \centering
    \includegraphics[width=0.771\textwidth]{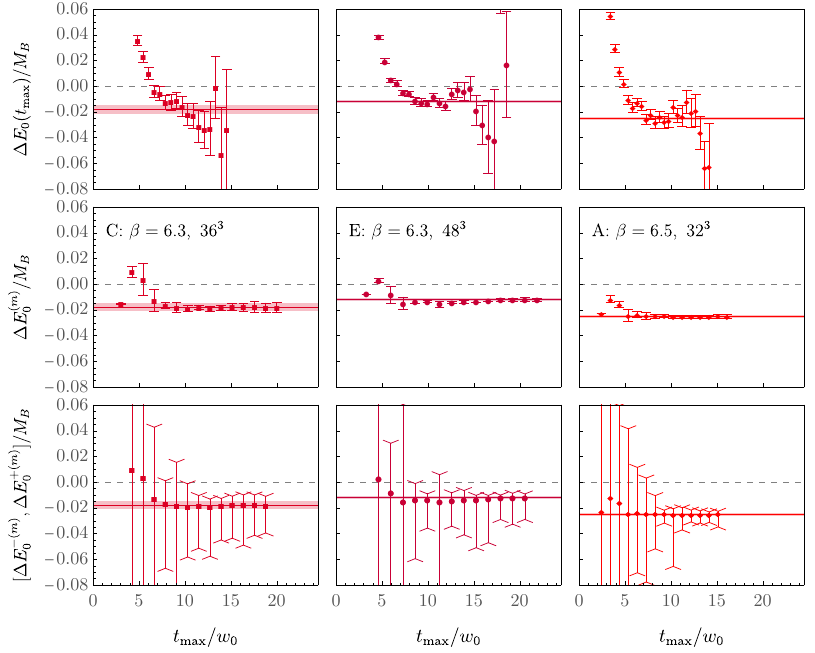}
    \caption{As in \cref{fig:convergence} for Ensembles C, E, and A.}
    \label{fig:convergence_CEA}
\end{figure*}

\Cref{fig:convergence_HJKF,fig:convergence_CEA} show the analogs of \cref{fig:convergence} for the remaining seven ensembles, ordered from coarsest to finest lattice spacing.
The large-$m$-averaged block-Lanczos ground-state energy estimators shown as bands are constructed in the same way for all ensembles.

\section{Proof of $\chi^2_{d=1}$ coverage for spectral bounds}\label{app:Wilks}

An essential ingredient for proving that standard one-dimensional $\chi^2$ coverage intervals apply to $\chi^2_{\rm bound}(\theta)$ is that the active set $\mathcal{A}$ is locally constant, that is the same active set applies within a neighborhood about all points except a set of measure zero (the active-set boundaries, discussed further below). 
The reason the active set is locally constant is that the KKT conditions guarantee that $\chi^2_{\rm bound}(\theta)$ is a continuous, differentiable, and piecewise-second-differentiable function of $\theta$.
Continuity follows because the $z$-scores  $z^i(\bm{x}(\theta_1,\ldots,\theta_{N_p}))$ are continuous functions of the parameters for any continuous fit function $\bm{x}(\theta_1,\ldots,\theta_{N_p})$, and the KKT dual variables are therefore continuous functions of the parameters by \cref{eq:lambda_A}.
This is sufficient to establish that the active set is locally constant: the KKT conditions that determine $\mathcal{A}$, dual feasibility $\lambda_i > 0$ for $i \in \mathcal{A}$ with $\lambda_i$ given by \cref{eq:lambda_A}, and strict primal feasibility $g^j(\bm{\eta}^*) < 0$ for $j \notin \mathcal{A}$ with $\bm{\eta}^*$ given by \cref{eq:eta_lambda_min}, are strict inequalities on functions that are linear in $z^i$ for $i \in \mathcal{A}$ and therefore continuous in the parameters; they continue to hold in a neighborhood of any point at which none of them is saturated, and active-set boundaries are the points where one becomes an equality.
For a particular point $\theta'$, denote the active set relevant for the nuisance-parameter minimum defining $\chi^2_{\rm bound}(\theta')$ by $\mathcal{A}(\theta')$ and
a neighborhood of $\theta'$ with radius $\epsilon$ by
\begin{equation}
    U_{\epsilon}(\theta') = \{ \theta \ : \ |\theta-\theta'| < \epsilon\}.
\end{equation}
Local constancy of the active set implies there is some $\epsilon > 0$ for which
\begin{equation}\label{eq:prof_min}
  \chi^2_{\rm bound}(\theta) = \min_{\theta_2,\ldots,\theta_{N_p}}  \sum_{i,j\in \mathcal{A}(\theta')} z^i [\mathcal{R}_{\mathcal{A}(\theta')\mathcal{A}(\theta')}]^{-1}_{ij} z^j,
\end{equation}
holds for all $\theta \in U_{\epsilon}(\theta')$,
where the parameter dependence of $z^i(\bm{x}(\theta_1,\ldots,\theta_{N_p}))$ is suppressed for brevity.

The first step in proving an analog of Wilks' theorem for LQCD spectroscopy with two-sided bounds is establishing the behavior of the $N \rightarrow \infty$ limit.  
The nonparametric probit-bootstrap copula construction above does not add any essential complication; by the nonparametric central limit theorem~\cite{vanderVaart:2011} 
\begin{equation}\label{eq:z_clt}
    \lim_{N\rightarrow \infty} \sqrt{N} \left[ z^{i,N}_{\pm}(\bm{x}) - z^{i,\infty}_{\pm}(\bm{x}) \right]
\end{equation}
approaches a Gaussian distribution with zero mean and covariance given by the $N\rightarrow \infty$ limit of $\mathcal{R}$, where $z^{i,N}_{\pm}$ explicitly denotes a finite-statistics $z$-score estimator with sample size $N$, $z^{i,\infty}_{\pm}$ denotes its infinite-statistics counterpart, and the parameter dependence of $\bm{x}(\theta_1,\ldots,\theta_{N_p})$ is suppressed for brevity.
This simply encodes the fact that bootstrap-median estimators $x_{i\pm}^{(b)}$ for the boundaries of each variational/gap-bound interval converge to their infinite-statistics counterparts\footnote{The finite widths of spectral bounds in the $N\rightarrow \infty$ limit arises because $E_n^{(m)}$ is strictly greater than $E_n$ for finite $m$ and the residual-norm-squares $B_n^{(m)}$ are non-zero for finite $m$. See Ref.~\cite{Detmold:2026vjx} for discussion and concrete examples of infinite-statistics two-sided bounds arising from finite-$m$ truncations effects in solvable models. } $x_{i\pm}^\infty$ up to $O(N^{-1/2})$ corrections.
In the infinite-statistics limit, the bootstrap half-widths entering the denominator of $z^{i,N}_{\pm}$ vanish as $N^{-1/2}$.
Therefore any $X$-$\sigma$ confidence interval with finite $X$, corresponding to $z^{i,N}_{\pm} \leq X$, shrinks in the $N\rightarrow \infty$ limit to a union of neighborhoods of width $\propto N^{-1/2}$ about the points on the boundaries of the feasible region, assuming it is non-empty.

If there is no strictly feasible $\theta$ satisfying $\chi^2_{\rm bound}(\theta) = 0$ at infinite statistics, then there will be one or more global minima where $\chi^2_{\rm bound}(\theta)$ has finite curvature.
With an empty feasible region, finite $z$-score intervals concentrate to regions of width $N^{-1/2}$ about these point-like minima. 
Wilks' theorem for unconstrained variables can be applied directly to \cref{eq:prof_min} using the active set relevant for each point-like minimum. 
In this case, the only important feature of the constrained problem is that local constancy of the active set implies that \cref{eq:prof_min} is applicable in a neighborhood of radius $\epsilon > 0$ that can be defined at infinite statistics and is therefore asymptotically larger than the region of width $N^{-1/2}$ relevant for finite coverage intervals.
Therefore, the remainder of this section considers the other case where the feasible region is non-empty and therefore $\Delta \chi^2_{\rm bound}(\theta)$ reduces to $\chi^2_{\rm bound}(\theta)$.

A complication that arises in this case is that the infinite-statistics feasible region could include multiple finite-width intervals, even for a one-parameter $\Delta \chi^2_{\rm bound}(\theta)$ with nuisance parameters profiled out, rather than collapsing to a point.
The region of feasible $\theta$ generically has boundaries wherever the profiled test statistic crosses an active-set boundary from $|\mathcal{A}| = 0$ to $|\mathcal{A}| > 0$.
However, confidence intervals can still be simply obtained as unions of (all connected intervals of) the feasible region and the $\Delta \chi^2_{\rm bound}(\theta) \leq X^2$ confidence intervals associated with regions of width $O(N^{-1/2})$ outside each feasible-region boundary.

Active-set boundary points such as the boundary of the feasible region are special points where $\Delta \chi^2_{\rm bound}(\theta)$ genuinely obeys $\overline{\chi}^2$-mixture statistics rather than following a one-dimensional $\chi^2$ distribution.
To see this, consider a boundary point between $|\mathcal{A}(\theta)|=0$ and $|\mathcal{A}(\theta)|=1$.
Fluctuations that move $\theta$ from the boundary point to the $|\mathcal{A}(\theta)|=1$ region lead to non-zero $z$-scores with likelihoods related to a one-dimensional $\chi^2$ distribution, while fluctuations into the $|\mathcal{A}(\theta)|=0$ region have uniform likelihood.
On a boundary point, fluctuations in either direction are equally likely and $\Delta \chi^2_{\rm bound}(\theta)$ is therefore distributed as an equal-weight mixture of a uniform and a one-dimensional $\chi^2$ random variable.

The key simplification for analysis of finite-width coverage intervals is that the $\theta$ relevant for describing $\Delta \chi^2_{\rm bound}(\theta) \leq X^2$ coverage intervals are guaranteed by continuity of $\chi^2_{\rm bound}(\theta)$ to be interior points not on the boundary of the feasible region.
For all $X > 0$ of interest, define the coverage interval endpoints $\{ \theta_X \}$ from the level set $\Delta \chi^2_{\rm bound}(\theta_X) = X^2$.
Denote the active set relevant for the nuisance-parameter minimum defining $\Delta \chi^2_{\rm bound}(\theta_X)$ for a given endpoint $\theta_X$ by $\mathcal{A}(\theta_X)$.
Local constancy of the active set then implies that \cref{eq:prof_min} with $\theta'$ replaced by $\theta_X$ is applicable in some neighborhood of the $X$-$\sigma$ coverage-interval boundary.
The size of this smooth neighborhood is bounded by the distance to the active-set boundary, which shrinks as $N^{-1/2}$ in the large-$N$ limit.
Within this neighborhood it is therefore permissible to Taylor expand $\Delta \chi^2_{\rm bound}(\theta)$ in $\theta-\theta_X$ and neglect subleading powers as $N^{-1/2}$ suppressed, as detailed below.

If the radius of convergence is set by the edge of the feasible region, then the entire region responsible for defining the likelihood contribution of this interval can be described by the Taylor-expanded likelihood for this neighborhood.
If multiple active-set boundaries are crossed between $\theta_X$ and the edge of the feasible region, then separate active sets must be constructed in order to define coordinate representations of $\chi^2_{\rm bound}(\theta)$ through \cref{eq:prof_min} for each interval between $\theta_X$ and the feasible region.
Denoting these boundaries as $\theta_X^{(1)}$, \dots, $\theta_X^{(N_A)}$ with $\theta_X^{(N_A)}$ the boundary of the active set containing $\theta_X$, the total coverage probability can be expressed as a sum of integrals
\begin{equation}\label{eq:CI_formal}
  \begin{split}
    \mathcal{P}(\Delta \chi^2_{\rm bound}(\theta) \leq X^2) &= \int_{\theta_F}^{\theta_X} d\theta \mathcal{P}_{\rm bound}(\theta) \\
    &= \sum_{I=1}^{N_A-1} \int_{\theta_X^{(I)}}^{\theta^{(I+1)}} d\theta \mathcal{P}_{\rm bound}(\theta),
  \end{split}
\end{equation}
Here, the integral endpoint ordering explicitly assumes $\theta > \theta_F$ is above an upper boundary of the feasible region; the opposite case is simply obtained by reversing the integral ordering.
Within each region $\theta_X^{(I)} < \theta < \theta_X^{(I+1)}$, differences between $\chi^2_{\rm bound}(\theta)$ and the active-set boundaries can be Taylor expanded using the active set $\mathcal{A}_I$.

To account for the nuisance-parameter minimization in \cref{eq:prof_min}, it is convenient to introduce an additional Lagrange multiplier $\Lambda$ to the KKT dual objective defined in \cref{eq:KKT_dual} so that $\bm{\theta} = (\theta_1,\ldots,\theta_{N_p})$ is an unconstrained minimization variable with the Lagrange multiplier term $\Lambda ( \theta_1 - \theta)$ enforcing the profile constraint,
\begin{equation}\label{eq:KKT_dual_prof}
  \begin{split}
    \mathcal{L}_{\theta}(\bm{\eta}, \bm{\lambda}, \bm{\theta}, \Lambda) 
    &= \Lambda (\theta_1 - \theta) + f(\bm{\eta}) + \sum_{i = 1}^{2K} \lambda_i g^i(\bm{\eta},\bm{\theta}),
\end{split}
\end{equation}
where the spectral-bound constraints already discussed in \cref{sec:KKT}, $g^i_{\pm}(\bm{\eta},\bm{\theta}) = \mp [\eta^i_{\pm} - z^i_{\pm}(\bm{\theta})]$, are defined here in terms of parametrized $z$-scores $z^i(\bm{\theta}) \equiv z^i(\bm{x}(\theta_1,\ldots,\theta_{N_p}))$.
The KKT stationarity condition $\partial_{\eta^i} \mathcal{L}_\theta = 0$ shows that $\eta^*_i$ is given by \cref{eq:eta_lambda_min} and $\lambda_i$ is given by \cref{eq:lambda_A} without modification from the profile constraint.
The objective at the minimum defined by the spectral-bound constraints is therefore
\begin{equation}
  \mathcal{L}_{\theta}(\bm{\eta}^*, \bm{\lambda}, \bm{\theta}, \Lambda) = \Lambda (\theta_1 - \theta) + \sum_{i,j \in \mathcal{A}_I} z^i(\bm{\theta}) [\mathcal{R}_{\mathcal{A}_I\mathcal{A}_I}]^{-1}_{ij} z^j(\bm{\theta}).
\end{equation}
Analogous conditions can be applied to the fit variables $\bm{\theta}$. The KKT stationarity condition $\partial_{\theta_p} \mathcal{L}_\theta = 0$ gives
\begin{equation}\label{eq:stationary_prof}
  \begin{split}
    0 &= \Lambda \delta_{p1} - 2 \sum_{i,j \in \mathcal{A}_I}  J_{pi}^{(I)}  [\mathcal{R}_{\mathcal{A}_I\mathcal{A}_I}]^{-1}_{ij} z^j(\bm{\theta}) ,
  \end{split}
\end{equation}
where the Jacobian matrix $J$ has elements
\begin{equation}
  J_{pi} = \frac{\partial z^i}{\partial \theta_p},
\end{equation}
and $J^{(I)}$ denotes the restriction of $J$ to the active $z$-scores in $\mathcal{A}_I$.
Within this neighborhood, the $z^i(\bm{\theta})$ have the Taylor expansion $z^i(\bm{\theta}) = z^i(\bm{\theta}_X^{(I)}) + \delta z^i(\bm{\theta})$ where
\begin{equation}\label{eq:taylor_z}
  \begin{split}
    \delta z^i(\bm{\theta}) &\equiv z^i(\bm{\theta}) - z^i(\bm{\theta}_X^{(I)}) \\
    &= \sum_p J^{(I)T}_{ip}(\theta_p - \theta_p^{(I)}) + \cdots,
  \end{split}
\end{equation}
where ellipses denote higher-order fluctuations that are suppressed by $N^{-1/2}$ in the large-$N$ limit where the widths of each interval collapse towards zero.
Here $\theta_{X1}^{(I)} \equiv \theta_X^{(I)}$ is the lower boundary of the active-set region (approached from its interior) and $\theta_{Xp}^{(I)}$ denotes the nuisance-parameter values $\theta_p = \theta_{Xp}^{(I)}$ minimizing $\chi^2_{\rm bound}(\theta_X^{(I)},\theta_2,\ldots,\theta_{N_p})$.

This $z$-score Taylor expansion can be combined with the KKT stationarity condition to compute Taylor expansions for the optimal nuisance parameters and the optimal Lagrange multiplier $\Lambda$ enforcing the profile constraint $\theta_1 = \theta$.
Inserting \cref{eq:taylor_z} into \cref{eq:stationary_prof} gives
\begin{equation}\label{eq:theta_inc}
  \begin{split}
    \theta_p - \theta_p^{(I)} &= \Lambda F^{-1}_{p1} - \sum_{q=1}^{N_p} F^{-1}_{pq} g_q^{(I)}  + \cdots ,
  \end{split}
\end{equation}
where the Fisher information matrix $F$ for $\bm{\theta}$ is
\begin{equation}\label{eq:fish}
  F_{pq} = 2 \sum_{i,j \in \mathcal{A}_I} J_{pi}^{(I)}  [\mathcal{R}_{\mathcal{A}_I\mathcal{A}_I}]^{-1}_{ij} J^{(I)T}_{jq},
\end{equation}
and $g_p^{(I)}$ is the gradient in \cref{eq:stationary_prof} evaluated at the active-set boundary,
\begin{equation}
  \begin{split}
    g_p^{(I)} &= 2 \sum_{i,j \in \mathcal{A}_I}  J_{pi}^{(I)}  [\mathcal{R}_{\mathcal{A}_I\mathcal{A}_I}]^{-1}_{ij} z^j(\bm{\theta}_X^I) .
  \end{split}
\end{equation}
The $p=1$ component of \cref{eq:theta_inc} can be used to solve for $\Lambda$,
\begin{equation}
  \Lambda = \frac{1}{F^{-1}_{11}}\left[ \theta_1 - \theta_1^{(I)} + \sum_{p=1}^{N_p} F^{-1}_{1p} g_p^{(I)} \right].
\end{equation}
Inserting this back into \cref{eq:theta_inc} gives
\begin{equation}
  \begin{split}
    \theta_p - \theta_p^{(I)} &= \frac{F^{-1}_{p1}}{F^{-1}_{11}} \left( \theta_1 - \theta_1^{(I)} \right)   \\
    &\hspace{10pt} - \sum_{q=1}^{N_p} \left( F^{-1}_{pq} - \frac{F^{-1}_{1p}F^{-1}_{1q}}{F^{-1}_{11}} \right) g_q^{(I)} + \cdots ,
  \end{split}
\end{equation}
which specifies how the profiled nuisance parameters respond to changes in $\theta$ within this active-set neighborhood.
This allows the $z$-score Taylor expansion in \cref{eq:taylor_z} to be simplified as
\begin{equation}\label{eq:delta_z_2}
  \begin{split}
    \delta z^i(\bm{\theta}) &=  \sum_{p=1}^{N_p} J^{(I)T}_{ip} \frac{F^{-1}_{p1}}{F^{-1}_{11}} \left( \theta_1 - \theta_1^{(I)} \right) \\
    &\hspace{10pt} - \sum_{p,q=1}^{N_p} J^{(I)T}_{ip} \left( F^{-1}_{pq} - \frac{F^{-1}_{1p}F^{-1}_{1q}}{F^{-1}_{11}} \right) g_q^{(I)} + \cdots.
  \end{split}
\end{equation}
Introducing the whitened $z$-scores $\widetilde{z}^i$,
\begin{equation}
  \widetilde{z}^i(\bm{\theta}) = \sum_{j \in \mathcal{A}_I}[\mathcal{R}_{\mathcal{A}_I\mathcal{A}_I}]^{-1/2}_{ij} z^j(\bm{\theta}),
\end{equation}
it is convenient to express $\chi^2_{\rm bound}(\theta)$ as
\begin{equation}\label{eq:chi2_z2_whitened}
  \begin{split}
    \chi^2_{\rm bound}(\theta) &= \sum_{i \in \mathcal{A}_I} \left[ \widetilde{z}^i(\bm{\theta}_X) + \delta \widetilde{z}^i(\bm{\theta}) \right]^2,
  \end{split}
\end{equation}
where $\delta \widetilde{z}^i = \sum_{j \in \mathcal{A}_I} [\mathcal{R}_{\mathcal{A}_I\mathcal{A}_I}]^{-1/2}_{ij} \delta z^j$ has a Taylor expansion following from \cref{eq:delta_z_2}.

Next, introduce the vector
\begin{equation}
  W_i = \sum_{p=1}^{N_p} \sum_{j \in \mathcal{A}_I} \frac{\sqrt{2} [\mathcal{R}_{\mathcal{A}_I\mathcal{A}_I}]^{-1/2}_{ij} J^{(I)^T}_{jp} F^{-1}_{p1} }{\sqrt{F^{-1}_{11}}}.
\end{equation}
This vector satisfies the unit-normalization condition $||\bm{W}|| = 1$ by \cref{eq:fish} and can therefore be used to construct a symmetric rank-one projection matrix $\Pi^{(I)}$,
\begin{equation}
  \begin{split}
    \Pi^{(I)}_{ij} &= W_i W_j^T  \\
    &= \sum_{p,q=1}^{N_p} \sum_{k,l\in\mathcal{A}_I} 2 [\mathcal{R}_{\mathcal{A}_I\mathcal{A}_I}]^{-1/2}_{ik} J^{(I)^T}_{kp} \\
    &\hspace{10pt} \times \left( \frac{ F^{-1}_{p1} F^{-1}_{1q} }{F^{-1}_{11}} \right)  J^{(I)}_{ql} [\mathcal{R}_{\mathcal{A}_I\mathcal{A}_I}]^{-1/2}_{lj} .
  \end{split}
\end{equation}
The second term in \cref{eq:delta_z_2} can be expressed using this projector by
\begin{equation}
  \begin{split}
    & \sum_{p,q=1}^{N_p} \sum_{j \in \mathcal{A}_I} [\mathcal{R}_{\mathcal{A}_I\mathcal{A}_I}]^{-1/2}_{ij} J^{(I)T}_{jp} \left( F^{-1}_{pq} - \frac{F^{-1}_{1p}F^{-1}_{1q}}{F^{-1}_{11}} \right) g_q^{(I)} \\
    &= \sum_{p,q=1}^{N_p}   \sum_{j,k,l \in \mathcal{A}_I} 2 [\mathcal{R}_{\mathcal{A}_I\mathcal{A}_I}]^{-1/2}_{ij} J^{(I)T}_{jp} \\
    &\hspace{10pt} \times  \left( F^{-1}_{pq} - \frac{F^{-1}_{1p}F^{-1}_{1q}}{F^{-1}_{11}} \right) J_{qk}^{(I)}  [\mathcal{R}_{\mathcal{A}_I\mathcal{A}_I}]^{-1/2}_{kl} \widetilde{z}^l(\bm{\theta}_X^I) \\
    &=  \sum_{j \in \mathcal{A}_I} \left[ \Xi^{(I)}_{ij} - \Pi^{(I)}_{ij} \right] \widetilde{z}^j(\bm{\theta}_X^I),
  \end{split}
\end{equation}
where $\Xi^{(I)}$ is another projection matrix defined by
\begin{equation}
  \begin{split}
    \Xi^{(I)}_{ij} &= \sum_{p,q=1}^{N_p} \sum_{k,l\in\mathcal{A}_I} 2 [\mathcal{R}_{\mathcal{A}_I\mathcal{A}_I}]^{-1/2}_{ik} J^{(I)^T}_{kp} \\
    &\hspace{10pt} \times F^{-1}_{pq} J^{(I)}_{ql} [\mathcal{R}_{\mathcal{A}_I\mathcal{A}_I}]^{-1/2}_{lj} .
  \end{split}
\end{equation}
The displaced whitened $z$-scores appearing in \cref{eq:chi2_z2_whitened} can be expressed in terms of these projection operators,
\begin{equation}\label{eq:Taylor_z_tilde}
  \begin{split}
    \widetilde{z}^i(\bm{\theta}) &=  \widetilde{z}^i(\bm{\theta}_X^{(I)}) + \delta \widetilde{z}^i(\bm{\theta}) \\
    &= \frac{W_i}{\sqrt{2 F^{-1}_{11}}} \left( \theta - \theta^{(I)} \right) \\
    &\hspace{10pt} + \sum_{j \in \mathcal{A}_I} \left[ \delta_{ij} -  \Xi^{(I)}_{ij} + \Pi^{(I)}_{ij} \right] \widetilde{z}^j(\bm{\theta}_X^I) + \cdots \\
    &= W_i  \mathcal{Z}_I(\theta)  + \sum_{j \in \mathcal{A}_I} \left[ \delta_{ij} -  \Xi^{(I)}_{ij} \right] \widetilde{z}^j(\bm{\theta}_X^I) + \cdots,
  \end{split}
\end{equation}
where
\begin{equation}\label{eq:profile_proj_Z}
  \mathcal{Z}_I(\theta) = \sum_{j \in \mathcal{A}_I} W_j^T  \widetilde{z}^j(\bm{\theta}_X^I) + \frac{\theta - \theta_X^{(I)}}{\sqrt{2 F^{-1}_{11}}} + \cdots.
\end{equation}
The orthogonality relation
\begin{equation}
  \begin{split}
    0 &= \sum_{j \in \mathcal{A}_I} ( \delta_{ij} -  \Xi^{(I)}_{ij} ) W_j,
  \end{split}
\end{equation}
shows that cross terms vanish in the square of \cref{eq:Taylor_z_tilde} and the Taylor expansion of \cref{eq:chi2_z2_whitened} can be expressed as
\begin{equation}\label{eq:chi2bound_Taylor}
  \begin{split}
    \chi^2_{\rm bound}(\theta) &=  \mathcal{Z}_I(\theta)^2  + \mathcal{C}_I + \cdots,
  \end{split}
\end{equation}
where
\begin{equation}\label{eq:Cprof}
  \mathcal{C}_I = \sum_{i, j \in \mathcal{A}_I} \widetilde{z}^i(\bm{\theta}_X^I) \left[ \delta_{ij} - \Xi^{(I)}_{ij} \right] \widetilde{z}^j(\bm{\theta}_X^I).
\end{equation}
The full $\chi^2_{\rm bound}(\theta)$ statistic is generally a sum of the one-dimensional $\mathcal{Z}^2$ and $[|\mathcal{A}_I| - N_p]$-dimensional $\mathcal{C}_I$, so that profiling over the $N_p - 1$ remaining parameters leaves a $[|\mathcal{A}_I| - (N_p - 1)]$-dimensional total.
In the case where a global minimum of $\chi^2_{\rm bound}(\theta)$ is within the same active-set neighborhood, the  latter can be removed by forming $\Delta \chi^2_{\rm bound}$ as in standard proofs of Wilks' theorem.

In the case at hand where a feasible region is present, $\Delta \chi^2_{\rm bound}(\theta) = \chi^2_{\rm bound}(\theta)$ is locally distributed as an $[|\mathcal{A}_I| - N_p]$-dimensional $\chi^2$ variable when $|\mathcal{A}_I| > N_p$.
The essential ingredient that asymptotically restores one-dimensional $\chi^2$ coverage is that the infinite-statistics active-set boundaries occur when $\theta$ crosses boundaries governed by the infinite-statistics widths of two-sided bounds and $\theta_X^{(I)} - \theta_F$ is therefore finite as $N \rightarrow \infty$.
On the other hand, the coverage-interval width $\theta_X - \theta_F$ asymptotically vanishes like $N^{-1/2}$ in which the parameter-space curvature $1/F^{-1}_{11}$ becomes large.
This implies that the number of active-set boundaries crossed between $\theta_F$ and $\theta_X$ shrinks towards zero as $N\rightarrow \infty$.
In this limit, the $\chi^2_{\rm bound}(\theta)$ for violating a single constraint becomes infinitely steep at $\theta_X$ sits in the $|\mathcal{A}_1|=1$ neighborhood adjacent to the feasible-region corner $\theta_F$.
Within this region, 
\begin{equation}
  \min_{\theta} \chi^2(\theta) = \mathcal{Z}_1(\theta_F)^2 + \mathcal{C}_1 = \mathcal{C}_1 = 0,
\end{equation}
and therefore\footnote{Since $1 - \Xi^{(I)}$ is rank $|\mathcal{A}_I| - N_p$ for $|\mathcal{A}_I| \geq N_p$ and vanishes otherwise, the stronger result holds that $\mathcal{C}_I = 0$ for all active-set neighborhoods with $|\mathcal{A}_I| \leq N_p$.
This implies that $\chi^2_{\rm bound}(\theta)$ is equal to the square of $\mathcal{Z}_I(\theta)$ for any excursions outside the feasible region in which $|\mathcal{A}_I| \leq N_p$ holds for all $\theta$ in the coverage interval.
For even larger excursions in which $|\mathcal{A}_I| > N_p$, which necessarily arise from finite-statistics effects, the statistics of $\chi^2_{\rm bound}(\theta)$ are more complicated.
However, other  $O(N^{-1/2})$ finite-statistics effects beyond the scope of this asymptotic analysis are also relevant in this regime.
The size of $|\mathcal{A}_I| - 1$ near $\theta_X$ therefore provides a qualitative measure of the size of finite-statistics effects, but non-asymptotic corrections to the distribution of $\chi^2_{\rm bound}(\theta)$ arise from a variety of sources and are not straightforward to quantify.
In the asymptotic limit, $|\mathcal{A}_I| < N_p$ arises automatically from $\theta_X - \theta_F = O(N^{-1/2})$.
}
\begin{equation}\label{eq:Deltachi2bound_Taylor}
  \begin{split}
    \lim_{N\rightarrow \infty} \Delta \chi^2_{\rm bound}(\theta_X) &=  \lim_{N\rightarrow \infty}  \mathcal{Z}_1(\theta_X)^2  + \mathcal{C}_1 +  \cdots \\
    &= \lim_{N\rightarrow \infty}  \mathcal{Z}_1(\theta_X)^2  +  \cdots .
  \end{split}
\end{equation}
In the asymptotic limit where the $z$-scores become Gaussian distributed by \cref{eq:z_clt}, the $\widetilde{z}^i$ approach independent unit normal random variables.
This means that $\bm{W}\cdot \widetilde{\bm{z}}$ approaches a linear combination of zero-mean unit-variance Gaussian random variables whose coefficients satisfy $||\bm{W}|| = 1$, and therefore $\bm{W}\cdot \widetilde{\bm{z}}$ also approaches a zero-mean unit-variance Gaussian random variable.
Since the confidence interval width shrinks as $N^{-1/2}$, $\theta-\theta_X^{(1)}$ vanishes asymptotically and $\mathcal{Z}_1(\theta)$ therefore also approaches a zero-mean unit-variance Gaussian random variable as $N \rightarrow \infty$.

Complete $\Delta \chi^2_{\rm bound} \leq X^2$ coverage intervals correspond to unions of two-sided windows about each connected component of the feasible region.
A signed $z$-score can be defined for a region surrounding each connected component of the feasible region by
\begin{equation}\label{eq:signed_root}
  \begin{split}
  \mathcal{Z}(\theta) &= \mathrm{sgn}(\theta-\theta_F)\,\sqrt{\Delta\chi^2_{\rm bound}(\theta)} \\
    &= \mathrm{sgn}(\theta-\theta_F)\,\sqrt{ \mathcal{Z}_I(\theta)^2 + \mathcal{C}_I } + \cdots.
  \end{split}
\end{equation}
Asymptotically, the $\Delta \chi^2_{\rm bound}(\theta) \leq X^2$ coverage region is composed of a $|\mathcal{A}_1|=1$ upper tail where $0 < \mathcal{Z}(\theta) \leq X$, a feasible interval where $\chi^2_{\rm bound}(\theta)=0$, and a
lower tail where $-X \leq \mathcal{Z}(\theta) < 0$.
In the upper tail region where $\mathcal{Z}(\theta) = \mathcal{Z}_1(\theta) + \cdots$, the $\Delta \chi^2_{\rm bound}$ likelihood is given \cref{eq:Deltachi2bound_Taylor}.
The probability coverage from the $0 < \mathcal{Z}(\theta) \leq X$ region is therefore
\begin{equation}\label{eq:CI_plus}
  \begin{split}
  \lim_{N\rightarrow \infty}  \int_{\theta_F}^{\theta_X} d\theta \, \mathcal{P}_{\rm bound}(\theta)  &= \int_{0}^{X} \frac{d \mathcal{Z}_1}{\sqrt{2\pi}}  e^{-\mathcal{Z}_1^2/2} + \cdots \\
    &= \Phi(X) - \frac{1}{2}.
  \end{split}
\end{equation}
The negative $z$-score branch $-X \leq \mathcal{Z}(\theta) < 0$ can be treated analogously.
Since the width of this region also shrinks like $N^{-1/2}$ as $N\rightarrow \infty$, only a single active-set neighborhood $\widetilde{\mathcal{A}}_1$ with $|\widetilde{\mathcal{A}}_1|=1$ is relevant asymptotically and $\mathcal{Z}(\theta)^2 = \widetilde{\mathcal{Z}}_1(\theta)^2 + \cdots$, where $\widetilde{\mathcal{Z}}_I(\theta)$ is defined by \cref{eq:profile_proj_Z} with $\mathcal{A}_I$ replaced by $\widetilde{\mathcal{A}}_I$.
Denoting by $\widetilde{\theta}_X$ the point where $\mathcal{Z}(\widetilde{\theta}_X) = -X$, the probability coverage from the lower-tail region is 
\begin{equation}\label{eq:CI_minus}
  \begin{split}
    \lim_{N\rightarrow \infty}  \int_{\widetilde{\theta}_X}^{\theta_F} d\theta \, \mathcal{P}_{\rm bound}(\theta) &= \int_{-X}^{0} \frac{d \widetilde{\mathcal{Z}}_1}{\sqrt{2\pi}}  e^{-\widetilde{\mathcal{Z}}_1^2/2} + \cdots \\
    &=  \frac{1}{2} - \Phi(-X).
  \end{split}
\end{equation}
The feasible region contributes zero to the total likelihood  and therefore
\begin{equation}
  \begin{split}
  \lim_{N\rightarrow \infty}  \int_{\widetilde{\theta}_X}^{\theta_X} d\theta \, \mathcal{P}_{\rm bound}(\theta) &=  \Phi(X) - \Phi(-X) \\
  &= 2\Phi(X) - 1.
  \end{split}
\end{equation}
Taking the union of $\Delta \chi^2_{\rm bound} \leq X^2$ regions about each feasible component therefore provides a confidence interval with the global coverage interpretation
\begin{equation}
  \begin{split}
  \mathcal{P}(\Delta \chi^2_{\rm bound} \leq X^2) = 2\Phi(X) - 1.
  \end{split}
\end{equation}
Coverage intervals for $\Delta \chi^2_{\rm bound}(\theta)$ therefore correspond to those of a one-dimensional $\chi^2$ distribution, for example  $\mathcal{P}(\Delta \chi^2_{\rm bound}(\theta) \leq 1) = 2\Phi(1) - 1 \approx 0.68$.

It is implicit in this derivation that there are no singularities that spoil the applicability of the KKT conditions or independence of the fit parameters.
One such singularity could occur if a pair of active constraints become linearly dependent and therefore linear independence constraint qualification (LICQ) is violated; for the simple constraint geometry (in $z$-score space) relevant for LQCD spectroscopy this is avoided as long as $\det(\mathcal{R}) \neq 0$, which is assumed (and verified) in all numerical applications.
Another singularity could occur if the Jacobian is not full rank, which could lead to a vanishing quadratic term in the $\Delta \chi^2_{\rm bound}$ statistic and therefore different coverage intervals than a one-dimensional $\chi^2$.
Avoiding this singularity places a restriction on the class of fit models, which corresponds to demanding that all fit parameters have linearly independent actions on all subsets of constraints.
In LQCD spectroscopy, it is sufficient to restrict to models where all parameters have linearly independent effects on $\Delta E_n / M_B$ for all energy levels, which is satisfied for all of the ERE and nuisance-parameter models discussed above.
This guarantees that $J^{(I)}$ has full column rank, although when $|\mathcal{A}_I| < N_p$ it is still the case that $F$ is not full-rank and $F^{-1}_{11}$ should be defined using a pseudo-inverse.
Together, these two constraints guarantee that there are no singularities obstructing computation of $\mathcal{Z}_I(\theta)$ using \cref{eq:profile_proj_Z}.

\section{Quantization-condition root finding}\label{app:rootfinding}

\begin{figure*}[tp]
    \centering
    \includegraphics[width=\textwidth]{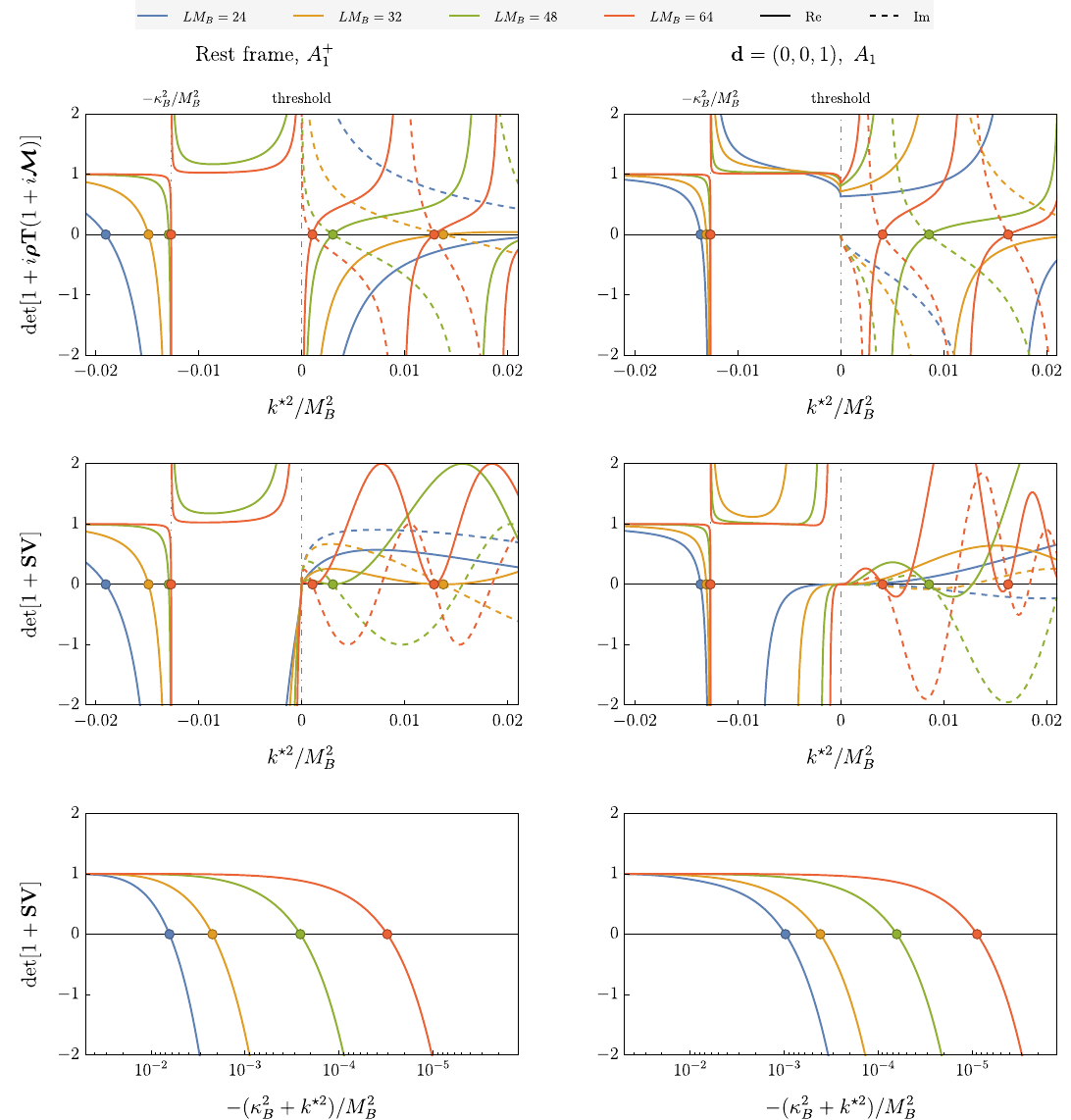}
    \caption{Quantization conditions near threshold for the rest-frame $A_1^+$ irrep (left) and the $\bm{d} = (0,0,1)$ $A_1$ irrep (right), evaluated with the continuum ERE parameters of the highest-weight boosted-frame model ($a_S$, $r_S$, $\rho_S$, $a_D$ with $a^2k^2$ and $m_\pi/M_N$ nuisance terms), $m_\pi/M_N = 1/2$, and $L M_B \in \{24, 32, 48, 64\}$.
    The positions of the bound-state pole at $-\kappa^2_B/M_B^2$ and the elastic threshold are marked with vertical lines, and points mark QC roots.
    Top: real (solid) and imaginary (dashed) parts of $\det[\id + \imag \bm{\rho}\bm{T}(\id + \imag \bm{\mathcal{M}})]$ from \cref{eq:QC} as functions of the squared center-of-mass relative momentum ${k^\star}^2/M_B^2 = s/(4M_B^2) - 1$.
    The determinant is real below threshold, diverges at the bound-state pole, and above threshold has poles at the non-interacting FV energies.
    Middle: the same for the Cayley-transformed form $\det[\id + \bm{S}\bm{V}]$ of \cref{eq:QC_SV}, which is bounded above threshold where $\bm{S}\bm{V}$ is unitary but has a spurious zero at threshold and, below threshold, additional poles where $\det(\id - \imag \bm{\mathcal{M}}) = 0$.
    Bottom: the Cayley-transformed QC as a function of the distance below the pole on a logarithmic scale.
    }
    \label{fig:qc_needle}
\end{figure*}

With the grid-search approach of \cref{sec:QCs}, it is important to guard against the possibility of multiple sign changes between adjacent grid points and other sharp features. In addition to using a fine grid (spacing of $2\times 10^{-6}$ in $\Delta E_n / M_B$), several cross-checks are applied to augment a naive grid-search method:
\begin{itemize}
  \item Both the minimum eigenvalue of $\bm{Q}$ and the function $\Omega(\mu) = \det(\bm{Q})/\det[(\mu^2 + \bm{Q} \bm{Q}^\dagger)^{1/2}]$ introduced in Ref.~\cite{Morningstar:2017spu} for $\mu = 0.3$ are computed concurrently from one computation of the eigenvalues of $\bm{Q}(E)$ at each grid point. This version of $\Omega(\mu)$ is built from $\bm{Q}$ rather than $\bm{\mathcal{M}}$ but shares the essential features of the Ref.~\cite{Morningstar:2017spu} construction in having a shallower slope than the QC determinant and insensitivity to eigenvalue labeling ambiguities. 
\item Intervals %
  containing sign flips of either $\text{min eig}(\bm{Q})$ or $\Omega(\mu = 0.3)$ 
  are used to initialize precise root-finding using Brent's method. 
  Below the elastic threshold  $(\Delta E/M_B)^{\rm th} = \sqrt{\bm{P}^2/M_B^2 + 4} - 2$, $\bm{Q}(E,L)$ has purely real eigenvalues with sign flips at QC roots. Above threshold $\bm{S}$ and therefore $\bm{S} \bm{V}$ are unitary. This implies that $\text{Re}[\id + \bm{S}\bm{V}] \geq 0$, and the imaginary part of $\text{min eig}(\bm{Q})$ is therefore used to search for sign flips.
  Grid cells intersecting the elastic threshold and ERE poles are treated separately; see below.
  The same treatment is applied to $\Omega(\mu)$.
  All Brent results are vetoed if $|\text{min eig}(\bm{Q})| > 10^{-3}$ at the returned root.
\item The QC in the form of \cref{eq:QC} is used for the root-finding objective near the elastic threshold in place of \cref{eq:QC_SV} in order to avoid spurious roots in the latter introduced by the Cayley transform. Specifically, we use \cref{eq:QC} when $\Delta E/M_B$ is within $10^{-4}$ of threshold.
\item The binding momentum and energy are computed from the ERE parameters. Particularly sharp ``needle-shaped'' roots can arise close to bound-state poles in large volumes, as illustrated in \cref{fig:qc_needle}. %
To detect such roots, the QC is computed on a geometric ladder with points at distances $\pm \{10^{-10},10^{-9},\ldots,10^{-5}\}$ from any bound-state poles present\footnote{Note that while FV roots are necessarily lower energy than bound-state poles in the rest frame, this is not true in all boosted frames considered here.} and sign flips between adjacent points are used to initialize Brent root-finding intervals as above. An identical geometric ladder is used to search for roots near threshold (using the \cref{eq:QC_SV} form of the QC as above).
    \item Roots corresponding to negative-amplitude ERE artifacts are vetoed. Concretely, the S-matrix residue predicted by the ERE 
  \begin{equation}
  \begin{split}
      Z(\kappa) &= \frac{2}{1-\kappa r_S + 4 \kappa^3 \rho_S}
      \end{split}
  \end{equation}
\vspace{2pt}

is computed for all real $\kappa$ solving \cref{eq:ERE_kappa}. If at least one real solution is found, then the $\kappa$ for which $\Delta E(\kappa)/M_B = 2\sqrt{1 - \kappa^2 / M_B^2} - 2$ is closest to a given QC root is determined. If $Z(\kappa) < 0$ for this pole and the closest positive-residue pole is more than twice as far from the root, then the QC root is vetoed as a FV manifestation of an unphysical ERE ``ghost pole.''  %
  \item {Two penalty terms prevent the fit from exploiting failures of the root search. First, if the ERE parameters give a physical bound-state pole (one with positive residue) whose energy in a given frame, $\Delta E_B$, lies below the lower edge $\Delta E_{\rm min}$ of the energy grid that is searched, the corresponding finite-volume level cannot be found, and a scattering-state root would instead be matched to the lowest LQCD level. Such poles are identified directly from the infinite-volume amplitude before the root search, and $\chi^2$ is increased by $\lambda\,(\Delta E_{\rm min} - \Delta E_B)^2$ with $\lambda = 10^5$, which steers the minimizer back towards parameters whose bound state lies within the search range. Second, an LQCD level for which no QC root is found is removed from the correlated $\chi^2$, and a constant penalty $\Delta\chi^2 = 25$ is added for each such level.}
\end{itemize}
These cross-checks are especially important for boosted frames with multi-dimensional QCs sensitive to D-wave amplitudes.

After optimization, it is explicitly verified that there are no grid-bounds or amplitude-positivity violations in (bootstrap-level) fit results.
It is further verified that there are no missing roots in comparison to the LQCD energies being fit.
Note that because $M_B$ varies across bootstrap draws, an independent set of grid-search tables is generated for each bootstrap sample per ensemble.

\section{Quantization-condition fit parameters}\label{app:qc_fits}

The values of the ERE parameters for the various fits leading to binding energies in the main text, \cref{tab:fit_variations_rest_be,tab:fit_variations_be}, are shown here in \cref{tab:fit_variations_rest,tab:fit_variations}.

\begin{table*}[tp]
    \centering
    \begin{ruledtabular}
    \begin{tabular}{llrrrrrr}
    ERE params & Nuisance & $\chi^2$ & $N_{\rm dof}$ & AIC & $1/(m_{\pi} a_{S})$ & $m_{\pi} r_{S}$ & $m_{\pi}^3 \rho_S$ \\ %
    $a_S$, $r_S$ & - & 456.3 & 23 & 460. & 0.197 & 2.33 & - \\
$a_S$, $r_S$, $\rho_S$ & - & 447.5 & 22 & 454. & 0.197 & 2.28 & $-0.22$ \\
$a_S$, $r_S$ & $m_{\pi}/M_N$ & 219.1 & 20 & 229. & 0.211 & 2.24 & - \\
$a_S$, $r_S$ & $e^{-m_{\pi}L}$ & 426.9 & 20 & 437. & 0.201 & 2.25 & - \\
 \\
$\bm{a_S,\  r_S}$ & \textbf{\boldmath $\text{ERE} + a^2 / w_0^2$} & \textbf{31.4} & \textbf{21} & \textbf{39.} & \textbf{0.106} & \textbf{3.29} & \textbf{-} \\
$a_S$, $r_S$, $\rho_S$ & $\text{ERE} + a^2 / w_0^2$ & 31.0 & 19 & 43. & 0.110 & 3.26 & 0.31 \\
$\bm{a_S,\  r_S}$ & \textbf{\boldmath $\text{ERE} + a^2 / w_0^2,\ m_{\pi}/M_N$} & \textbf{25.8} & \textbf{18} & \textbf{40.} & \textbf{0.110} & \textbf{3.26} & \textbf{-} \\
$a_S$, $r_S$, $\rho_S$ & $\text{ERE} + a^2 / w_0^2,\ m_{\pi}/M_N$ & 23.4 & 16 & 41. & 0.130 & 3.16 & 1.41 \\
 \\
$a_S$, $r_S$ & $a^2k^2$ & 155.0 & 20 & 165. & 0.173 & 2.46 & - \\
$a_S$, $r_S$, $\rho_S$ & $a^2k^2$ & 45.0 & 19 & 57. & 0.166 & 2.78 & 3.18 \\
$a_S$, $r_S$ & $a^2k^2_{\text{cntm}}$ & 163.5 & 20 & 174. & 0.168 & 2.36 & - \\
$a_S$, $r_S$, $\rho_S$ & $a^2k^2_{\text{cntm}}$ & 57.0 & 19 & 69. & 0.162 & 2.41 & 3.08 \\
$a_S$, $r_S$ & $ak$ & 105.6 & 20 & 116. & 0.066 & 3.88 & - \\
$a_S$, $r_S$, $\rho_S$ & $ak$ & 61.4 & 19 & 73. & 0.046 & 4.19 & 3.53 \\
$a_S$, $r_S$ & $ak_{\text{cntm}}$ & 170.6 & 20 & 181. & 0.118 & 2.43 & - \\
$a_S$, $r_S$, $\rho_S$ & $ak_{\text{cntm}}$ & 122.1 & 19 & 134. & 0.105 & 1.21 & 2.70 \\
$a_S$, $r_S$ & $a^2/w_0^2$ & 165.6 & 20 & 176. & 0.162 & 2.42 & - \\
$a_S$, $r_S$, $\rho_S$ & $a^2/w_0^2$ & 163.0 & 19 & 175. & 0.157 & 2.48 & $-0.58$ \\
 \\
$a_S$, $r_S$ & $a^2k^2,\ m_{\pi}/M_N$ & 128.6 & 17 & 145. & 0.184 & 2.42 & - \\
$\bm{a_S,\  r_S,\  \rho_S}$ & \textbf{\boldmath $a^2k^2,\ m_{\pi}/M_N$} & \textbf{20.0} & \textbf{16} & \textbf{38.} & \textbf{0.173} & \textbf{2.70} & \textbf{3.17} \\
$a_S$, $r_S$ & $a^2k^2,\ e^{-m_{\pi}L}$ & 33.8 & 17 & 50. & 0.146 & 2.92 & - \\
$a_S$, $r_S$, $\rho_S$ & $a^2k^2,\ e^{-m_{\pi}L}$ & 28.4 & 16 & 46. & 0.146 & 3.02 & 1.21 \\
$a_S$, $r_S$ & $a^2k_{\text{cntm}}^2,\ m_{\pi}/M_N$ & 134.5 & 17 & 150. & 0.181 & 2.39 & - \\
$a_S$, $r_S$ & $a^2k_{\text{cntm}}^2,\ e^{-m_{\pi}L}$ & 68.7 & 17 & 85. & 0.150 & 2.58 & - \\
 \\
$a_S$, $r_S$ & $ak,\ a^2k^2$ & 67.5 & 17 & 83. & 0.000 & 5.15 & - \\
$a_S$, $r_S$, $\rho_S$ & $ak,\ a^2k^2$ & 35.9 & 16 & 54. & 0.162 & 2.34 & 4.19 \\
$a_S$, $r_S$ & $ak_{\text{cntm}},\ a^2k_{\text{cntm}}^2$ & 155.1 & 17 & 171. & 0.149 & 2.40 & - \\
$a_S$, $r_S$, $\rho_S$ & $ak_{\text{cntm}},\ a^2k_{\text{cntm}}^2$ & 35.3 & 16 & 53. & 0.187 & 3.05 & 3.09 \\
$a_S$, $r_S$ & $a^2k^2,\ a^2/w_0^2$ & 108.7 & 17 & 125. & 0.145 & 2.76 & - \\
$a_S$, $r_S$, $\rho_S$ & $a^2k^2,\ a^2/w_0^2$ & 40.6 & 16 & 59. & 0.163 & 2.73 & 3.33 \\
$a_S$, $r_S$ & $a^2k^2,\ a^3k^3$ & 80.1 & 17 & 96. & 0.110 & 3.30 & - \\
$a_S$, $r_S$, $\rho_S$ & $a^2k^2,\ a^3k^3$ & 29.9 & 16 & 48. & 0.117 & 3.45 & 3.64 \\
$a_S$, $r_S$ & $a^2k^2,\ a^4k^4$ & 84.0 & 17 & 100. & 0.123 & 3.16 & - \\
$a_S$, $r_S$, $\rho_S$ & $a^2k^2,\ a^4k^4$ & 29.9 & 16 & 48. & 0.128 & 3.32 & 3.54 \\

     \end{tabular}
    \end{ruledtabular}
    \caption{H-dibaryon fit-model parameters for each of the energy-estimator fits in \cref{tab:fit_variations_rest_be}.
    \label{tab:fit_variations_rest}
    }
\end{table*}

\begin{table*}[tp]
    \centering
    \begin{ruledtabular}\footnotesize
    \begin{tabular}{llrrrrrrrr}
    ERE params & Nuisance & $\chi^2$ & $N_{\rm dof}$ & AIC & $1/(m_{\pi} a_{S})$ & $m_{\pi} r_{S}$ & $m_{\pi}^3 \rho_{S}$ & $m_\pi^5 a_{D}$ & $r_{D} / m_{\pi}^3$ \\
    $a_S$, $r_S$ & - & 1382.9 & 65 & 1387. & 0.178 & 2.55 & - & - & - \\
$a_S$, $r_S$, $a_D$ & - & 601.3 & 64 & 607. & 0.193 & 2.37 & - & $-11.08$ & - \\
$a_S$, $r_S$, $\rho_S$ & - & 1375.4 & 64 & 1381. & 0.179 & 2.59 & 0.15 & - & - \\
$a_S$, $r_S$, $\rho_S$, $a_D$ & - & 588.0 & 63 & 596. & 0.193 & 2.32 & $-0.23$ & $-11.48$ & - \\
$a_S$, $r_S$, $\rho_S$, $a_D$, $r_D$ & - & 577.1 & 62 & 587. & 0.193 & 2.30 & $-0.28$ & $-25.39$ & 0.5 \\
 \\
$a_S$, $r_S$ & $\text{ERE} + a^2 / w_0^2$ & 998.5 & 63 & 1006. & 0.118 & 3.14 & - & - & - \\
$a_S$, $r_S$, $a_D$ & $\text{ERE} + a^2 / w_0^2$ & 139.8 & 61 & 152. & 0.122 & 3.07 & - & $-2.53$ & - \\
$a_S$, $r_S$, $\rho_S$ & $\text{ERE} + a^2 / w_0^2$ & 926.9 & 61 & 939. & 0.122 & 3.10 & 1.04 & - & - \\
$a_S$, $r_S$, $\rho_S$, $a_D$ & $\text{ERE} + a^2 / w_0^2$ & 125.6 & 59 & 142. & 0.125 & 3.12 & 1.47 & $-2.13$ & - \\
$a_S$, $r_S$, $\rho_S$, $a_D$, $r_D$ & $\text{ERE} + a^2 / w_0^2$ & 124.1 & 57 & 144. & 0.128 & 3.08 & 1.49 & $-3.93$ & 2.2 \\
 \\
$a_S$, $r_S$ & $\text{ERE} + a^2 / w_0^2,\ m_{\pi}/M_N$ & 613.0 & 54 & 639. & 0.150 & 2.55 & - & - & - \\
$a_S$, $r_S$, $a_D$ & $\text{ERE} + a^2 / w_0^2,\ m_{\pi}/M_N$ & 97.2 & 52 & 127. & 0.122 & 3.04 & - & $-0.67$ & - \\
$a_S$, $r_S$, $\rho_S$ & $\text{ERE} + a^2 / w_0^2,\ m_{\pi}/M_N$ & 579.3 & 52 & 609. & 0.158 & 2.52 & 1.30 & - & - \\
$a_S$, $r_S$, $\rho_S$, $a_D$ & $\text{ERE} + a^2 / w_0^2,\ m_{\pi}/M_N$ & 89.2 & 50 & 123. & 0.133 & 3.08 & 1.37 & $-0.38$ & - \\
$a_S$, $r_S$, $\rho_S$, $a_D$, $r_D$ & $\text{ERE} + a^2 / w_0^2,\ m_{\pi}/M_N$ & 89.2 & 48 & 127. & 0.133 & 3.08 & 1.37 & $-0.38$ & 0.2 \\
 \\
$a_S$, $r_S$ & $a^2k^2$ & 261.0 & 56 & 283. & 0.172 & 2.46 & - & - & - \\
$a_S$, $r_S$, $a_D$ & $a^2k^2$ & 215.8 & 55 & 240. & 0.173 & 2.44 & - & $-5.73$ & - \\
$a_S$, $r_S$, $\rho_S$ & $a^2k^2$ & 92.3 & 55 & 116. & 0.161 & 2.82 & 3.59 & - & - \\
$a_S$, $r_S$, $\rho_S$, $a_D$ & $a^2k^2$ & 80.6 & 54 & 107. & 0.162 & 2.80 & 3.13 & $-2.74$ & - \\
$a_S$, $r_S$, $\rho_S$, $a_D$, $r_D$ & $a^2k^2$ & 79.4 & 53 & 107. & 0.162 & 2.80 & 3.07 & $-5.35$ & 1.4 \\
 \\
$a_S$, $r_S$ & $ak,\ a^2k^2$ & 231.0 & 47 & 271. & 0.161 & 2.57 & - & - & - \\
$a_S$, $r_S$, $a_D$ & $ak,\ a^2k^2$ & 190.1 & 46 & 232. & 0.167 & 2.50 & - & $-5.76$ & - \\
$a_S$, $r_S$, $\rho_S$ & $ak,\ a^2k^2$ & 82.0 & 46 & 124. & 0.149 & 2.78 & 4.03 & - & - \\
$a_S$, $r_S$, $\rho_S$, $a_D$ & $ak,\ a^2k^2$ & 71.5 & 45 & 116. & 0.153 & 2.70 & 3.54 & $-2.84$ & - \\
$a_S$, $r_S$, $\rho_S$, $a_D$, $r_D$ & $ak,\ a^2k^2$ & 69.9 & 44 & 116. & 0.153 & 2.68 & 3.49 & $-5.83$ & 1.4 \\
 \\
$a_S$, $r_S$ & $a^2k^2,\ m_{\pi}/M_N$ & 207.1 & 47 & 247. & 0.180 & 2.43 & - & - & - \\
$a_S$, $r_S$, $a_D$ & $a^2k^2,\ m_{\pi}/M_N$ & 181.7 & 46 & 224. & 0.179 & 2.43 & - & $-4.63$ & - \\
$a_S$, $r_S$, $\rho_S$ & $a^2k^2,\ m_{\pi}/M_N$ & 63.9 & 46 & 106. & 0.168 & 2.78 & 3.29 & - & - \\
$\bm{a_S,\  r_S,\  \rho_S,\ a_D }$ & \bm{$a^2k^2,\ m_{\pi}/M_N$} & \textbf{53.7} & \textbf{45} & \textbf{98.} & \textbf{0.166} & \textbf{2.62} & \textbf{3.03} & \textbf{\boldmath $-3.10$} & \textbf{-} \\
$\bm{a_S,\  r_S,\  \rho_S,\ a_D,\ r_D }$ & \bm{$a^2k^2,\ m_{\pi}/M_N$} & \textbf{52.4} & \textbf{44} & \textbf{98.} & \textbf{0.167} & \textbf{2.61} & \textbf{2.98} & \textbf{\boldmath $-6.22$} & \textbf{1.3} \\
 \\
$a_S$, $r_S$ & $a^2k^2,\ a^2/w_0^2$ & 173.0 & 47 & 213. & 0.145 & 2.72 & - & - & - \\
$a_S$, $r_S$, $a_D$ & $a^2k^2,\ a^2/w_0^2$ & 156.1 & 46 & 198. & 0.150 & 2.67 & - & $-4.93$ & - \\
$a_S$, $r_S$, $\rho_S$ & $a^2k^2,\ a^2/w_0^2$ & 80.0 & 46 & 122. & 0.154 & 2.82 & 3.21 & - & - \\
$a_S$, $r_S$, $\rho_S$, $a_D$ & $a^2k^2,\ a^2/w_0^2$ & 74.8 & 45 & 119. & 0.156 & 2.81 & 2.97 & $-2.46$ & - \\
$a_S$, $r_S$, $\rho_S$, $a_D$, $r_D$ & $a^2k^2,\ a^2/w_0^2$ & 73.9 & 44 & 120. & 0.156 & 2.81 & 2.92 & $-4.93$ & 1.5 \\
 \\
$a_S$, $r_S$ & $a^2k^2,\ a^3k^3$ & 236.7 & 47 & 277. & 0.166 & 2.53 & - & - & - \\
$a_S$, $r_S$, $a_D$ & $a^2k^2,\ a^3k^3$ & 190.8 & 46 & 233. & 0.169 & 2.48 & - & $-6.34$ & - \\
$a_S$, $r_S$, $\rho_S$ & $a^2k^2,\ a^3k^3$ & 80.6 & 46 & 123. & 0.155 & 2.85 & 3.81 & - & - \\
$a_S$, $r_S$, $\rho_S$, $a_D$ & $a^2k^2,\ a^3k^3$ & 70.7 & 45 & 115. & 0.158 & 2.80 & 3.31 & $-2.75$ & - \\
$a_S$, $r_S$, $\rho_S$, $a_D$, $r_D$ & $a^2k^2,\ a^3k^3$ & 69.8 & 44 & 116. & 0.158 & 2.80 & 3.26 & $-4.94$ & 1.3 \\
 \\
$a_S$, $r_S$ & $a^2k^2,\ a^4k^4$ & 232.6 & 47 & 273. & 0.163 & 2.56 & - & - & - \\
$a_S$, $r_S$, $a_D$ & $a^2k^2,\ a^4k^4$ & 188.0 & 46 & 230. & 0.167 & 2.51 & - & $-6.31$ & - \\
$a_S$, $r_S$, $\rho_S$ & $a^2k^2,\ a^4k^4$ & 76.7 & 46 & 119. & 0.154 & 2.90 & 3.84 & - & - \\
$a_S$, $r_S$, $\rho_S$, $a_D$ & $a^2k^2,\ a^4k^4$ & 68.1 & 45 & 112. & 0.156 & 2.86 & 3.35 & $-2.54$ & - \\
$a_S$, $r_S$, $\rho_S$, $a_D$, $r_D$ & $a^2k^2,\ a^4k^4$ & 67.3 & 44 & 113. & 0.156 & 2.86 & 3.29 & $-4.65$ & 1.4 \\

     \end{tabular}
    \end{ruledtabular}
    \caption{H-dibaryon fit-model parameters for each of the energy-estimator fits in \cref{tab:fit_variations_be}.
    \label{tab:fit_variations}
    }
\end{table*}

\newpage
\clearpage

\bibliography{bib}

\begin{thebibliography}{158}%
\makeatletter
\providecommand \@ifxundefined [1]{%
 \@ifx{#1\undefined}
}%
\providecommand \@ifnum [1]{%
 \ifnum #1\expandafter \@firstoftwo
 \else \expandafter \@secondoftwo
 \fi
}%
\providecommand \@ifx [1]{%
 \ifx #1\expandafter \@firstoftwo
 \else \expandafter \@secondoftwo
 \fi
}%
\providecommand \natexlab [1]{#1}%
\providecommand \enquote  [1]{``#1''}%
\providecommand \bibnamefont  [1]{#1}%
\providecommand \bibfnamefont [1]{#1}%
\providecommand \citenamefont [1]{#1}%
\providecommand \href@noop [0]{\@secondoftwo}%
\providecommand \href [0]{\begingroup \@sanitize@url \@href}%
\providecommand \@href[1]{\@@startlink{#1}\@@href}%
\providecommand \@@href[1]{\endgroup#1\@@endlink}%
\providecommand \@sanitize@url [0]{\catcode `\\12\catcode `\$12\catcode
  `\&12\catcode `\#12\catcode `\^12\catcode `\_12\catcode `\%12\relax}%
\providecommand \@@startlink[1]{}%
\providecommand \@@endlink[0]{}%
\providecommand \url  [0]{\begingroup\@sanitize@url \@url }%
\providecommand \@url [1]{\endgroup\@href {#1}{\urlprefix }}%
\providecommand \urlprefix  [0]{URL }%
\providecommand \Eprint [0]{\href }%
\providecommand \doibase [0]{https://doi.org/}%
\providecommand \selectlanguage [0]{\@gobble}%
\providecommand \bibinfo  [0]{\@secondoftwo}%
\providecommand \bibfield  [0]{\@secondoftwo}%
\providecommand \translation [1]{[#1]}%
\providecommand \BibitemOpen [0]{}%
\providecommand \bibitemStop [0]{}%
\providecommand \bibitemNoStop [0]{.\EOS\space}%
\providecommand \EOS [0]{\spacefactor3000\relax}%
\providecommand \BibitemShut  [1]{\csname bibitem#1\endcsname}%
\let\auto@bib@innerbib\@empty
\bibitem [{\citenamefont {Jaffe}(1977)}]{Jaffe:1976yi}%
  \BibitemOpen
  \bibfield  {author} {\bibinfo {author} {\bibfnamefont {R.~L.}\ \bibnamefont
  {Jaffe}},\ }\bibfield  {title} {\bibinfo {title} {{Perhaps a Stable
  Dihyperon}},\ }\href {https://doi.org/10.1103/PhysRevLett.38.195} {\bibfield
  {journal} {\bibinfo  {journal} {Phys. Rev. Lett.}\ }\textbf {\bibinfo
  {volume} {38}},\ \bibinfo {pages} {195} (\bibinfo {year} {1977})},\ \bibinfo
  {note} {[Erratum: Phys.Rev.Lett. 38, 617 (1977)]}\BibitemShut {NoStop}%
\bibitem [{\citenamefont {Farrar}\ and\ \citenamefont
  {Zaharijas}(2004)}]{Farrar:2003qy}%
  \BibitemOpen
  \bibfield  {author} {\bibinfo {author} {\bibfnamefont {G.~R.}\ \bibnamefont
  {Farrar}}\ and\ \bibinfo {author} {\bibfnamefont {G.}~\bibnamefont
  {Zaharijas}},\ }\bibfield  {title} {\bibinfo {title} {{Nuclear and nucleon
  transitions of the H dibaryon}},\ }\href
  {https://doi.org/10.1103/PhysRevD.70.014008} {\bibfield  {journal} {\bibinfo
  {journal} {Phys. Rev. D}\ }\textbf {\bibinfo {volume} {70}},\ \bibinfo
  {pages} {014008} (\bibinfo {year} {2004})},\ \Eprint
  {https://arxiv.org/abs/hep-ph/0308137} {arXiv:hep-ph/0308137} \BibitemShut
  {NoStop}%
\bibitem [{\citenamefont {Farrar}(2017)}]{Farrar:2017eqq}%
  \BibitemOpen
  \bibfield  {author} {\bibinfo {author} {\bibfnamefont {G.~R.}\ \bibnamefont
  {Farrar}},\ }\href@noop {} {\bibinfo {title} {{Stable Sexaquark}}} (\bibinfo
  {year} {2017}),\ \Eprint {https://arxiv.org/abs/1708.08951} {arXiv:1708.08951
  [hep-ph]} \BibitemShut {NoStop}%
\bibitem [{\citenamefont {Kolb}\ and\ \citenamefont
  {Turner}(2019)}]{Kolb:2018bxv}%
  \BibitemOpen
  \bibfield  {author} {\bibinfo {author} {\bibfnamefont {E.~W.}\ \bibnamefont
  {Kolb}}\ and\ \bibinfo {author} {\bibfnamefont {M.~S.}\ \bibnamefont
  {Turner}},\ }\bibfield  {title} {\bibinfo {title} {{Dibaryons cannot be the
  dark matter}},\ }\href {https://doi.org/10.1103/PhysRevD.99.063519}
  {\bibfield  {journal} {\bibinfo  {journal} {Phys. Rev. D}\ }\textbf {\bibinfo
  {volume} {99}},\ \bibinfo {pages} {063519} (\bibinfo {year} {2019})},\
  \Eprint {https://arxiv.org/abs/1809.06003} {arXiv:1809.06003 [hep-ph]}
  \BibitemShut {NoStop}%
\bibitem [{\citenamefont {McDermott}\ \emph {et~al.}(2019)\citenamefont
  {McDermott}, \citenamefont {Reddy},\ and\ \citenamefont
  {Sen}}]{McDermott:2018ofd}%
  \BibitemOpen
  \bibfield  {author} {\bibinfo {author} {\bibfnamefont {S.~D.}\ \bibnamefont
  {McDermott}}, \bibinfo {author} {\bibfnamefont {S.}~\bibnamefont {Reddy}},\
  and\ \bibinfo {author} {\bibfnamefont {S.}~\bibnamefont {Sen}},\ }\bibfield
  {title} {\bibinfo {title} {{Deeply bound dibaryon is incompatible with
  neutron stars and supernovae}},\ }\href
  {https://doi.org/10.1103/PhysRevD.99.035013} {\bibfield  {journal} {\bibinfo
  {journal} {Phys. Rev. D}\ }\textbf {\bibinfo {volume} {99}},\ \bibinfo
  {pages} {035013} (\bibinfo {year} {2019})},\ \Eprint
  {https://arxiv.org/abs/1809.06765} {arXiv:1809.06765 [hep-ph]} \BibitemShut
  {NoStop}%
\bibitem [{\citenamefont {Gross}\ \emph {et~al.}(2018)\citenamefont {Gross},
  \citenamefont {Polosa}, \citenamefont {Strumia}, \citenamefont {Urbano},\
  and\ \citenamefont {Xue}}]{Gross:2018ivp}%
  \BibitemOpen
  \bibfield  {author} {\bibinfo {author} {\bibfnamefont {C.}~\bibnamefont
  {Gross}}, \bibinfo {author} {\bibfnamefont {A.}~\bibnamefont {Polosa}},
  \bibinfo {author} {\bibfnamefont {A.}~\bibnamefont {Strumia}}, \bibinfo
  {author} {\bibfnamefont {A.}~\bibnamefont {Urbano}},\ and\ \bibinfo {author}
  {\bibfnamefont {W.}~\bibnamefont {Xue}},\ }\bibfield  {title} {\bibinfo
  {title} {{Dark Matter in the Standard Model?}},\ }\href
  {https://doi.org/10.1103/PhysRevD.98.063005} {\bibfield  {journal} {\bibinfo
  {journal} {Phys. Rev. D}\ }\textbf {\bibinfo {volume} {98}},\ \bibinfo
  {pages} {063005} (\bibinfo {year} {2018})},\ \Eprint
  {https://arxiv.org/abs/1803.10242} {arXiv:1803.10242 [hep-ph]} \BibitemShut
  {NoStop}%
\bibitem [{\citenamefont {Azizi}\ \emph {et~al.}(2020)\citenamefont {Azizi},
  \citenamefont {Agaev},\ and\ \citenamefont {Sundu}}]{Azizi:2019xla}%
  \BibitemOpen
  \bibfield  {author} {\bibinfo {author} {\bibfnamefont {K.}~\bibnamefont
  {Azizi}}, \bibinfo {author} {\bibfnamefont {S.~S.}\ \bibnamefont {Agaev}},\
  and\ \bibinfo {author} {\bibfnamefont {H.}~\bibnamefont {Sundu}},\ }\bibfield
   {title} {\bibinfo {title} {{The Scalar Hexaquark $uuddss$: a Candidate to
  Dark Matter?}},\ }\href {https://doi.org/10.1088/1361-6471/ab9a0e} {\bibfield
   {journal} {\bibinfo  {journal} {J. Phys. G}\ }\textbf {\bibinfo {volume}
  {47}},\ \bibinfo {pages} {095001} (\bibinfo {year} {2020})},\ \Eprint
  {https://arxiv.org/abs/1904.09913} {arXiv:1904.09913 [hep-ph]} \BibitemShut
  {NoStop}%
\bibitem [{\citenamefont {Moore}\ and\ \citenamefont
  {Slatyer}(2024)}]{Moore:2024mot}%
  \BibitemOpen
  \bibfield  {author} {\bibinfo {author} {\bibfnamefont {M.}~\bibnamefont
  {Moore}}\ and\ \bibinfo {author} {\bibfnamefont {T.~R.}\ \bibnamefont
  {Slatyer}},\ }\bibfield  {title} {\bibinfo {title} {{Cosmology and
  terrestrial signals of sexaquark dark matter}},\ }\href
  {https://doi.org/10.1103/PhysRevD.110.023515} {\bibfield  {journal} {\bibinfo
   {journal} {Phys. Rev. D}\ }\textbf {\bibinfo {volume} {110}},\ \bibinfo
  {pages} {023515} (\bibinfo {year} {2024})},\ \Eprint
  {https://arxiv.org/abs/2403.03972} {arXiv:2403.03972 [hep-ph]} \BibitemShut
  {NoStop}%
\bibitem [{\citenamefont {Dover}\ and\ \citenamefont
  {Walker}(1982)}]{Dover:1982zh}%
  \BibitemOpen
  \bibfield  {author} {\bibinfo {author} {\bibfnamefont {C.~B.}\ \bibnamefont
  {Dover}}\ and\ \bibinfo {author} {\bibfnamefont {G.~E.}\ \bibnamefont
  {Walker}},\ }\bibfield  {title} {\bibinfo {title} {{The interaction of kaons
  with nucleons and nuclei}},\ }\href
  {https://doi.org/10.1016/0370-1573(82)90043-6} {\bibfield  {journal}
  {\bibinfo  {journal} {Phys. Rept.}\ }\textbf {\bibinfo {volume} {89}},\
  \bibinfo {pages} {1} (\bibinfo {year} {1982})}\BibitemShut {NoStop}%
\bibitem [{\citenamefont {Yamamoto}\ \emph {et~al.}(2000)\citenamefont
  {Yamamoto} \emph {et~al.}}]{E885:2000ped}%
  \BibitemOpen
  \bibfield  {author} {\bibinfo {author} {\bibfnamefont {K.}~\bibnamefont
  {Yamamoto}} \emph {et~al.} (\bibinfo {collaboration} {E885}),\ }\bibfield
  {title} {\bibinfo {title} {{Search for double-Lambda hypernuclei and the H
  dibaryon in the (K-,K+) reaction on C-12}},\ }\href
  {https://doi.org/10.1016/S0370-2693(00)00299-9} {\bibfield  {journal}
  {\bibinfo  {journal} {Phys. Lett. B}\ }\textbf {\bibinfo {volume} {478}},\
  \bibinfo {pages} {401} (\bibinfo {year} {2000})}\BibitemShut {NoStop}%
\bibitem [{\citenamefont {Yoon}\ \emph {et~al.}(2007)\citenamefont {Yoon} \emph
  {et~al.}}]{Yoon:2007aq}%
  \BibitemOpen
  \bibfield  {author} {\bibinfo {author} {\bibfnamefont {C.~J.}\ \bibnamefont
  {Yoon}} \emph {et~al.},\ }\bibfield  {title} {\bibinfo {title} {{Search for
  the H-dibaryon resonance in $^{12}\mathrm{C}$
  $({K}^{\ensuremath{-}},{K}^{+}\ensuremath{\Lambda}\ensuremath{\Lambda}X)$}},\
  }\href {https://doi.org/10.1103/PhysRevC.75.022201} {\bibfield  {journal}
  {\bibinfo  {journal} {Phys. Rev. C}\ }\textbf {\bibinfo {volume} {75}},\
  \bibinfo {pages} {022201} (\bibinfo {year} {2007})}\BibitemShut {NoStop}%
\bibitem [{\citenamefont {Takahashi}\ \emph {et~al.}(2001)\citenamefont
  {Takahashi} \emph {et~al.}}]{Takahashi:2001nm}%
  \BibitemOpen
  \bibfield  {author} {\bibinfo {author} {\bibfnamefont {H.}~\bibnamefont
  {Takahashi}} \emph {et~al.},\ }\bibfield  {title} {\bibinfo {title}
  {{Observation of a (Lambda Lambda)He-6 double hypernucleus}},\ }\href
  {https://doi.org/10.1103/PhysRevLett.87.212502} {\bibfield  {journal}
  {\bibinfo  {journal} {Phys. Rev. Lett.}\ }\textbf {\bibinfo {volume} {87}},\
  \bibinfo {pages} {212502} (\bibinfo {year} {2001})}\BibitemShut {NoStop}%
\bibitem [{\citenamefont {Acharya}\ \emph {et~al.}(2019)\citenamefont {Acharya}
  \emph {et~al.}}]{ALICE:2018ysd}%
  \BibitemOpen
  \bibfield  {author} {\bibinfo {author} {\bibfnamefont {S.}~\bibnamefont
  {Acharya}} \emph {et~al.} (\bibinfo {collaboration} {ALICE}),\ }\bibfield
  {title} {\bibinfo {title} {{p-p, p-$\Lambda$ and $\Lambda$-$\Lambda$
  correlations studied via femtoscopy in pp reactions at $\sqrt{s}$ = 7 TeV}},\
  }\href {https://doi.org/10.1103/PhysRevC.99.024001} {\bibfield  {journal}
  {\bibinfo  {journal} {Phys. Rev. C}\ }\textbf {\bibinfo {volume} {99}},\
  \bibinfo {pages} {024001} (\bibinfo {year} {2019})},\ \Eprint
  {https://arxiv.org/abs/1805.12455} {arXiv:1805.12455 [nucl-ex]} \BibitemShut
  {NoStop}%
\bibitem [{\citenamefont {Fabbietti}\ \emph {et~al.}(2021)\citenamefont
  {Fabbietti}, \citenamefont {Mantovani~Sarti},\ and\ \citenamefont
  {Vazquez~Doce}}]{Fabbietti:2020bfg}%
  \BibitemOpen
  \bibfield  {author} {\bibinfo {author} {\bibfnamefont {L.}~\bibnamefont
  {Fabbietti}}, \bibinfo {author} {\bibfnamefont {V.}~\bibnamefont
  {Mantovani~Sarti}},\ and\ \bibinfo {author} {\bibfnamefont {O.}~\bibnamefont
  {Vazquez~Doce}},\ }\bibfield  {title} {\bibinfo {title} {{Study of the Strong
  Interaction Among Hadrons with Correlations at the LHC}},\ }\href
  {https://doi.org/10.1146/annurev-nucl-102419-034438} {\bibfield  {journal}
  {\bibinfo  {journal} {Ann. Rev. Nucl. Part. Sci.}\ }\textbf {\bibinfo
  {volume} {71}},\ \bibinfo {pages} {377} (\bibinfo {year} {2021})},\ \Eprint
  {https://arxiv.org/abs/2012.09806} {arXiv:2012.09806 [nucl-ex]} \BibitemShut
  {NoStop}%
\bibitem [{\citenamefont {Kim}\ \emph {et~al.}(2022)\citenamefont {Kim},
  \citenamefont {Ichikawa}, \citenamefont {Hayakawa},\ and\ \citenamefont
  {Ahn}}]{Kim:2022bwb}%
  \BibitemOpen
  \bibfield  {author} {\bibinfo {author} {\bibfnamefont {S.~H.}\ \bibnamefont
  {Kim}}, \bibinfo {author} {\bibfnamefont {Y.}~\bibnamefont {Ichikawa}},
  \bibinfo {author} {\bibfnamefont {S.}~\bibnamefont {Hayakawa}},\ and\
  \bibinfo {author} {\bibfnamefont {J.~K.}\ \bibnamefont {Ahn}},\ }\bibfield
  {title} {\bibinfo {title} {{Search for the H-Dibaryon near \(\Lambda \Lambda
  \) and \(\Xi ^{ - }p\) Thresholds via \(^{12}\text{C}(K^{ - },K^{ + })\)
  Reactions at J-PARC}},\ }\href {https://doi.org/10.7566/JPSCP.37.021002}
  {\bibfield  {journal} {\bibinfo  {journal} {JPS Conf. Proc.}\ }\textbf
  {\bibinfo {volume} {37}},\ \bibinfo {pages} {021002} (\bibinfo {year}
  {2022})}\BibitemShut {NoStop}%
\bibitem [{\citenamefont {Maury}\ \emph {et~al.}(2014)\citenamefont {Maury},
  \citenamefont {Oelert}, \citenamefont {Bartmann}, \citenamefont
  {Belochitskii}, \citenamefont {Breuker}, \citenamefont {Butin}, \citenamefont
  {Carli}, \citenamefont {Eriksson}, \citenamefont {Pasinelli},\ and\
  \citenamefont {Tranquille}}]{Maury:2014gxa}%
  \BibitemOpen
  \bibfield  {author} {\bibinfo {author} {\bibfnamefont {S.}~\bibnamefont
  {Maury}}, \bibinfo {author} {\bibfnamefont {W.}~\bibnamefont {Oelert}},
  \bibinfo {author} {\bibfnamefont {W.}~\bibnamefont {Bartmann}}, \bibinfo
  {author} {\bibfnamefont {P.}~\bibnamefont {Belochitskii}}, \bibinfo {author}
  {\bibfnamefont {H.}~\bibnamefont {Breuker}}, \bibinfo {author} {\bibfnamefont
  {F.}~\bibnamefont {Butin}}, \bibinfo {author} {\bibfnamefont
  {C.}~\bibnamefont {Carli}}, \bibinfo {author} {\bibfnamefont
  {T.}~\bibnamefont {Eriksson}}, \bibinfo {author} {\bibfnamefont
  {S.}~\bibnamefont {Pasinelli}},\ and\ \bibinfo {author} {\bibfnamefont
  {G.}~\bibnamefont {Tranquille}},\ }\bibfield  {title} {\bibinfo {title}
  {{ELENA: the extra low energy anti-proton facility at CERN}},\ }\href
  {https://doi.org/10.1007/s10751-014-1067-y} {\bibfield  {journal} {\bibinfo
  {journal} {Hyperfine Interact.}\ }\textbf {\bibinfo {volume} {229}},\
  \bibinfo {pages} {105} (\bibinfo {year} {2014})}\BibitemShut {NoStop}%
\bibitem [{\citenamefont {Caravita}\ \emph {et~al.}(2025)\citenamefont
  {Caravita}, \citenamefont {Cridland~Mathad}, \citenamefont {Hangst},
  \citenamefont {Hori}, \citenamefont {Latacz}, \citenamefont {Obertelli},
  \citenamefont {Perez}, \citenamefont {Ulmer},\ and\ \citenamefont
  {Widmann}}]{Caravita:2025peq}%
  \BibitemOpen
  \bibfield  {author} {\bibinfo {author} {\bibfnamefont {R.}~\bibnamefont
  {Caravita}}, \bibinfo {author} {\bibfnamefont {A.}~\bibnamefont
  {Cridland~Mathad}}, \bibinfo {author} {\bibfnamefont {J.~S.}\ \bibnamefont
  {Hangst}}, \bibinfo {author} {\bibfnamefont {M.}~\bibnamefont {Hori}},
  \bibinfo {author} {\bibfnamefont {B.~M.}\ \bibnamefont {Latacz}}, \bibinfo
  {author} {\bibfnamefont {A.}~\bibnamefont {Obertelli}}, \bibinfo {author}
  {\bibfnamefont {P.}~\bibnamefont {Perez}}, \bibinfo {author} {\bibfnamefont
  {S.}~\bibnamefont {Ulmer}},\ and\ \bibinfo {author} {\bibfnamefont
  {E.}~\bibnamefont {Widmann}},\ }\href@noop {} {\bibinfo {title} {{CERN
  AD/ELENA Antimatter Program}}} (\bibinfo {year} {2025}),\ \Eprint
  {https://arxiv.org/abs/2503.22471} {arXiv:2503.22471 [nucl-ex]} \BibitemShut
  {NoStop}%
\bibitem [{\citenamefont {Acharya}\ \emph {et~al.}(2024)\citenamefont {Acharya}
  \emph {et~al.}}]{ALICE:2022wpn}%
  \BibitemOpen
  \bibfield  {author} {\bibinfo {author} {\bibfnamefont {S.}~\bibnamefont
  {Acharya}} \emph {et~al.} (\bibinfo {collaboration} {ALICE}),\ }\bibfield
  {title} {\bibinfo {title} {{The ALICE experiment: a journey through QCD}},\
  }\href {https://doi.org/10.1140/epjc/s10052-024-12935-y} {\bibfield
  {journal} {\bibinfo  {journal} {Eur. Phys. J. C}\ }\textbf {\bibinfo {volume}
  {84}},\ \bibinfo {pages} {813} (\bibinfo {year} {2024})},\ \Eprint
  {https://arxiv.org/abs/2211.04384} {arXiv:2211.04384 [nucl-ex]} \BibitemShut
  {NoStop}%
\bibitem [{\citenamefont {Gal}\ \emph {et~al.}(2016)\citenamefont {Gal},
  \citenamefont {Hungerford},\ and\ \citenamefont {Millener}}]{Gal:2016boi}%
  \BibitemOpen
  \bibfield  {author} {\bibinfo {author} {\bibfnamefont {A.}~\bibnamefont
  {Gal}}, \bibinfo {author} {\bibfnamefont {E.~V.}\ \bibnamefont
  {Hungerford}},\ and\ \bibinfo {author} {\bibfnamefont {D.~J.}\ \bibnamefont
  {Millener}},\ }\bibfield  {title} {\bibinfo {title} {{Strangeness in nuclear
  physics}},\ }\href {https://doi.org/10.1103/RevModPhys.88.035004} {\bibfield
  {journal} {\bibinfo  {journal} {Rev. Mod. Phys.}\ }\textbf {\bibinfo {volume}
  {88}},\ \bibinfo {pages} {035004} (\bibinfo {year} {2016})},\ \Eprint
  {https://arxiv.org/abs/1605.00557} {arXiv:1605.00557 [nucl-th]} \BibitemShut
  {NoStop}%
\bibitem [{\citenamefont {Mackenzie}\ and\ \citenamefont
  {Thacker}(1985)}]{Mackenzie:1985vv}%
  \BibitemOpen
  \bibfield  {author} {\bibinfo {author} {\bibfnamefont {P.~B.}\ \bibnamefont
  {Mackenzie}}\ and\ \bibinfo {author} {\bibfnamefont {H.~B.}\ \bibnamefont
  {Thacker}},\ }\bibfield  {title} {\bibinfo {title} {{Evidence Against a
  Stable Dibaryon from Lattice QCD}},\ }\href
  {https://doi.org/10.1103/PhysRevLett.55.2539} {\bibfield  {journal} {\bibinfo
   {journal} {Phys. Rev. Lett.}\ }\textbf {\bibinfo {volume} {55}},\ \bibinfo
  {pages} {2539} (\bibinfo {year} {1985})}\BibitemShut {NoStop}%
\bibitem [{\citenamefont {Iwasaki}\ \emph {et~al.}(1988)\citenamefont
  {Iwasaki}, \citenamefont {Yoshie},\ and\ \citenamefont
  {Tsuboi}}]{Iwasaki:1987db}%
  \BibitemOpen
  \bibfield  {author} {\bibinfo {author} {\bibfnamefont {Y.}~\bibnamefont
  {Iwasaki}}, \bibinfo {author} {\bibfnamefont {T.}~\bibnamefont {Yoshie}},\
  and\ \bibinfo {author} {\bibfnamefont {Y.}~\bibnamefont {Tsuboi}},\
  }\bibfield  {title} {\bibinfo {title} {{The $H$ Dibaryon in Lattice {QCD}}},\
  }\href {https://doi.org/10.1103/PhysRevLett.60.1371} {\bibfield  {journal}
  {\bibinfo  {journal} {Phys. Rev. Lett.}\ }\textbf {\bibinfo {volume} {60}},\
  \bibinfo {pages} {1371} (\bibinfo {year} {1988})}\BibitemShut {NoStop}%
\bibitem [{\citenamefont {Pochinsky}\ \emph {et~al.}(1999)\citenamefont
  {Pochinsky}, \citenamefont {Negele},\ and\ \citenamefont
  {Scarlet}}]{Pochinsky:1998zi}%
  \BibitemOpen
  \bibfield  {author} {\bibinfo {author} {\bibfnamefont {A.}~\bibnamefont
  {Pochinsky}}, \bibinfo {author} {\bibfnamefont {J.~W.}\ \bibnamefont
  {Negele}},\ and\ \bibinfo {author} {\bibfnamefont {B.}~\bibnamefont
  {Scarlet}},\ }\bibfield  {title} {\bibinfo {title} {{Lattice study of the H
  dibaryon}},\ }\href {https://doi.org/10.1016/S0920-5632(99)85040-3}
  {\bibfield  {journal} {\bibinfo  {journal} {Nucl. Phys. B Proc. Suppl.}\
  }\textbf {\bibinfo {volume} {73}},\ \bibinfo {pages} {255} (\bibinfo {year}
  {1999})},\ \Eprint {https://arxiv.org/abs/hep-lat/9809077}
  {arXiv:hep-lat/9809077} \BibitemShut {NoStop}%
\bibitem [{\citenamefont {Wetzorke}\ and\ \citenamefont
  {Karsch}(2003)}]{Wetzorke:2002mx}%
  \BibitemOpen
  \bibfield  {author} {\bibinfo {author} {\bibfnamefont {I.}~\bibnamefont
  {Wetzorke}}\ and\ \bibinfo {author} {\bibfnamefont {F.}~\bibnamefont
  {Karsch}},\ }\bibfield  {title} {\bibinfo {title} {{The H dibaryon on the
  lattice}},\ }\href {https://doi.org/10.1016/S0920-5632(03)01531-7} {\bibfield
   {journal} {\bibinfo  {journal} {Nucl. Phys. B Proc. Suppl.}\ }\textbf
  {\bibinfo {volume} {119}},\ \bibinfo {pages} {278} (\bibinfo {year}
  {2003})},\ \Eprint {https://arxiv.org/abs/hep-lat/0208029}
  {arXiv:hep-lat/0208029} \BibitemShut {NoStop}%
\bibitem [{\citenamefont {Luo}\ \emph {et~al.}(2007)\citenamefont {Luo},
  \citenamefont {Loan},\ and\ \citenamefont {Luo}}]{Luo:2007zzb}%
  \BibitemOpen
  \bibfield  {author} {\bibinfo {author} {\bibfnamefont {Z.-H.}\ \bibnamefont
  {Luo}}, \bibinfo {author} {\bibfnamefont {M.}~\bibnamefont {Loan}},\ and\
  \bibinfo {author} {\bibfnamefont {X.-Q.}\ \bibnamefont {Luo}},\ }\bibfield
  {title} {\bibinfo {title} {{H-dibaryon from lattice QCD with improved
  anisotropic actions}},\ }\href {https://doi.org/10.1142/S0217732307023171}
  {\bibfield  {journal} {\bibinfo  {journal} {Mod. Phys. Lett. A}\ }\textbf
  {\bibinfo {volume} {22}},\ \bibinfo {pages} {591} (\bibinfo {year} {2007})},\
  \Eprint {https://arxiv.org/abs/0803.3171} {arXiv:0803.3171 [hep-lat]}
  \BibitemShut {NoStop}%
\bibitem [{\citenamefont {Beane}\ \emph {et~al.}(2010)\citenamefont {Beane},
  \citenamefont {Detmold}, \citenamefont {Lin}, \citenamefont {Luu},
  \citenamefont {Orginos}, \citenamefont {Savage}, \citenamefont {Torok},\ and\
  \citenamefont {Walker-Loud}}]{Beane:2009py}%
  \BibitemOpen
  \bibfield  {author} {\bibinfo {author} {\bibfnamefont {S.~R.}\ \bibnamefont
  {Beane}}, \bibinfo {author} {\bibfnamefont {W.}~\bibnamefont {Detmold}},
  \bibinfo {author} {\bibfnamefont {H.-W.}\ \bibnamefont {Lin}}, \bibinfo
  {author} {\bibfnamefont {T.~C.}\ \bibnamefont {Luu}}, \bibinfo {author}
  {\bibfnamefont {K.}~\bibnamefont {Orginos}}, \bibinfo {author} {\bibfnamefont
  {M.~J.}\ \bibnamefont {Savage}}, \bibinfo {author} {\bibfnamefont
  {A.}~\bibnamefont {Torok}},\ and\ \bibinfo {author} {\bibfnamefont
  {A.}~\bibnamefont {Walker-Loud}} (\bibinfo {collaboration} {NPLQCD}),\
  }\bibfield  {title} {\bibinfo {title} {{High Statistics Analysis using
  Anisotropic Clover Lattices: (III) Baryon-Baryon Interactions}},\ }\href
  {https://doi.org/10.1103/PhysRevD.81.054505} {\bibfield  {journal} {\bibinfo
  {journal} {Phys. Rev. D}\ }\textbf {\bibinfo {volume} {81}},\ \bibinfo
  {pages} {054505} (\bibinfo {year} {2010})},\ \Eprint
  {https://arxiv.org/abs/0912.4243} {arXiv:0912.4243 [hep-lat]} \BibitemShut
  {NoStop}%
\bibitem [{\citenamefont {Luo}\ \emph {et~al.}(2011)\citenamefont {Luo},
  \citenamefont {Loan},\ and\ \citenamefont {Liu}}]{Luo:2011ar}%
  \BibitemOpen
  \bibfield  {author} {\bibinfo {author} {\bibfnamefont {Z.-H.}\ \bibnamefont
  {Luo}}, \bibinfo {author} {\bibfnamefont {M.}~\bibnamefont {Loan}},\ and\
  \bibinfo {author} {\bibfnamefont {Y.}~\bibnamefont {Liu}},\ }\bibfield
  {title} {\bibinfo {title} {{Search for H dibaryon on the lattice}},\ }\href
  {https://doi.org/10.1103/PhysRevD.84.034502} {\bibfield  {journal} {\bibinfo
  {journal} {Phys. Rev. D}\ }\textbf {\bibinfo {volume} {84}},\ \bibinfo
  {pages} {034502} (\bibinfo {year} {2011})},\ \Eprint
  {https://arxiv.org/abs/1106.1945} {arXiv:1106.1945 [hep-lat]} \BibitemShut
  {NoStop}%
\bibitem [{\citenamefont {Beane}\ \emph
  {et~al.}(2011{\natexlab{a}})\citenamefont {Beane} \emph
  {et~al.}}]{NPLQCD:2010ocs}%
  \BibitemOpen
  \bibfield  {author} {\bibinfo {author} {\bibfnamefont {S.~R.}\ \bibnamefont
  {Beane}} \emph {et~al.} (\bibinfo {collaboration} {NPLQCD}),\ }\bibfield
  {title} {\bibinfo {title} {{Evidence for a Bound H-dibaryon from Lattice
  QCD}},\ }\href {https://doi.org/10.1103/PhysRevLett.106.162001} {\bibfield
  {journal} {\bibinfo  {journal} {Phys. Rev. Lett.}\ }\textbf {\bibinfo
  {volume} {106}},\ \bibinfo {pages} {162001} (\bibinfo {year}
  {2011}{\natexlab{a}})},\ \Eprint {https://arxiv.org/abs/1012.3812}
  {arXiv:1012.3812 [hep-lat]} \BibitemShut {NoStop}%
\bibitem [{\citenamefont {Inoue}\ \emph {et~al.}(2011)\citenamefont {Inoue},
  \citenamefont {Ishii}, \citenamefont {Aoki}, \citenamefont {Doi},
  \citenamefont {Hatsuda}, \citenamefont {Ikeda}, \citenamefont {Murano},
  \citenamefont {Nemura},\ and\ \citenamefont {Sasaki}}]{Inoue:2010es}%
  \BibitemOpen
  \bibfield  {author} {\bibinfo {author} {\bibfnamefont {T.}~\bibnamefont
  {Inoue}}, \bibinfo {author} {\bibfnamefont {N.}~\bibnamefont {Ishii}},
  \bibinfo {author} {\bibfnamefont {S.}~\bibnamefont {Aoki}}, \bibinfo {author}
  {\bibfnamefont {T.}~\bibnamefont {Doi}}, \bibinfo {author} {\bibfnamefont
  {T.}~\bibnamefont {Hatsuda}}, \bibinfo {author} {\bibfnamefont
  {Y.}~\bibnamefont {Ikeda}}, \bibinfo {author} {\bibfnamefont
  {K.}~\bibnamefont {Murano}}, \bibinfo {author} {\bibfnamefont
  {H.}~\bibnamefont {Nemura}},\ and\ \bibinfo {author} {\bibfnamefont
  {K.}~\bibnamefont {Sasaki}} (\bibinfo {collaboration} {HAL QCD}),\ }\bibfield
   {title} {\bibinfo {title} {{Bound H-dibaryon in Flavor SU(3) Limit of
  Lattice QCD}},\ }\href {https://doi.org/10.1103/PhysRevLett.106.162002}
  {\bibfield  {journal} {\bibinfo  {journal} {Phys. Rev. Lett.}\ }\textbf
  {\bibinfo {volume} {106}},\ \bibinfo {pages} {162002} (\bibinfo {year}
  {2011})},\ \Eprint {https://arxiv.org/abs/1012.5928} {arXiv:1012.5928
  [hep-lat]} \BibitemShut {NoStop}%
\bibitem [{\citenamefont {Inoue}\ \emph {et~al.}(2012)\citenamefont {Inoue},
  \citenamefont {Aoki}, \citenamefont {Doi}, \citenamefont {Hatsuda},
  \citenamefont {Ikeda}, \citenamefont {Ishii}, \citenamefont {Murano},
  \citenamefont {Nemura},\ and\ \citenamefont {Sasaki}}]{Inoue:2011ai}%
  \BibitemOpen
  \bibfield  {author} {\bibinfo {author} {\bibfnamefont {T.}~\bibnamefont
  {Inoue}}, \bibinfo {author} {\bibfnamefont {S.}~\bibnamefont {Aoki}},
  \bibinfo {author} {\bibfnamefont {T.}~\bibnamefont {Doi}}, \bibinfo {author}
  {\bibfnamefont {T.}~\bibnamefont {Hatsuda}}, \bibinfo {author} {\bibfnamefont
  {Y.}~\bibnamefont {Ikeda}}, \bibinfo {author} {\bibfnamefont
  {N.}~\bibnamefont {Ishii}}, \bibinfo {author} {\bibfnamefont
  {K.}~\bibnamefont {Murano}}, \bibinfo {author} {\bibfnamefont
  {H.}~\bibnamefont {Nemura}},\ and\ \bibinfo {author} {\bibfnamefont
  {K.}~\bibnamefont {Sasaki}} (\bibinfo {collaboration} {HAL QCD}),\ }\bibfield
   {title} {\bibinfo {title} {{Two-Baryon Potentials and H-Dibaryon from
  3-flavor Lattice QCD Simulations}},\ }\href
  {https://doi.org/10.1016/j.nuclphysa.2012.02.008} {\bibfield  {journal}
  {\bibinfo  {journal} {Nucl. Phys. A}\ }\textbf {\bibinfo {volume} {881}},\
  \bibinfo {pages} {28} (\bibinfo {year} {2012})},\ \Eprint
  {https://arxiv.org/abs/1112.5926} {arXiv:1112.5926 [hep-lat]} \BibitemShut
  {NoStop}%
\bibitem [{\citenamefont {Beane}\ \emph {et~al.}(2013)\citenamefont {Beane},
  \citenamefont {Chang}, \citenamefont {Cohen}, \citenamefont {Detmold},
  \citenamefont {Lin}, \citenamefont {Luu}, \citenamefont {Orginos},
  \citenamefont {Parre\~no}, \citenamefont {Savage},\ and\ \citenamefont
  {Walker-Loud}}]{NPLQCD:2012mex}%
  \BibitemOpen
  \bibfield  {author} {\bibinfo {author} {\bibfnamefont {S.~R.}\ \bibnamefont
  {Beane}}, \bibinfo {author} {\bibfnamefont {E.}~\bibnamefont {Chang}},
  \bibinfo {author} {\bibfnamefont {S.~D.}\ \bibnamefont {Cohen}}, \bibinfo
  {author} {\bibfnamefont {W.}~\bibnamefont {Detmold}}, \bibinfo {author}
  {\bibfnamefont {H.~W.}\ \bibnamefont {Lin}}, \bibinfo {author} {\bibfnamefont
  {T.~C.}\ \bibnamefont {Luu}}, \bibinfo {author} {\bibfnamefont
  {K.}~\bibnamefont {Orginos}}, \bibinfo {author} {\bibfnamefont
  {A.}~\bibnamefont {Parre\~no}}, \bibinfo {author} {\bibfnamefont {M.~J.}\
  \bibnamefont {Savage}},\ and\ \bibinfo {author} {\bibfnamefont
  {A.}~\bibnamefont {Walker-Loud}} (\bibinfo {collaboration} {NPLQCD}),\
  }\bibfield  {title} {\bibinfo {title} {{Light Nuclei and Hypernuclei from
  Quantum Chromodynamics in the Limit of SU(3) Flavor Symmetry}},\ }\href
  {https://doi.org/10.1103/PhysRevD.87.034506} {\bibfield  {journal} {\bibinfo
  {journal} {Phys. Rev. D}\ }\textbf {\bibinfo {volume} {87}},\ \bibinfo
  {pages} {034506} (\bibinfo {year} {2013})},\ \Eprint
  {https://arxiv.org/abs/1206.5219} {arXiv:1206.5219 [hep-lat]} \BibitemShut
  {NoStop}%
\bibitem [{\citenamefont {Sasaki}\ \emph {et~al.}(2016)\citenamefont {Sasaki}
  \emph {et~al.}}]{Sasaki:2016gpc}%
  \BibitemOpen
  \bibfield  {author} {\bibinfo {author} {\bibfnamefont {K.}~\bibnamefont
  {Sasaki}} \emph {et~al.},\ }\bibfield  {title} {\bibinfo {title} {{First
  results of baryon interactions from lattice QCD with physical masses (3) --
  Strangeness $S=-2$ two-baryon system}},\ }\href
  {https://doi.org/10.22323/1.251.0088} {\bibfield  {journal} {\bibinfo
  {journal} {PoS}\ }\textbf {\bibinfo {volume} {LATTICE2015}},\ \bibinfo
  {pages} {088} (\bibinfo {year} {2016})}\BibitemShut {NoStop}%
\bibitem [{\citenamefont {Wagman}\ \emph {et~al.}(2017)\citenamefont {Wagman},
  \citenamefont {Winter}, \citenamefont {Chang}, \citenamefont {Davoudi},
  \citenamefont {Detmold}, \citenamefont {Orginos}, \citenamefont {Savage},\
  and\ \citenamefont {Shanahan}}]{Wagman:2017tmp}%
  \BibitemOpen
  \bibfield  {author} {\bibinfo {author} {\bibfnamefont {M.~L.}\ \bibnamefont
  {Wagman}}, \bibinfo {author} {\bibfnamefont {F.}~\bibnamefont {Winter}},
  \bibinfo {author} {\bibfnamefont {E.}~\bibnamefont {Chang}}, \bibinfo
  {author} {\bibfnamefont {Z.}~\bibnamefont {Davoudi}}, \bibinfo {author}
  {\bibfnamefont {W.}~\bibnamefont {Detmold}}, \bibinfo {author} {\bibfnamefont
  {K.}~\bibnamefont {Orginos}}, \bibinfo {author} {\bibfnamefont {M.~J.}\
  \bibnamefont {Savage}},\ and\ \bibinfo {author} {\bibfnamefont {P.~E.}\
  \bibnamefont {Shanahan}},\ }\bibfield  {title} {\bibinfo {title}
  {{Baryon-Baryon Interactions and Spin-Flavor Symmetry from Lattice Quantum
  Chromodynamics}},\ }\href {https://doi.org/10.1103/PhysRevD.96.114510}
  {\bibfield  {journal} {\bibinfo  {journal} {Phys. Rev. D}\ }\textbf {\bibinfo
  {volume} {96}},\ \bibinfo {pages} {114510} (\bibinfo {year} {2017})},\
  \Eprint {https://arxiv.org/abs/1706.06550} {arXiv:1706.06550 [hep-lat]}
  \BibitemShut {NoStop}%
\bibitem [{\citenamefont {Francis}\ \emph {et~al.}(2019)\citenamefont
  {Francis}, \citenamefont {Green}, \citenamefont {Junnarkar}, \citenamefont
  {Miao}, \citenamefont {Rae},\ and\ \citenamefont {Wittig}}]{Francis:2018qch}%
  \BibitemOpen
  \bibfield  {author} {\bibinfo {author} {\bibfnamefont {A.}~\bibnamefont
  {Francis}}, \bibinfo {author} {\bibfnamefont {J.~R.}\ \bibnamefont {Green}},
  \bibinfo {author} {\bibfnamefont {P.~M.}\ \bibnamefont {Junnarkar}}, \bibinfo
  {author} {\bibfnamefont {C.}~\bibnamefont {Miao}}, \bibinfo {author}
  {\bibfnamefont {T.~D.}\ \bibnamefont {Rae}},\ and\ \bibinfo {author}
  {\bibfnamefont {H.}~\bibnamefont {Wittig}},\ }\bibfield  {title} {\bibinfo
  {title} {{Lattice QCD study of the $H$ dibaryon using hexaquark and
  two-baryon interpolators}},\ }\href
  {https://doi.org/10.1103/PhysRevD.99.074505} {\bibfield  {journal} {\bibinfo
  {journal} {Phys. Rev. D}\ }\textbf {\bibinfo {volume} {99}},\ \bibinfo
  {pages} {074505} (\bibinfo {year} {2019})},\ \Eprint
  {https://arxiv.org/abs/1805.03966} {arXiv:1805.03966 [hep-lat]} \BibitemShut
  {NoStop}%
\bibitem [{\citenamefont {Green}\ \emph {et~al.}(2021)\citenamefont {Green},
  \citenamefont {Hanlon}, \citenamefont {Junnarkar},\ and\ \citenamefont
  {Wittig}}]{Green:2021qol}%
  \BibitemOpen
  \bibfield  {author} {\bibinfo {author} {\bibfnamefont {J.~R.}\ \bibnamefont
  {Green}}, \bibinfo {author} {\bibfnamefont {A.~D.}\ \bibnamefont {Hanlon}},
  \bibinfo {author} {\bibfnamefont {P.~M.}\ \bibnamefont {Junnarkar}},\ and\
  \bibinfo {author} {\bibfnamefont {H.}~\bibnamefont {Wittig}},\ }\bibfield
  {title} {\bibinfo {title} {{Weakly bound $H$ dibaryon from
  SU(3)-flavor-symmetric QCD}},\ }\href
  {https://doi.org/10.1103/PhysRevLett.127.242003} {\bibfield  {journal}
  {\bibinfo  {journal} {Phys. Rev. Lett.}\ }\textbf {\bibinfo {volume} {127}},\
  \bibinfo {pages} {242003} (\bibinfo {year} {2021})},\ \Eprint
  {https://arxiv.org/abs/2103.01054} {arXiv:2103.01054 [hep-lat]} \BibitemShut
  {NoStop}%
\bibitem [{\citenamefont {Raposo}\ \emph {et~al.}(2026)\citenamefont {Raposo}
  \emph {et~al.}}]{BaSc:2026fdy}%
  \BibitemOpen
  \bibfield  {author} {\bibinfo {author} {\bibfnamefont {A.~B.}\ \bibnamefont
  {Raposo}} \emph {et~al.} (\bibinfo {collaboration} {BaSc}),\ }\bibfield
  {title} {\bibinfo {title} {{Preliminary study of the $H$ dibaryon in $N_{\rm
  f}=2+1$ lattice QCD}},\ }in\ \href@noop {} {\emph {\bibinfo {booktitle}
  {{42th International Symposium on Lattice Field Theory}}}}\ (\bibinfo {year}
  {2026})\ \Eprint {https://arxiv.org/abs/2603.00698} {arXiv:2603.00698
  [hep-lat]} \BibitemShut {NoStop}%
\bibitem [{\citenamefont {Beane}\ \emph
  {et~al.}(2011{\natexlab{b}})\citenamefont {Beane} \emph
  {et~al.}}]{Beane:2011zpa}%
  \BibitemOpen
  \bibfield  {author} {\bibinfo {author} {\bibfnamefont {S.~R.}\ \bibnamefont
  {Beane}} \emph {et~al.},\ }\bibfield  {title} {\bibinfo {title} {{Present
  Constraints on the H-dibaryon at the Physical Point from Lattice QCD}},\
  }\href {https://doi.org/10.1142/S0217732311036978} {\bibfield  {journal}
  {\bibinfo  {journal} {Mod. Phys. Lett. A}\ }\textbf {\bibinfo {volume}
  {26}},\ \bibinfo {pages} {2587} (\bibinfo {year} {2011}{\natexlab{b}})},\
  \Eprint {https://arxiv.org/abs/1103.2821} {arXiv:1103.2821 [hep-lat]}
  \BibitemShut {NoStop}%
\bibitem [{\citenamefont {Hu}\ and\ \citenamefont {Guo}(2026)}]{Hu:2026pyr}%
  \BibitemOpen
  \bibfield  {author} {\bibinfo {author} {\bibfnamefont {T.-R.}\ \bibnamefont
  {Hu}}\ and\ \bibinfo {author} {\bibfnamefont {F.-K.}\ \bibnamefont {Guo}},\
  }\href@noop {} {\bibinfo {title} {{$H$ dibaryon and its cousins from
  SU(6)-constrained baryon-baryon interaction}}} (\bibinfo {year} {2026}),\
  \Eprint {https://arxiv.org/abs/2601.14922} {arXiv:2601.14922 [nucl-th]}
  \BibitemShut {NoStop}%
\bibitem [{\citenamefont {Shanahan}\ \emph {et~al.}(2011)\citenamefont
  {Shanahan}, \citenamefont {Thomas},\ and\ \citenamefont
  {Young}}]{Shanahan:2011su}%
  \BibitemOpen
  \bibfield  {author} {\bibinfo {author} {\bibfnamefont {P.~E.}\ \bibnamefont
  {Shanahan}}, \bibinfo {author} {\bibfnamefont {A.~W.}\ \bibnamefont
  {Thomas}},\ and\ \bibinfo {author} {\bibfnamefont {R.~D.}\ \bibnamefont
  {Young}},\ }\bibfield  {title} {\bibinfo {title} {{Mass of the H-dibaryon}},\
  }\href {https://doi.org/10.1103/PhysRevLett.107.092004} {\bibfield  {journal}
  {\bibinfo  {journal} {Phys. Rev. Lett.}\ }\textbf {\bibinfo {volume} {107}},\
  \bibinfo {pages} {092004} (\bibinfo {year} {2011})},\ \Eprint
  {https://arxiv.org/abs/1106.2851} {arXiv:1106.2851 [nucl-th]} \BibitemShut
  {NoStop}%
\bibitem [{\citenamefont {Haidenbauer}\ and\ \citenamefont
  {Meissner}(2011)}]{Haidenbauer:2011ah}%
  \BibitemOpen
  \bibfield  {author} {\bibinfo {author} {\bibfnamefont {J.}~\bibnamefont
  {Haidenbauer}}\ and\ \bibinfo {author} {\bibfnamefont {U.-G.}\ \bibnamefont
  {Meissner}},\ }\bibfield  {title} {\bibinfo {title} {{To bind or not to bind:
  The H-dibaryon in light of chiral effective field theory}},\ }\href
  {https://doi.org/10.1016/j.physletb.2011.10.070} {\bibfield  {journal}
  {\bibinfo  {journal} {Phys. Lett. B}\ }\textbf {\bibinfo {volume} {706}},\
  \bibinfo {pages} {100} (\bibinfo {year} {2011})},\ \Eprint
  {https://arxiv.org/abs/1109.3590} {arXiv:1109.3590 [hep-ph]} \BibitemShut
  {NoStop}%
\bibitem [{\citenamefont {Haidenbauer}\ and\ \citenamefont
  {Meissner}(2012)}]{Haidenbauer:2011za}%
  \BibitemOpen
  \bibfield  {author} {\bibinfo {author} {\bibfnamefont {J.}~\bibnamefont
  {Haidenbauer}}\ and\ \bibinfo {author} {\bibfnamefont {U.~G.}\ \bibnamefont
  {Meissner}},\ }\bibfield  {title} {\bibinfo {title} {{Exotic bound states of
  two baryons in light of chiral effective field theory}},\ }\href
  {https://doi.org/10.1016/j.nuclphysa.2012.01.021} {\bibfield  {journal}
  {\bibinfo  {journal} {Nucl. Phys. A}\ }\textbf {\bibinfo {volume} {881}},\
  \bibinfo {pages} {44} (\bibinfo {year} {2012})},\ \Eprint
  {https://arxiv.org/abs/1111.4069} {arXiv:1111.4069 [nucl-th]} \BibitemShut
  {NoStop}%
\bibitem [{\citenamefont {Shanahan}\ \emph {et~al.}(2014)\citenamefont
  {Shanahan}, \citenamefont {Thomas},\ and\ \citenamefont
  {Young}}]{Shanahan:2013yta}%
  \BibitemOpen
  \bibfield  {author} {\bibinfo {author} {\bibfnamefont {P.~E.}\ \bibnamefont
  {Shanahan}}, \bibinfo {author} {\bibfnamefont {A.~W.}\ \bibnamefont
  {Thomas}},\ and\ \bibinfo {author} {\bibfnamefont {R.~D.}\ \bibnamefont
  {Young}},\ }\bibfield  {title} {\bibinfo {title} {{Updated Analysis of the
  Mass of the H Dibaryon from Lattice QCD}},\ }\href
  {https://doi.org/10.7566/JPSCP.1.013028} {\bibfield  {journal} {\bibinfo
  {journal} {JPS Conf. Proc.}\ }\textbf {\bibinfo {volume} {1}},\ \bibinfo
  {pages} {013028} (\bibinfo {year} {2014})},\ \Eprint
  {https://arxiv.org/abs/1308.1748} {arXiv:1308.1748 [nucl-th]} \BibitemShut
  {NoStop}%
\bibitem [{\citenamefont {Yamaguchi}\ and\ \citenamefont
  {Hyodo}(2016)}]{Yamaguchi:2016kxa}%
  \BibitemOpen
  \bibfield  {author} {\bibinfo {author} {\bibfnamefont {Y.}~\bibnamefont
  {Yamaguchi}}\ and\ \bibinfo {author} {\bibfnamefont {T.}~\bibnamefont
  {Hyodo}},\ }\bibfield  {title} {\bibinfo {title} {{Quark-mass dependence of
  the H dibaryon in $\Lambda\Lambda$ scattering}},\ }\href
  {https://doi.org/10.1103/PhysRevC.94.065207} {\bibfield  {journal} {\bibinfo
  {journal} {Phys. Rev. C}\ }\textbf {\bibinfo {volume} {94}},\ \bibinfo
  {pages} {065207} (\bibinfo {year} {2016})},\ \Eprint
  {https://arxiv.org/abs/1607.04053} {arXiv:1607.04053 [hep-ph]} \BibitemShut
  {NoStop}%
\bibitem [{\citenamefont {Iritani}\ \emph {et~al.}(2016)\citenamefont
  {Iritani}, \citenamefont {Doi}, \citenamefont {Aoki}, \citenamefont {Gongyo},
  \citenamefont {Hatsuda}, \citenamefont {Ikeda}, \citenamefont {Inoue},
  \citenamefont {Ishii}, \citenamefont {Murano}, \citenamefont {Nemura},
  \citenamefont {Sasaki},\ and\ \citenamefont
  {collaboration}}]{Iritani:2016jie}%
  \BibitemOpen
  \bibfield  {author} {\bibinfo {author} {\bibfnamefont {T.}~\bibnamefont
  {Iritani}}, \bibinfo {author} {\bibfnamefont {T.}~\bibnamefont {Doi}},
  \bibinfo {author} {\bibfnamefont {S.}~\bibnamefont {Aoki}}, \bibinfo {author}
  {\bibfnamefont {S.}~\bibnamefont {Gongyo}}, \bibinfo {author} {\bibfnamefont
  {T.}~\bibnamefont {Hatsuda}}, \bibinfo {author} {\bibfnamefont
  {Y.}~\bibnamefont {Ikeda}}, \bibinfo {author} {\bibfnamefont
  {T.}~\bibnamefont {Inoue}}, \bibinfo {author} {\bibfnamefont
  {N.}~\bibnamefont {Ishii}}, \bibinfo {author} {\bibfnamefont
  {K.}~\bibnamefont {Murano}}, \bibinfo {author} {\bibfnamefont
  {H.}~\bibnamefont {Nemura}}, \bibinfo {author} {\bibfnamefont
  {K.}~\bibnamefont {Sasaki}},\ and\ \bibinfo {author} {\bibfnamefont
  {T.~H.~Q.}\ \bibnamefont {collaboration}},\ }\bibfield  {title} {\bibinfo
  {title} {{Mirage in Temporal Correlation functions for Baryon-Baryon
  Interactions in Lattice QCD}},\ }\href
  {https://doi.org/10.1007/JHEP10(2016)101} {\bibfield  {journal} {\bibinfo
  {journal} {JHEP}\ }\textbf {\bibinfo {volume} {10}},\ \bibinfo {pages}
  {101}},\ \Eprint {https://arxiv.org/abs/1607.06371} {arXiv:1607.06371
  [hep-lat]} \BibitemShut {NoStop}%
\bibitem [{\citenamefont {Amarasinghe}\ \emph {et~al.}(2023)\citenamefont
  {Amarasinghe}, \citenamefont {Baghdadi}, \citenamefont {Davoudi},
  \citenamefont {Detmold}, \citenamefont {Illa}, \citenamefont {Parre\~no},
  \citenamefont {Pochinsky}, \citenamefont {Shanahan},\ and\ \citenamefont
  {Wagman}}]{Amarasinghe:2021lqa}%
  \BibitemOpen
  \bibfield  {author} {\bibinfo {author} {\bibfnamefont {S.}~\bibnamefont
  {Amarasinghe}}, \bibinfo {author} {\bibfnamefont {R.}~\bibnamefont
  {Baghdadi}}, \bibinfo {author} {\bibfnamefont {Z.}~\bibnamefont {Davoudi}},
  \bibinfo {author} {\bibfnamefont {W.}~\bibnamefont {Detmold}}, \bibinfo
  {author} {\bibfnamefont {M.}~\bibnamefont {Illa}}, \bibinfo {author}
  {\bibfnamefont {A.}~\bibnamefont {Parre\~no}}, \bibinfo {author}
  {\bibfnamefont {A.~V.}\ \bibnamefont {Pochinsky}}, \bibinfo {author}
  {\bibfnamefont {P.~E.}\ \bibnamefont {Shanahan}},\ and\ \bibinfo {author}
  {\bibfnamefont {M.~L.}\ \bibnamefont {Wagman}},\ }\bibfield  {title}
  {\bibinfo {title} {{Variational study of two-nucleon systems with lattice
  QCD}},\ }\href {https://doi.org/10.1103/PhysRevD.107.094508} {\bibfield
  {journal} {\bibinfo  {journal} {Phys. Rev. D}\ }\textbf {\bibinfo {volume}
  {107}},\ \bibinfo {pages} {094508} (\bibinfo {year} {2023})},\ \Eprint
  {https://arxiv.org/abs/2108.10835} {arXiv:2108.10835 [hep-lat]} \BibitemShut
  {NoStop}%
\bibitem [{\citenamefont {Detmold}\ \emph
  {et~al.}(2026{\natexlab{a}})\citenamefont {Detmold}, \citenamefont {Grebe},
  \citenamefont {Hackett}, \citenamefont {Illa}, \citenamefont {Perry},
  \citenamefont {Shanahan},\ and\ \citenamefont {Wagman}}]{Detmold:2026shh}%
  \BibitemOpen
  \bibfield  {author} {\bibinfo {author} {\bibfnamefont {W.}~\bibnamefont
  {Detmold}}, \bibinfo {author} {\bibfnamefont {A.~V.}\ \bibnamefont {Grebe}},
  \bibinfo {author} {\bibfnamefont {D.~C.}\ \bibnamefont {Hackett}}, \bibinfo
  {author} {\bibfnamefont {M.}~\bibnamefont {Illa}}, \bibinfo {author}
  {\bibfnamefont {R.~J.}\ \bibnamefont {Perry}}, \bibinfo {author}
  {\bibfnamefont {P.~E.}\ \bibnamefont {Shanahan}},\ and\ \bibinfo {author}
  {\bibfnamefont {M.~L.}\ \bibnamefont {Wagman}} (\bibinfo {collaboration}
  {NPLQCD}),\ }\href@noop {} {\bibinfo {title} {{Excited-state uncertainties in
  lattice-QCD calculations of hadron masses and scattering phase shifts}}}
  (\bibinfo {year} {2026}{\natexlab{a}}),\ \Eprint
  {https://arxiv.org/abs/2601.22273} {arXiv:2601.22273 [hep-lat]} \BibitemShut
  {NoStop}%
\bibitem [{\citenamefont {Detmold}\ \emph
  {et~al.}(2026{\natexlab{b}})\citenamefont {Detmold}, \citenamefont {Grebe},
  \citenamefont {Hackett}, \citenamefont {Illa}, \citenamefont {Perry},
  \citenamefont {Shanahan},\ and\ \citenamefont {Wagman}}]{Detmold:2026vjx}%
  \BibitemOpen
  \bibfield  {author} {\bibinfo {author} {\bibfnamefont {W.}~\bibnamefont
  {Detmold}}, \bibinfo {author} {\bibfnamefont {A.~V.}\ \bibnamefont {Grebe}},
  \bibinfo {author} {\bibfnamefont {D.~C.}\ \bibnamefont {Hackett}}, \bibinfo
  {author} {\bibfnamefont {M.}~\bibnamefont {Illa}}, \bibinfo {author}
  {\bibfnamefont {R.~J.}\ \bibnamefont {Perry}}, \bibinfo {author}
  {\bibfnamefont {P.~E.}\ \bibnamefont {Shanahan}},\ and\ \bibinfo {author}
  {\bibfnamefont {M.~L.}\ \bibnamefont {Wagman}} (\bibinfo {collaboration}
  {NPLQCD}),\ }\href@noop {} {\bibinfo {title} {{Excited-state uncertainties in
  lattice-QCD calculations of multi-hadron systems}}} (\bibinfo {year}
  {2026}{\natexlab{b}}),\ \Eprint {https://arxiv.org/abs/2601.22272}
  {arXiv:2601.22272 [hep-lat]} \BibitemShut {NoStop}%
\bibitem [{\citenamefont {Maiani}\ and\ \citenamefont
  {Testa}(1990)}]{Maiani:1990ca}%
  \BibitemOpen
  \bibfield  {author} {\bibinfo {author} {\bibfnamefont {L.}~\bibnamefont
  {Maiani}}\ and\ \bibinfo {author} {\bibfnamefont {M.}~\bibnamefont {Testa}},\
  }\bibfield  {title} {\bibinfo {title} {{Final state interactions from
  Euclidean correlation functions}},\ }\href
  {https://doi.org/10.1016/0370-2693(90)90695-3} {\bibfield  {journal}
  {\bibinfo  {journal} {Phys. Lett. B}\ }\textbf {\bibinfo {volume} {245}},\
  \bibinfo {pages} {585} (\bibinfo {year} {1990})}\BibitemShut {NoStop}%
\bibitem [{\citenamefont {L{\"u}scher}(1986)}]{Luscher:1986pf}%
  \BibitemOpen
  \bibfield  {author} {\bibinfo {author} {\bibfnamefont {M.}~\bibnamefont
  {L{\"u}scher}},\ }\bibfield  {title} {\bibinfo {title} {{Volume Dependence of
  the Energy Spectrum in Massive Quantum Field Theories. 2. Scattering
  States}},\ }\href {https://doi.org/10.1007/BF01211097} {\bibfield  {journal}
  {\bibinfo  {journal} {Commun. Math. Phys.}\ }\textbf {\bibinfo {volume}
  {105}},\ \bibinfo {pages} {153} (\bibinfo {year} {1986})}\BibitemShut
  {NoStop}%
\bibitem [{\citenamefont {Eliyahu}\ \emph {et~al.}(2020)\citenamefont
  {Eliyahu}, \citenamefont {Bazak},\ and\ \citenamefont
  {Barnea}}]{Eliyahu:2019nkz}%
  \BibitemOpen
  \bibfield  {author} {\bibinfo {author} {\bibfnamefont {M.}~\bibnamefont
  {Eliyahu}}, \bibinfo {author} {\bibfnamefont {B.}~\bibnamefont {Bazak}},\
  and\ \bibinfo {author} {\bibfnamefont {N.}~\bibnamefont {Barnea}},\
  }\bibfield  {title} {\bibinfo {title} {{Extrapolating Lattice QCD Results
  using Effective Field Theory}},\ }\href
  {https://doi.org/10.1103/PhysRevC.102.044003} {\bibfield  {journal} {\bibinfo
   {journal} {Phys. Rev. C}\ }\textbf {\bibinfo {volume} {102}},\ \bibinfo
  {pages} {044003} (\bibinfo {year} {2020})},\ \Eprint
  {https://arxiv.org/abs/1912.07017} {arXiv:1912.07017 [nucl-th]} \BibitemShut
  {NoStop}%
\bibitem [{\citenamefont {Detmold}\ and\ \citenamefont
  {Shanahan}(2021)}]{Detmold:2021oro}%
  \BibitemOpen
  \bibfield  {author} {\bibinfo {author} {\bibfnamefont {W.}~\bibnamefont
  {Detmold}}\ and\ \bibinfo {author} {\bibfnamefont {P.~E.}\ \bibnamefont
  {Shanahan}},\ }\bibfield  {title} {\bibinfo {title} {{Few-nucleon matrix
  elements in pionless effective field theory in a finite volume}},\ }\href
  {https://doi.org/10.1103/PhysRevD.103.074503} {\bibfield  {journal} {\bibinfo
   {journal} {Phys. Rev. D}\ }\textbf {\bibinfo {volume} {103}},\ \bibinfo
  {pages} {074503} (\bibinfo {year} {2021})},\ \Eprint
  {https://arxiv.org/abs/2102.04329} {arXiv:2102.04329 [nucl-th]} \BibitemShut
  {NoStop}%
\bibitem [{\citenamefont {Sun}\ \emph {et~al.}(2022)\citenamefont {Sun},
  \citenamefont {Detmold}, \citenamefont {Luo},\ and\ \citenamefont
  {Shanahan}}]{Sun:2022frr}%
  \BibitemOpen
  \bibfield  {author} {\bibinfo {author} {\bibfnamefont {X.}~\bibnamefont
  {Sun}}, \bibinfo {author} {\bibfnamefont {W.}~\bibnamefont {Detmold}},
  \bibinfo {author} {\bibfnamefont {D.}~\bibnamefont {Luo}},\ and\ \bibinfo
  {author} {\bibfnamefont {P.~E.}\ \bibnamefont {Shanahan}},\ }\bibfield
  {title} {\bibinfo {title} {{Finite-volume pionless effective field theory for
  few-nucleon systems with differentiable programming}},\ }\href
  {https://doi.org/10.1103/PhysRevD.105.074508} {\bibfield  {journal} {\bibinfo
   {journal} {Phys. Rev. D}\ }\textbf {\bibinfo {volume} {105}},\ \bibinfo
  {pages} {074508} (\bibinfo {year} {2022})},\ \Eprint
  {https://arxiv.org/abs/2202.03530} {arXiv:2202.03530 [nucl-th]} \BibitemShut
  {NoStop}%
\bibitem [{\citenamefont {Detmold}\ \emph {et~al.}(2023)\citenamefont
  {Detmold}, \citenamefont {Romero-L{\'o}pez},\ and\ \citenamefont
  {Shanahan}}]{Detmold:2023lwn}%
  \BibitemOpen
  \bibfield  {author} {\bibinfo {author} {\bibfnamefont {W.}~\bibnamefont
  {Detmold}}, \bibinfo {author} {\bibfnamefont {F.}~\bibnamefont
  {Romero-L{\'o}pez}},\ and\ \bibinfo {author} {\bibfnamefont {P.~E.}\
  \bibnamefont {Shanahan}},\ }\bibfield  {title} {\bibinfo {title} {{Constraint
  of pionless EFT using two-nucleon spectra from lattice QCD}},\ }\href
  {https://doi.org/10.1103/PhysRevD.108.034509} {\bibfield  {journal} {\bibinfo
   {journal} {Phys. Rev. D}\ }\textbf {\bibinfo {volume} {108}},\ \bibinfo
  {pages} {034509} (\bibinfo {year} {2023})},\ \Eprint
  {https://arxiv.org/abs/2305.06313} {arXiv:2305.06313 [nucl-th]} \BibitemShut
  {NoStop}%
\bibitem [{\citenamefont {Wagman}(2025)}]{Wagman:2024rid}%
  \BibitemOpen
  \bibfield  {author} {\bibinfo {author} {\bibfnamefont {M.~L.}\ \bibnamefont
  {Wagman}},\ }\bibfield  {title} {\bibinfo {title} {{Lanczos Algorithm, the
  Transfer Matrix, and the Signal-to-Noise Problem}},\ }\href
  {https://doi.org/10.1103/pcvc-734h} {\bibfield  {journal} {\bibinfo
  {journal} {Phys. Rev. Lett.}\ }\textbf {\bibinfo {volume} {134}},\ \bibinfo
  {pages} {241901} (\bibinfo {year} {2025})},\ \Eprint
  {https://arxiv.org/abs/2406.20009} {arXiv:2406.20009 [hep-lat]} \BibitemShut
  {NoStop}%
\bibitem [{\citenamefont {Fleming}(2023)}]{Fleming:2023zml}%
  \BibitemOpen
  \bibfield  {author} {\bibinfo {author} {\bibfnamefont {G.~T.}\ \bibnamefont
  {Fleming}},\ }\bibfield  {title} {\bibinfo {title} {{Beyond Generalized
  Eigenvalues in Lattice Quantum Field Theory}},\ }in\ \href@noop {} {\emph
  {\bibinfo {booktitle} {{40th International Symposium on Lattice Field
  Theory}}}}\ (\bibinfo {year} {2023})\ \Eprint
  {https://arxiv.org/abs/2309.05111} {arXiv:2309.05111 [hep-lat]} \BibitemShut
  {NoStop}%
\bibitem [{\citenamefont {Detmold}\ \emph {et~al.}(2025)\citenamefont
  {Detmold}, \citenamefont {Illa}, \citenamefont {Jay}, \citenamefont
  {Parre\~no}, \citenamefont {Perry}, \citenamefont {Shanahan},\ and\
  \citenamefont {Wagman}}]{Detmold:2024iwz}%
  \BibitemOpen
  \bibfield  {author} {\bibinfo {author} {\bibfnamefont {W.}~\bibnamefont
  {Detmold}}, \bibinfo {author} {\bibfnamefont {M.}~\bibnamefont {Illa}},
  \bibinfo {author} {\bibfnamefont {W.~I.}\ \bibnamefont {Jay}}, \bibinfo
  {author} {\bibfnamefont {A.}~\bibnamefont {Parre\~no}}, \bibinfo {author}
  {\bibfnamefont {R.~J.}\ \bibnamefont {Perry}}, \bibinfo {author}
  {\bibfnamefont {P.~E.}\ \bibnamefont {Shanahan}},\ and\ \bibinfo {author}
  {\bibfnamefont {M.~L.}\ \bibnamefont {Wagman}},\ }\bibfield  {title}
  {\bibinfo {title} {{Constraints on the finite volume two-nucleon spectrum at
  $m_\pi \approx 806$ MeV}},\ }\href
  {https://doi.org/10.1103/PhysRevD.111.114501} {\bibfield  {journal} {\bibinfo
   {journal} {Phys. Rev. D}\ }\textbf {\bibinfo {volume} {111}},\ \bibinfo
  {pages} {114501} (\bibinfo {year} {2025})},\ \Eprint
  {https://arxiv.org/abs/2404.12039} {arXiv:2404.12039 [hep-lat]} \BibitemShut
  {NoStop}%
\bibitem [{\citenamefont {Hansen}\ and\ \citenamefont
  {Peterken}(2024)}]{Hansen:2024cai}%
  \BibitemOpen
  \bibfield  {author} {\bibinfo {author} {\bibfnamefont {M.~T.}\ \bibnamefont
  {Hansen}}\ and\ \bibinfo {author} {\bibfnamefont {T.}~\bibnamefont
  {Peterken}},\ }\href@noop {} {\bibinfo {title} {{Discretization effects in
  finite-volume $2\to2$ scattering}}} (\bibinfo {year} {2024}),\ \Eprint
  {https://arxiv.org/abs/2408.07062} {arXiv:2408.07062 [hep-lat]} \BibitemShut
  {NoStop}%
\bibitem [{\citenamefont {Detmold}\ \emph {et~al.}(2021)\citenamefont
  {Detmold}, \citenamefont {Murphy}, \citenamefont {Pochinsky}, \citenamefont
  {Savage}, \citenamefont {Shanahan},\ and\ \citenamefont
  {Wagman}}]{Detmold:2019fbk}%
  \BibitemOpen
  \bibfield  {author} {\bibinfo {author} {\bibfnamefont {W.}~\bibnamefont
  {Detmold}}, \bibinfo {author} {\bibfnamefont {D.~J.}\ \bibnamefont {Murphy}},
  \bibinfo {author} {\bibfnamefont {A.~V.}\ \bibnamefont {Pochinsky}}, \bibinfo
  {author} {\bibfnamefont {M.~J.}\ \bibnamefont {Savage}}, \bibinfo {author}
  {\bibfnamefont {P.~E.}\ \bibnamefont {Shanahan}},\ and\ \bibinfo {author}
  {\bibfnamefont {M.~L.}\ \bibnamefont {Wagman}},\ }\bibfield  {title}
  {\bibinfo {title} {{Sparsening algorithm for multihadron lattice QCD
  correlation functions}},\ }\href
  {https://doi.org/10.1103/PhysRevD.104.034502} {\bibfield  {journal} {\bibinfo
   {journal} {Phys. Rev. D}\ }\textbf {\bibinfo {volume} {104}},\ \bibinfo
  {pages} {034502} (\bibinfo {year} {2021})},\ \Eprint
  {https://arxiv.org/abs/1908.07050} {arXiv:1908.07050 [hep-lat]} \BibitemShut
  {NoStop}%
\bibitem [{\citenamefont {Detmold}\ \emph {et~al.}(2024)\citenamefont
  {Detmold}, \citenamefont {Jay}, \citenamefont {Kanwar}, \citenamefont
  {Shanahan},\ and\ \citenamefont {Wagman}}]{Detmold:2024ifm}%
  \BibitemOpen
  \bibfield  {author} {\bibinfo {author} {\bibfnamefont {W.}~\bibnamefont
  {Detmold}}, \bibinfo {author} {\bibfnamefont {W.~I.}\ \bibnamefont {Jay}},
  \bibinfo {author} {\bibfnamefont {G.}~\bibnamefont {Kanwar}}, \bibinfo
  {author} {\bibfnamefont {P.~E.}\ \bibnamefont {Shanahan}},\ and\ \bibinfo
  {author} {\bibfnamefont {M.~L.}\ \bibnamefont {Wagman}},\ }\bibfield  {title}
  {\bibinfo {title} {{Multiparticle interpolating operators in quantum field
  theories with cubic symmetry}},\ }\href
  {https://doi.org/10.1103/PhysRevD.109.094516} {\bibfield  {journal} {\bibinfo
   {journal} {Phys. Rev. D}\ }\textbf {\bibinfo {volume} {109}},\ \bibinfo
  {pages} {094516} (\bibinfo {year} {2024})},\ \Eprint
  {https://arxiv.org/abs/2403.00672} {arXiv:2403.00672 [hep-lat]} \BibitemShut
  {NoStop}%
\bibitem [{\citenamefont {Hackett}\ and\ \citenamefont
  {Wagman}(2025{\natexlab{a}})}]{Hackett:2024nbe}%
  \BibitemOpen
  \bibfield  {author} {\bibinfo {author} {\bibfnamefont {D.~C.}\ \bibnamefont
  {Hackett}}\ and\ \bibinfo {author} {\bibfnamefont {M.~L.}\ \bibnamefont
  {Wagman}},\ }\bibfield  {title} {\bibinfo {title} {{Block Lanczos algorithm
  for lattice QCD spectroscopy and matrix elements}},\ }\href
  {https://doi.org/10.1103/fp74-q35q} {\bibfield  {journal} {\bibinfo
  {journal} {Phys. Rev. D}\ }\textbf {\bibinfo {volume} {112}},\ \bibinfo
  {pages} {014514} (\bibinfo {year} {2025}{\natexlab{a}})},\ \Eprint
  {https://arxiv.org/abs/2412.04444} {arXiv:2412.04444 [hep-lat]} \BibitemShut
  {NoStop}%
\bibitem [{\citenamefont {Lanczos}(1950)}]{Lanczos:1950zz}%
  \BibitemOpen
  \bibfield  {author} {\bibinfo {author} {\bibfnamefont {C.}~\bibnamefont
  {Lanczos}},\ }\bibfield  {title} {\bibinfo {title} {{An iteration method for
  the solution of the eigenvalue problem of linear differential and integral
  operators}},\ }\href {https://doi.org/10.6028/jres.045.026} {\bibfield
  {journal} {\bibinfo  {journal} {J. Res. Natl. Bur. Stand. B}\ }\textbf
  {\bibinfo {volume} {45}},\ \bibinfo {pages} {255} (\bibinfo {year}
  {1950})}\BibitemShut {NoStop}%
\bibitem [{\citenamefont {Fischer}\ \emph {et~al.}(2020)\citenamefont
  {Fischer}, \citenamefont {Kostrzewa}, \citenamefont {Ostmeyer}, \citenamefont
  {Ottnad}, \citenamefont {Ueding},\ and\ \citenamefont
  {Urbach}}]{Fischer:2020bgv}%
  \BibitemOpen
  \bibfield  {author} {\bibinfo {author} {\bibfnamefont {M.}~\bibnamefont
  {Fischer}}, \bibinfo {author} {\bibfnamefont {B.}~\bibnamefont {Kostrzewa}},
  \bibinfo {author} {\bibfnamefont {J.}~\bibnamefont {Ostmeyer}}, \bibinfo
  {author} {\bibfnamefont {K.}~\bibnamefont {Ottnad}}, \bibinfo {author}
  {\bibfnamefont {M.}~\bibnamefont {Ueding}},\ and\ \bibinfo {author}
  {\bibfnamefont {C.}~\bibnamefont {Urbach}},\ }\bibfield  {title} {\bibinfo
  {title} {{On the generalised eigenvalue method and its relation to Prony and
  generalised pencil of function methods}},\ }\href
  {https://doi.org/10.1140/epja/s10050-020-00205-w} {\bibfield  {journal}
  {\bibinfo  {journal} {Eur. Phys. J. A}\ }\textbf {\bibinfo {volume} {56}},\
  \bibinfo {pages} {206} (\bibinfo {year} {2020})},\ \Eprint
  {https://arxiv.org/abs/2004.10472} {arXiv:2004.10472 [hep-lat]} \BibitemShut
  {NoStop}%
\bibitem [{\citenamefont {Ostmeyer}\ \emph {et~al.}(2025)\citenamefont
  {Ostmeyer}, \citenamefont {Sen},\ and\ \citenamefont
  {Urbach}}]{Ostmeyer:2024qgu}%
  \BibitemOpen
  \bibfield  {author} {\bibinfo {author} {\bibfnamefont {J.}~\bibnamefont
  {Ostmeyer}}, \bibinfo {author} {\bibfnamefont {A.}~\bibnamefont {Sen}},\ and\
  \bibinfo {author} {\bibfnamefont {C.}~\bibnamefont {Urbach}},\ }\bibfield
  {title} {\bibinfo {title} {{On the equivalence of Prony and Lanczos methods
  for Euclidean correlation functions}},\ }\href
  {https://doi.org/10.1140/epja/s10050-025-01495-8} {\bibfield  {journal}
  {\bibinfo  {journal} {Eur. Phys. J. A}\ }\textbf {\bibinfo {volume} {61}},\
  \bibinfo {pages} {26} (\bibinfo {year} {2025})},\ \Eprint
  {https://arxiv.org/abs/2411.14981} {arXiv:2411.14981 [hep-lat]} \BibitemShut
  {NoStop}%
\bibitem [{\citenamefont {Chakraborty}\ \emph {et~al.}(2025)\citenamefont
  {Chakraborty}, \citenamefont {Sood}, \citenamefont {Radhakrishnan},\ and\
  \citenamefont {Mathur}}]{Chakraborty:2024scw}%
  \BibitemOpen
  \bibfield  {author} {\bibinfo {author} {\bibfnamefont {D.}~\bibnamefont
  {Chakraborty}}, \bibinfo {author} {\bibfnamefont {D.}~\bibnamefont {Sood}},
  \bibinfo {author} {\bibfnamefont {A.}~\bibnamefont {Radhakrishnan}},\ and\
  \bibinfo {author} {\bibfnamefont {N.}~\bibnamefont {Mathur}},\ }\bibfield
  {title} {\bibinfo {title} {{Estimating energy levels from lattice QCD
  correlation functions using a transfer matrix formalism}},\ }\href
  {https://doi.org/10.1103/x3kb-8zw8} {\bibfield  {journal} {\bibinfo
  {journal} {Phys. Rev. D}\ }\textbf {\bibinfo {volume} {112}},\ \bibinfo
  {pages} {074506} (\bibinfo {year} {2025})},\ \Eprint
  {https://arxiv.org/abs/2412.01900} {arXiv:2412.01900 [hep-lat]} \BibitemShut
  {NoStop}%
\bibitem [{\citenamefont {Abbott}\ \emph {et~al.}(2026)\citenamefont {Abbott},
  \citenamefont {Hackett}, \citenamefont {Fleming}, \citenamefont {Pefkou},\
  and\ \citenamefont {Wagman}}]{Abbott:2025yhm}%
  \BibitemOpen
  \bibfield  {author} {\bibinfo {author} {\bibfnamefont {R.}~\bibnamefont
  {Abbott}}, \bibinfo {author} {\bibfnamefont {D.~C.}\ \bibnamefont {Hackett}},
  \bibinfo {author} {\bibfnamefont {G.~T.}\ \bibnamefont {Fleming}}, \bibinfo
  {author} {\bibfnamefont {D.~A.}\ \bibnamefont {Pefkou}},\ and\ \bibinfo
  {author} {\bibfnamefont {M.~L.}\ \bibnamefont {Wagman}},\ }\bibfield  {title}
  {\bibinfo {title} {{Filtered Rayleigh-Ritz and the Prony-Ritz equivalence
  class}},\ }\href {https://doi.org/10.1103/w8h9-rr32} {\bibfield  {journal}
  {\bibinfo  {journal} {Phys. Rev. E}\ }\textbf {\bibinfo {volume} {114}},\
  \bibinfo {pages} {015302} (\bibinfo {year} {2026})},\ \Eprint
  {https://arxiv.org/abs/2503.17357} {arXiv:2503.17357 [hep-lat]} \BibitemShut
  {NoStop}%
\bibitem [{\citenamefont {Golub}(1973)}]{Golub:1973}%
  \BibitemOpen
  \bibfield  {author} {\bibinfo {author} {\bibfnamefont {G.~H.}\ \bibnamefont
  {Golub}},\ }\bibfield  {title} {\bibinfo {title} {Some uses of the {Lanczos}
  algorithm in numerical algebra},\ }in\ \href@noop {} {\emph {\bibinfo
  {booktitle} {{Topics in numerical analysis: Proceedings of the Royal Irish
  Academy Conference on Numerical Analysis, Dublin, 14--18 August, 1972}}}},\
  \bibinfo {editor} {edited by\ \bibinfo {editor} {\bibfnamefont {J.~J.~H.}\
  \bibnamefont {Miller}}}\ (\bibinfo  {publisher} {Academic Press},\ \bibinfo
  {address} {New York, USA},\ \bibinfo {year} {1973})\ pp.\ \bibinfo {pages}
  {173--184}\BibitemShut {NoStop}%
\bibitem [{\citenamefont {Cullum}\ and\ \citenamefont
  {Donath}(1974)}]{Cullum:1974}%
  \BibitemOpen
  \bibfield  {author} {\bibinfo {author} {\bibfnamefont {J.}~\bibnamefont
  {Cullum}}\ and\ \bibinfo {author} {\bibfnamefont {W.~E.}\ \bibnamefont
  {Donath}},\ }\bibfield  {title} {\bibinfo {title} {A block lanczos algorithm
  for computing the q algebraically largest eigenvalues and a corresponding
  eigenspace of large, sparse, real symmetric matrices},\ }in\ \href
  {https://doi.org/10.1109/CDC.1974.270490} {\emph {\bibinfo {booktitle} {1974
  IEEE Conference on Decision and Control including the 13th Symposium on
  Adaptive Processes}}}\ (\bibinfo {year} {1974})\ pp.\ \bibinfo {pages}
  {505--509}\BibitemShut {NoStop}%
\bibitem [{\citenamefont {Golub}\ and\ \citenamefont
  {Underwood}(1977)}]{Golub:1977}%
  \BibitemOpen
  \bibfield  {author} {\bibinfo {author} {\bibfnamefont {G.}~\bibnamefont
  {Golub}}\ and\ \bibinfo {author} {\bibfnamefont {R.}~\bibnamefont
  {Underwood}},\ }\bibfield  {title} {\bibinfo {title} {The block lanczos
  method for computing eigenvalues},\ }in\ \href
  {https://doi.org/https://doi.org/10.1016/B978-0-12-587260-7.50018-2} {\emph
  {\bibinfo {booktitle} {Mathematical Software}}},\ \bibinfo {editor} {edited
  by\ \bibinfo {editor} {\bibfnamefont {J.~R.}\ \bibnamefont {Rice}}}\
  (\bibinfo  {publisher} {Academic Press},\ \bibinfo {year} {1977})\ pp.\
  \bibinfo {pages} {361--377}\BibitemShut {NoStop}%
\bibitem [{\citenamefont {Kim}\ and\ \citenamefont
  {Craig~Jr.}(1988)}]{Kim:1988}%
  \BibitemOpen
  \bibfield  {author} {\bibinfo {author} {\bibfnamefont {H.~M.}\ \bibnamefont
  {Kim}}\ and\ \bibinfo {author} {\bibfnamefont {R.~R.}\ \bibnamefont
  {Craig~Jr.}},\ }\bibfield  {title} {\bibinfo {title} {Structural dynamics
  analysis using an unsymmetric block lanczos algorithm},\ }\href
  {https://doi.org/https://doi.org/10.1002/nme.1620261012} {\bibfield
  {journal} {\bibinfo  {journal} {International Journal for Numerical Methods
  in Engineering}\ }\textbf {\bibinfo {volume} {26}},\ \bibinfo {pages} {2305}
  (\bibinfo {year} {1988})}\BibitemShut {NoStop}%
\bibitem [{\citenamefont {Kim}\ and\ \citenamefont
  {Craig~Jr.}(1990)}]{Kim:1990}%
  \BibitemOpen
  \bibfield  {author} {\bibinfo {author} {\bibfnamefont {H.~M.}\ \bibnamefont
  {Kim}}\ and\ \bibinfo {author} {\bibfnamefont {R.~R.}\ \bibnamefont
  {Craig~Jr.}},\ }\bibfield  {title} {\bibinfo {title} {Computational
  enhancement of an unsymmetric block lanczos algorithm},\ }\href
  {https://doi.org/https://doi.org/10.1002/nme.1620300509} {\bibfield
  {journal} {\bibinfo  {journal} {International Journal for Numerical Methods
  in Engineering}\ }\textbf {\bibinfo {volume} {30}},\ \bibinfo {pages} {1083}
  (\bibinfo {year} {1990})}\BibitemShut {NoStop}%
\bibitem [{\citenamefont {Bai}\ \emph {et~al.}(1999)\citenamefont {Bai},
  \citenamefont {Day},\ and\ \citenamefont {Ye}}]{Bai:1999}%
  \BibitemOpen
  \bibfield  {author} {\bibinfo {author} {\bibfnamefont {Z.}~\bibnamefont
  {Bai}}, \bibinfo {author} {\bibfnamefont {D.}~\bibnamefont {Day}},\ and\
  \bibinfo {author} {\bibfnamefont {Q.}~\bibnamefont {Ye}},\ }\bibfield
  {title} {\bibinfo {title} {Able: An adaptive block lanczos method for
  non-hermitian eigenvalue problems},\ }\href
  {https://doi.org/10.1137/S0895479897317806} {\bibfield  {journal} {\bibinfo
  {journal} {SIAM Journal on Matrix Analysis and Applications}\ }\textbf
  {\bibinfo {volume} {20}},\ \bibinfo {pages} {1060} (\bibinfo {year}
  {1999})}\BibitemShut {NoStop}%
\bibitem [{\citenamefont {Abdel-Rehim}\ \emph {et~al.}(2014)\citenamefont
  {Abdel-Rehim}, \citenamefont {Stathopoulos},\ and\ \citenamefont
  {Orginos}}]{Abdel-Rehim:2014}%
  \BibitemOpen
  \bibfield  {author} {\bibinfo {author} {\bibfnamefont {A.~M.}\ \bibnamefont
  {Abdel-Rehim}}, \bibinfo {author} {\bibfnamefont {A.}~\bibnamefont
  {Stathopoulos}},\ and\ \bibinfo {author} {\bibfnamefont {K.}~\bibnamefont
  {Orginos}},\ }\bibfield  {title} {\bibinfo {title} {Extending the eigcg
  algorithm to nonsymmetric lanczos for linear systems with multiple right-hand
  sides},\ }\href {https://doi.org/https://doi.org/10.1002/nla.1893} {\bibfield
   {journal} {\bibinfo  {journal} {Numerical Linear Algebra with Applications}\
  }\textbf {\bibinfo {volume} {21}},\ \bibinfo {pages} {473} (\bibinfo {year}
  {2014})}\BibitemShut {NoStop}%
\bibitem [{\citenamefont {Prony}(1795)}]{Prony}%
  \BibitemOpen
  \bibfield  {author} {\bibinfo {author} {\bibfnamefont {G.~C. F.~M.}\
  \bibnamefont {Prony}},\ }\href@noop {} {\bibfield  {journal} {\bibinfo
  {journal} {Essai Experimental et Analytique. Journal de l'école
  Polytechnique de Paris}\ }\textbf {\bibinfo {volume} {1}},\ \bibinfo {pages}
  {24} (\bibinfo {year} {1795})}\BibitemShut {NoStop}%
\bibitem [{\citenamefont {Fleming}(2004)}]{Fleming:2004hs}%
  \BibitemOpen
  \bibfield  {author} {\bibinfo {author} {\bibfnamefont {G.~T.}\ \bibnamefont
  {Fleming}},\ }\bibfield  {title} {\bibinfo {title} {{What can lattice QCD
  theorists learn from NMR spectroscopists?}},\ }in\ \href@noop {} {\emph
  {\bibinfo {booktitle} {{3rd International Workshop on Numerical Analysis and
  Lattice QCD}}}}\ (\bibinfo {year} {2004})\ pp.\ \bibinfo {pages} {143--152},\
  \Eprint {https://arxiv.org/abs/hep-lat/0403023} {arXiv:hep-lat/0403023}
  \BibitemShut {NoStop}%
\bibitem [{\citenamefont {Lin}\ and\ \citenamefont {Cohen}(2007)}]{Lin:2007iq}%
  \BibitemOpen
  \bibfield  {author} {\bibinfo {author} {\bibfnamefont {H.-W.}\ \bibnamefont
  {Lin}}\ and\ \bibinfo {author} {\bibfnamefont {S.~D.}\ \bibnamefont
  {Cohen}},\ }\bibfield  {title} {\bibinfo {title} {{Lattice QCD beyond ground
  states}},\ }in\ \href@noop {} {\emph {\bibinfo {booktitle} {{4th
  International Workshop on Numerical Analysis and Lattice QCD}}}}\ (\bibinfo
  {year} {2007})\ \Eprint {https://arxiv.org/abs/0709.1902} {arXiv:0709.1902
  [hep-lat]} \BibitemShut {NoStop}%
\bibitem [{\citenamefont {Beane}\ \emph
  {et~al.}(2009{\natexlab{a}})\citenamefont {Beane}, \citenamefont {Detmold},
  \citenamefont {Luu}, \citenamefont {Orginos}, \citenamefont {Parre\~no},
  \citenamefont {Savage}, \citenamefont {Torok},\ and\ \citenamefont
  {Walker-Loud}}]{Beane:2009kya}%
  \BibitemOpen
  \bibfield  {author} {\bibinfo {author} {\bibfnamefont {S.~R.}\ \bibnamefont
  {Beane}}, \bibinfo {author} {\bibfnamefont {W.}~\bibnamefont {Detmold}},
  \bibinfo {author} {\bibfnamefont {T.~C.}\ \bibnamefont {Luu}}, \bibinfo
  {author} {\bibfnamefont {K.}~\bibnamefont {Orginos}}, \bibinfo {author}
  {\bibfnamefont {A.}~\bibnamefont {Parre\~no}}, \bibinfo {author}
  {\bibfnamefont {M.~J.}\ \bibnamefont {Savage}}, \bibinfo {author}
  {\bibfnamefont {A.}~\bibnamefont {Torok}},\ and\ \bibinfo {author}
  {\bibfnamefont {A.}~\bibnamefont {Walker-Loud}},\ }\bibfield  {title}
  {\bibinfo {title} {{High Statistics Analysis using Anisotropic Clover
  Lattices: (I) Single Hadron Correlation Functions}},\ }\href
  {https://doi.org/10.1103/PhysRevD.79.114502} {\bibfield  {journal} {\bibinfo
  {journal} {Phys. Rev. D}\ }\textbf {\bibinfo {volume} {79}},\ \bibinfo
  {pages} {114502} (\bibinfo {year} {2009}{\natexlab{a}})},\ \Eprint
  {https://arxiv.org/abs/0903.2990} {arXiv:0903.2990 [hep-lat]} \BibitemShut
  {NoStop}%
\bibitem [{\citenamefont {Beane}\ \emph
  {et~al.}(2009{\natexlab{b}})\citenamefont {Beane}, \citenamefont {Detmold},
  \citenamefont {Luu}, \citenamefont {Orginos}, \citenamefont {Parre\~no},
  \citenamefont {Savage}, \citenamefont {Torok},\ and\ \citenamefont
  {Walker-Loud}}]{Beane:2009gs}%
  \BibitemOpen
  \bibfield  {author} {\bibinfo {author} {\bibfnamefont {S.~R.}\ \bibnamefont
  {Beane}}, \bibinfo {author} {\bibfnamefont {W.}~\bibnamefont {Detmold}},
  \bibinfo {author} {\bibfnamefont {T.~C.}\ \bibnamefont {Luu}}, \bibinfo
  {author} {\bibfnamefont {K.}~\bibnamefont {Orginos}}, \bibinfo {author}
  {\bibfnamefont {A.}~\bibnamefont {Parre\~no}}, \bibinfo {author}
  {\bibfnamefont {M.~J.}\ \bibnamefont {Savage}}, \bibinfo {author}
  {\bibfnamefont {A.}~\bibnamefont {Torok}},\ and\ \bibinfo {author}
  {\bibfnamefont {A.}~\bibnamefont {Walker-Loud}},\ }\bibfield  {title}
  {\bibinfo {title} {{High Statistics Analysis using Anisotropic Clover
  Lattices. II. Three-Baryon Systems}},\ }\href
  {https://doi.org/10.1103/PhysRevD.80.074501} {\bibfield  {journal} {\bibinfo
  {journal} {Phys. Rev. D}\ }\textbf {\bibinfo {volume} {80}},\ \bibinfo
  {pages} {074501} (\bibinfo {year} {2009}{\natexlab{b}})},\ \Eprint
  {https://arxiv.org/abs/0905.0466} {arXiv:0905.0466 [hep-lat]} \BibitemShut
  {NoStop}%
\bibitem [{\citenamefont {Fleming}\ \emph {et~al.}(2009)\citenamefont
  {Fleming}, \citenamefont {Cohen}, \citenamefont {Lin},\ and\ \citenamefont
  {Pereyra}}]{Fleming:2009wb}%
  \BibitemOpen
  \bibfield  {author} {\bibinfo {author} {\bibfnamefont {G.~T.}\ \bibnamefont
  {Fleming}}, \bibinfo {author} {\bibfnamefont {S.~D.}\ \bibnamefont {Cohen}},
  \bibinfo {author} {\bibfnamefont {H.-W.}\ \bibnamefont {Lin}},\ and\ \bibinfo
  {author} {\bibfnamefont {V.}~\bibnamefont {Pereyra}},\ }\bibfield  {title}
  {\bibinfo {title} {{Excited-State Effective Masses in Lattice QCD}},\ }\href
  {https://doi.org/10.1103/PhysRevD.80.074506} {\bibfield  {journal} {\bibinfo
  {journal} {Phys. Rev. D}\ }\textbf {\bibinfo {volume} {80}},\ \bibinfo
  {pages} {074506} (\bibinfo {year} {2009})},\ \Eprint
  {https://arxiv.org/abs/0903.2314} {arXiv:0903.2314 [hep-lat]} \BibitemShut
  {NoStop}%
\bibitem [{\citenamefont {Hua}\ and\ \citenamefont {Sarkar}(1989)}]{Hua:1989}%
  \BibitemOpen
  \bibfield  {author} {\bibinfo {author} {\bibfnamefont {Y.}~\bibnamefont
  {Hua}}\ and\ \bibinfo {author} {\bibfnamefont {T.}~\bibnamefont {Sarkar}},\
  }\bibfield  {title} {\bibinfo {title} {Generalized pencil-of-function method
  for extracting poles of an em system from its transient response},\ }\href
  {https://doi.org/10.1109/8.18710} {\bibfield  {journal} {\bibinfo  {journal}
  {IEEE Transactions on Antennas and Propagation}\ }\textbf {\bibinfo {volume}
  {37}},\ \bibinfo {pages} {229} (\bibinfo {year} {1989})}\BibitemShut
  {NoStop}%
\bibitem [{\citenamefont {Sarkar}\ and\ \citenamefont
  {Pereira}(1995)}]{Sarkar:1995}%
  \BibitemOpen
  \bibfield  {author} {\bibinfo {author} {\bibfnamefont {T.}~\bibnamefont
  {Sarkar}}\ and\ \bibinfo {author} {\bibfnamefont {O.}~\bibnamefont
  {Pereira}},\ }\bibfield  {title} {\bibinfo {title} {Using the matrix pencil
  method to estimate the parameters of a sum of complex exponentials},\ }\href
  {https://doi.org/10.1109/74.370583} {\bibfield  {journal} {\bibinfo
  {journal} {IEEE Antennas and Propagation Magazine}\ }\textbf {\bibinfo
  {volume} {37}},\ \bibinfo {pages} {48} (\bibinfo {year} {1995})}\BibitemShut
  {NoStop}%
\bibitem [{\citenamefont {Aubin}\ and\ \citenamefont
  {Orginos}(2011{\natexlab{a}})}]{Aubin:2010jc}%
  \BibitemOpen
  \bibfield  {author} {\bibinfo {author} {\bibfnamefont {C.}~\bibnamefont
  {Aubin}}\ and\ \bibinfo {author} {\bibfnamefont {K.}~\bibnamefont
  {Orginos}},\ }\bibfield  {title} {\bibinfo {title} {{A new approach for Delta
  form factors}},\ }\href {https://doi.org/10.1063/1.3647217} {\bibfield
  {journal} {\bibinfo  {journal} {AIP Conf. Proc.}\ }\textbf {\bibinfo {volume}
  {1374}},\ \bibinfo {pages} {621} (\bibinfo {year} {2011}{\natexlab{a}})},\
  \Eprint {https://arxiv.org/abs/1010.0202} {arXiv:1010.0202 [hep-lat]}
  \BibitemShut {NoStop}%
\bibitem [{\citenamefont {Aubin}\ and\ \citenamefont
  {Orginos}(2011{\natexlab{b}})}]{Aubin:2011zz}%
  \BibitemOpen
  \bibfield  {author} {\bibinfo {author} {\bibfnamefont {C.}~\bibnamefont
  {Aubin}}\ and\ \bibinfo {author} {\bibfnamefont {K.}~\bibnamefont
  {Orginos}},\ }\bibfield  {title} {\bibinfo {title} {{An improved method for
  extracting matrix elements from lattice three-point functions}},\ }\href
  {https://doi.org/10.22323/1.139.0148} {\bibfield  {journal} {\bibinfo
  {journal} {PoS}\ }\textbf {\bibinfo {volume} {LATTICE2011}},\ \bibinfo
  {pages} {148} (\bibinfo {year} {2011}{\natexlab{b}})}\BibitemShut {NoStop}%
\bibitem [{\citenamefont {Hackett}\ and\ \citenamefont
  {Wagman}(2025{\natexlab{b}})}]{Hackett:2024xnx}%
  \BibitemOpen
  \bibfield  {author} {\bibinfo {author} {\bibfnamefont {D.~C.}\ \bibnamefont
  {Hackett}}\ and\ \bibinfo {author} {\bibfnamefont {M.~L.}\ \bibnamefont
  {Wagman}},\ }\bibfield  {title} {\bibinfo {title} {{Lanczos algorithm for
  lattice QCD matrix elements}},\ }\href {https://doi.org/10.1103/zjzt-rv86}
  {\bibfield  {journal} {\bibinfo  {journal} {Phys. Rev. D}\ }\textbf {\bibinfo
  {volume} {112}},\ \bibinfo {pages} {054506} (\bibinfo {year}
  {2025}{\natexlab{b}})},\ \Eprint {https://arxiv.org/abs/2407.21777}
  {arXiv:2407.21777 [hep-lat]} \BibitemShut {NoStop}%
\bibitem [{\citenamefont {Haas}\ and\ \citenamefont
  {Nakatsukasa}(2026)}]{Haas:2025}%
  \BibitemOpen
  \bibfield  {author} {\bibinfo {author} {\bibfnamefont {I.-B.}\ \bibnamefont
  {Haas}}\ and\ \bibinfo {author} {\bibfnamefont {Y.}~\bibnamefont
  {Nakatsukasa}},\ }\bibfield  {title} {\bibinfo {title} {Sharp error bounds
  for approximate eigenvalues and singular values from subspace methods},\
  }\href {https://doi.org/10.1137/25M1764554} {\bibfield  {journal} {\bibinfo
  {journal} {SIAM J. Matrix Anal. Appl.}\ }\textbf {\bibinfo {volume} {47}},\
  \bibinfo {pages} {308} (\bibinfo {year} {2026})},\ \Eprint
  {https://arxiv.org/abs/2506.01207} {arXiv:2506.01207 [math.NA]} \BibitemShut
  {NoStop}%
\bibitem [{\citenamefont {L{\"u}scher}(1991)}]{Luscher:1990ux}%
  \BibitemOpen
  \bibfield  {author} {\bibinfo {author} {\bibfnamefont {M.}~\bibnamefont
  {L{\"u}scher}},\ }\bibfield  {title} {\bibinfo {title} {{Two particle states
  on a torus and their relation to the scattering matrix}},\ }\href
  {https://doi.org/10.1016/0550-3213(91)90366-6} {\bibfield  {journal}
  {\bibinfo  {journal} {Nucl. Phys. B}\ }\textbf {\bibinfo {volume} {354}},\
  \bibinfo {pages} {531} (\bibinfo {year} {1991})}\BibitemShut {NoStop}%
\bibitem [{\citenamefont {Rummukainen}\ and\ \citenamefont
  {Gottlieb}(1995)}]{Rummukainen:1995vs}%
  \BibitemOpen
  \bibfield  {author} {\bibinfo {author} {\bibfnamefont {K.}~\bibnamefont
  {Rummukainen}}\ and\ \bibinfo {author} {\bibfnamefont {S.~A.}\ \bibnamefont
  {Gottlieb}},\ }\bibfield  {title} {\bibinfo {title} {{Resonance scattering
  phase shifts on a nonrest frame lattice}},\ }\href
  {https://doi.org/10.1016/0550-3213(95)00313-H} {\bibfield  {journal}
  {\bibinfo  {journal} {Nucl. Phys. B}\ }\textbf {\bibinfo {volume} {450}},\
  \bibinfo {pages} {397} (\bibinfo {year} {1995})},\ \Eprint
  {https://arxiv.org/abs/hep-lat/9503028} {arXiv:hep-lat/9503028} \BibitemShut
  {NoStop}%
\bibitem [{\citenamefont {Beane}\ \emph {et~al.}(2004)\citenamefont {Beane},
  \citenamefont {Bedaque}, \citenamefont {Parre\~no},\ and\ \citenamefont
  {Savage}}]{Beane:2003da}%
  \BibitemOpen
  \bibfield  {author} {\bibinfo {author} {\bibfnamefont {S.~R.}\ \bibnamefont
  {Beane}}, \bibinfo {author} {\bibfnamefont {P.~F.}\ \bibnamefont {Bedaque}},
  \bibinfo {author} {\bibfnamefont {A.}~\bibnamefont {Parre\~no}},\ and\
  \bibinfo {author} {\bibfnamefont {M.~J.}\ \bibnamefont {Savage}},\ }\bibfield
   {title} {\bibinfo {title} {{Two nucleons on a lattice}},\ }\href
  {https://doi.org/10.1016/j.physletb.2004.02.007} {\bibfield  {journal}
  {\bibinfo  {journal} {Phys. Lett. B}\ }\textbf {\bibinfo {volume} {585}},\
  \bibinfo {pages} {106} (\bibinfo {year} {2004})},\ \Eprint
  {https://arxiv.org/abs/hep-lat/0312004} {arXiv:hep-lat/0312004} \BibitemShut
  {NoStop}%
\bibitem [{\citenamefont {Bedaque}(2004)}]{Bedaque:2004kc}%
  \BibitemOpen
  \bibfield  {author} {\bibinfo {author} {\bibfnamefont {P.~F.}\ \bibnamefont
  {Bedaque}},\ }\bibfield  {title} {\bibinfo {title} {{Aharonov-Bohm effect and
  nucleon nucleon phase shifts on the lattice}},\ }\href
  {https://doi.org/10.1016/j.physletb.2004.04.045} {\bibfield  {journal}
  {\bibinfo  {journal} {Phys. Lett. B}\ }\textbf {\bibinfo {volume} {593}},\
  \bibinfo {pages} {82} (\bibinfo {year} {2004})},\ \Eprint
  {https://arxiv.org/abs/nucl-th/0402051} {arXiv:nucl-th/0402051} \BibitemShut
  {NoStop}%
\bibitem [{\citenamefont {Feng}\ \emph {et~al.}(2004)\citenamefont {Feng},
  \citenamefont {Li},\ and\ \citenamefont {Liu}}]{Feng:2004ua}%
  \BibitemOpen
  \bibfield  {author} {\bibinfo {author} {\bibfnamefont {X.}~\bibnamefont
  {Feng}}, \bibinfo {author} {\bibfnamefont {X.}~\bibnamefont {Li}},\ and\
  \bibinfo {author} {\bibfnamefont {C.}~\bibnamefont {Liu}},\ }\bibfield
  {title} {\bibinfo {title} {{Two particle states in an asymmetric box and the
  elastic scattering phases}},\ }\href
  {https://doi.org/10.1103/PhysRevD.70.014505} {\bibfield  {journal} {\bibinfo
  {journal} {Phys. Rev. D}\ }\textbf {\bibinfo {volume} {70}},\ \bibinfo
  {pages} {014505} (\bibinfo {year} {2004})},\ \Eprint
  {https://arxiv.org/abs/hep-lat/0404001} {arXiv:hep-lat/0404001} \BibitemShut
  {NoStop}%
\bibitem [{\citenamefont {Kim}\ \emph {et~al.}(2005)\citenamefont {Kim},
  \citenamefont {Sachrajda},\ and\ \citenamefont {Sharpe}}]{Kim:2005gf}%
  \BibitemOpen
  \bibfield  {author} {\bibinfo {author} {\bibfnamefont {C.~h.}\ \bibnamefont
  {Kim}}, \bibinfo {author} {\bibfnamefont {C.~T.}\ \bibnamefont {Sachrajda}},\
  and\ \bibinfo {author} {\bibfnamefont {S.~R.}\ \bibnamefont {Sharpe}},\
  }\bibfield  {title} {\bibinfo {title} {{Finite-volume effects for two-hadron
  states in moving frames}},\ }\href
  {https://doi.org/10.1016/j.nuclphysb.2005.08.029} {\bibfield  {journal}
  {\bibinfo  {journal} {Nucl. Phys. B}\ }\textbf {\bibinfo {volume} {727}},\
  \bibinfo {pages} {218} (\bibinfo {year} {2005})},\ \Eprint
  {https://arxiv.org/abs/hep-lat/0507006} {arXiv:hep-lat/0507006} \BibitemShut
  {NoStop}%
\bibitem [{\citenamefont {Christ}\ \emph {et~al.}(2005)\citenamefont {Christ},
  \citenamefont {Kim},\ and\ \citenamefont {Yamazaki}}]{Christ:2005gi}%
  \BibitemOpen
  \bibfield  {author} {\bibinfo {author} {\bibfnamefont {N.~H.}\ \bibnamefont
  {Christ}}, \bibinfo {author} {\bibfnamefont {C.}~\bibnamefont {Kim}},\ and\
  \bibinfo {author} {\bibfnamefont {T.}~\bibnamefont {Yamazaki}},\ }\bibfield
  {title} {\bibinfo {title} {{Finite volume corrections to the two-particle
  decay of states with non-zero momentum}},\ }\href
  {https://doi.org/10.1103/PhysRevD.72.114506} {\bibfield  {journal} {\bibinfo
  {journal} {Phys. Rev. D}\ }\textbf {\bibinfo {volume} {72}},\ \bibinfo
  {pages} {114506} (\bibinfo {year} {2005})},\ \Eprint
  {https://arxiv.org/abs/hep-lat/0507009} {arXiv:hep-lat/0507009} \BibitemShut
  {NoStop}%
\bibitem [{\citenamefont {He}\ \emph {et~al.}(2005)\citenamefont {He},
  \citenamefont {Feng},\ and\ \citenamefont {Liu}}]{He:2005ey}%
  \BibitemOpen
  \bibfield  {author} {\bibinfo {author} {\bibfnamefont {S.}~\bibnamefont
  {He}}, \bibinfo {author} {\bibfnamefont {X.}~\bibnamefont {Feng}},\ and\
  \bibinfo {author} {\bibfnamefont {C.}~\bibnamefont {Liu}},\ }\bibfield
  {title} {\bibinfo {title} {{Two particle states and the S-matrix elements in
  multi-channel scattering}},\ }\href
  {https://doi.org/10.1088/1126-6708/2005/07/011} {\bibfield  {journal}
  {\bibinfo  {journal} {JHEP}\ }\textbf {\bibinfo {volume} {07}},\ \bibinfo
  {pages} {011}},\ \Eprint {https://arxiv.org/abs/hep-lat/0504019}
  {arXiv:hep-lat/0504019} \BibitemShut {NoStop}%
\bibitem [{\citenamefont {Bernard}\ \emph {et~al.}(2008)\citenamefont
  {Bernard}, \citenamefont {Lage}, \citenamefont {Meissner},\ and\
  \citenamefont {Rusetsky}}]{Bernard:2008ax}%
  \BibitemOpen
  \bibfield  {author} {\bibinfo {author} {\bibfnamefont {V.}~\bibnamefont
  {Bernard}}, \bibinfo {author} {\bibfnamefont {M.}~\bibnamefont {Lage}},
  \bibinfo {author} {\bibfnamefont {U.-G.}\ \bibnamefont {Meissner}},\ and\
  \bibinfo {author} {\bibfnamefont {A.}~\bibnamefont {Rusetsky}},\ }\bibfield
  {title} {\bibinfo {title} {{Resonance properties from the finite-volume
  energy spectrum}},\ }\href {https://doi.org/10.1088/1126-6708/2008/08/024}
  {\bibfield  {journal} {\bibinfo  {journal} {JHEP}\ }\textbf {\bibinfo
  {volume} {08}},\ \bibinfo {pages} {024}},\ \Eprint
  {https://arxiv.org/abs/0806.4495} {arXiv:0806.4495 [hep-lat]} \BibitemShut
  {NoStop}%
\bibitem [{\citenamefont {Luu}\ and\ \citenamefont
  {Savage}(2011)}]{Luu:2011ep}%
  \BibitemOpen
  \bibfield  {author} {\bibinfo {author} {\bibfnamefont {T.}~\bibnamefont
  {Luu}}\ and\ \bibinfo {author} {\bibfnamefont {M.~J.}\ \bibnamefont
  {Savage}},\ }\bibfield  {title} {\bibinfo {title} {{Extracting Scattering
  Phase-Shifts in Higher Partial-Waves from Lattice QCD Calculations}},\ }\href
  {https://doi.org/10.1103/PhysRevD.83.114508} {\bibfield  {journal} {\bibinfo
  {journal} {Phys. Rev. D}\ }\textbf {\bibinfo {volume} {83}},\ \bibinfo
  {pages} {114508} (\bibinfo {year} {2011})},\ \Eprint
  {https://arxiv.org/abs/1101.3347} {arXiv:1101.3347 [hep-lat]} \BibitemShut
  {NoStop}%
\bibitem [{\citenamefont {Davoudi}\ and\ \citenamefont
  {Savage}(2011)}]{Davoudi:2011md}%
  \BibitemOpen
  \bibfield  {author} {\bibinfo {author} {\bibfnamefont {Z.}~\bibnamefont
  {Davoudi}}\ and\ \bibinfo {author} {\bibfnamefont {M.~J.}\ \bibnamefont
  {Savage}},\ }\bibfield  {title} {\bibinfo {title} {{Improving the Volume
  Dependence of Two-Body Binding Energies Calculated with Lattice QCD}},\
  }\href {https://doi.org/10.1103/PhysRevD.84.114502} {\bibfield  {journal}
  {\bibinfo  {journal} {Phys. Rev. D}\ }\textbf {\bibinfo {volume} {84}},\
  \bibinfo {pages} {114502} (\bibinfo {year} {2011})},\ \Eprint
  {https://arxiv.org/abs/1108.5371} {arXiv:1108.5371 [hep-lat]} \BibitemShut
  {NoStop}%
\bibitem [{\citenamefont {Leskovec}\ and\ \citenamefont
  {Prelovsek}(2012)}]{Leskovec:2012gb}%
  \BibitemOpen
  \bibfield  {author} {\bibinfo {author} {\bibfnamefont {L.}~\bibnamefont
  {Leskovec}}\ and\ \bibinfo {author} {\bibfnamefont {S.}~\bibnamefont
  {Prelovsek}},\ }\bibfield  {title} {\bibinfo {title} {{Scattering phase
  shifts for two particles of different mass and non-zero total momentum in
  lattice QCD}},\ }\href {https://doi.org/10.1103/PhysRevD.85.114507}
  {\bibfield  {journal} {\bibinfo  {journal} {Phys. Rev. D}\ }\textbf {\bibinfo
  {volume} {85}},\ \bibinfo {pages} {114507} (\bibinfo {year} {2012})},\
  \Eprint {https://arxiv.org/abs/1202.2145} {arXiv:1202.2145 [hep-lat]}
  \BibitemShut {NoStop}%
\bibitem [{\citenamefont {Hansen}\ and\ \citenamefont
  {Sharpe}(2012)}]{Hansen:2012tf}%
  \BibitemOpen
  \bibfield  {author} {\bibinfo {author} {\bibfnamefont {M.~T.}\ \bibnamefont
  {Hansen}}\ and\ \bibinfo {author} {\bibfnamefont {S.~R.}\ \bibnamefont
  {Sharpe}},\ }\bibfield  {title} {\bibinfo {title} {{Multiple-channel
  generalization of Lellouch-L{\"u}scher formula}},\ }\href
  {https://doi.org/10.1103/PhysRevD.86.016007} {\bibfield  {journal} {\bibinfo
  {journal} {Phys. Rev. D}\ }\textbf {\bibinfo {volume} {86}},\ \bibinfo
  {pages} {016007} (\bibinfo {year} {2012})},\ \Eprint
  {https://arxiv.org/abs/1204.0826} {arXiv:1204.0826 [hep-lat]} \BibitemShut
  {NoStop}%
\bibitem [{\citenamefont {Briceno}\ and\ \citenamefont
  {Davoudi}(2013)}]{Briceno:2012yi}%
  \BibitemOpen
  \bibfield  {author} {\bibinfo {author} {\bibfnamefont {R.~A.}\ \bibnamefont
  {Briceno}}\ and\ \bibinfo {author} {\bibfnamefont {Z.}~\bibnamefont
  {Davoudi}},\ }\bibfield  {title} {\bibinfo {title} {{Moving multichannel
  systems in a finite volume with application to proton-proton fusion}},\
  }\href {https://doi.org/10.1103/PhysRevD.88.094507} {\bibfield  {journal}
  {\bibinfo  {journal} {Phys. Rev. D}\ }\textbf {\bibinfo {volume} {88}},\
  \bibinfo {pages} {094507} (\bibinfo {year} {2013})},\ \Eprint
  {https://arxiv.org/abs/1204.1110} {arXiv:1204.1110 [hep-lat]} \BibitemShut
  {NoStop}%
\bibitem [{\citenamefont {Gockeler}\ \emph {et~al.}(2012)\citenamefont
  {Gockeler}, \citenamefont {Horsley}, \citenamefont {Lage}, \citenamefont
  {Meissner}, \citenamefont {Rakow}, \citenamefont {Rusetsky}, \citenamefont
  {Schierholz},\ and\ \citenamefont {Zanotti}}]{Gockeler:2012yj}%
  \BibitemOpen
  \bibfield  {author} {\bibinfo {author} {\bibfnamefont {M.}~\bibnamefont
  {Gockeler}}, \bibinfo {author} {\bibfnamefont {R.}~\bibnamefont {Horsley}},
  \bibinfo {author} {\bibfnamefont {M.}~\bibnamefont {Lage}}, \bibinfo {author}
  {\bibfnamefont {U.~G.}\ \bibnamefont {Meissner}}, \bibinfo {author}
  {\bibfnamefont {P.~E.~L.}\ \bibnamefont {Rakow}}, \bibinfo {author}
  {\bibfnamefont {A.}~\bibnamefont {Rusetsky}}, \bibinfo {author}
  {\bibfnamefont {G.}~\bibnamefont {Schierholz}},\ and\ \bibinfo {author}
  {\bibfnamefont {J.~M.}\ \bibnamefont {Zanotti}},\ }\bibfield  {title}
  {\bibinfo {title} {{Scattering phases for meson and baryon resonances on
  general moving-frame lattices}},\ }\href
  {https://doi.org/10.1103/PhysRevD.86.094513} {\bibfield  {journal} {\bibinfo
  {journal} {Phys. Rev. D}\ }\textbf {\bibinfo {volume} {86}},\ \bibinfo
  {pages} {094513} (\bibinfo {year} {2012})},\ \Eprint
  {https://arxiv.org/abs/1206.4141} {arXiv:1206.4141 [hep-lat]} \BibitemShut
  {NoStop}%
\bibitem [{\citenamefont {Briceno}\ \emph {et~al.}(2013)\citenamefont
  {Briceno}, \citenamefont {Davoudi},\ and\ \citenamefont
  {Luu}}]{Briceno:2013lba}%
  \BibitemOpen
  \bibfield  {author} {\bibinfo {author} {\bibfnamefont {R.~A.}\ \bibnamefont
  {Briceno}}, \bibinfo {author} {\bibfnamefont {Z.}~\bibnamefont {Davoudi}},\
  and\ \bibinfo {author} {\bibfnamefont {T.~C.}\ \bibnamefont {Luu}},\
  }\bibfield  {title} {\bibinfo {title} {{Two-Nucleon Systems in a Finite
  Volume: (I) Quantization Conditions}},\ }\href
  {https://doi.org/10.1103/PhysRevD.88.034502} {\bibfield  {journal} {\bibinfo
  {journal} {Phys. Rev. D}\ }\textbf {\bibinfo {volume} {88}},\ \bibinfo
  {pages} {034502} (\bibinfo {year} {2013})},\ \Eprint
  {https://arxiv.org/abs/1305.4903} {arXiv:1305.4903 [hep-lat]} \BibitemShut
  {NoStop}%
\bibitem [{\citenamefont {Brice{\~n}o}\ \emph {et~al.}(2013)\citenamefont
  {Brice{\~n}o}, \citenamefont {Davoudi}, \citenamefont {Luu},\ and\
  \citenamefont {Savage}}]{Briceno:2013bda}%
  \BibitemOpen
  \bibfield  {author} {\bibinfo {author} {\bibfnamefont {R.~A.}\ \bibnamefont
  {Brice{\~n}o}}, \bibinfo {author} {\bibfnamefont {Z.}~\bibnamefont
  {Davoudi}}, \bibinfo {author} {\bibfnamefont {T.}~\bibnamefont {Luu}},\ and\
  \bibinfo {author} {\bibfnamefont {M.~J.}\ \bibnamefont {Savage}},\ }\bibfield
   {title} {\bibinfo {title} {{Two-nucleon systems in a finite volume. II.
  $^3S_1-^3D_1$ coupled channels and the deuteron}},\ }\href
  {https://doi.org/10.1103/PhysRevD.88.114507} {\bibfield  {journal} {\bibinfo
  {journal} {Phys. Rev. D}\ }\textbf {\bibinfo {volume} {88}},\ \bibinfo
  {pages} {114507} (\bibinfo {year} {2013})},\ \Eprint
  {https://arxiv.org/abs/1309.3556} {arXiv:1309.3556 [hep-lat]} \BibitemShut
  {NoStop}%
\bibitem [{\citenamefont {Briceno}(2014)}]{Briceno:2014oea}%
  \BibitemOpen
  \bibfield  {author} {\bibinfo {author} {\bibfnamefont {R.~A.}\ \bibnamefont
  {Briceno}},\ }\bibfield  {title} {\bibinfo {title} {{Two-particle
  multichannel systems in a finite volume with arbitrary spin}},\ }\href
  {https://doi.org/10.1103/PhysRevD.89.074507} {\bibfield  {journal} {\bibinfo
  {journal} {Phys. Rev. D}\ }\textbf {\bibinfo {volume} {89}},\ \bibinfo
  {pages} {074507} (\bibinfo {year} {2014})},\ \Eprint
  {https://arxiv.org/abs/1401.3312} {arXiv:1401.3312 [hep-lat]} \BibitemShut
  {NoStop}%
\bibitem [{\citenamefont {Morningstar}\ \emph {et~al.}(2017)\citenamefont
  {Morningstar}, \citenamefont {Bulava}, \citenamefont {Singha}, \citenamefont
  {Brett}, \citenamefont {Fallica}, \citenamefont {Hanlon},\ and\ \citenamefont
  {H{\"o}rz}}]{Morningstar:2017spu}%
  \BibitemOpen
  \bibfield  {author} {\bibinfo {author} {\bibfnamefont {C.}~\bibnamefont
  {Morningstar}}, \bibinfo {author} {\bibfnamefont {J.}~\bibnamefont {Bulava}},
  \bibinfo {author} {\bibfnamefont {B.}~\bibnamefont {Singha}}, \bibinfo
  {author} {\bibfnamefont {R.}~\bibnamefont {Brett}}, \bibinfo {author}
  {\bibfnamefont {J.}~\bibnamefont {Fallica}}, \bibinfo {author} {\bibfnamefont
  {A.}~\bibnamefont {Hanlon}},\ and\ \bibinfo {author} {\bibfnamefont
  {B.}~\bibnamefont {H{\"o}rz}},\ }\bibfield  {title} {\bibinfo {title}
  {{Estimating the two-particle $K$-matrix for multiple partial waves and decay
  channels from finite-volume energies}},\ }\href
  {https://doi.org/10.1016/j.nuclphysb.2017.09.014} {\bibfield  {journal}
  {\bibinfo  {journal} {Nucl. Phys. B}\ }\textbf {\bibinfo {volume} {924}},\
  \bibinfo {pages} {477} (\bibinfo {year} {2017})},\ \Eprint
  {https://arxiv.org/abs/1707.05817} {arXiv:1707.05817 [hep-lat]} \BibitemShut
  {NoStop}%
\bibitem [{\citenamefont {Briceno}\ \emph {et~al.}(2018)\citenamefont
  {Briceno}, \citenamefont {Dudek},\ and\ \citenamefont
  {Young}}]{Briceno:2017max}%
  \BibitemOpen
  \bibfield  {author} {\bibinfo {author} {\bibfnamefont {R.~A.}\ \bibnamefont
  {Briceno}}, \bibinfo {author} {\bibfnamefont {J.~J.}\ \bibnamefont {Dudek}},\
  and\ \bibinfo {author} {\bibfnamefont {R.~D.}\ \bibnamefont {Young}},\
  }\bibfield  {title} {\bibinfo {title} {{Scattering processes and resonances
  from lattice QCD}},\ }\href {https://doi.org/10.1103/RevModPhys.90.025001}
  {\bibfield  {journal} {\bibinfo  {journal} {Rev. Mod. Phys.}\ }\textbf
  {\bibinfo {volume} {90}},\ \bibinfo {pages} {025001} (\bibinfo {year}
  {2018})},\ \Eprint {https://arxiv.org/abs/1706.06223} {arXiv:1706.06223
  [hep-lat]} \BibitemShut {NoStop}%
\bibitem [{\citenamefont {Woss}(2019)}]{Woss:2019dnv}%
  \BibitemOpen
  \bibfield  {author} {\bibinfo {author} {\bibfnamefont {A.~J.}\ \bibnamefont
  {Woss}},\ }\emph {\bibinfo {title} {{The scattering of spinning hadrons from
  lattice QCD}}},\ \href {https://doi.org/10.17863/CAM.45966} {Ph.D. thesis},\
  \bibinfo  {school} {Cambridge U., DAMTP} (\bibinfo {year} {2019})\BibitemShut
  {NoStop}%
\bibitem [{\citenamefont {Woss}\ \emph {et~al.}(2020)\citenamefont {Woss},
  \citenamefont {Wilson},\ and\ \citenamefont {Dudek}}]{Woss:2020cmp}%
  \BibitemOpen
  \bibfield  {author} {\bibinfo {author} {\bibfnamefont {A.~J.}\ \bibnamefont
  {Woss}}, \bibinfo {author} {\bibfnamefont {D.~J.}\ \bibnamefont {Wilson}},\
  and\ \bibinfo {author} {\bibfnamefont {J.~J.}\ \bibnamefont {Dudek}}
  (\bibinfo {collaboration} {Hadron Spectrum}),\ }\bibfield  {title} {\bibinfo
  {title} {{Efficient solution of the multichannel L{\"u}scher determinant
  condition through eigenvalue decomposition}},\ }\href
  {https://doi.org/10.1103/PhysRevD.101.114505} {\bibfield  {journal} {\bibinfo
   {journal} {Phys. Rev. D}\ }\textbf {\bibinfo {volume} {101}},\ \bibinfo
  {pages} {114505} (\bibinfo {year} {2020})},\ \Eprint
  {https://arxiv.org/abs/2001.08474} {arXiv:2001.08474 [hep-lat]} \BibitemShut
  {NoStop}%
\bibitem [{\citenamefont {Brent}(1973)}]{Brent:1973}%
  \BibitemOpen
  \bibfield  {author} {\bibinfo {author} {\bibfnamefont {R.~P.}\ \bibnamefont
  {Brent}},\ }\href@noop {} {\emph {\bibinfo {title} {Algorithms for
  Minimization without Derivatives}}}\ (\bibinfo  {publisher} {Prentice-Hall},\
  \bibinfo {address} {Englewood Cliffs, NJ},\ \bibinfo {year}
  {1973})\BibitemShut {NoStop}%
\bibitem [{\citenamefont {Liu}\ \emph {et~al.}(2026)\citenamefont {Liu},
  \citenamefont {Liu}, \citenamefont {Tan}, \citenamefont {Wang}, \citenamefont
  {Yan},\ and\ \citenamefont {Zhu}}]{Liu:2026gxr}%
  \BibitemOpen
  \bibfield  {author} {\bibinfo {author} {\bibfnamefont {H.}~\bibnamefont
  {Liu}}, \bibinfo {author} {\bibfnamefont {L.}~\bibnamefont {Liu}}, \bibinfo
  {author} {\bibfnamefont {J.-X.}\ \bibnamefont {Tan}}, \bibinfo {author}
  {\bibfnamefont {W.}~\bibnamefont {Wang}}, \bibinfo {author} {\bibfnamefont
  {H.}~\bibnamefont {Yan}},\ and\ \bibinfo {author} {\bibfnamefont {Q.-T.}\
  \bibnamefont {Zhu}},\ }\href@noop {} {\bibinfo {title} {{A Lattice QCD study
  of $p-\Lambda$ scattering in continuum and chiral limits}}} (\bibinfo {year}
  {2026}),\ \Eprint {https://arxiv.org/abs/2603.05854} {arXiv:2603.05854
  [hep-lat]} \BibitemShut {NoStop}%
\bibitem [{\citenamefont {Symanzik}(1983)}]{Symanzik:1983dc}%
  \BibitemOpen
  \bibfield  {author} {\bibinfo {author} {\bibfnamefont {K.}~\bibnamefont
  {Symanzik}},\ }\bibfield  {title} {\bibinfo {title} {{Continuum Limit and
  Improved Action in Lattice Theories. 1. Principles and $\varphi^4$ Theory}},\
  }\href {https://doi.org/10.1016/0550-3213(83)90468-6} {\bibfield  {journal}
  {\bibinfo  {journal} {Nucl. Phys. B}\ }\textbf {\bibinfo {volume} {226}},\
  \bibinfo {pages} {187} (\bibinfo {year} {1983})}\BibitemShut {NoStop}%
\bibitem [{\citenamefont {Sharpe}\ and\ \citenamefont
  {Singleton}(1998)}]{Sharpe:1998xm}%
  \BibitemOpen
  \bibfield  {author} {\bibinfo {author} {\bibfnamefont {S.~R.}\ \bibnamefont
  {Sharpe}}\ and\ \bibinfo {author} {\bibfnamefont {R.~L.}\ \bibnamefont
  {Singleton}, \bibfnamefont {Jr}},\ }\bibfield  {title} {\bibinfo {title}
  {{Spontaneous flavor and parity breaking with Wilson fermions}},\ }\href
  {https://doi.org/10.1103/PhysRevD.58.074501} {\bibfield  {journal} {\bibinfo
  {journal} {Phys. Rev. D}\ }\textbf {\bibinfo {volume} {58}},\ \bibinfo
  {pages} {074501} (\bibinfo {year} {1998})},\ \Eprint
  {https://arxiv.org/abs/hep-lat/9804028} {arXiv:hep-lat/9804028} \BibitemShut
  {NoStop}%
\bibitem [{\citenamefont {Dudek}\ \emph {et~al.}(2013)\citenamefont {Dudek},
  \citenamefont {Edwards},\ and\ \citenamefont {Thomas}}]{Dudek:2012xn}%
  \BibitemOpen
  \bibfield  {author} {\bibinfo {author} {\bibfnamefont {J.~J.}\ \bibnamefont
  {Dudek}}, \bibinfo {author} {\bibfnamefont {R.~G.}\ \bibnamefont {Edwards}},\
  and\ \bibinfo {author} {\bibfnamefont {C.~E.}\ \bibnamefont {Thomas}}
  (\bibinfo {collaboration} {Hadron Spectrum}),\ }\bibfield  {title} {\bibinfo
  {title} {{Energy dependence of the $\rho$ resonance in $\pi\pi$ elastic
  scattering from lattice QCD}},\ }\href
  {https://doi.org/10.1103/PhysRevD.87.034505} {\bibfield  {journal} {\bibinfo
  {journal} {Phys. Rev. D}\ }\textbf {\bibinfo {volume} {87}},\ \bibinfo
  {pages} {034505} (\bibinfo {year} {2013})},\ \bibinfo {note} {[Erratum:
  Phys.Rev.D 90, 099902 (2014)]},\ \Eprint {https://arxiv.org/abs/1212.0830}
  {arXiv:1212.0830 [hep-ph]} \BibitemShut {NoStop}%
\bibitem [{\citenamefont {Dudek}\ \emph {et~al.}(2014)\citenamefont {Dudek},
  \citenamefont {Edwards}, \citenamefont {Thomas},\ and\ \citenamefont
  {Wilson}}]{Dudek:2014qha}%
  \BibitemOpen
  \bibfield  {author} {\bibinfo {author} {\bibfnamefont {J.~J.}\ \bibnamefont
  {Dudek}}, \bibinfo {author} {\bibfnamefont {R.~G.}\ \bibnamefont {Edwards}},
  \bibinfo {author} {\bibfnamefont {C.~E.}\ \bibnamefont {Thomas}},\ and\
  \bibinfo {author} {\bibfnamefont {D.~J.}\ \bibnamefont {Wilson}} (\bibinfo
  {collaboration} {Hadron Spectrum}),\ }\bibfield  {title} {\bibinfo {title}
  {{Resonances in coupled $\pi K -\eta K$ scattering from quantum
  chromodynamics}},\ }\href {https://doi.org/10.1103/PhysRevLett.113.182001}
  {\bibfield  {journal} {\bibinfo  {journal} {Phys. Rev. Lett.}\ }\textbf
  {\bibinfo {volume} {113}},\ \bibinfo {pages} {182001} (\bibinfo {year}
  {2014})},\ \Eprint {https://arxiv.org/abs/1406.4158} {arXiv:1406.4158
  [hep-ph]} \BibitemShut {NoStop}%
\bibitem [{\citenamefont {Wilson}\ \emph {et~al.}(2015)\citenamefont {Wilson},
  \citenamefont {Brice\~{n}o}, \citenamefont {Dudek}, \citenamefont {Edwards},\
  and\ \citenamefont {Thomas}}]{Wilson:2015dqa}%
  \BibitemOpen
  \bibfield  {author} {\bibinfo {author} {\bibfnamefont {D.~J.}\ \bibnamefont
  {Wilson}}, \bibinfo {author} {\bibfnamefont {R.~A.}\ \bibnamefont
  {Brice\~{n}o}}, \bibinfo {author} {\bibfnamefont {J.~J.}\ \bibnamefont
  {Dudek}}, \bibinfo {author} {\bibfnamefont {R.~G.}\ \bibnamefont {Edwards}},\
  and\ \bibinfo {author} {\bibfnamefont {C.~E.}\ \bibnamefont {Thomas}},\
  }\bibfield  {title} {\bibinfo {title} {{Coupled $\pi\pi, K\bar{K}$ scattering
  in $P$-wave and the $\rho$ resonance from lattice QCD}},\ }\href
  {https://doi.org/10.1103/PhysRevD.92.094502} {\bibfield  {journal} {\bibinfo
  {journal} {Phys. Rev. D}\ }\textbf {\bibinfo {volume} {92}},\ \bibinfo
  {pages} {094502} (\bibinfo {year} {2015})},\ \Eprint
  {https://arxiv.org/abs/1507.02599} {arXiv:1507.02599 [hep-ph]} \BibitemShut
  {NoStop}%
\bibitem [{\citenamefont {Golub}\ and\ \citenamefont
  {Pereyra}(1973)}]{Golub:1973vp}%
  \BibitemOpen
  \bibfield  {author} {\bibinfo {author} {\bibfnamefont {G.~H.}\ \bibnamefont
  {Golub}}\ and\ \bibinfo {author} {\bibfnamefont {V.}~\bibnamefont
  {Pereyra}},\ }\bibfield  {title} {\bibinfo {title} {{The differentiation of
  pseudo-inverses and nonlinear least squares problems whose variables
  separate}},\ }\href {https://doi.org/10.1137/0710036} {\bibfield  {journal}
  {\bibinfo  {journal} {SIAM J. Numer. Anal.}\ }\textbf {\bibinfo {volume}
  {10}},\ \bibinfo {pages} {413} (\bibinfo {year} {1973})}\BibitemShut
  {NoStop}%
\bibitem [{\citenamefont {Golub}\ and\ \citenamefont
  {Pereyra}(2003)}]{Golub:2003vp}%
  \BibitemOpen
  \bibfield  {author} {\bibinfo {author} {\bibfnamefont {G.}~\bibnamefont
  {Golub}}\ and\ \bibinfo {author} {\bibfnamefont {V.}~\bibnamefont
  {Pereyra}},\ }\bibfield  {title} {\bibinfo {title} {{Separable nonlinear
  least squares: the variable projection method and its applications}},\ }\href
  {https://doi.org/10.1088/0266-5611/19/2/201} {\bibfield  {journal} {\bibinfo
  {journal} {Inverse Problems}\ }\textbf {\bibinfo {volume} {19}},\ \bibinfo
  {pages} {R1} (\bibinfo {year} {2003})}\BibitemShut {NoStop}%
\bibitem [{\citenamefont {Kud{\^{o}}}(1963)}]{Kudo:1963}%
  \BibitemOpen
  \bibfield  {author} {\bibinfo {author} {\bibfnamefont {A.}~\bibnamefont
  {Kud{\^{o}}}},\ }\bibfield  {title} {\bibinfo {title} {A multivariate
  analogue of the one-sided test},\ }\href
  {https://doi.org/10.1093/biomet/50.3-4.403} {\bibfield  {journal} {\bibinfo
  {journal} {Biometrika}\ }\textbf {\bibinfo {volume} {50}},\ \bibinfo {pages}
  {403} (\bibinfo {year} {1963})},\ \Eprint
  {https://arxiv.org/abs/https://academic.oup.com/biomet/article-pdf/50/3-4/403/711360/50-3-4-403.pdf}
  {https://academic.oup.com/biomet/article-pdf/50/3-4/403/711360/50-3-4-403.pdf}
  \BibitemShut {NoStop}%
\bibitem [{\citenamefont {Perlman}(1969)}]{Perlman:1969}%
  \BibitemOpen
  \bibfield  {author} {\bibinfo {author} {\bibfnamefont {M.~D.}\ \bibnamefont
  {Perlman}},\ }\bibfield  {title} {\bibinfo {title} {{One-Sided Testing
  Problems in Multivariate Analysis}},\ }\href
  {https://doi.org/10.1214/aoms/1177697723} {\bibfield  {journal} {\bibinfo
  {journal} {The Annals of Mathematical Statistics}\ }\textbf {\bibinfo
  {volume} {40}},\ \bibinfo {pages} {549 } (\bibinfo {year}
  {1969})}\BibitemShut {NoStop}%
\bibitem [{\citenamefont {Shapiro}(1985)}]{Shapiro:1985}%
  \BibitemOpen
  \bibfield  {author} {\bibinfo {author} {\bibfnamefont {A.}~\bibnamefont
  {Shapiro}},\ }\bibfield  {title} {\bibinfo {title} {Asymptotic distribution
  of test statistics in the analysis of moment structures under inequality
  constraints},\ }\href {https://doi.org/10.1093/biomet/72.1.133} {\bibfield
  {journal} {\bibinfo  {journal} {Biometrika}\ }\textbf {\bibinfo {volume}
  {72}},\ \bibinfo {pages} {133} (\bibinfo {year} {1985})},\ \Eprint
  {https://arxiv.org/abs/https://academic.oup.com/biomet/article-pdf/72/1/133/666790/72-1-133.pdf}
  {https://academic.oup.com/biomet/article-pdf/72/1/133/666790/72-1-133.pdf}
  \BibitemShut {NoStop}%
\bibitem [{\citenamefont {Self}\ and\ \citenamefont {Liang}(1987)}]{Self:1987}%
  \BibitemOpen
  \bibfield  {author} {\bibinfo {author} {\bibfnamefont {S.~G.}\ \bibnamefont
  {Self}}\ and\ \bibinfo {author} {\bibfnamefont {K.-Y.}\ \bibnamefont
  {Liang}},\ }\bibfield  {title} {\bibinfo {title} {Asymptotic properties of
  maximum likelihood estimators and likelihood ratio tests under nonstandard
  conditions},\ }\href {https://doi.org/10.1080/01621459.1987.10478472}
  {\bibfield  {journal} {\bibinfo  {journal} {Journal of the American
  Statistical Association}\ }\textbf {\bibinfo {volume} {82}},\ \bibinfo
  {pages} {605} (\bibinfo {year} {1987})}\BibitemShut {NoStop}%
\bibitem [{\citenamefont {Shapiro}(1988)}]{Shapiro:1988}%
  \BibitemOpen
  \bibfield  {author} {\bibinfo {author} {\bibfnamefont {A.}~\bibnamefont
  {Shapiro}},\ }\bibfield  {title} {\bibinfo {title} {Towards a unified theory
  of inequality constrained testing in multivariate analysis},\ }\href
  {http://www.jstor.org/stable/1403361} {\bibfield  {journal} {\bibinfo
  {journal} {International Statistical Review / Revue Internationale de
  Statistique}\ }\textbf {\bibinfo {volume} {56}},\ \bibinfo {pages} {49}
  (\bibinfo {year} {1988})}\BibitemShut {NoStop}%
\bibitem [{\citenamefont {Brunk}\ \emph {et~al.}(1973)\citenamefont {Brunk},
  \citenamefont {Barlow}, \citenamefont {Bartholomew},\ and\ \citenamefont
  {Bremner}}]{Brunk:1973}%
  \BibitemOpen
  \bibfield  {author} {\bibinfo {author} {\bibfnamefont {H.~D.}\ \bibnamefont
  {Brunk}}, \bibinfo {author} {\bibfnamefont {R.~E.}\ \bibnamefont {Barlow}},
  \bibinfo {author} {\bibfnamefont {D.~J.}\ \bibnamefont {Bartholomew}},\ and\
  \bibinfo {author} {\bibfnamefont {J.~M.}\ \bibnamefont {Bremner}},\
  }\bibfield  {title} {\bibinfo {title} {Statistical inference under order
  restrictions : the theory and application of isotonic regression},\ }\href
  {https://api.semanticscholar.org/CorpusID:120349543} {\bibfield  {journal}
  {\bibinfo  {journal} {International Statistical Review}\ }\textbf {\bibinfo
  {volume} {41}},\ \bibinfo {pages} {395} (\bibinfo {year} {1973})}\BibitemShut
  {NoStop}%
\bibitem [{\citenamefont {Silvapulle}\ and\ \citenamefont
  {Sen}(2011)}]{Silvapulle:2005}%
  \BibitemOpen
  \bibfield  {author} {\bibinfo {author} {\bibfnamefont {M.}~\bibnamefont
  {Silvapulle}}\ and\ \bibinfo {author} {\bibfnamefont {P.}~\bibnamefont
  {Sen}},\ }\href {https://books.google.com/books?id=TEh4fcDVfbQC} {\emph
  {\bibinfo {title} {Constrained Statistical Inference: Order, Inequality, and
  Shape Constraints}}},\ Wiley Series in Probability and Statistics\ (\bibinfo
  {publisher} {Wiley},\ \bibinfo {year} {2011})\BibitemShut {NoStop}%
\bibitem [{\citenamefont {Karush}(1939)}]{Karush:1939}%
  \BibitemOpen
  \bibfield  {author} {\bibinfo {author} {\bibfnamefont {W.}~\bibnamefont
  {Karush}},\ }\bibfield  {title} {\bibinfo {title} {Minima of functions of
  several variables with inequalities as side constraints},\ }\href@noop {}
  {\bibfield  {journal} {\bibinfo  {journal} {M. Sc. Dissertation. Dept. of
  Mathematics, Univ. of Chicago}\ } (\bibinfo {year} {1939})}\BibitemShut
  {NoStop}%
\bibitem [{\citenamefont {Kuhn}\ and\ \citenamefont
  {Tucker}(1951)}]{Kuhn:1951}%
  \BibitemOpen
  \bibfield  {author} {\bibinfo {author} {\bibfnamefont {H.~W.}\ \bibnamefont
  {Kuhn}}\ and\ \bibinfo {author} {\bibfnamefont {A.~W.}\ \bibnamefont
  {Tucker}},\ }\bibfield  {title} {\bibinfo {title} {Nonlinear programming},\
  }in\ \href@noop {} {\emph {\bibinfo {booktitle} {Proceedings of the Second
  Berkeley Symposium on Mathematical Statistics and Probability, 1950}}}\
  (\bibinfo  {publisher} {University of California Press},\ \bibinfo {address}
  {Berkeley and Los Angeles},\ \bibinfo {year} {1951})\ pp.\ \bibinfo {pages}
  {481--492}\BibitemShut {NoStop}%
\bibitem [{\citenamefont {van~der Waerden}(1952)}]{vanderWaerden:1952}%
  \BibitemOpen
  \bibfield  {author} {\bibinfo {author} {\bibfnamefont {B.~L.}\ \bibnamefont
  {van~der Waerden}},\ }\bibfield  {title} {\bibinfo {title} {Order tests for
  the two-sample problem and their power},\ }\href@noop {} {\bibfield
  {journal} {\bibinfo  {journal} {Indagationes Mathematicae}\ }\textbf
  {\bibinfo {volume} {14}},\ \bibinfo {pages} {453} (\bibinfo {year}
  {1952})}\BibitemShut {NoStop}%
\bibitem [{\citenamefont {Lehmann}\ and\ \citenamefont
  {D'Abrera}(1975)}]{Lehmann:1975}%
  \BibitemOpen
  \bibfield  {author} {\bibinfo {author} {\bibfnamefont {E.}~\bibnamefont
  {Lehmann}}\ and\ \bibinfo {author} {\bibfnamefont {H.}~\bibnamefont
  {D'Abrera}},\ }\href {https://books.google.com/books?id=r5AQAQAAIAAJ} {\emph
  {\bibinfo {title} {Nonparametrics: Statistical Methods Based on Ranks}}},\
  Holden-Day series in probability and statistics\ (\bibinfo  {publisher}
  {Holden-Day},\ \bibinfo {year} {1975})\BibitemShut {NoStop}%
\bibitem [{\citenamefont {Kochar}(2001)}]{Kochar:2001}%
  \BibitemOpen
  \bibfield  {author} {\bibinfo {author} {\bibfnamefont {S.}~\bibnamefont
  {Kochar}},\ }\bibfield  {title} {\bibinfo {title} {Theory of rank tests},\
  }\href@noop {} {\bibfield  {journal} {\bibinfo  {journal} {Statistics in
  Medicine}\ }\textbf {\bibinfo {volume} {20}},\ \bibinfo {pages} {1146}
  (\bibinfo {year} {2001})}\BibitemShut {NoStop}%
\bibitem [{\citenamefont {Mahalanobis}(1936)}]{Mahalanobis:1936}%
  \BibitemOpen
  \bibfield  {author} {\bibinfo {author} {\bibfnamefont {P.~C.}\ \bibnamefont
  {Mahalanobis}},\ }\bibfield  {title} {\bibinfo {title} {On the generalized
  distance in statistics},\ }\href@noop {} {\bibfield  {journal} {\bibinfo
  {journal} {Proceedings of the National Institute of Sciences (Calcutta)}\
  }\textbf {\bibinfo {volume} {2}},\ \bibinfo {pages} {49} (\bibinfo {year}
  {1936})}\BibitemShut {NoStop}%
\bibitem [{\citenamefont {Sklar}(1959)}]{Sklar:1959}%
  \BibitemOpen
  \bibfield  {author} {\bibinfo {author} {\bibfnamefont {A.}~\bibnamefont
  {Sklar}},\ }\bibfield  {title} {\bibinfo {title} {Fonctions de
  r{\'e}partition à n dimensions et leurs marges},\ }\href@noop {} {\bibfield
  {journal} {\bibinfo  {journal} {Publ. Inst. Statist. Univ. Paris}\ }\textbf
  {\bibinfo {volume} {8}},\ \bibinfo {pages} {229} (\bibinfo {year}
  {1959})}\BibitemShut {NoStop}%
\bibitem [{\citenamefont {Gill}\ \emph {et~al.}(1981)\citenamefont {Gill},
  \citenamefont {Murray},\ and\ \citenamefont {Wright}}]{Gill:81}%
  \BibitemOpen
  \bibfield  {author} {\bibinfo {author} {\bibfnamefont {P.~E.}\ \bibnamefont
  {Gill}}, \bibinfo {author} {\bibfnamefont {W.}~\bibnamefont {Murray}},\ and\
  \bibinfo {author} {\bibfnamefont {M.~H.}\ \bibnamefont {Wright}},\
  }\href@noop {} {\emph {\bibinfo {title} {Practical optimization}}}\ (\bibinfo
   {publisher} {Academic Press Inc. [Harcourt Brace Jovanovich Publishers]},\
  \bibinfo {address} {London},\ \bibinfo {year} {1981})\ pp.\ \bibinfo {pages}
  {xvi+401}\BibitemShut {NoStop}%
\bibitem [{\citenamefont {Fletcher}(2000)}]{Fletcher:2000}%
  \BibitemOpen
  \bibfield  {author} {\bibinfo {author} {\bibfnamefont {R.}~\bibnamefont
  {Fletcher}},\ }\href {https://books.google.com/books?id=z3m_EAAAQBAJ} {\emph
  {\bibinfo {title} {Practical Methods of Optimization}}}\ (\bibinfo
  {publisher} {Wiley},\ \bibinfo {year} {2000})\BibitemShut {NoStop}%
\bibitem [{\citenamefont {Lawson}\ and\ \citenamefont
  {Hanson}(1995)}]{Lawson:1995}%
  \BibitemOpen
  \bibfield  {author} {\bibinfo {author} {\bibfnamefont {C.~L.}\ \bibnamefont
  {Lawson}}\ and\ \bibinfo {author} {\bibfnamefont {R.~J.}\ \bibnamefont
  {Hanson}},\ }\href@noop {} {\emph {\bibinfo {title} {Solving least squares
  problems}}},\ \bibinfo {series} {Classics in Applied Mathematics},
  Vol.~\bibinfo {volume} {15}\ (\bibinfo  {publisher} {Society for Industrial
  and Applied Mathematics (SIAM)},\ \bibinfo {address} {Philadelphia, PA},\
  \bibinfo {year} {1995})\ pp.\ \bibinfo {pages} {xii+337},\ \bibinfo {note}
  {revised reprint of the 1974 original}\BibitemShut {NoStop}%
\bibitem [{\citenamefont {Wilks}(1938)}]{Wilks:1938}%
  \BibitemOpen
  \bibfield  {author} {\bibinfo {author} {\bibfnamefont {S.~S.}\ \bibnamefont
  {Wilks}},\ }\bibfield  {title} {\bibinfo {title} {The large-sample
  distribution of the likelihood ratio for testing composite hypotheses},\
  }\href@noop {} {\bibfield  {journal} {\bibinfo  {journal} {The Annals of
  Mathematical Statistics}\ }\textbf {\bibinfo {volume} {9}},\ \bibinfo {pages}
  {60} (\bibinfo {year} {1938})}\BibitemShut {NoStop}%
\bibitem [{\citenamefont {Morningstar}\ and\ \citenamefont
  {Peardon}(2004)}]{Morningstar:2003gk}%
  \BibitemOpen
  \bibfield  {author} {\bibinfo {author} {\bibfnamefont {C.}~\bibnamefont
  {Morningstar}}\ and\ \bibinfo {author} {\bibfnamefont {M.~J.}\ \bibnamefont
  {Peardon}},\ }\bibfield  {title} {\bibinfo {title} {{Analytic smearing of
  SU(3) link variables in lattice QCD}},\ }\href
  {https://doi.org/10.1103/PhysRevD.69.054501} {\bibfield  {journal} {\bibinfo
  {journal} {Phys. Rev. D}\ }\textbf {\bibinfo {volume} {69}},\ \bibinfo
  {pages} {054501} (\bibinfo {year} {2004})},\ \Eprint
  {https://arxiv.org/abs/hep-lat/0311018} {arXiv:hep-lat/0311018} \BibitemShut
  {NoStop}%
\bibitem [{\citenamefont {Clark}\ and\ \citenamefont
  {Kennedy}(2007)}]{Clark:2006fx}%
  \BibitemOpen
  \bibfield  {author} {\bibinfo {author} {\bibfnamefont {M.~A.}\ \bibnamefont
  {Clark}}\ and\ \bibinfo {author} {\bibfnamefont {A.~D.}\ \bibnamefont
  {Kennedy}},\ }\bibfield  {title} {\bibinfo {title} {{Accelerating dynamical
  fermion computations using the rational hybrid Monte Carlo (RHMC) algorithm
  with multiple pseudofermion fields}},\ }\href
  {https://doi.org/10.1103/PhysRevLett.98.051601} {\bibfield  {journal}
  {\bibinfo  {journal} {Phys. Rev. Lett.}\ }\textbf {\bibinfo {volume} {98}},\
  \bibinfo {pages} {051601} (\bibinfo {year} {2007})},\ \Eprint
  {https://arxiv.org/abs/hep-lat/0608015} {arXiv:hep-lat/0608015} \BibitemShut
  {NoStop}%
\bibitem [{\citenamefont {Omelyan}\ \emph {et~al.}(2003)\citenamefont
  {Omelyan}, \citenamefont {Mryglod},\ and\ \citenamefont
  {Folk}}]{Omelyan:2002qkh}%
  \BibitemOpen
  \bibfield  {author} {\bibinfo {author} {\bibfnamefont {I.~P.}\ \bibnamefont
  {Omelyan}}, \bibinfo {author} {\bibfnamefont {I.~M.}\ \bibnamefont
  {Mryglod}},\ and\ \bibinfo {author} {\bibfnamefont {R.}~\bibnamefont
  {Folk}},\ }\bibfield  {title} {\bibinfo {title} {{Symplectic analytically
  integrable decomposition algorithms: classification, derivation, and
  application to molecular dynamics, quantum and celestial mechanics
  simulations}},\ }\href {https://doi.org/10.1016/S0010-4655(02)00754-3}
  {\bibfield  {journal} {\bibinfo  {journal} {Comput. Phys. Commun.}\ }\textbf
  {\bibinfo {volume} {151}},\ \bibinfo {pages} {272} (\bibinfo {year}
  {2003})}\BibitemShut {NoStop}%
\bibitem [{\citenamefont {Takaishi}\ and\ \citenamefont
  {de~Forcrand}(2006)}]{Takaishi:2005tz}%
  \BibitemOpen
  \bibfield  {author} {\bibinfo {author} {\bibfnamefont {T.}~\bibnamefont
  {Takaishi}}\ and\ \bibinfo {author} {\bibfnamefont {P.}~\bibnamefont
  {de~Forcrand}},\ }\bibfield  {title} {\bibinfo {title} {{Testing and tuning
  new symplectic integrators for hybrid Monte Carlo algorithm in lattice
  QCD}},\ }\href {https://doi.org/10.1103/PhysRevE.73.036706} {\bibfield
  {journal} {\bibinfo  {journal} {Phys. Rev. E}\ }\textbf {\bibinfo {volume}
  {73}},\ \bibinfo {pages} {036706} (\bibinfo {year} {2006})},\ \Eprint
  {https://arxiv.org/abs/hep-lat/0505020} {arXiv:hep-lat/0505020} \BibitemShut
  {NoStop}%
\bibitem [{\citenamefont {Sexton}\ and\ \citenamefont
  {Weingarten}(1992)}]{Sexton:1992nu}%
  \BibitemOpen
  \bibfield  {author} {\bibinfo {author} {\bibfnamefont {J.~C.}\ \bibnamefont
  {Sexton}}\ and\ \bibinfo {author} {\bibfnamefont {D.~H.}\ \bibnamefont
  {Weingarten}},\ }\bibfield  {title} {\bibinfo {title} {{Hamiltonian evolution
  for the hybrid Monte Carlo algorithm}},\ }\href
  {https://doi.org/10.1016/0550-3213(92)90263-B} {\bibfield  {journal}
  {\bibinfo  {journal} {Nucl. Phys. B}\ }\textbf {\bibinfo {volume} {380}},\
  \bibinfo {pages} {665} (\bibinfo {year} {1992})}\BibitemShut {NoStop}%
\bibitem [{\citenamefont {Aoki}\ \emph {et~al.}(2026)\citenamefont {Aoki} \emph
  {et~al.}}]{FlavourLatticeAveragingGroupFLAG:2024oxs}%
  \BibitemOpen
  \bibfield  {author} {\bibinfo {author} {\bibfnamefont {Y.}~\bibnamefont
  {Aoki}} \emph {et~al.} (\bibinfo {collaboration} {Flavour Lattice Averaging
  Group (FLAG)}),\ }\bibfield  {title} {\bibinfo {title} {{FLAG review 2024}},\
  }\href {https://doi.org/10.1103/nfzp-p5dn} {\bibfield  {journal} {\bibinfo
  {journal} {Phys. Rev. D}\ }\textbf {\bibinfo {volume} {113}},\ \bibinfo
  {pages} {014508} (\bibinfo {year} {2026})},\ \Eprint
  {https://arxiv.org/abs/2411.04268} {arXiv:2411.04268 [hep-lat]} \BibitemShut
  {NoStop}%
\bibitem [{\citenamefont {Bazavov}\ \emph {et~al.}(2026)\citenamefont {Bazavov}
  \emph {et~al.}}]{FermilabLattice:2025dui}%
  \BibitemOpen
  \bibfield  {author} {\bibinfo {author} {\bibfnamefont {A.}~\bibnamefont
  {Bazavov}} \emph {et~al.} (\bibinfo {collaboration} {Fermilab Lattice,
  MILC}),\ }\bibfield  {title} {\bibinfo {title} {{High-precision scale setting
  with the {\ensuremath{\Omega}}-baryon mass and gradient flow}},\ }\href
  {https://doi.org/10.1103/t18c-bpqy} {\bibfield  {journal} {\bibinfo
  {journal} {Phys. Rev. D}\ }\textbf {\bibinfo {volume} {113}},\ \bibinfo
  {pages} {054501} (\bibinfo {year} {2026})},\ \Eprint
  {https://arxiv.org/abs/2509.14367} {arXiv:2509.14367 [hep-lat]} \BibitemShut
  {NoStop}%
\bibitem [{\citenamefont {Gusken}\ \emph {et~al.}(1989)\citenamefont {Gusken},
  \citenamefont {Low}, \citenamefont {Mutter}, \citenamefont {Sommer},
  \citenamefont {Patel},\ and\ \citenamefont {Schilling}}]{Gusken:1989ad}%
  \BibitemOpen
  \bibfield  {author} {\bibinfo {author} {\bibfnamefont {S.}~\bibnamefont
  {Gusken}}, \bibinfo {author} {\bibfnamefont {U.}~\bibnamefont {Low}},
  \bibinfo {author} {\bibfnamefont {K.~H.}\ \bibnamefont {Mutter}}, \bibinfo
  {author} {\bibfnamefont {R.}~\bibnamefont {Sommer}}, \bibinfo {author}
  {\bibfnamefont {A.}~\bibnamefont {Patel}},\ and\ \bibinfo {author}
  {\bibfnamefont {K.}~\bibnamefont {Schilling}},\ }\bibfield  {title} {\bibinfo
  {title} {{Nonsinglet Axial Vector Couplings of the Baryon Octet in Lattice
  {QCD}}},\ }\href {https://doi.org/10.1016/S0370-2693(89)80034-6} {\bibfield
  {journal} {\bibinfo  {journal} {Phys. Lett. B}\ }\textbf {\bibinfo {volume}
  {227}},\ \bibinfo {pages} {266} (\bibinfo {year} {1989})}\BibitemShut
  {NoStop}%
\bibitem [{\citenamefont {Gusken}(1990)}]{Gusken:1989qx}%
  \BibitemOpen
  \bibfield  {author} {\bibinfo {author} {\bibfnamefont {S.}~\bibnamefont
  {Gusken}},\ }\bibfield  {title} {\bibinfo {title} {{A Study of smearing
  techniques for hadron correlation functions}},\ }\href
  {https://doi.org/10.1016/0920-5632(90)90273-W} {\bibfield  {journal}
  {\bibinfo  {journal} {Nucl. Phys. B Proc. Suppl.}\ }\textbf {\bibinfo
  {volume} {17}},\ \bibinfo {pages} {361} (\bibinfo {year} {1990})}\BibitemShut
  {NoStop}%
\bibitem [{\citenamefont {Alexandrou}\ \emph {et~al.}(1991)\citenamefont
  {Alexandrou}, \citenamefont {Jegerlehner}, \citenamefont {G{\"u}sken},
  \citenamefont {Schilling},\ and\ \citenamefont {Sommer}}]{Alexandrou:1990dq}%
  \BibitemOpen
  \bibfield  {author} {\bibinfo {author} {\bibfnamefont {C.}~\bibnamefont
  {Alexandrou}}, \bibinfo {author} {\bibfnamefont {F.}~\bibnamefont
  {Jegerlehner}}, \bibinfo {author} {\bibfnamefont {S.}~\bibnamefont
  {G{\"u}sken}}, \bibinfo {author} {\bibfnamefont {K.}~\bibnamefont
  {Schilling}},\ and\ \bibinfo {author} {\bibfnamefont {R.}~\bibnamefont
  {Sommer}},\ }\bibfield  {title} {\bibinfo {title} {{B meson properties from
  lattice QCD}},\ }\href {https://doi.org/10.1016/0370-2693(91)90219-G}
  {\bibfield  {journal} {\bibinfo  {journal} {Phys. Lett. B}\ }\textbf
  {\bibinfo {volume} {256}},\ \bibinfo {pages} {60} (\bibinfo {year}
  {1991})}\BibitemShut {NoStop}%
\bibitem [{\citenamefont {Jay}\ and\ \citenamefont {Neil}(2021)}]{Jay:2020jkz}%
  \BibitemOpen
  \bibfield  {author} {\bibinfo {author} {\bibfnamefont {W.~I.}\ \bibnamefont
  {Jay}}\ and\ \bibinfo {author} {\bibfnamefont {E.~T.}\ \bibnamefont {Neil}},\
  }\bibfield  {title} {\bibinfo {title} {{Bayesian model averaging for analysis
  of lattice field theory results}},\ }\href
  {https://doi.org/10.1103/PhysRevD.103.114502} {\bibfield  {journal} {\bibinfo
   {journal} {Phys. Rev. D}\ }\textbf {\bibinfo {volume} {103}},\ \bibinfo
  {pages} {114502} (\bibinfo {year} {2021})},\ \Eprint
  {https://arxiv.org/abs/2008.01069} {arXiv:2008.01069 [stat.ME]} \BibitemShut
  {NoStop}%
\bibitem [{\citenamefont {Beane}\ \emph {et~al.}(2014)\citenamefont {Beane},
  \citenamefont {Cohen}, \citenamefont {Detmold}, \citenamefont {Lin},\ and\
  \citenamefont {Savage}}]{Beane:2013kca}%
  \BibitemOpen
  \bibfield  {author} {\bibinfo {author} {\bibfnamefont {S.~R.}\ \bibnamefont
  {Beane}}, \bibinfo {author} {\bibfnamefont {S.~D.}\ \bibnamefont {Cohen}},
  \bibinfo {author} {\bibfnamefont {W.}~\bibnamefont {Detmold}}, \bibinfo
  {author} {\bibfnamefont {H.-W.}\ \bibnamefont {Lin}},\ and\ \bibinfo {author}
  {\bibfnamefont {M.~J.}\ \bibnamefont {Savage}},\ }\bibfield  {title}
  {\bibinfo {title} {{Nuclear $\sigma$ terms and scalar-isoscalar WIMP-nucleus
  interactions from lattice QCD}},\ }\href
  {https://doi.org/10.1103/PhysRevD.89.074505} {\bibfield  {journal} {\bibinfo
  {journal} {Phys. Rev. D}\ }\textbf {\bibinfo {volume} {89}},\ \bibinfo
  {pages} {074505} (\bibinfo {year} {2014})},\ \Eprint
  {https://arxiv.org/abs/1306.6939} {arXiv:1306.6939 [hep-lat]} \BibitemShut
  {NoStop}%
\bibitem [{\citenamefont {Hoffmann}\ \emph {et~al.}(2026)\citenamefont
  {Hoffmann}, \citenamefont {Lowdon},\ and\ \citenamefont
  {Philipsen}}]{Hoffmann:2026tur}%
  \BibitemOpen
  \bibfield  {author} {\bibinfo {author} {\bibfnamefont {J.}~\bibnamefont
  {Hoffmann}}, \bibinfo {author} {\bibfnamefont {P.}~\bibnamefont {Lowdon}},\
  and\ \bibinfo {author} {\bibfnamefont {O.}~\bibnamefont {Philipsen}},\
  }\href@noop {} {\bibinfo {title} {{Resonances at finite temperature from the
  lattice}}} (\bibinfo {year} {2026}),\ \Eprint
  {https://arxiv.org/abs/2607.22346} {arXiv:2607.22346 [hep-lat]} \BibitemShut
  {NoStop}%
\bibitem [{\citenamefont {Green}(2026)}]{Green:2025rel}%
  \BibitemOpen
  \bibfield  {author} {\bibinfo {author} {\bibfnamefont {J.~R.}\ \bibnamefont
  {Green}},\ }\bibfield  {title} {\bibinfo {title} {{Status of two-baryon
  scattering in lattice QCD}},\ }\href {https://doi.org/10.22323/1.479.0019}
  {\bibfield  {journal} {\bibinfo  {journal} {PoS}\ }\textbf {\bibinfo {volume}
  {CD2024}},\ \bibinfo {pages} {019} (\bibinfo {year} {2026})},\ \Eprint
  {https://arxiv.org/abs/2502.15546} {arXiv:2502.15546 [hep-lat]} \BibitemShut
  {NoStop}%
\bibitem [{\citenamefont {Edwards}\ and\ \citenamefont
  {Joo}(2005)}]{Edwards:2004sx}%
  \BibitemOpen
  \bibfield  {author} {\bibinfo {author} {\bibfnamefont {R.~G.}\ \bibnamefont
  {Edwards}}\ and\ \bibinfo {author} {\bibfnamefont {B.}~\bibnamefont {Joo}}
  (\bibinfo {collaboration} {SciDAC, LHPC, UKQCD}),\ }\bibfield  {title}
  {\bibinfo {title} {{The Chroma software system for lattice QCD}},\ }\href
  {https://doi.org/10.1016/j.nuclphysbps.2004.11.254} {\bibfield  {journal}
  {\bibinfo  {journal} {Nucl. Phys. B Proc. Suppl.}\ }\textbf {\bibinfo
  {volume} {140}},\ \bibinfo {pages} {832} (\bibinfo {year} {2005})},\ \Eprint
  {https://arxiv.org/abs/hep-lat/0409003} {arXiv:hep-lat/0409003} \BibitemShut
  {NoStop}%
\bibitem [{\citenamefont {Grebe}(2026)}]{qc}%
  \BibitemOpen
  \bibfield  {author} {\bibinfo {author} {\bibfnamefont {A.~V.}\ \bibnamefont
  {Grebe}},\ }\href {https://arxiv.org/abs/2610.35526} {\bibinfo {title}
  {Toward compute-bound lattice-{QCD} software}} (\bibinfo {year} {2026}),\
  \Eprint {https://arxiv.org/abs/2610.35526} {arXiv:2610.35526 [hep-lat]}
  \BibitemShut {NoStop}%
\bibitem [{\citenamefont {Winter}\ \emph {et~al.}(2014)\citenamefont {Winter},
  \citenamefont {Clark}, \citenamefont {Edwards},\ and\ \citenamefont
  {Jo{\'o}}}]{Winter:2014dka}%
  \BibitemOpen
  \bibfield  {author} {\bibinfo {author} {\bibfnamefont {F.~T.}\ \bibnamefont
  {Winter}}, \bibinfo {author} {\bibfnamefont {M.~A.}\ \bibnamefont {Clark}},
  \bibinfo {author} {\bibfnamefont {R.~G.}\ \bibnamefont {Edwards}},\ and\
  \bibinfo {author} {\bibfnamefont {B.}~\bibnamefont {Jo{\'o}}},\ }\bibfield
  {title} {\bibinfo {title} {{A Framework for Lattice QCD Calculations on
  GPUs}},\ }in\ \href {https://doi.org/10.1109/IPDPS.2014.112} {\emph {\bibinfo
  {booktitle} {{28th IEEE International Parallel and Distributed Processing
  Symposium}}}}\ (\bibinfo {year} {2014})\ \Eprint
  {https://arxiv.org/abs/1408.5925} {arXiv:1408.5925 [hep-lat]} \BibitemShut
  {NoStop}%
\bibitem [{\citenamefont {Jo\'o}\ \emph {et~al.}(2016)\citenamefont {Jo\'o},
  \citenamefont {Kalamkar}, \citenamefont {Kurth}, \citenamefont
  {Vaidyanathan},\ and\ \citenamefont {Walden}}]{qphix}%
  \BibitemOpen
  \bibfield  {author} {\bibinfo {author} {\bibfnamefont {B.}~\bibnamefont
  {Jo\'o}}, \bibinfo {author} {\bibfnamefont {D.~D.}\ \bibnamefont {Kalamkar}},
  \bibinfo {author} {\bibfnamefont {T.}~\bibnamefont {Kurth}}, \bibinfo
  {author} {\bibfnamefont {K.}~\bibnamefont {Vaidyanathan}},\ and\ \bibinfo
  {author} {\bibfnamefont {A.}~\bibnamefont {Walden}},\ }\bibfield  {title}
  {\bibinfo {title} {Optimizing {W}ilson-{D}irac operator and linear solvers
  for {I}ntel {KNL}},\ }in\ \href@noop {} {\emph {\bibinfo {booktitle} {Proc.
  ISC High Performance 2016}}},\ \bibinfo {series} {LNCS}, Vol.\ \bibinfo
  {volume} {9945}\ (\bibinfo  {publisher} {Springer},\ \bibinfo {year} {2016})\
  pp.\ \bibinfo {pages} {415--427}\BibitemShut {NoStop}%
\bibitem [{\citenamefont {Clark}\ \emph {et~al.}(2010)\citenamefont {Clark},
  \citenamefont {Babich}, \citenamefont {Barros}, \citenamefont {Brower},\ and\
  \citenamefont {Rebbi}}]{Clark:2009wm}%
  \BibitemOpen
  \bibfield  {author} {\bibinfo {author} {\bibfnamefont {M.~A.}\ \bibnamefont
  {Clark}}, \bibinfo {author} {\bibfnamefont {R.}~\bibnamefont {Babich}},
  \bibinfo {author} {\bibfnamefont {K.}~\bibnamefont {Barros}}, \bibinfo
  {author} {\bibfnamefont {R.~C.}\ \bibnamefont {Brower}},\ and\ \bibinfo
  {author} {\bibfnamefont {C.}~\bibnamefont {Rebbi}} (\bibinfo {collaboration}
  {QUDA}),\ }\bibfield  {title} {\bibinfo {title} {{Solving Lattice QCD systems
  of equations using mixed precision solvers on GPUs}},\ }\href
  {https://doi.org/10.1016/j.cpc.2010.05.002} {\bibfield  {journal} {\bibinfo
  {journal} {Comput. Phys. Commun.}\ }\textbf {\bibinfo {volume} {181}},\
  \bibinfo {pages} {1517} (\bibinfo {year} {2010})},\ \Eprint
  {https://arxiv.org/abs/0911.3191} {arXiv:0911.3191 [hep-lat]} \BibitemShut
  {NoStop}%
\bibitem [{\citenamefont {Babich}\ \emph {et~al.}(2010)\citenamefont {Babich},
  \citenamefont {Clark},\ and\ \citenamefont {Joo}}]{Babich:2010mu}%
  \BibitemOpen
  \bibfield  {author} {\bibinfo {author} {\bibfnamefont {R.}~\bibnamefont
  {Babich}}, \bibinfo {author} {\bibfnamefont {M.~A.}\ \bibnamefont {Clark}},\
  and\ \bibinfo {author} {\bibfnamefont {B.}~\bibnamefont {Joo}},\ }\bibfield
  {title} {\bibinfo {title} {{Parallelizing the QUDA Library for Multi-GPU
  Calculations in Lattice Quantum Chromodynamics}},\ }in\ \href
  {https://doi.org/10.1109/SC.2010.40} {\emph {\bibinfo {booktitle} {{The
  International Conference for High Performance Computing, Networking, Storage
  and Analysis}}}}\ (\bibinfo {year} {2010})\ \Eprint
  {https://arxiv.org/abs/1011.0024} {arXiv:1011.0024 [hep-lat]} \BibitemShut
  {NoStop}%
\bibitem [{\citenamefont {de~Swart}(1963)}]{RevModPhys.35.916}%
  \BibitemOpen
  \bibfield  {author} {\bibinfo {author} {\bibfnamefont {J.~J.}\ \bibnamefont
  {de~Swart}},\ }\bibfield  {title} {\bibinfo {title} {The octet model and its
  clebsch-gordan coefficients},\ }\href
  {https://doi.org/10.1103/RevModPhys.35.916} {\bibfield  {journal} {\bibinfo
  {journal} {Rev. Mod. Phys.}\ }\textbf {\bibinfo {volume} {35}},\ \bibinfo
  {pages} {916} (\bibinfo {year} {1963})}\BibitemShut {NoStop}%
\bibitem [{\citenamefont {Inoue}\ \emph {et~al.}(2010)\citenamefont {Inoue},
  \citenamefont {Ishii}, \citenamefont {Aoki}, \citenamefont {Doi},
  \citenamefont {Hatsuda}, \citenamefont {Ikeda}, \citenamefont {Murano},
  \citenamefont {Nemura},\ and\ \citenamefont {Sasaki}}]{Inoue:2010hs}%
  \BibitemOpen
  \bibfield  {author} {\bibinfo {author} {\bibfnamefont {T.}~\bibnamefont
  {Inoue}}, \bibinfo {author} {\bibfnamefont {N.}~\bibnamefont {Ishii}},
  \bibinfo {author} {\bibfnamefont {S.}~\bibnamefont {Aoki}}, \bibinfo {author}
  {\bibfnamefont {T.}~\bibnamefont {Doi}}, \bibinfo {author} {\bibfnamefont
  {T.}~\bibnamefont {Hatsuda}}, \bibinfo {author} {\bibfnamefont
  {Y.}~\bibnamefont {Ikeda}}, \bibinfo {author} {\bibfnamefont
  {K.}~\bibnamefont {Murano}}, \bibinfo {author} {\bibfnamefont
  {H.}~\bibnamefont {Nemura}},\ and\ \bibinfo {author} {\bibfnamefont
  {K.}~\bibnamefont {Sasaki}} (\bibinfo {collaboration} {HAL QCD}),\ }\bibfield
   {title} {\bibinfo {title} {{Baryon-Baryon Interactions in the Flavor SU(3)
  Limit from Full QCD Simulations on the Lattice}},\ }\href
  {https://doi.org/10.1143/PTP.124.591} {\bibfield  {journal} {\bibinfo
  {journal} {Prog. Theor. Phys.}\ }\textbf {\bibinfo {volume} {124}},\ \bibinfo
  {pages} {591} (\bibinfo {year} {2010})},\ \Eprint
  {https://arxiv.org/abs/1007.3559} {arXiv:1007.3559 [hep-lat]} \BibitemShut
  {NoStop}%
\bibitem [{\citenamefont {Savage}\ and\ \citenamefont
  {Wise}(1996)}]{Savage:1995kv}%
  \BibitemOpen
  \bibfield  {author} {\bibinfo {author} {\bibfnamefont {M.~J.}\ \bibnamefont
  {Savage}}\ and\ \bibinfo {author} {\bibfnamefont {M.~B.}\ \bibnamefont
  {Wise}},\ }\bibfield  {title} {\bibinfo {title} {{Hyperon masses in nuclear
  matter}},\ }\href {https://doi.org/10.1103/PhysRevD.53.349} {\bibfield
  {journal} {\bibinfo  {journal} {Phys. Rev. D}\ }\textbf {\bibinfo {volume}
  {53}},\ \bibinfo {pages} {349} (\bibinfo {year} {1996})},\ \Eprint
  {https://arxiv.org/abs/hep-ph/9507288} {arXiv:hep-ph/9507288} \BibitemShut
  {NoStop}%
\bibitem [{\citenamefont {Frigo}\ and\ \citenamefont {Johnson}(2005)}]{fftw}%
  \BibitemOpen
  \bibfield  {author} {\bibinfo {author} {\bibfnamefont {M.}~\bibnamefont
  {Frigo}}\ and\ \bibinfo {author} {\bibfnamefont {S.~G.}\ \bibnamefont
  {Johnson}},\ }\bibfield  {title} {\bibinfo {title} {{The Design and
  Implementation of FFTW3}},\ }\href
  {https://doi.org/10.1109/JPROC.2004.840301} {\bibfield  {journal} {\bibinfo
  {journal} {Proc. IEEE}\ }\textbf {\bibinfo {volume} {93}},\ \bibinfo {pages}
  {216} (\bibinfo {year} {2005})}\BibitemShut {NoStop}%
\bibitem [{\citenamefont {{NVIDIA Corporation}}(2025)}]{cuda}%
  \BibitemOpen
  \bibfield  {author} {\bibinfo {author} {\bibnamefont {{NVIDIA
  Corporation}}},\ }\href@noop {} {\bibinfo {title} {{CUDA} toolkit 12.9}},\
  \bibinfo {howpublished} {\url{https://developer.nvidia.com/cuda-toolkit}}
  (\bibinfo {year} {2025})\BibitemShut {NoStop}%
\bibitem [{\citenamefont {van~der Vaart}\ and\ \citenamefont
  {Wellner}(2023)}]{vanderVaart:2011}%
  \BibitemOpen
  \bibfield  {author} {\bibinfo {author} {\bibfnamefont {A.}~\bibnamefont
  {van~der Vaart}}\ and\ \bibinfo {author} {\bibfnamefont {J.}~\bibnamefont
  {Wellner}},\ }\href {https://books.google.com/books?id=ZiwN0AEACAAJ} {\emph
  {\bibinfo {title} {Weak Convergence and Empirical Processes: With
  Applications to Statistics}}},\ Springer Series in Statistics\ (\bibinfo
  {publisher} {Springer},\ \bibinfo {year} {2023})\BibitemShut {NoStop}%
\end{thebibliography}%

\end{document}